\documentclass[10pt]{article}
\usepackage{fullpage}

\makeatletter\providecommand{\bstctlcite}[1]{\@bsphack\if@filesw\immediate\write\@auxout{\string\citation{#1}}\fi\@esphack}\makeatother
\providecommand{\appendices}{\appendix}
\def\fullversion{} %
\makeatletter\def\appref@check#1#2\relax{\ifnum`#1>64 Appendix~\else\S\fi}
\newcommand{\appref}[1]{\edef\appref@n{\getrefnumber{#1}}\expandafter\appref@check\appref@n\relax\ref{#1}}\makeatother
\AtBeginDocument{\let\fullorigtable\table\let\fullorigendtable\endtable\renewenvironment{table}[1][]{\fullorigtable[!tb]}{\fullorigendtable}\expandafter\let\expandafter\fullorigtables\csname table*\endcsname\expandafter\let\expandafter\fullorigendtables\csname endtable*\endcsname\renewenvironment{table*}[1][]{\fullorigtables[!tb]}{\fullorigendtables}}
\AtBeginDocument{\let\fullorigfigure\figure\let\fullorigendfigure\endfigure\renewenvironment{figure}[1][]{\fullorigfigure[!tbp]}{\fullorigendfigure}\expandafter\let\expandafter\fullorigfigures\csname figure*\endcsname\expandafter\let\expandafter\fullorigendfigures\csname endfigure*\endcsname\renewenvironment{figure*}[1][]{\fullorigfigures[!tbp]}{\fullorigendfigures}}

\usepackage[T1]{fontenc}

\usepackage{amsmath,amssymb,amsthm,mathtools}
\usepackage{booktabs}
\usepackage{capt-of}
\usepackage{enumitem}
\usepackage{listings}
\usepackage{longtable}
\usepackage{tabularx}
\usepackage{fontawesome5}

\usepackage{float}
\usepackage{placeins}
\makeatletter
\if@twocolumn
  \newenvironment{widefig}{\begin{figure*}[!tp]}{\end{figure*}}
\else
  \newenvironment{widefig}{\begin{figure}[H]}{\end{figure}}
\fi
\makeatother
\usepackage{pifont}
\usepackage{tikz}
\usepackage{xcolor}
\usepackage{url}
\usepackage{adjustbox}
\newcommand{\cmark}
{\textcolor{green!55!black}{$\checkmark$}}
\newcommand{\xmark}{\textcolor{red!80!black}{$\times$}}
\newcommand{\pmark}{\textcolor{orange}{$\sim$}}
\usetikzlibrary{arrows.meta,positioning,fit,backgrounds,calc}
\newcommand{\nohyph}{\hyphenpenalty=10000\exhyphenpenalty=10000\relax}
\usepackage[colorlinks=true,linkcolor=blue!50!black,citecolor=blue!50!black,urlcolor=blue!50!black]{hyperref}
\usepackage{xurl}
\usepackage{xparse}

\newsavebox{\capmeasure}
\newlength{\fighmax}

\ExplSyntaxOn

\cs_new_eq:NN \ieee_original_paragraph \paragraph

\cs_new_protected:Npn \ieee_strip_final_period:N #1
  {
    \regex_replace_once:nnN { \. \s* \Z } { } #1
  }

\RenewDocumentCommand{\paragraph}{s o m}
  {
    \tl_set:Nn \l_tmpa_tl {#3}
    \ieee_strip_final_period:N \l_tmpa_tl

    \IfNoValueTF{#2}
      {
        \IfBooleanTF{#1}
          { \ieee_original_paragraph*{\tl_use:N \l_tmpa_tl} }
          { \ieee_original_paragraph{\tl_use:N \l_tmpa_tl} }
      }
      {
        \tl_set:Nn \l_tmpb_tl {#2}
        \ieee_strip_final_period:N \l_tmpb_tl
        \IfBooleanTF{#1}
          { \ieee_original_paragraph*[\tl_use:N \l_tmpb_tl]{\tl_use:N \l_tmpa_tl} }
          { \ieee_original_paragraph[\tl_use:N \l_tmpb_tl]{\tl_use:N \l_tmpa_tl} }
      }
  }

\ExplSyntaxOff
\newcommand{\AIS}{\mathsf{AuTHENA}}
\newcommand{\OTT}{\mathsf{OTT}}
\newcommand{\user}{\mathsf{U}}
\newcommand{\agent}{\mathsf{A}}
\newcommand{\verifier}{\mathsf{V}}
\newcommand{\ca}{\mathsf{IS}}
\newcommand{\regA}{\mathcal{B}_{\mathsf{I}}}
\newcommand{\regT}{\mathcal{B}_{\mathsf{T}}}

\newcommand{\IT}{\mathsf{IT}}
\newcommand{\TT}{\mathsf{TT}}
\newcommand{\SI}{S_{\mathsf{I}}}
\newcommand{\ST}{S_{\mathsf{T}}}
\newcommand{\tid}{\mathsf{tid}}
\newcommand{\pk}{\mathsf{pk}}
\newcommand{\sk}{\mathsf{sk}}
\newcommand{\cert}{\mathsf{KB}}
\newcommand{\ubind}{\cert_\user}
\newcommand{\Sig}{\mathsf{Sig}}
\newcommand{\Gen}{\mathsf{Gen}}
\newcommand{\Sign}{\mathsf{Sign}}

\newcommand{\Mact}{M_{\mathsf{act}}}
\newcommand{\Vrfy}{\mathsf{Vrfy}}
\newcommand{\Adm}{\mathsf{Adm}}
\newcommand{\aid}{\mathsf{aid}}
\newcommand{\IsCons}{\texttt{IsConsistent}}
\newcommand{\lab}[1]{\texttt{"#1"}}
\newcommand{\adv}{\mathcal{A}}
\newcommand{\B}{\mathcal{R}}
\newcommand{\negl}{\mathsf{negl}}
\newcommand{\Adv}{\mathsf{Adv}}

\theoremstyle{definition}
\newtheorem{definition}{Definition}
\newtheorem{construction}{Construction}
\newtheorem{remark}{Remark}
\theoremstyle{plain}
\newtheorem{theorem}{Theorem}

\newtheorem{corollary}{Corollary}
\newcommand{\insupp}[2]{\appref{#1}}
\newcommand{\yes}{\ding{51}}
\newcommand{\no}{\ding{55}}
\AtBeginDocument{\renewcommand{\cmark}{\yes}\renewcommand{\pmark}{\half}\renewcommand{\xmark}{\no}}
\usepackage{accsupp}
\DeclareRobustCommand{\half}{\BeginAccSupp{method=plain,ActualText=partial}\tikz[baseline=-0.6ex]{\draw (0,0) circle (0.6ex);
  \fill (0,-0.6ex) arc (-90:90:0.6ex) -- cycle;}\EndAccSupp{}}

\newcommand{\sys}{\textsc{AuTHENA}}
\newif\ifsinglecolumn
\singlecolumntrue

\title{ \sys{}: Verifiable Identity, Delegation, and Mandates\\for Autonomous AI Agents}

\author{Yue Guo,
Harish Karthikeyan,
Leo de Castro,
Antigoni Polychroniadou,
 Larry Ray Voss,\\ Jeremy Wimmer, Brenden Lane, Zack Anderson, Sumitra Ganesh\\[2pt]
\small JPMorgan Chase $\&$ Co}

\hypersetup{pdftitle={AuTHENA: Verifiable Identity, Delegation, and Mandates for Autonomous AI Agents},pdfauthor={Anonymous}}

\makeatletter
\newcommand\boldparagraph{\@startsection{paragraph}{4}{\z@}%
  {1.2ex plus 0.4ex minus 0.2ex}{-0.6em}{\normalfont\normalsize\bfseries}}
\makeatother
\ExplSyntaxOn
\cs_set_eq:NN \ieee_original_paragraph \boldparagraph
\ExplSyntaxOff

\begin{document}
\bstctlcite{BSTcontrol}
\maketitle

\begin{abstract}
AI agents increasingly act on users' behalf. They access accounts, make
purchases, and spawn sub-agents. Yet deployed systems commonly hand agents the
user's full credentials. That leaves no way to tell user actions from agent
actions, to limit what an agent may do, or to prove that a human approved a
consequential action. Current proposals and standards, including Amazon
AgentCore and the Personal Agent Protocol (PAP, also known as Poppy) introduced
by Sierra AI and Meta, do not fully address these gaps.

We present AuTHENA, a four step framework for trusted agent execution. In addition, AuTHENA is designed so that agents hold no long-lived
cryptographic keys. Each
agent acts with a short-lived \emph{scope token}: an OAuth~2.0 token extended to
carry a fine-grained, machine-readable verifiable \emph{scope}, which is the set
of actions the user has authorized. The scope token is bound to the user, the
agent's operator. In use cases involving sensitive information, zero-knowledge
proofs enable relying parties to verify that an action falls within the
authorized scope without revealing sensitive intent values or features.

We implemented and tested \sys{}, an end-to-end authorization system featuring
our interpreter that translates natural-language instructions into
machine-readable scopes. Users review and confirm the proposed scopes before
they are issued as tokens and verified by the receiving endpoint. We formally
prove \sys{}'s security properties and implement the system using OAuth~2.0
Rich Authorization Requests, JWT access tokens, and Demonstrating Proof of
Possession (DPoP), enabling existing authorization servers and gateways to
support \sys{} tokens.
\end{abstract}

\section{Introduction}
\label{sec:intro}

AI agents now access accounts, move money, and operate enterprise systems on
users' behalf, and they often spawn sub-agents to complete multi-step tasks.
When an agent acts for a user, the endpoint typically receives credentials
that identify the account, but not who requested the action or what the user
authorized. Signatures, credentials, and token-based authorization are mature,
yet an endpoint still cannot distinguish the authority the user granted from
the action the agent requested.

Agents now act for users on mainstream consumer platforms. Meta's Muse
agent, for example, can answer buyers and arrange sales on a user's behalf. To do so, such an agent
holds either a standing permission or the user's full credentials. In both
cases nothing ties that authority to the particular action the agent
completes. The agent can confirm a consequential action, and nothing
distinguishes its action from the user's own.

Agents receive the user's credentials because current infrastructure grants
authority per account or per OAuth grant, while an agent needs fine-grained,
verifiable, short-lived authority. Human-presence checks such as CAPTCHAs do
not close the gap. Capable agents now pass them through ordinary browsing and
clicking, without custom exploits. These cases leave four
questions without verifiable answers: \emph{who} stood behind the agent,
\emph{what} it was allowed to do, whether a human \emph{approved} this
specific action, and whether anyone can \emph{check} afterward who authorized
the request and which agent signed it. This calls for an approval that is
tied to the exact action and its parameters and that the agent cannot
produce itself.

\sys{} answers these questions with three objects that the user signs: an
Identity Token that binds the agent's key to a ceiling on its authority, a Task
Token for each task that narrows this ceiling, and a user approval for each
consequential action, bound to its exact parameters. The
endpoint checks every action against the tokens and the signed evidence lets
an auditor check afterward who authorized the action and
which agent signed it.

\subsection{Security Goals for Agentic Identity}
\label{sec:goals}

Let us begin with the terminology, the adversary model, and the four steps of our framework.

\paragraph{Terminology.}
An agent's \emph{scope} is the fine-grained set of actions its user has
authorized it to perform, derived from what the user asked for. Unlike a
conventional OAuth scope, which is a coarse string interpreted by the
authorization server, a scope in \sys{} is structured, carries parameters such
as spending limits and permitted merchants for agentic payments, and has terms that any
relying party can check. A \emph{scope token} is the OAuth~2.0 token that carries an agent's
scope (\S\ref{sec:bind}, realized in \S\ref{sec:oauth-profile}). It is a pair of user-signed JSON Web Tokens (JWTs), the Identity Token and the Task Token, that any verifier can check, following the
issuer--holder--verifier model of verifiable credentials~\cite{vc-data-model}.
It binds the agent to its
user, and is usable only with the agent's key. An action is \emph{consequential} if it is high-impact or hard to undo, such
as enrolling a payee in a bank account, and so needs the user's explicit approval even
within the scope. The verifier requests an approval for each action that its
\emph{consequential-action policy} marks. A \emph{user approval} is the user's signature on one specific consequential action, bound to that action and its exact parameters. The scope
limits everything an agent may do. A user approval authorizes one particular
high-impact step inside it.

\paragraph{Adversary model (summary).}
The adversary can compromise individual agents, steal scope tokens and
user approvals in transit or at rest, and run its own malicious agents. It can
also manipulate an honest agent's inputs, for example through prompt
injection. A relying party may also try to work out the user's intent from
the scope tokens it receives, and \S\ref{sec:mandates} shows how to hide the
scopes from it. The adversary
cannot break standard cryptographic primitives and does not control the user's device that holds the user's key. We take the scopes the user signs as what the user approved. Sections~\ref{sec:setup} and~\ref{sec:threat} give the full model.

Next, we define four goals that trusted agent execution must satisfy, one for each
step of AUTHENA's pipeline (Figure~\ref{fig:pipeline}): \textsc{Bind}, \textsc{Specify},
\textsc{Enforce}, and \textsc{Verify}.

\paragraph{G1 -- Bound agent identity (Bind).}
\emph{Who is this agent, and who stands behind it?}
A verifier can cryptographically confirm which user delegated authority to an
agent, and the agent's scope token is
usable only by the agent it was issued to. An adversary cannot produce a scope
token claiming delegation from a user who never granted it, and an adversary
who obtains a scope token but not the agent's key cannot use it.
Authority expires with the scope token, and the user can revoke it at any
time, so a compromised agent's ability to act is bounded, assuming revocation
takes effect as in \appref{rem:instant}.

\paragraph{G2 -- Verifiable scope (Specify).}
\emph{What may this agent do?}
The agent's scope is expressed at fine granularity. Any relying party can
verify that a requested action falls within the scope without contacting the
issuing authorization server. The zero-knowledge variant of
Section~\ref{sec:mandates} aims to hide sensitive intent values such as
spending limits, merchants, or product categories. As an extension (\S\ref{sec:subagents}), an agent may delegate to sub-agents, but no
sub-agent's scope can exceed its parent's. The delegation chain can be verified
back to the originating human, and revoking a parent revokes all of its
descendants.

\paragraph{G3 -- Action-bound consent (Enforce).}
\emph{Did the human approve this specific action?}
Every consequential operation requires a user approval that cryptographically
binds the user's approval to the exact action and its parameters. Enforcement
is mandatory rather than optional. A user approval for one action cannot be
replayed or altered to authorize a different one. In particular, an agent
cannot produce a user approval on its own.

\paragraph{G4 -- Non-repudiable attribution (Verify).}
\emph{Can we prove what happened afterward?}
When an agent takes an action, an authorized verifier can clearly attribute
it to that agent, and determine under which scope token and user approval it
acted and whether it stayed within the scope. The answer rests on cryptographic evidence, not
heuristic inference.

For instance, consider a bank customer who authorizes an agent to enroll up
to three new payees. The customer receives a proposed Identity Token that
binds the agent's key to a machine-readable limit of three payees. When the
customer later asks the agent to enroll Alice Smith, they sign a Task Token
that authorizes only that enrollment. The bank checks every request against
both tokens and keeps a count of the payees enrolled so far.
Figure~\ref{fig:overview-bank} traces this flow step by step. In this
example, the bank operates both the identity service and the resource
server: the customer signs in through the bank, and the bank's resource
server verifies that each action complies with the tokens. We also present
a design for the cases in which a third party operates the resource server in Appendix~\ref{sec:rs-as}.

\ifsinglecolumn
\begin{figure*}[!t]
\centering
\begin{tikzpicture}[
  card/.style={draw=black!25, rounded corners=8pt, fill=white,
    minimum width=0.225\textwidth, minimum height=4.4cm, inner sep=0pt},
  num/.style={rounded corners=2pt, fill=#1, text=white, inner sep=0pt,
    minimum width=0.75cm, minimum height=0.55cm, font=\footnotesize\bfseries},
  tag/.style={font=\footnotesize\bfseries\sffamily, text=#1, inner sep=0pt},
  head/.style={font=\small\bfseries\nohyph, align=left,
    text width=0.2\textwidth, inner sep=0pt},
  body/.style={font=\scriptsize\nohyph, align=left,
    text width=0.195\textwidth, inner sep=0pt},
  foot/.style={font=\tiny\sffamily, text=black!55, inner sep=0pt},
  arr/.style={-{Stealth[length=6pt,width=5pt]}, draw=black!50, line width=1pt}]
  \foreach \i/\c/\t/\h/\b/\f in {
    1/blue!65!black/BIND/{Bind the Agent to Its User}/{The user signs an
      Identity Token binding the agent's key to the user and an
      interpreted identity scope.}/{G1 $\cdot$ IDENTITY},
    2/violet!70!black/SPECIFY/{Machine-Readable Scope}/{An LLM interprets each
      task into a task scope within the identity scope, which the user reviews
      and signs as a Task Token.}/{G2 $\cdot$ SCOPE},
    3/teal!80!black/ENFORCE/{Deterministic Controls}/{The verifier checks every
      action against the signed scopes, and requires a user approval for each
      consequential action. No model is consulted.}/{G3 $\cdot$ CONSENT},
    4/orange!85!black/VERIFY/{Independent Verification}/{Every accepted action
      carries the agent's signature over the action and both tokens, so a
      verifier can attribute it afterward.}/{G4 $\cdot$ ATTRIBUTION}} {
    \node[card] (c\i) at ({(\i-1)*0.25\textwidth},0) {};
    \coordinate (o\i) at ([xshift=0.3cm,yshift=-0.35cm]c\i.north west);
    \node[num=\c, anchor=north west] (n\i) at (o\i) {0\i};
    \node[tag=\c, anchor=north west] (t\i) at ([yshift=-0.3cm]n\i.south west) {\t};
    \node[head, anchor=north west] (h\i) at ([yshift=-0.15cm]t\i.south west) {\h};
    \node[body, anchor=north west] at ([yshift=-0.2cm]h\i.south west) {\b};
  }
  \foreach \i/\j in {1/2,2/3,3/4} \draw[arr] (c\i.east) -- (c\j.west);
\end{tikzpicture}
\caption{The four steps of \sys{}, one for each goal. In \emph{Bind}, a large language model (LLM)
interprets the user's description of the agent into an identity scope within
the endpoint's contract, the vocabulary of actions, resources, and limits the
endpoint publishes, and the user reviews it and signs the Identity Token
for the agent's key. In \emph{Specify}, the LLM interprets each
task into a task scope within the identity scope, and the user reviews it and
signs the Task Token. In \emph{Enforce}, the verifier checks every action against the signed
scopes, and the user signs a user approval for each consequential action. In
\emph{Verify}, the agent's signature on each action lets a verifier attribute
it.}
\label{fig:pipeline}
\end{figure*}
\fi

\subsection{\sys{} Overview}
\label{sec:overview}

Let us begin with how \sys{} meets these goals. It binds, limits, and records agent authority in four steps, one per
goal (Figure~\ref{fig:pipeline}; Figure~\ref{fig:overview-bank} for the bank example):

\begin{itemize}[leftmargin=*]
  \item \textbf{Bind (G1).} Each agent receives a scope token (see Terminology), which cryptographically links it to
  the issuing user and the authority delegated to
  it. The scope token is bound to the agent's key, which is held outside the agent's context (\S\ref{rem:custody}). A keyless variant serves single-action tasks (\S\ref{sec:ott-main}).
  \item \textbf{Specify (G2).} The agent's permitted workflow is expressed as
  its scope: a machine-readable, fine-grained description of the actions it may
  take, proposed from what the user asked for, signed by the user, and carried in the scope
  token.
  \item \textbf{Enforce (G3).} Deterministic controls ensure the agent can act
  only within its scope. Consequential actions require a user approval bound to
  the exact operation and its parameters, and the relying party rejects non-compliant actions.
  \item \textbf{Verify (G4).} Each accepted action leaves signed evidence that an
  auditor can check against the signed scopes.
\end{itemize}

\begin{widefig}
\centering
\begin{adjustbox}{max width=\textwidth, max totalheight=0.72\textheight}
\begin{tikzpicture}[font=\footnotesize, ph/.style={draw=#1!55!black, fill=white, rounded corners=3pt, align=center, text width=28mm, minimum height=12mm, inner sep=2pt, line width=0.6pt, font=\footnotesize}, phl/.style={draw=black!35, dashed, line width=0.4pt}, pm/.style={-{Stealth[length=2mm]}, thick, black!75}, pl/.style={font=\scriptsize, inner sep=1.2pt, fill=white, fill opacity=0.9, text opacity=1, align=center}, pn/.style={draw=black!40, fill=white, rounded corners=2pt, font=\scriptsize, align=left, inner sep=2.5pt}, band/.style={rounded corners=4pt}, bandl/.style={font=\scriptsize\bfseries\sffamily, rotate=90, align=center}]
  \node[ph=teal] at (0.00,0) {{\large\color{teal!70!black}\faRobot}\\User's Agent $\agent$};
  \node[ph=blue] at (3.60,0) {{\large\color{blue!65!black}\faUser}\\User $\user$ (customer)};
  \node[ph=violet] at (7.20,0) {{\large\color{violet!70!black}\faBrain}\\User's Interpreter\\(LLM)};
  \node[ph=blue] at (10.80,0) {{\large\color{blue!65!black}\faIdCard}\\Bank as\\identity service};
  \node[ph=orange] at (14.40,0) {{\large\color{orange!80!black}\faServer}\\Verifier $\verifier$\\Bank's Resource\\Server RS};
  \draw[pm] (3.60,-1.55) -- node[pl, above] {(1) log in via WebAuthn; provide public key $\pk_\user$} (10.80,-1.55);
  \node[pn, anchor=north west, text width=33mm] (B2) at (10.95,-1.55) {(2) Issue key-binding token $\cert_\user$ of \S\ref{sec:kb}, certifying $\pk_\user$ and the role of the user, $\mathsf{role}_\user=$``owner of account 1234''};
  \draw[pm] (10.80,0 |- B2.south) -- node[pl, above] {(3) $\cert_\user$} (3.60,0 |- B2.south);
  \coordinate (r4) at ([yshift=-7mm]B2.south);
  \draw[pm] (3.60,0 |- r4) -- node[pl, above] {(4) $\mathsf{nl}_{\mathsf{I}}$: ``Enroll up to three payees''} (7.20,0 |- r4);
  \node[pn, anchor=north west, text width=30mm] (B5) at (7.35,0 |- r4) {(5) produce the identity scope $\SI$, from $\mathsf{nl}_{\mathsf{I}}$ capturing the agent's permission to enroll up to three payees to account 1234};
  \draw[pm] (7.20,0 |- B5.south) -- node[pl, above] {(6) identity scope $\SI$} (3.60,0 |- B5.south);
  \node[pn, anchor=north west, text width=27mm] (B7) at ([yshift=-3mm]3.75,0 |- B5.south) {(7) review $\SI$; from $\SI$ generate and sign the Identity Token $\IT$};
  \draw[pm] (3.60,0 |- B7.west) -- node[pl, above] {(8) Identity Token $\IT$} (0.00,0 |- B7.west);
  \coordinate (endbind) at ([yshift=-3mm]B7.south);
  \coordinate (r9) at ([yshift=-7mm]endbind);
  \draw[pm] (3.60,0 |- r9) -- node[pl, above] {(9) $\mathsf{nl}$: ``Enroll Alice Smith''} (7.20,0 |- r9);
  \node[pn, anchor=north west, text width=30mm] (B10) at (7.35,0 |- r9) {(10) produce the task scope $\ST$, capturing the task's permission to enroll Alice Smith as a payee};
  \draw[pm] (7.20,0 |- B10.south) -- node[pl, above] {(11) task scope $\ST$} (3.60,0 |- B10.south);
  \node[pn, anchor=north west, text width=27mm] (B12) at ([yshift=-3mm]3.75,0 |- B10.south) {(12) review $\ST$; from $\ST$ generate and sign the Task Token $\TT$};
  \draw[pm] (3.60,0 |- B12.west) -- node[pl, above] {(13) Task Token $\TT$} (0.00,0 |- B12.west);
  \coordinate (endspec) at ([yshift=-3mm]B12.south);
  \node[pn, anchor=north west, text width=31mm] (B14) at ([yshift=-8mm]0.15,0 |- endspec) {(14) generate the agent's signature $\sigma_\agent$ by signing the intended action $\tau \coloneqq$ ``invoke the \texttt{Enroll\_Payee} tool with Alice Smith''};
  \draw[pm] (0.00,0 |- B14.south) -- node[pl, above, pos=0.62] {(15) $\tau$, $\IT$, $\TT$, $\cert_\user$, $\sigma_\agent$} (14.40,0 |- B14.south);
  \node[pn, anchor=west, text width=31mm] (B16) at (14.50,0 |- B14.south) {(16) if the signatures on $\cert_\user$, $\IT$, $\TT$, and $\sigma_\agent$ verify and $\mathsf{role}_\user$ and both scopes allow $\tau$ (e.g., not a fourth payee), then enroll Alice Smith};
  \coordinate (endenf) at ([yshift=-3mm]B16.south);
  \node[pn, anchor=north east] (B17) at ([yshift=-5mm]18.10,0 |- endenf) {(17) log $\cert_\user$, $\IT$, $\TT$, $\tau$, $\sigma_\agent$};
  \coordinate (endver) at ([yshift=-3mm]B17.south);
  \foreach \x in {0.00,3.60,7.20,10.80,14.40} \draw[phl] (\x,-0.70) -- (\x,0 |- endver);
  \begin{pgfonlayer}{background}
  \path[band, fill=blue!7]   (-2.0,-1.00) rectangle (18.20,0 |- endbind);
  \path[band, fill=violet!7] ([yshift=-1mm]-2.0,0 |- endbind) rectangle (18.20,0 |- endspec);
  \path[band, fill=teal!7]   ([yshift=-1mm]-2.0,0 |- endspec) rectangle (18.20,0 |- endenf);
  \path[band, fill=orange!7] ([yshift=-1mm]-2.0,0 |- endenf) rectangle (18.20,0 |- endver);
  \end{pgfonlayer}
  \node[bandl, text=blue!70!black] at ($(-1.65,-1.00)!0.5!(-1.65,0 |- endbind)$) {\faLink\ BIND (G1)};
  \node[bandl, text=violet!70!black] at ($(-1.65,0 |- endbind)!0.5!(-1.65,0 |- endspec)$) {\faEdit\ SPECIFY (G2)};
  \node[bandl, text=teal!70!black] at ($(-1.65,0 |- endspec)!0.5!(-1.65,0 |- endenf)$) {\faShield*\ ENFORCE (G3)};
   \node[bandl, text=orange!70!black] at ($(-1.65,0 |- endenf)!0.5!(-1.65,0 |- endver)$) {\faSearch\ VERIFY\\(G4)};
\end{tikzpicture}
\end{adjustbox}
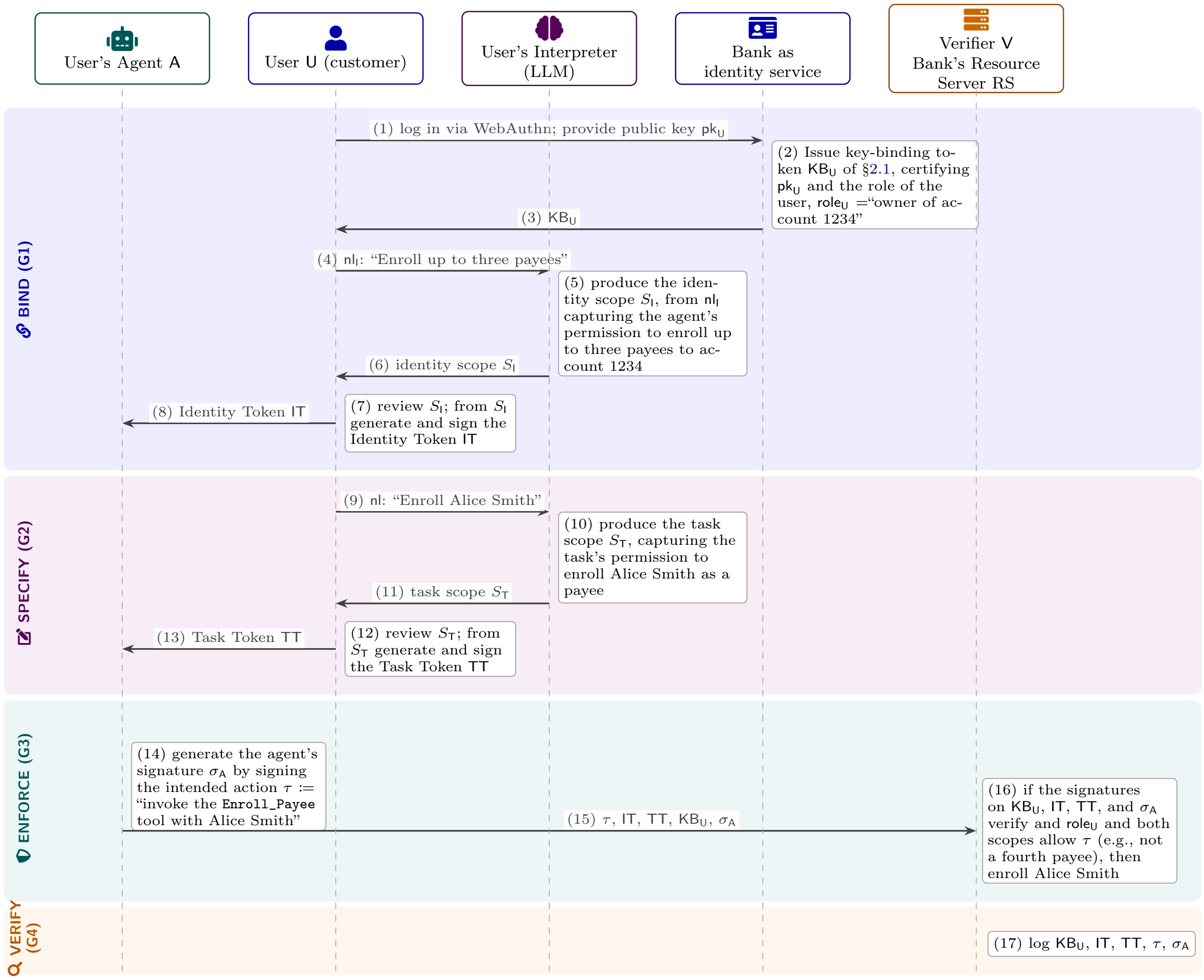
\caption{End-to-end flow of \sys{} for an agent that enrolls a new payee at a bank,
which acts as both the identity service and the verifier. Here $\pk_\user$ is
the user's key, $\mathsf{role}_\user$ the user's role, $\cert_\user$ the
key-binding token, $\mathsf{nl}_{\mathsf{I}}$ and $\mathsf{nl}$ the identity
and task natural-language prompts, $\SI$ and $\ST$ the identity and task scopes, with $\ST \preceq \SI$ the issuance check of \S\ref{sec:atten},
$\IT$ and $\TT$ the Identity Token and the Task Token, $\tau$ the action, and
$\sigma_\agent$ the agent's signature on it. The signing keys, the agent-key
setup, the contract $\mathcal{C}$, nonces, and revocation are omitted; Figures~\ref{fig:p-bind}
to~\ref{fig:p-verify} give each step in full.}%
\label{fig:overview-bank}
\end{widefig}

\paragraph{Privacy through zero-knowledge proofs.}
Publicly verifiable scopes create a privacy risk. A scope such as ``purchase
medication from pharmacy X, up to \$200'' reveals sensitive intent to every
relying party that checks it. \sys{} implements a value-level variant
(\S\ref{sec:mandates}): the user replaces selected values, such as a limit, a
budget, or a merchant list, by commitments, and for each term on such a value
the agent attaches a zero-knowledge proof that the committed value satisfies
it, for example that the amount is within the committed limit. The verifier
still sees the structure of both scopes, the action and its public values, its
own state, and whether the request is accepted, and it can link the
requests of one agent. Hiding whole scopes is a sketch in
\S\ref{sec:mandates}.

\paragraph{Revocation.}
Short lifetimes limit exposure, and the user can also withdraw an agent or a
task before expiry (\S\ref{sec:protocol-revoke}).

\paragraph{Issuer compromise.}
A deployment may reissue the tokens through an authorization server
(Remark~\ref{rem:issuers} in \S\ref{sec:oauth-profile}), and the verifier still checks the user's
signature embedded in each reissued token. The user
signs both tokens and every user approval with the user's key, and such an
issuer only reissues them. A compromised issuer therefore cannot make a verifier accept authority
beyond the scopes the user signed, nor a consequential action without an
approval the user signed for it (Corollary~\ref{cor:issuer}). The identity
service that binds the user's key is instead the trust anchor itself
(\appref{sec:prelims}).

\paragraph{Scope interpretation.}
Writing fine-grained scopes by hand is impractical for users. \sys{} includes an
interpreter that parses a user's natural-language instructions within the
endpoint's contract (\S\ref{sec:interpreter-impl}) and extracts the scopes their agents need.
 The interpreter
only \emph{proposes} scopes, and the user reviews each token, after the
application has verified it, before signing it. Enforcement is defined against the signed
scope and is deterministic.

\paragraph{Deployability and incentives.}
Scope tokens extend OAuth~2.0 tokens rather than replacing them, so existing
authorization servers and relying parties can adopt \sys{} incrementally.
Merchants and banks can use signed approvals and the retained evidence when
investigating disputed transactions. Agents that do
not use \sys{} fall back to existing controls, including heuristic detection.

\begin{table}[!t]
\centering
\caption{Existing approaches against the security goals.
\yes{} = provided, \half{} = partial (some but not all parts of the goal),
\no{} = not provided.
RAR = Rich Authorization Requests.}
\label{tab:comparison}
\footnotesize
\setlength{\tabcolsep}{3pt}
\begin{adjustbox}{max width=\columnwidth}%
\begin{tabular}{lcccc}
\toprule
 & G1 & G2 & G3 & G4 \\
Approach & Identity & Scope & Consent & Attribution \\
\midrule
Credential sharing + CAPTCHA (\S\ref{sec:intro}) & \no & \no & \no & \no \\
Amazon AgentCore~\cite{agentcore-identity,agentcore-policy} & \no  & \half & \no  & \no  \\
OAuth ext.\ (RAR, Token Exch., DPoP, CIBA)        & \half & \half & \half & \half \\
Macaroons~\cite{macaroons}                        & \no   & \half & \no   & \no   \\
Biscuit~\cite{biscuit}                            & \no   & \half & \no   & \no   \\
UCAN~\cite{ucan}                                  & \half & \half & \no   & \half \\
PAP~\cite{pap}                                  & \half & \no  & \no   & \half \\
AP2~\cite{ap2}                                    & \half & \half & \half$^{\ddagger}$ & \half \\
Heuristic verification                            & \no   & \no   & \no   & \no   \\
\midrule
\textbf{\sys{}}                       & \yes  & \yes  & \yes  & \yes  \\
\bottomrule
\end{tabular}
\end{adjustbox}

\smallskip
\begin{minipage}{\columnwidth}
\footnotesize
$^{\ddagger}$\,Payments only.
\end{minipage}
\end{table}

\subsection{Why Existing Approaches Fall Short}
\label{sec:existing}

Let us now compare \sys{} with the approaches that a deployment can use today to give
an agent authority, grouped by where that authority comes from: the user's
own credentials, shared with the agent (credential sharing); a token that an
authorization server issues (OAuth and its extensions); a token that
attenuates along a chain of holders (capability tokens); an agent platform or
protocol that mediates the agent's access (Amazon AgentCore); agent and payment protocols (PAP and AP2); and
inference from the agent's traffic (heuristic verification).
Table~\ref{tab:comparison} scores each family against G1 to G4. We score a
published specification or documentation as written, and mark a goal as
partial when a family provides some of its parts or provides it only under
conditions that it leaves optional. Throughout, we distinguish three things:
an authorization server signing a grant, proof that a caller holds a key, and
the user signing the authority. Section~\ref{supp:related} discusses further
related systems.

\paragraph{OAuth and its extensions.}
Rich Authorization Requests (RFC~9396)~\cite{rfc9396} carry structured,
fine-grained authorization details, Token Exchange (RFC~8693)~\cite{rfc8693}
records delegation in the \texttt{act} claim, and Client-Initiated Backchannel
Authentication (CIBA)~\cite{ciba} obtains out-of-band user approval.
Demonstrating Proof-of-Possession (DPoP, RFC~9449)~\cite{rfc9449} and
mTLS-bound tokens~\cite{rfc8705} make tokens sender-constrained: under DPoP, a
token names the thumbprint of a client key, and the client signs every HTTP
request with that key, so a stolen token is useless without the key.
\sys{} uses Rich Authorization Requests and DPoP directly. Rich Authorization
Requests details are interpreted by the authorization and resource servers
rather than being publicly verifiable, and they expose the full details to the
verifier. Token Exchange does not enforce attenuation, and CIBA does not bind
the approval cryptographically to the exact action parameters. DPoP proves
that the caller holds a key, but none of these standards has the user sign a
grant to that key: the authorization server signs the grant, and the evidence
of what was authorized stays with it.
Deployed products for agents combine these extensions. For example, Auth0
for AI Agents~\cite{auth0-ai-agents} keeps the user's third-party tokens in a
token vault and gives the agent short-lived tokens through Token Exchange,
obtains approvals through CIBA, and evaluates fine-grained authorization on
its own servers, so here too the authorization server signs every grant.

\paragraph{Agent-specific identity proposals.}
Amazon AgentCore~\cite{agentcore-identity,agentcore-policy} gives each agent a
workload identity and binds it to the calling user through an AWS-signed token
that only AWS services accept, so it does not provide the user-signed binding
of G1. Its gateway evaluates every tool call against Cedar policies over the
call's arguments, which partly addresses G2, but the deploying account writes
the policies, and downstream parties receive no user-signed scope with which to
check the decision (\insupp{sec:agentcore}{S4.6}). A work-access token that
AgentCore grants to one agent can leak to another and be used without
authorization, since the agent's identity is not bound to its user or to a
scope the user signed. \insupp{sec:justify}{S12} details the comparison with
AgentCore entry by entry.

\paragraph{Capability tokens.}
Macaroons~\cite{macaroons}, Biscuit~\cite{biscuit}, and UCAN~\cite{ucan}
support attenuating delegation, which partly addresses G2. Macaroons are
symmetric bearer tokens, verified under a secret shared with the issuing
service, so they provide neither G1 nor G4. Biscuit verifies offline under a
public key and admits only attenuating checks, so it provides G2 except for
hiding the scope, but it is a bearer token. UCAN binds each delegation and invocation to
a key, so it attributes an invocation to a key, but no statement the user signs
binds that key to a user. None of the three provides user approvals or hides
the scope from verifiers. \sys{} uses the same attenuation principle, with the
user signing the root grant.

\paragraph{Agent and payment protocols.}
The Personal Agent Protocol (PAP), also known as Poppy~\cite{pap}, version~1.0,
specifies signed messages between agents and services, and handles shopping
by handing off to the Universal Commerce Protocol through an optional
extension, with no portable authority signed by the user (\S\ref{sec:pap}, \appref{sec:justify}).
Google's Agent Payments Protocol (AP2), version 0.2.0~\cite{ap2}, uses
verifiable-credential-based mandates for agentic payments. Its Intent Mandate
plays a role similar to our scope, and its Cart Mandate a role similar to our
user approval. The user signs the Intent Mandate when no human is present, but
the specification is not consistent on who signs the Cart Mandate
(\S\ref{supp:related}), and its mandates cover payments only. \sys{} applies
user approvals to any consequential action, has an agent key sign each
request, keeps the state of cumulative limits at the verifier, and seals
selected scope values with zero-knowledge proofs. \insupp{sec:justify}{S12}
also details the comparison with PAP. \footnote{The team behind Poppy is in the process of incorporating \sys{} into the platform.}

\paragraph{Heuristic agent verification.}
Heuristic classifiers of agent traffic and human-presence challenges, which
capable agents can now pass, cannot serve as evidence of human consent.
Signed-request proposals such as Web Bot Auth~\cite{webbotauth} attribute
traffic to an operator's key, not to a user, and carry no scope the user
signed. Such checks remain available for agents that do not use scope tokens.

\subsection{Contributions}
\label{sec:contributions}

\sys{} builds on established primitives, namely proof-of-possession tokens,
signed capabilities, and status lists, and extends OAuth~2.0 tokens rather than
replacing them. It composes them for agents in four ways: a user-signed
identity scope caps every task scope, both before the user signs and at
every action (\S\ref{sec:atten}); the
verifier that the agent cannot bypass holds the state of the limits of every task and
every Identity Token; a user approval names the exact action and the agent's
key; and the user can withdraw an agent or a task by a signed revocation
(\S\ref{sec:protocol-revoke}). Our contributions are:

\begin{enumerate}[leftmargin=*]
  \item \textbf{A security model for agentic identity.} We state the
  guarantees we target for autonomous agents. We define four goals
  (bound identity, verifiable scope, action-bound consent, and non-repudiable
  attribution) and state each as a guarantee against an explicit adversary
  that can compromise agents, steal scope tokens and user approvals,
  and manipulate agent inputs.
  We compare these guarantees with credential sharing, selected OAuth
  extensions and capability tokens, and recent agent protocols, including
  Amazon AgentCore, PAP, and AP2 (Table~\ref{tab:comparison}).

    \item \textbf{The \sys{} framework.} We design a framework in which the
  user signs an Identity Token that binds the agent's key to the user and an identity scope, a Task Token for each task,
  and a user approval for each consequential action. We build the framework over DPoP~\cite{rfc9449}: the identity
  service binds the user's key, the user binds the agent's key, and a signed
  status list records the withdrawal of an agent or a task (\S\ref{sec:build}). The agent's key is held by an isolated signer outside the
  agent's context and carries authority only through short-lived Task Tokens. For a single-action task that needs no attribution to an
  agent key, we give a keyless construction, in which the agent holds no key at
  all and the user signs a One-Time Token that the first eligible presenter can
  redeem once for an action within its scope (\S\ref{sec:ott-main}), and we
  prove it unforgeable and one-time (\insupp{sec:ott-app}{S6}); as an extension (\S\ref{sec:keys}), where the agent does hold a key, it can rotate
  the key every epoch or share it with the user's device and refresh the
  shares (\insupp{sec:recovery}{S11}).
\item \textbf{Scope interpretation.} We present an interpreter that translates a
  user's natural-language instructions into proposed fine-grained scopes,
  bounded by the endpoint's approved scopes. We refer to the approved scopes
  and actions of an application as its \emph{contract}. The application
  checks the proposed scopes against the contract, and the user then reviews
  and signs them (\S\ref{sec:interpreter-impl}). The contract can be shared
  with all participating entities or displayed on a trusted surface.

  \item \textbf{Security analysis.} We prove that \sys{} meets four security
  conditions (\S\ref{sec:composed}), which formalize the parts of G1--G4 that signatures and the
  verifier's state can guarantee, for any number of agents of one user and
  a single honest verifier that holds its state, and for the scopes the
  user signs in the scope language of \S\ref{sec:scope-lang}. Revocation and the policy that marks actions consequential are
  assumptions of the model (\appref{sec:setup});
  whether those scopes match the user's intent is evaluated in
  \S\ref{sec:eval-interp}. We prove that every accepted action lies within scopes
  the user signed, even when the host of the status list is corrupt, that every
  accepted request under the key of an uncorrupted agent was signed by that
  agent, so that a leaked scope token is useless without the agent's key, that a consequential action is accepted only with a user approval the user
  signed for exactly that action, which cannot be spent twice, and that a
  compromised authorization server that only reissues the tokens cannot widen
  the authority a verifier accepts beyond what the user signed; the identity
  service that certifies the user's key is the trust anchor. A composed theorem
  states these guarantees for one execution in which all steps run at once,
  together with the cumulative limits that the verifier's state enforces
  (Section~\ref{sec:analysis}). Attenuated delegation to
  sub-agents is a sketched extension (\S\ref{sec:subagents}).

  \item \textbf{Instantiation over OAuth.} We instantiate \sys{} on standard
  OAuth~2.0 infrastructure, carrying each scope in the
  \texttt{authorization\_details} claim of Rich Authorization
  Requests~\cite{rfc9396} inside JWT access tokens, with DPoP~\cite{rfc9449} for
  key binding (\S\ref{sec:oauth-profile}). Existing JWT libraries can parse the tokens and verify their signatures, and
  an authorization server can reissue them so that existing gateways validate
  the outer token; the resource server runs the checks we add. We give example tokens for a calendar agent in
  \insupp{sec:examples}{S9} and record standards compliance in
    \insupp{sec:compliance}{S10}.

\item \textbf{Deployment settings.} \sys{} separates three roles: the
\emph{identity service}, which certifies the user's key; the
\emph{endpoint}, the resource server that performs the action; and the
\emph{verifier}, which decides whether the endpoint may perform it. In our
main setting, one entity plays all three: a customer delegates to an agent
on the bank's website, and since every action takes place at the bank, its
resource server sees them all and can enforce limits such as at most three
new payees (Figure~\ref{fig:overview-bank}). We also cover deployments in
which the roles are split (Appendix \ref{sec:rs-as}). For example, when an employee's
agent books a hotel, the employer's identity provider certifies the
employee's key, the external hotel booking service performs the booking, and the
employer's authorization server is the verifier, deciding each action over
the OpenID AuthZEN API.

  \item \textbf{Implementation and evaluation.}
  We implement a prototype of \sys{}, with the identity service, the bulletin board, and the verifier each behind its own HTTP API; on the fixed-scope workload, it matched the expected decision for all 6,663 actions of 796 token pairs, including the replayed actions of 245 agent trajectories adapted from STATE-Bench~\cite{statebench}, and a loopback purchase without user approval or sealed values takes a median 16.5\,ms round trip.
 Across seven LLMs in the interpreter, the issuance check rejected all 24 task
proposals in which an injected prompt tried to exceed the identity scope, so no
injection widened an issued token beyond it.
\end{enumerate}

Section~\ref{sec:build} builds \sys{} in four steps and proves it secure,
Section~\ref{sec:interpreter} instantiates it over OAuth~2.0 together with the
interpreter, Section~\ref{sec:eval} evaluates it, and
Section~\ref{supp:related} discusses related work.. The
appendices give the preliminaries and threat model (\appref{sec:prelims}), the proofs (\appref{sec:proofs}), the keyless One-Time Token
(\appref{sec:ott-app}), example tokens (\appref{sec:examples}), standards
compliance (\appref{sec:compliance}), the detailed comparison with PAP and AgentCore
(\appref{sec:justify}), and the interpreter and its prompts
(\appref{sec:interpreter-app}).

\section{Building and Proving \texorpdfstring{$\AIS$}{AuTHENA} over DPoP}
\label{sec:model}
\label{sec:build}
\label{sec:protocol}
\label{sec:analysis}
\label{sec:security}

We build $\AIS$ in four steps, one for each
goal of \S\ref{sec:goals}, and instantiate it with DPoP~\cite{rfc9449}, in
which a party vouches for a key by signing a token that names the key. The construction works over the system model of \appref{sec:setup}. Each of the four steps gives its
construction and the messages the parties exchange over DPoP. In \emph{Bind}
(\S\ref{sec:bind}), the identity service binds the user's key, the agent
proves possession of its own, and the user issues the Identity Token from an
interpretation of the agent's description within the endpoint's contract. In \emph{Specify} (\S\ref{sec:spec}), the
interpreter turns each task into a task scope, which is checked and then signed
by the user as the Task Token, and the user can revoke an agent or a task
(\S\ref{sec:protocol-revoke}). In
\emph{Enforce} (\S\ref{sec:enforce}), the agent signs each action and the
verifier checks it, a user approval accompanies each consequential action
(\S\ref{sec:ua}), and for a single action the agent may instead hold no key and
carry a One-Time Token that the user signs (\S\ref{sec:ott-main}).
In \emph{Verify} (\S\ref{sec:attribution}), an auditor, the verifier itself or
another party such as a payment service, later checks the retained evidence
and attributes each accepted action to the user who authorized it and the agent
that signed it, in a variant without seeing the scopes (\S\ref{sec:mandates}).
Figures~\ref{fig:p-bind} to~\ref{fig:p-verify} specify the protocol of each
phase in full. We then define the
security of the whole scheme (\S\ref{sec:composed}), whose proofs
\appref{sec:proofs} gives, sketch an extension to sub-agents
(\S\ref{sec:subagents}), enforce restrictions that span several verifiers
(\S\ref{sec:multi-verifier}), and describe how the agent's keys are held and
recovered (\S\ref{sec:keys}). The construction uses a signature scheme
$\Sig$, a collision-resistant hash $H$, and the status list of
\S\ref{sec:kb}, with $\pk_\ca$ as its trust anchor, and names each agent
by its public key $\pk_\agent$. Table~\ref{tab:objects} summarizes every signed object it uses.
In the OAuth profile of \S\ref{sec:oauth-profile}, $\sigma_\agent$ is a DPoP
proof whose hashes \texttt{ath}, \texttt{tth}, and \texttt{adh} stand for
$\IT$, $\TT$, and $\tau$ in $\Mact$, so it needs no further label.

\begin{table}[!tb]
\centering\footnotesize
\caption{\ifdefined\fullversion The signed objects of \sys{}.\else The signed objects of \sys{}, without the further fields.\fi}
\label{tab:objects}
\setlength{\tabcolsep}{3pt}
\begin{tabularx}{\columnwidth}{@{}l l >{\raggedright\arraybackslash}X l@{}}
\toprule
Object & Signer & Signed message & Checked by \\
\midrule
$\cert_\user$ & $\ca$ & $\lab{kb} \| \pk_\user \| \mathsf{role}_\user$ & verifier (V1) \\
$\mathsf{att}_\user$ & $\user$ & $\lab{att} \| \pk_\user \| c_\ca$ & $\ca$ \\
$\mathsf{att}_\agent$ & $\agent$ & $\lab{att} \| \pk_\agent \| c_\user$ & $\user$ \\
$\IT$ & $\user$ & $\lab{ID} \| \pk_\agent \| \SI \| H(\mathsf{nl}_{\mathsf{I}})$ & $\ca$, verifier (V2) \\
$\TT$ & $\user$ & $\lab{task} \| \tid \| \pk_\agent \| H(\IT) \| \ST \| H(\mathsf{nl})$ & $\ca$, verifier (V2) \\
$\sigma_\agent$ & $\agent$ & $\Mact = \lab{act} \| \tau \| \IT \| \TT \| N_\verifier \| \mathsf{ts}$ & verifier (V4) \\
$\mathsf{UA}$ & $\user$ & $\lab{ua} \| \aid \| S \| \pk_\agent \| \tid \| H(\tau) \| N'_\verifier \| t''$ & verifier (V7) \\
$R_{\mathsf{rev}}$ & $\user$ & $\lab{revoke} \| \mathsf{type} \| x \| N_{\mathsf{rev}}$ & $\ca$ \\
$L_t$ & $\ca$ & status bits, issue time, lifetime & verifier (V6) \\
\bottomrule
\end{tabularx}
\end{table}

Each token also carries the standard fields of an OAuth~2.0 access token, and
we specify our added fields under its \texttt{authorization\_details} claim in
\S\ref{sec:oauth-profile}; the rest of this section and its figures omit
them.

\subsection{Bind: Binding the Agent to Its User}
\label{sec:bind}

\label{sec:construction}
\label{sec:pki}
\label{sec:protocol-bind}
The first step creates the agent's identity.
Figure~\ref{fig:p-bind} specifies the protocol of Bind in full, message by
message, and the text below explains its steps.
The identity service binds the user's key, the agent proves possession of its
key, and the user binds that key in the Identity Token, whose identity scope
the interpreter of \S\ref{sec:interpreter-impl} proposes within the
endpoint's contract, a versioned description of the actions, resources,
and fields the endpoint accepts.

\paragraph{Binding a Prompt.} For each prompt, the user's application samples an independent random salt
$r \stackrel{\$}{\gets} \{0,1\}^\kappa$ and computes the intent digest
$H(r \| \mathsf{nl})$. To keep the notation short, we write
$H(\mathsf{nl})$ for this salted digest throughout the paper, and use the same
convention for the identity prompt $\mathsf{nl}_{\mathsf{I}}$ and the
instruction in a One-Time Token. The salt is retained with the original prompt
in the user's protected records and is disclosed only when the user chooses
to open the binding for audit. It is not carried in the public token.

\paragraph{Binding the User's Key.}
\label{sec:kb} The user's key is bound by the
\emph{identity service} $\ca$ of the application or endpoint, which holds a key
pair $(\sk_\ca, \pk_\ca)$ whose public key verifiers obtain out of band. The
identity service binds the user's key by signing it together with the user's role $\mathsf{role}_\user$,
which states what the user is allowed to do at the endpoint and which the
identity service knows from the user's account, such as ``owner of account
1234'', in the \emph{key-binding token}
\[
  \cert_\user \coloneqq \Sign_{\sk_\ca}(\lab{kb} \| \pk_\user \| \mathsf{role}_\user),
\]%
where $\|$ denotes concatenation. The identity service may also issue it as two
signed tokens, a key binding for $\pk_\user$ and an entitlement statement for
$\mathsf{role}_\user$ bound to it, so that it can withdraw the user's roles
without revoking the key binding; a verifier then checks both signatures, that
the entitlement statement is bound to the key binding, and the status of both,
so that withdrawing a role takes effect only at a verifier that reads the
entitlement's status fresh. %
This token grants no access, so an agent that sees it holds nothing with
which it could act as the user. Whenever we say that a verifier verifies
$\ubind$ under $\pk_\ca$, it checks the identity
service's signature and reads $\pk_\user$ and $\mathsf{role}_\user$ from the
signed message. The role is what ties $\pk_\user$ to an account: the identity
service issues it only after authenticating the account holder at log-in.
Producing a valid such signature for a key the user does not own then requires forging a signature under $\pk_\ca$ or holding $\sk_\ca$. The identity service is thus the trust
anchor. An agent, by contrast, needs no token from the identity
service. It is named by its
public key $\pk_\agent$, so resolving its name requires no registry.
Appendix~\ref{sec:onboard-platform} describes how an endpoint binds an
agent that it offers itself and how it may onboard the platform of a
third-party agent.

\paragraph{Holding the Keys.}
The agent's key $\sk_\agent$ is held by a signer that the agent cannot read,
and the user's key $\sk_\user$ by the user's device
(\S\ref{sec:custody}). For a single action, the agent need not hold a key at
all: the user can instead sign a One-Time Token, which names no agent and which
the agent redeems once at the verifier (\S\ref{sec:ott-main}).

\paragraph{Status List.} Verification reads a \emph{status list}, which the
identity service publishes signed under $\sk_\ca$ with its issue time and
lifetime: an array of bits, one per agent and one per task, in which a set bit
means that the agent or task is revoked (\S\ref{sec:protocol-revoke}). We
write $\regA$ for the bits of the agents and $\regT$ for those of the tasks.
The position of an agent or task in the list is its \emph{status index}:
$i_\agent$ for an agent, recorded against its key $\pk_\agent$ and kept
across renewals of its Identity Token, and $i_\tid$ for a task, recorded
against $\tid$. The signed list names, with each index, the agent key or task
identifier it was recorded against, so the list itself
authenticates the mapping, and a verifier or auditor checks a status by
reading a single bit.
Scopes are never posted, and every withdrawal carries the user's
signature.\footnote{\label{rem:board-revocation}The status list can also be
realized by other deployed status mechanisms, such as an OCSP
responder~\cite{ocsp}, or by a publicly visible bulletin board on which the
user posts signed revocations, and optionally registrations of each Identity
Token, so that an Identity Token signed on a compromised device becomes
visible, in the spirit of Certificate Transparency~\cite{ct}. We focus on the
status list for simplicity.} A corrupt host of the status list may omit a
withdrawal, but it cannot forge one or widen a signed scope.

\label{sec:agent-cred}
\label{sec:creds}
\label{sec:aic}
\label{sec:twocred}

\begin{widefig}
\centering
\resizebox{0.8\textwidth}{!}{%
\begin{tikzpicture}[font=\footnotesize, ph/.style={draw=#1!55!black, fill=white, rounded corners=3pt, align=center, text width=30mm, minimum height=12mm, inner sep=2pt, line width=0.6pt, font=\footnotesize}, phl/.style={draw=black!35, dashed, line width=0.4pt}, pm/.style={-{Stealth[length=2mm]}, thick, black!75}, pr/.style={-{Stealth[length=2mm]}, dashed, black!60}, pl/.style={font=\footnotesize, inner sep=1.5pt, fill=white, fill opacity=0.9, text opacity=1, align=center}, pn/.style={draw=black!40, fill=white, rounded corners=2pt, font=\footnotesize, align=left, inner sep=3pt}]
  \node[ph=teal] at (0.00,0) {{\large\color{teal!70!black}\faRobot}\\User's Agent $\agent$};
  \node[ph=blue] at (4.50,0) {{\large\color{blue!65!black}\faUser}\\User $\user$};
  \node[ph=violet] at (9.00,0) {{\large\color{violet!70!black}\faBrain}\\User's Interpreter\\(LLM)};
  \node[ph=blue] at (13.50,0) {{\large\color{blue!65!black}\faIdCard}\\Identity service\\holds $\sk_\ca$;\\hosts status list};
  \node[font=\footnotesize\bfseries, anchor=center] at (9.00,-1.45) {Binding the user's key};
  \draw[pm] (4.50,-2.10) -- node[pl, above, pos=0.5] {(1) log in (via WebAuthn)} (13.50,-2.10);
  \node[pn, anchor=west] (B2) at (13.65,-2.10) {(2) check log-in};
  \node[pn, anchor=north west] (B3) at ([yshift=-3mm]4.65,0 |- B2.south) {(3) generate $(\sk_\user, \pk_\user)$};
  \coordinate (r4) at ([yshift=-6mm]B3.south);
  \draw[pm] (4.50,0 |- r4) -- node[pl, above, pos=0.5] {(4) $\pk_\user$, $\mathsf{att}_\user = \Sign_{\sk_\user}(\lab{att} \| \pk_\user \| c_\ca)$} (13.50,0 |- r4);
  \node[pn, anchor=north west] (B5) at (13.65,0 |- r4) {(5) if $\mathsf{att}_\user$ verifies,\\then identify the\\user's role $\mathsf{role}_\user$};
  \draw[pm] (13.50,0 |- B5.south) -- node[pl, above, pos=0.5] {(6) $\cert_\user = \Sign_{\sk_\ca}(\lab{kb} \| \pk_\user \| \mathsf{role}_\user)$} (4.50,0 |- B5.south);
  \node[font=\footnotesize\bfseries, anchor=west] (T2) at ([yshift=-5mm]-0.90,0 |- B5.south) {Binding the agent's key};
  \node[pn, anchor=north west] (B7) at ([yshift=-2mm]0.15,0 |- T2.south) {(7) generate $(\sk_\agent, \pk_\agent)$};
  \coordinate (r8) at ([yshift=-9mm]B7.south);
  \draw[pm] (0.00,0 |- r8) -- node[pl, above, pos=0.5] {(8) $\pk_\agent$, $\mathsf{att}_\agent =$\\$\Sign_{\sk_\agent}(\lab{att} \| \pk_\agent \| c_\user)$} (4.50,0 |- r8);
  \node[pn, anchor=west] (B9) at (4.65,0 |- r8) {(9) verify $\mathsf{att}_\agent$};
  \node[font=\footnotesize\bfseries, anchor=west] (T3) at ([yshift=-5mm]-0.90,0 |- B9.south) {Issuing the Identity Token};
  \coordinate (r10) at ([yshift=-5mm]T3.south);
  \draw[pm] (13.50,0 |- r10) -- node[pl, above, pos=0.5] {(10) contract $\mathcal{C}$ for this agent type} (9.00,0 |- r10);
  \coordinate (r11) at ([yshift=-7mm]r10);
  \draw[pm] (4.50,0 |- r11) -- node[pl, above, pos=0.5] {(11) natural language identity prompt $\mathsf{nl}_{\mathsf{I}}$} (9.00,0 |- r11);
  \node[pn, anchor=north west] (B12) at (9.15,0 |- r11) {(12) propose identity scope $\SI$\\from $\mathsf{nl}_{\mathsf{I}}$ and $\mathcal{C}$};
  \draw[pm] (9.00,0 |- B12.south) -- node[pl, above, pos=0.5] {(13) $\SI$} (4.50,0 |- B12.south);
  \node[pn, anchor=north west] (B14) at ([yshift=-2mm]4.65,0 |- B12.south) {(14) user reviews $\SI$; if it is allowed by $\mathcal{C}$\\and $\mathsf{role}_\user$, then sign the Identity Token $\IT$};
  \coordinate (r15) at ([yshift=-10mm]B14.south);
  \draw[pm] (4.50,0 |- r15) -- node[pl, above, pos=0.5] {(15) $\cert_\user$, request status index for $\pk_\agent$,\\$\IT \coloneqq \Sign_{\sk_\user}(\lab{ID} \| \pk_\agent \| \SI \| H(\mathsf{nl}_{\mathsf{I}}))$} (13.50,0 |- r15);
  \node[pn, anchor=north west] (B16) at (13.65,0 |- r15) {if the signatures\\in $\cert_\user$ and $\IT$ verify,\\then allocate $i_\agent$};
  \draw[pm] (13.50,0 |- B16.south) -- node[pl, above, pos=0.5] {(16) $i_\agent$} (4.50,0 |- B16.south);
  \coordinate (r17) at ([yshift=-6mm]B16.south);
  \draw[pm] (4.50,0 |- r17) -- node[pl, above, pos=0.5] {(17) $\IT$, $\cert_\user$, $i_\agent$} (0.00,0 |- r17);
  \coordinate (end) at ([yshift=-3mm]r17);
  \foreach \x in {0.00,4.50,9.00,13.50} \draw[phl] (\x,-0.75) -- (\x,0 |- end);
  \begin{pgfonlayer}{background}
  \path[fill=blue!7, rounded corners=4pt] (-2.1,-1.1) rectangle (16.40,0 |- end);
  \end{pgfonlayer}
  \node[font=\footnotesize\bfseries\sffamily, text=blue!70!black, rotate=90] at ($(-1.75,-1.1)!0.5!(-1.75,0 |- end)$) {\faLink\ BIND};
\end{tikzpicture}}
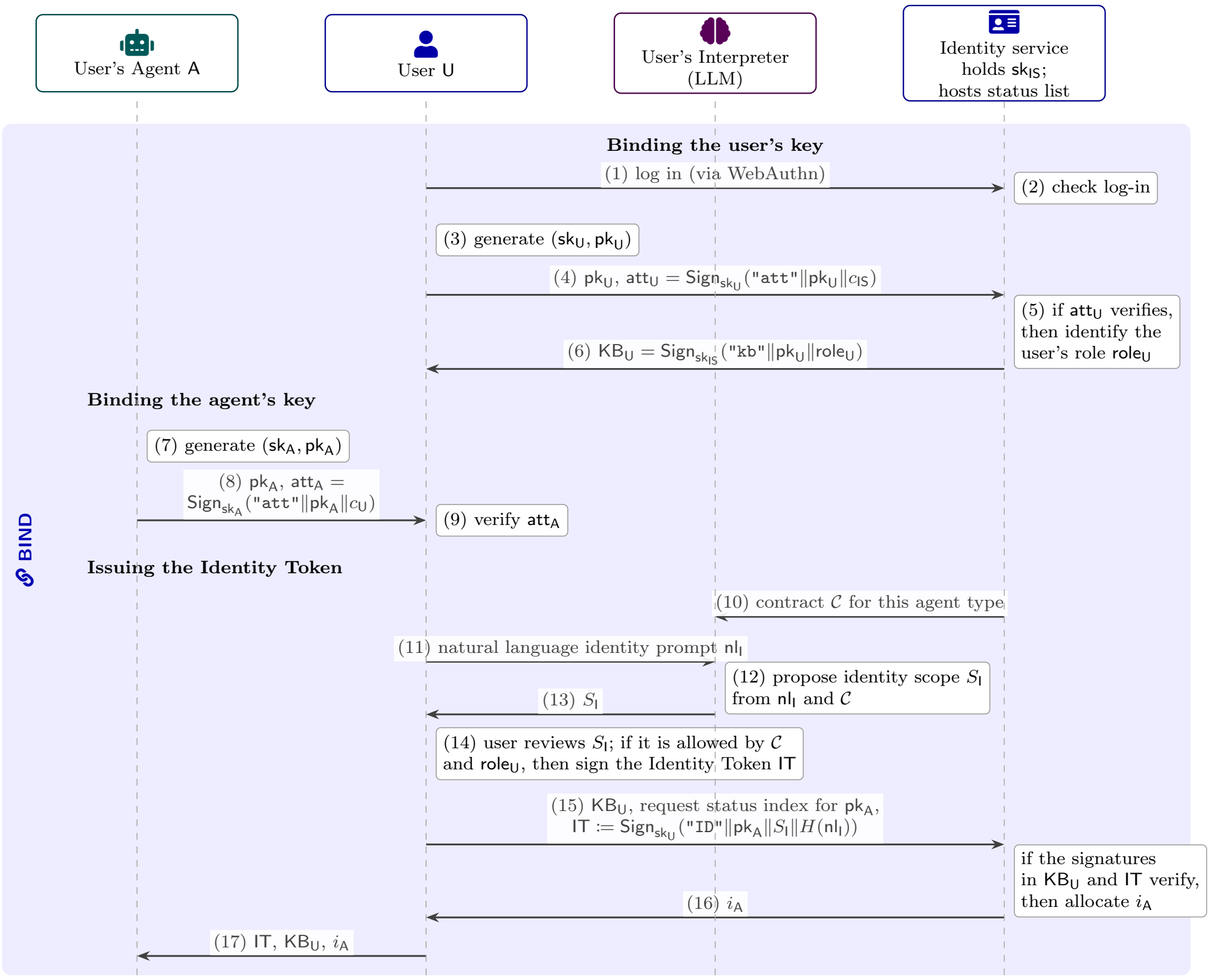
\caption{The Bind phase: binding the user's key (1 to 6), binding the agent's key
(7 to 9), and issuing the Identity Token (10 to 17). Here $(\sk_\user,
\pk_\user)$ and $(\sk_\agent, \pk_\agent)$ are the user's and the agent's key
pairs, $\sk_\ca$ the identity service's signing key, $\Sign_{\sk}(x)$ a
signature on $x$ under $\sk$, $\|$ concatenation, and $H$ a collision-resistant
hash function. The attestations $\mathsf{att}_\user$ and $\mathsf{att}_\agent$
prove possession of $\sk_\user$ and $\sk_\agent$ by signing a one-time
challenge $c_\ca$ of the identity service and $c_\user$ of the user, and the key-binding token
$\cert_\user$ of \S\ref{sec:kb} binds $\pk_\user$ to the user's role
$\mathsf{role}_\user$. The contract $\mathcal{C}$ lists the actions,
resources, and limits the endpoint supports for this agent type,
$\mathsf{nl}_{\mathsf{I}}$ is the user's identity prompt in natural language,
and $\SI$ the identity scope. $\IT$ is shown without the further fields of
\S\ref{sec:build}, and $i_\agent$ is the agent's position in the status list.}
\label{fig:p-bind}
\end{widefig}

The user logs in to the
identity service, generates $(\sk_\user, \pk_\user)$, and proves possession of
$\sk_\user$ with the attestation $\mathsf{att}_\user = \Sign_{\sk_\user}(\lab{att}
\| \pk_\user \| c_\ca)$ over a one-time challenge $c_\ca$ of the identity service,
so that a recorded attestation cannot be replayed. The identity service
identifies the user's role and returns the key-binding token $\cert_\user$
(steps 1 to 6). The agent generates $(\sk_\agent,
\pk_\agent)$ and proves possession to the user in the same way, over a one-time
challenge $c_\user$ of the user (7 to 9). The
interpreter of \S\ref{sec:interpreter-impl} proposes an identity scope $\SI$
from the user's identity prompt $\mathsf{nl}_{\mathsf{I}}$ and the endpoint's
contract $\mathcal{C}$ (10 to 13). If $\SI$ is allowed by $\mathcal{C}$ and
$\mathsf{role}_\user$, the user signs the Identity Token
\[
  \IT = \Sign_{\sk_\user}\bigl(\lab{ID} \| \pk_\agent \| \SI \|
  H(\mathsf{nl}_{\mathsf{I}})\bigr),
\]
together with the further fields of \S\ref{sec:oauth-profile} (14).
The identity service verifies $\cert_\user$ and $\IT$ and returns the agent's
status index $i_\agent$, which it records against $\pk_\agent$ (15, 16), and the user
hands $\IT$, $\cert_\user$, and $i_\agent$ to the agent (17).

The Identity Token states who the agent is and the most it may do under that
token. Its
\emph{identity scope} $\SI$ acts as a ``ceiling'', an outer bound that no task
scope may exceed, so that none of the many Task Tokens a user signs over time
authorizes more than the agent was ever permitted. The user signs $\IT$ before
the agent has a status index, so $\IT$ does not carry one, and a verifier
obtains $i_\agent$ from the identity service's authenticated record.
\S\ref{sec:multi-verifier} extends Bind to several resource servers that share
restrictions across them.

\subsection{Specify: Interpreting Each Task into a Task Scope}
\label{sec:interpret}

For each task, the user states a task prompt $\mathsf{nl}$ in natural language,
and the interpreter of \S\ref{sec:interpreter-impl} turns it into a task scope
$\ST$ within the identity scope $\SI$, which the user reviews and signs as the
Task Token. Figure~\ref{fig:p-specify} specifies the protocol of Specify in
full.

\label{sec:spec}
\label{sec:scope}
\label{sec:subsumption}
\label{sec:atten}
\begin{widefig}
\centering
\resizebox{0.8\textwidth}{!}{%
\begin{tikzpicture}[font=\footnotesize, ph/.style={draw=#1!55!black, fill=white, rounded corners=3pt, align=center, text width=30mm, minimum height=12mm, inner sep=2pt, line width=0.6pt, font=\footnotesize}, phl/.style={draw=black!35, dashed, line width=0.4pt}, pm/.style={-{Stealth[length=2mm]}, thick, black!75}, pr/.style={-{Stealth[length=2mm]}, dashed, black!60}, pl/.style={font=\footnotesize, inner sep=1.5pt, fill=white, fill opacity=0.9, text opacity=1, align=center}, pn/.style={draw=black!40, fill=white, rounded corners=2pt, font=\footnotesize, align=left, inner sep=3pt}]
  \path[fill=violet!7, rounded corners=4pt] (-2.1,-1.1) rectangle (16.60,-7.10);
  \node[font=\footnotesize\bfseries\sffamily, text=violet!70!black, rotate=90] at (-1.75,-3.65) {\faEdit\ SPECIFY};
  \node[ph=teal] at (0.00,0) {{\large\color{teal!70!black}\faRobot}\\User's Agent $\agent$};
  \draw[phl] (0.00,-0.75) -- (0.00,-7.05);
  \node[ph=blue] at (4.50,0) {{\large\color{blue!65!black}\faUser}\\User $\user$};
  \draw[phl] (4.50,-0.75) -- (4.50,-7.05);
  \node[ph=violet] at (9.00,0) {{\large\color{violet!70!black}\faBrain}\\User's Interpreter\\(LLM)};
  \draw[phl] (9.00,-0.75) -- (9.00,-7.05);
  \node[ph=blue] at (13.50,0) {{\large\color{blue!65!black}\faIdCard}\\Identity service\\holds $\sk_\ca$;\\hosts status list};
  \draw[phl] (13.50,-0.75) -- (13.50,-7.05);
  \draw[pm] (4.50,-1.80) -- node[pl, above, pos=0.5] {(1) natural language task\\prompt $\mathsf{nl}$,\\identity scope $\SI$} (9.00,-1.80);
  \draw[pm] (9.00,-2.60) -- node[pl, above, pos=0.5] {(2) proposed task scope $\ST$ with a\\fresh task identifier $\tid$} (4.50,-2.60);
  \node[pn, anchor=north west] at (4.65,-2.85) {(3) user reviews $\ST$; if it is allowed by $\mathcal{C}$\\and $\ST \preceq \SI$, then sign the Task Token};
  \draw[pm] (4.50,-4.95) -- node[pl, above, pos=0.5] {(4) $\cert_\user$, request task status index for $\tid$,\\$\TT \coloneqq \Sign_{\sk_\user}(\lab{task} \| \tid \| \pk_\agent \| H(\IT) \| \ST \| H(\mathsf{nl}))$} (13.50,-4.95);
  \node[pn, anchor=north west] at (13.65,-4.95) {if the signatures\\in $\cert_\user$ and $\TT$ verify,\\then allocate $i_\tid$};
  \draw[pm] (13.50,-6.05) -- node[pl, above, pos=0.5] {(5) $i_\tid$} (4.50,-6.05);
  \draw[pm] (4.50,-6.75) -- node[pl, above, pos=0.5] {(6) Task Token $\TT$, $i_\tid$} (0.00,-6.75);
\end{tikzpicture}}
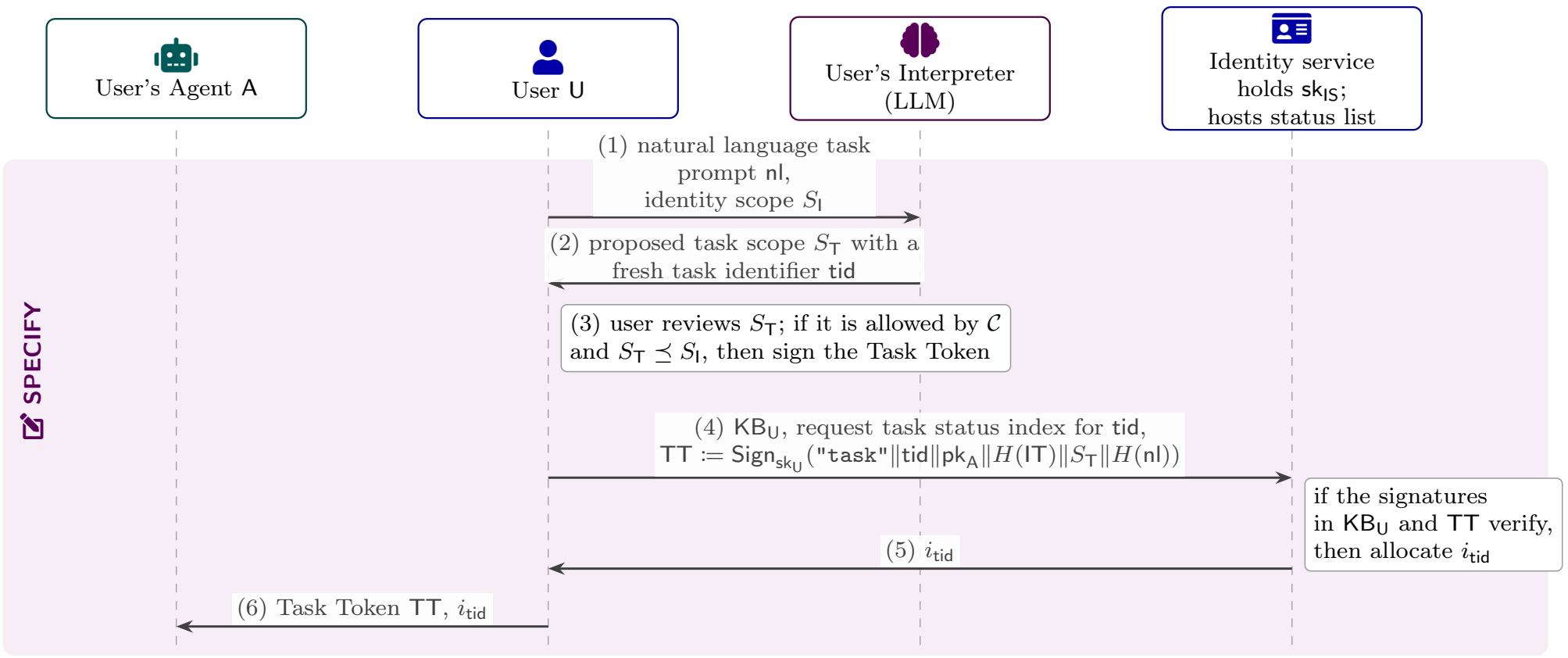
\caption{The Specify phase for one task. Here $\mathsf{nl}$ is the user's task prompt
in natural language, $\mathcal{C}$ the contract the interpreter received in
step 10 of Figure~\ref{fig:p-bind}, $\SI$ the identity scope, $\ST$ the
proposed task scope with a fresh task identifier $\tid$, $H$ a
collision-resistant hash function, and $\|$ concatenation. $H(\IT)$ names the parent Identity Token. $\TT$ is shown
without the further fields of \S\ref{sec:build}, and $i_\tid$ is the task's
position in the status list.}
\label{fig:p-specify}
\end{widefig}

\label{sec:protocol-specify}

\label{sec:task-cred}

For one task, the interpreter proposes a task scope $\ST$, with a fresh task identifier $\tid$,
from the user's task prompt $\mathsf{nl}$, the contract $\mathcal{C}$, and the
identity scope $\SI$ (steps 1 and 2). If $\ST$ is allowed by $\mathcal{C}$ and
passes the issuance check $\ST \preceq \SI$ defined below, the user signs the Task Token
\[
  \TT = \Sign_{\sk_\user}\bigl(\lab{task} \| \tid \| \pk_\agent \| H(\IT) \| \ST \|
  H(\mathsf{nl})\bigr),
\]
together with the further fields of \S\ref{sec:oauth-profile} (3).
The digest $H(\IT)$ names the parent Identity Token, so a task belongs to
exactly one Identity Token and draws on that token's budget.
As in Bind, the identity service verifies $\cert_\user$ and $\TT$ and returns
the task's status index $i_\tid$, which it records against $\tid$ (4, 5), and
the user hands $\TT$ and $i_\tid$ to the agent (6).

The Task Token states what the agent may do for one task, within the identity
scope. Because identity is stable, deputing the agent to a new task requires no
change to its key or its Identity Token, and one Identity Token serves many
tasks.
We call the pair $(\IT, \TT)$ the
agent's \emph{scope token}, and \S\ref{sec:oauth-profile} realizes it as two
JWTs.

\paragraph{Renewing the Identity Token.} When an Identity Token nears expiry, the user renews it by signing a
new Identity Token for the same $\pk_\agent$. The identity service keeps the
agent's status index $i_\agent$, and each new Task Token names the new
Identity Token. Task Tokens under the old Identity Token expire with it,
since a Task Token's lifetime lies within its parent's. The verifier keys the
state of each restriction of the identity scope by the agent's key, the
restriction identifier $r$, and a digest of the kind, window, units, and limits
of $r$. A \emph{series} of $r$ consists of all accepted actions under any
Identity Token of the agent whose scope contains $r$ with that digest, so a
renewal that keeps the semantics of $r$ continues its series. Changing a
restriction's kind, window, units, or limits starts a new series with its own
state. An accepted action whose scope lacks $r$ neither belongs to nor
interrupts the series of $r$. A cumulative limit of $\SI$
bounds the agent across renewals; Theorem~\ref{thm:composed} states this bound
per series (E2 of \S\ref{sec:composed}); a renewal
that should start a fresh budget gives the restriction a new identifier. Since the Task Token is short-lived, its expiry can be set tightly
without affecting the agent's continuity.

\paragraph{Scopes, Containment, and the Issuance Check.}
A \emph{scope} is a structured object describing what the user delegates. We
treat the scope language abstractly, although in our deployment profile a
scope is a JSON object (\S\ref{sec:scope-lang}): a list of
\emph{capabilities}, each naming actions, a resource type with selectors such
as an account or a merchant, constraints on input fields such as an amount
of at most USD~100, and usage limits, together with \emph{restrictions} such as
a total spending cap over several capabilities. We keep apart what the
verifier enforces and what is checked before the user signs, and write
them with two symbols. A scope $S'$ \emph{lies within} a scope $S$, written
$S' \sqsubseteq S$, if every action that $\Adm(S', \cdot, \bot)$ accepts,
$\Adm(S, \cdot, \bot)$ also accepts, for the admissibility function $\Adm$ of
\S\ref{sec:adm}.
At enforcement, the verifier evaluates $\Adm$ under $\ST$ and under $\SI$
independently, each against its own state, and accepts only if both
accept, so the \emph{effective authority} of a task is the set of actions that
both scopes admit, all of which $\SI$ admits. In other words, a term that
the Task Token omits stays in force at the endpoint through the Identity
Token. For example, a Task Token that omits the identity scope's restriction
to a total of USD~50 across orders admits on its own a single order of
USD~60, and the verifier still rejects that order under the identity scope.
Before the user signs a
scope $S'$ meant to lie within a scope $S$, such as a Task Token under its
Identity Token, the application runs the \emph{issuance check}, written
$S' \preceq S$: every capability of $S'$ keeps the action, the resource type,
and a subset of the selector values of some single capability of $S$, and
states any input constraint or usage limit of that capability that it repeats
with an equal or stricter condition. A task capability may omit the other
input constraints, usage limits, and restrictions of the identity scope,
since the identity scope is evaluated as well. The
issuance check rejects a proposal that reaches outside the identity scope
before the user is asked to sign, the verifier repeats it in check V3 at every action (\S\ref{sec:verify}), and
\S\ref{sec:scope-lang} gives it for our language.

Since a task capability may omit a restriction of the identity scope, a Task
Token that passes the issuance check, $\ST \preceq \SI$, need not satisfy
$\ST \sqsubseteq \SI$, as the USD~60 order above shows. What holds instead
is that the verifier accepts an action only if $\Adm$ accepts it under both $\ST$
and $\SI$ (check V5 of \S\ref{sec:verify}), so the effective authority of a task lies within the identity
scope.

In other words, the issuance check is a syntactic filter that rejects a task
asking for actions or resources outside the identity scope before the user is
asked to sign, and containment of what is actually enforced comes from
evaluating $\SI$ at every action.

\paragraph{Matching an Action at Enforcement.} At enforcement (V5), a
capability \emph{matches} an action if its action, resource type, and
selectors match those of the action. $\Adm$ accepts the action under a scope
only if some matching capability's input constraints also hold, and the
limits of every matching capability, and of every restriction that involves
one of them, apply and are charged. The
pairing used by the issuance check therefore plays no role at enforcement.
Our results assume this rule; \S\ref{sec:oauth-profile} describes first-match
in token order as an alternative. One consequence is that a task capability that lies within one
identity capability is still denied when another identity capability that
also matches the action has exhausted its budget.

\paragraph{Keeping Authority Short-Lived and Single-Use.} The Identity Token
outlives a single task, since it names the agent and caps all of its tasks, but
the authority the agent acts on is short-lived. Each Task Token is short-lived and covers one task. Since the user
defines the task scope, it can also allow an action at most once: the verifier
counts the actions it accepts under each task (\S\ref{sec:verify}), and updates that
count only when it accepts an action, so a second action beyond the limit
fails. \S\ref{sec:scope-lang} gives the concrete usage limit. Looking
ahead, a user approval serves a related purpose. When the verifier requires an
explicit approval from the user before a consequential action, such as a
payment, the user signs a user approval for exactly that action, which can be
used only once (\S\ref{sec:ua}).
Since each Task Token covers one task and expires with it, an attacker who
compromises the agent cannot use a task's authority after its Task Token
expires, after its revocation takes effect, or once a bound of its scope is
exhausted,
and a spent single-use capability or approval cannot be replayed. As an extension against a
compromise of the agent's key itself (\S\ref{sec:keys}), the key can be rotated every epoch, so
that a key stolen in an earlier epoch no longer signs, or split between the
agent and the user's device and refreshed periodically, so that a share stolen
before a refresh is useless after it (\insupp{sec:recovery}{S11}).

\paragraph{Where the Interpreter Sits} The interpreter lies outside the trust
boundary of the scheme. In other words, the LLM only proposes a scope, and the
user's signature is what makes it authoritative. A mistranslation can at worst
produce a scope the user did not intend. For a task scope, even then the
agent's effective authority cannot exceed the identity scope, since every
verifier evaluates $\SI$ at every action (\S\ref{sec:atten}). From the moment the user
signs, every check is deterministic, and no model is consulted at enforcement.
\insupp{supp:related}{S4} discusses related approaches to translating intent
into policy. \S\ref{sec:multi-verifier} runs Specify once for each resource
server under its own Identity Token.

\label{sec:boards}%

\subsection{Revoking Agents and Tasks}
\label{sec:revoke-app}
\label{sec:protocol-revoke}
\label{sec:dpop-revocation}
\label{supp:revoke}

The user can submit the withdrawal of an agent or a task at any time, as in
Figure~\ref{fig:p-revoke}. Once the identity service sets the corresponding
status bit, every honest verifier that reads that status list, after the
status validity check of \appref{sec:setup}, rejects every chain of trust that
uses the withdrawn agent or task. A verifier that relies on a cached list sees
the withdrawal only when it reads a list issued after it, so a withdrawal
takes effect at each verifier when that verifier observes fresh authentic
status. The identity service issues a fresh nonce
$N_{\mathsf{rev}}$, and the user signs the revocation record
$R_{\mathsf{rev}} = \Sign_{\sk_\user}(\lab{revoke} \| \mathsf{type} \| x \|
N_{\mathsf{rev}})$,
where $\mathsf{type}$ is $\lab{IT}$ with target $x = \pk_\agent$ to revoke the
agent, $\lab{TT}$ with $x = (\pk_\agent, \tid)$ to revoke one task, or
$\lab{OTT}$ with $x = \aid$ for a One-Time Token (\appref{sec:ott-app}). If the
record verifies under the $\pk_\user$ named in $\ubind$, the user owns the
target, and $N_{\mathsf{rev}}$ is unused, the identity service sets the
corresponding bit: $i_\agent$, which invalidates every Task Token that depends
on the agent, or $i_\tid$, or, for type $\lab{OTT}$, it adds $\aid$ to a list of withdrawn
identifiers that it signs and publishes with the status list. A verifier
reads that list in check V7 and in the verification of a One-Time Token.
The user need not know $\sk_\agent$, so revocation
works even when the agent's key is lost or the agent is compromised. The
identity service never allocates a new index for a revoked $\pk_\agent$, so
replaying or renewing an Identity Token for that key does not reactivate it.

Revocation withdraws authority, not the key. A caller that holds $\sk_\agent$
still produces valid request signatures after revocation, so the verifier
checks the status bits (check V6 of \S\ref{sec:verify}) in addition to the
signature.

\begin{figure}[!tb]
\centering
\resizebox{\ifsinglecolumn 0.55\fi\columnwidth}{!}{%
\begin{tikzpicture}[font=\footnotesize, ph/.style={draw=#1!55!black, fill=white, rounded corners=3pt, align=center, text width=30mm, minimum height=12mm, inner sep=2pt, line width=0.6pt, font=\footnotesize}, phl/.style={draw=black!35, dashed, line width=0.4pt}, pm/.style={-{Stealth[length=2mm]}, thick, black!75}, pr/.style={-{Stealth[length=2mm]}, dashed, black!60}, pl/.style={font=\footnotesize, inner sep=1.5pt, fill=white, fill opacity=0.9, text opacity=1, align=center}, pn/.style={draw=black!40, fill=white, rounded corners=2pt, font=\footnotesize, align=left, inner sep=3pt}]
  \node[ph=blue] at (0.00,0) {{\large\color{blue!65!black}\faUser}\\User $\user$};
  \node[ph=blue] at (6.00,0) {{\large\color{blue!65!black}\faIdCard}\\Identity service\\holds $\sk_\ca$;\\hosts status list};
  \draw[pm] (0.00,-1.80) -- node[pl, above, pos=0.50] {(1) $\Sign_{\sk_\user}(\lab{revoke} \| \lab{IT} \| \pk_\agent\ifsinglecolumn \| N_{\mathsf{rev}}\fi)$, $\cert_\user$} (6.00,-1.80);
  \draw[pm] (0.00,-2.80) -- node[pl, above, pos=0.50] {(2) $\Sign_{\sk_\user}(\lab{revoke} \| \lab{TT} \| \pk_\agent \| \tid\ifsinglecolumn \| N_{\mathsf{rev}}\fi)$, $\cert_\user$} (6.00,-2.80);
  \node[pn, anchor=north west, text width=27mm] (B3) at (6.15,-3.05) {(3) if \ifsinglecolumn $\cert_\user$ verifies under $\pk_\ca$, \fi the record verifies under the $\pk_\user$ in $\cert_\user$\ifsinglecolumn, $N_{\mathsf{rev}}$ is unused,\fi\ and the user owns the target, then set the bit and sign the status list};
  \coordinate (end) at ([yshift=-2mm]B3.south);
  \draw[phl] (0.00,-0.75) -- (0.00,0 |- end);
  \draw[phl] (6.00,-0.75) -- (6.00,0 |- end);
  \begin{pgfonlayer}{background}
  \path[fill=gray!7, rounded corners=4pt] (-2.1,-1.1) rectangle ([xshift=2mm]B3.east |- end);
  \end{pgfonlayer}
  \node[font=\footnotesize\bfseries\sffamily, text=gray!70!black, rotate=90] at ($(-1.75,-1.1)!0.5!(-1.75,0 |- end)$) {\faBan\ REVOKE};
\end{tikzpicture}}
\caption{Revoking an agent (1) or a task (2). The user signs, under $\sk_\user$, a
record with the label ``revoke'', the token type, ``IT'' or ``TT'' (the label ``OTT'' of a One-Time Token record is not shown), and its target, $\pk_\agent$ or $(\pk_\agent,
\tid)$, and sends it with $\cert_\user$; \ifsinglecolumn the message in which the identity service issues the nonce $N_{\mathsf{rev}}$\fi{} of
\S\ref{sec:protocol-revoke} is omitted. The identity service sets the bit at
$i_\agent$ or $i_\tid$ and republishes the status list signed under $\sk_\ca$
(3), which verifiers read in check V6 of \S\ref{sec:verify}.}
\label{fig:p-revoke}
\end{figure}

A revocation record names one of three targets: an agent through its Identity
Token ($\lab{IT}$), whose target is the agent key $\pk_\agent$ rather than one Identity Token, so it applies across renewals of the Identity Token, a task ($\lab{TT}$), or a single identifier $\aid$
($\lab{OTT}$), the label of a One-Time Token record. A user approval carries an identifier $\aid$ like a One-Time
Token, so a record of this type naming the approval's identifier withdraws the
approval before it is spent, which check V7 reads. A task becomes unusable
when its Task Token expires, when its withdrawal takes effect at the
verifier, or when a bound it carries is exhausted; completing the task is not
itself a status transition, so a user who wants to rule out further use of a
finished task revokes it. A verifier reads the status of each target only from a list that passes the status validity check of \appref{sec:setup}.

\begin{remark}[Key Compromise of the Agent]
\label{rem:agent-compromise}
Even if the agent's key $\sk_\agent$ is compromised, an adversary holding it
remains bounded by the
scopes the user signed, the limits that the verifier's state enforces, and user approvals for
consequential actions, and a user who suspects a compromise can submit a revocation of the
agent at any time.

The construction does not rely on detecting a compromise. The agent can rotate its key every epoch
(\S\ref{sec:recovery}) or share it with the user's device, and both limit a
compromise whether or not anyone detects it (\S\ref{sec:keys}).
\end{remark}

\subsection{Enforce: Authorizing and Verifying Each Action}
\label{sec:enforce}

Let us begin with what an action is and when a scope admits it, then
describe how the agent signs an action and the verifier checks it, and how the
request travels over DPoP.

\paragraph{Actions and Admissibility.}
\label{sec:adm}
An \emph{action} $\tau$ is an operation that the agent asks the endpoint to
perform, such as a tool call, with its structured arguments and the audience
$\tau.\mathsf{aud}$ of the verifier that receives it. The action contains exactly what the agent requests and signs. Values that only the
verifier knows, such as the current price of an item, are not part of $\tau$.
They belong to the verifier's state, alongside the amounts and counts of earlier actions, and $\Adm$ reads
them there. The verifier decides whether an action is admissible under a scope
with the following function:
\begin{itemize}[leftmargin=1.4em,itemsep=1pt]
  \item $\Adm(S, \tau, \mathsf{state}) \to (\mathsf{state}',\mathsf{b})$, where
  $\mathsf{b}\in \{0,1\}$ decides whether $\tau$ is admissible under the scope
  $S$ given $\mathsf{state}$, such as the amount spent by earlier successful actions,
  which let a scope cap how often an action may run, down to exactly once,
  and $\mathsf{state}'$ is the updated state. We say that $\Adm$ \emph{accepts}
  $\tau$ when $\mathsf{b} = 1$, and, where the updated state is not needed,
  write $\Adm(S, \tau, \mathsf{state}) = 1$ for acceptance, using $\Adm$ as a
  predicate. The stateless variant of $\Adm$ has
  $\mathsf{state}=\bot$, and skips every term that reads the state, so that if
  $\Adm$ accepts $\tau$ under $S$ given any state, it also accepts $\tau$ under
  $S$ given $\bot$.
  \item If $S' \sqsubseteq S$ (\S\ref{sec:spec}), then whenever $\Adm(S', \tau,
  \bot)$ accepts, so does $\Adm(S, \tau, \bot)$, by the definition of
  $\sqsubseteq$. The issuance check $S' \preceq S$ does not give this
property on its own (\S\ref{sec:spec}).
\end{itemize}
$\Adm$ fails closed: an unknown term, or a field a term names but the action
lacks, yields 0. Our proofs use that $\Adm$ is deterministic
and computed identically by every honest party, so no model may be invoked in
it, and that it is monotone in the state as stated above. The language we use in the instantiation, of
``capabilities'' and cross-capability ``restrictions'' over a closed set of
operators, is described in \S\ref{sec:scope-lang}.

\subsubsection{Authorizing and Verifying an Action}
\label{sec:verify}

The agent signs each action and the verifier checks it as follows;
Figure~\ref{fig:p-enforce} fixes the order of the messages
(\S\ref{sec:protocol-enforce}). Throughout, we
write $\IsCons_t(\IT, \TT, \tau)$ for the checks that depend only on the
tokens, the action, and the time: both tokens name the same $\pk_\agent$, the
Task Token names $H(\IT)$, the
Task Token's lifetime lies within the Identity Token's and contains $t$, the
action is addressed to the Task Token's audience, and $\ST \preceq \SI$.

When the agent acts, the verifier issues a fresh nonce
$N_\verifier$, and the agent answers with the action $\tau$ and its
\emph{chain of trust}, the signed objects that link $\pk_\ca$ through
$\pk_\user$ to $\pk_\agent$ and to $\tau$,
\[
  \pi = (\cert_\user, \IT, \TT, N_\verifier, \mathsf{ts}, \sigma_\agent, \mathsf{UA}),
\]
consisting of the key-binding token, both tokens, the nonce, the time $\mathsf{ts}$ at
which the agent signed, the agent's signature $\sigma_\agent$ on the action,
and a user approval $\mathsf{UA}$, or $\bot$ if the action is not
consequential.

We fix an \emph{acceptance window} $w_{\mathsf{acc}}>0$, the maximum
allowed difference between a signature's timestamp and the verifier's commit
time. Both the agent's signature and a requested user approval must lie within
this window; the token lifetimes are checked separately.

\paragraph{Signing an Action.} The agent holds $\sk_\agent$ and the
pinned $\pk_\user$. Given both tokens, an action $\tau$, and the verifier's
nonce $N_\verifier$, it reads its clock as the timestamp $\mathsf{ts}$ and
signs the \emph{action message}
\[
  \Mact(\tau, \IT, \TT, N_\verifier, \mathsf{ts}) = \lab{act} \| \tau \| \IT
  \| \TT \| N_\verifier \| \mathsf{ts},
\]
giving $\sigma_\agent = \Sign_{\sk_\agent}(\Mact(\tau, \IT, \TT, N_\verifier,
\mathsf{ts}))$. The audience $\tau.\mathsf{aud}$ is a field of $\tau$, so the
signature also names the verifier, and including $\TT$ names the Task Token
the action is made under.

\paragraph{Authorizing an Action.} The verifier derives $\tau$ from the
request it received and runs the following checks at time $t$, with
$\mathsf{UA} = \bot$ in $\pi$ unless the verifier requests an approval (V7).
\begin{itemize}[leftmargin=2.4em,itemsep=1pt]
  \item[V1] $\cert_\user$ verifies under $\pk_\ca$ and names $\pk_\user$ and
  $\mathsf{role}_\user$.
  \item[V2] $\IT$ and $\TT$ verify under $\pk_\user$, and $\verifier$ supports
  the schema version of $\ST$.
  \item[V3] $\IsCons_t(\IT, \TT, \tau)$ holds.
  \item[V4] $\sigma_\agent$ verifies under the $\pk_\agent$ that both tokens
  name, on $\Mact(\tau, \IT, \TT, N_\verifier, \mathsf{ts})$, where
  $N_\verifier$ was issued by $\verifier$ for this request and is unused, and
  $|t - \mathsf{ts}| \le w_{\mathsf{acc}}$.
  \item[V5] $\Adm$ accepts $\tau$ under $\SI$ and under $\ST$, each against
  its own state in $\mathsf{state}_\verifier$, and $\mathsf{role}_\user$
  allows $\tau$.
  \item[V6] The signed status list shows $i_\agent$ and $i_\tid$ unset.
  \item[V7] If $\tau$ is consequential, a user approval for $\tau$ passes the
  checks given under User Approvals below.
\end{itemize}%
Here $\mathsf{role}_\user$ \emph{allows} $\tau$ when $\tau$ lies within the
privileges that the user's role grants at this endpoint. The role condition
protects the endpoint against a user who delegates more than they hold, and
the security conditions of \S\ref{sec:composed} do not depend on it.
In the instantiation, the privileges are a list of entries, each granting
actions of a contract on one resource type with selectors and input limits,
taken from the endpoint's own user records or from the roles in the identity
service's entitlement statement; the verifier accepts the Identity Token only if
every scope string and every action of every identity capability lies within
one entry, under the narrowing rule of the issuance check, so that
$\mathsf{role}_\user$ allows every action that $\SI$ admits.
If every check passes, the verifier \emph{commits} in one atomic step, the only
point at which the action takes effect. It rechecks everything that may have
changed while an approval was pending, namely the nonces, the lifetimes, the
status bits, the spent approvals, V5, and, for a consequential action, the
approval's scope $S$ against the current $\mathsf{state}_\verifier$, all at
the commit time $t$, and only then updates $\mathsf{state}_\verifier$,
marks the nonces and the approval used, and applies $\tau$. Otherwise it
changes nothing, so a rejection or an approval that never arrives charges
nothing, and concurrent actions that share a budget, nonce, or approval are
serialized. $\mathsf{Authorize}(\pk_\ca, \pi, \tau, t)$ of \S\ref{sec:composed}
outputs 1 exactly when the verifier commits. When the effect of $\tau$ lies
outside the verifier, such as a transfer on a payment network, we assume that the endpoint delivers it exactly once, by recording the
commit and the delivery under the action's nonce and retrying an idempotent
delivery until it succeeds.

The task identifier $\tid$ keeps two otherwise identical Task Tokens apart for
revocation and audit, the nonce $N_\verifier$ makes each $\sigma_\agent$
single-use, and the audience in $\sigma_\agent$ prevents its replay at another
verifier.

\paragraph{User Approvals.}
\label{sec:ua}
For a consequential action, the verifier keeps the request pending and asks,
with a fresh nonce $N'_\verifier$, for a user approval $\mathsf{UA}$ over
the digest $H(\tau)$ of the canonical request, which \S\ref{full-sec:ua}
defines together with check V7. The
agent signs $\tau$ itself in $\Mact$.
If $\tau$ changes before V7 runs, the approval no longer matches and the
verifier denies the request. Since the approval names $H(\tau)$ and is spent
on first use, it authorizes exactly one action, once. $\Adm$ evaluates the approval's scope $S$ against the state of the
task $\tid$ without changing it: the commit updates only the state of $\ST$
and $\SI$, so a limit that $S$ repeats adds a condition but no state.

In the bank example, the agent requests \texttt{Enroll\_Payee} with Alice
Smith's name, bank, routing number, and account number, all fields of $\tau$,
and the verifier keeps the request pending after V1 to V6 until the user
approves it (\S\ref{full-sec:ua}). The approval may also
constrain values that the endpoint resolves separately and that are not part
of $\tau$. When the application displays such a value and requires the user
to approve it, such as a price that the verifier sends with the approval
request, the approval scope $S$ includes an equality constraint for that
value. At the commit, the verifier checks the request digest and reevaluates
that constraint against the current value, so a change denies the action. A
value that $S$ leaves unconstrained is evaluated at the commit under the
other applicable scope terms, those of $\ST$ and $\SI$.

\subsubsection{Checking an Action over DPoP}
\label{sec:protocol-enforce}

\begin{widefig}
\centering
\resizebox{0.7\textwidth}{!}{%
\begin{tikzpicture}[font=\footnotesize, ph/.style={draw=#1!55!black, fill=white, rounded corners=3pt, align=center, text width=30mm, minimum height=12mm, inner sep=2pt, line width=0.6pt, font=\footnotesize}, phl/.style={draw=black!35, dashed, line width=0.4pt}, pm/.style={-{Stealth[length=2mm]}, thick, black!75}, pr/.style={-{Stealth[length=2mm]}, dashed, black!60}, pl/.style={font=\footnotesize, inner sep=1.5pt, fill=white, fill opacity=0.9, text opacity=1, align=center}, pn/.style={draw=black!40, fill=white, rounded corners=2pt, font=\footnotesize, align=left, inner sep=3pt}]
  \path[fill=teal!7, rounded corners=4pt] (-2.1,-1.1) rectangle (15.80,-8.70);
  \node[font=\footnotesize\bfseries\sffamily, text=teal!70!black, rotate=90] at (-1.75,-4.90) {\faShield*\ ENFORCE};
  \node[ph=teal] at (0.00,0) {{\large\color{teal!70!black}\faRobot}\\User's Agent $\agent$};
  \draw[phl] (0.00,-0.75) -- (0.00,-8.60);
  \node[ph=gray] at (4.50,0) {{\large\color{black!70}\faList}\\Status list\\signed by $\sk_\ca$};
  \draw[phl] (4.50,-0.75) -- (4.50,-8.60);
  \node[ph=orange] at (9.00,0) {{\large\color{orange!80!black}\faServer}\\Verifier $\verifier$\\Resource Server RS\\knows $\pk_\ca$};
  \draw[phl] (9.00,-0.75) -- (9.00,-8.60);
  \draw[pm] (9.00,-1.80) -- node[pl, above, pos=0.5] {(1) DPoP nonce $N_\verifier$} (0.00,-1.80);
  \node[pn, anchor=north west] at (0.15,-2.05) {(2) sign the action $\tau$ with $\sk_\agent$};
  \draw[pm] (0.00,-3.40) -- node[pl, above, pos=0.5] {(3) $\tau$, $\pi \coloneqq (\cert_\user, \IT, \TT, N_\verifier, \mathsf{ts}, \sigma_\agent, \mathsf{UA} = \bot)$,\\$\sigma_\agent \coloneqq \Sign_{\sk_\agent}(\lab{act} \| \tau \| \IT \| \TT \| N_\verifier \| \mathsf{ts})$} (9.00,-3.40);
  \draw[pr] (4.50,-4.10) -- node[pl, above, pos=0.5] {(4) status list} (9.00,-4.10);
  \node[pn, anchor=north west] at (9.15,-3.65) {(5) verify:\\V1 signature $\cert_\user$ under $\pk_\ca$\\V2 signatures $\IT$, $\TT$ under $\pk_\user$\\V3 $\IsCons$: same $\pk_\agent$ in $\IT$ and $\TT$,\ifsinglecolumn\ $\TT$ names $H(\IT)$,\fi\\\phantom{V3 }nested lifetimes, audience, $\ST \preceq \SI$\\V4 signature $\sigma_\agent$ under $\pk_\agent$;\\\phantom{V4 }$N_\verifier$ \ifsinglecolumn issued by $\verifier$ and \fi unused, $|t - \mathsf{ts}|$ in window\\V5 $\Adm(\SI, \tau, \mathsf{state}_\verifier)$, $\Adm(\ST, \tau, \mathsf{state}_\verifier)$;\\\phantom{V5 }$\mathsf{role}_\user$ allows $\tau$\\V6 status list: $i_\agent$, $i_\tid$ unset};
  \node[pn, anchor=north west] at (9.15,-7.40) {(6) if V1 to V6 pass and $\tau$ is not\\consequential, then commit:\\update $\mathsf{state}_\verifier$ and accept};
\end{tikzpicture}}
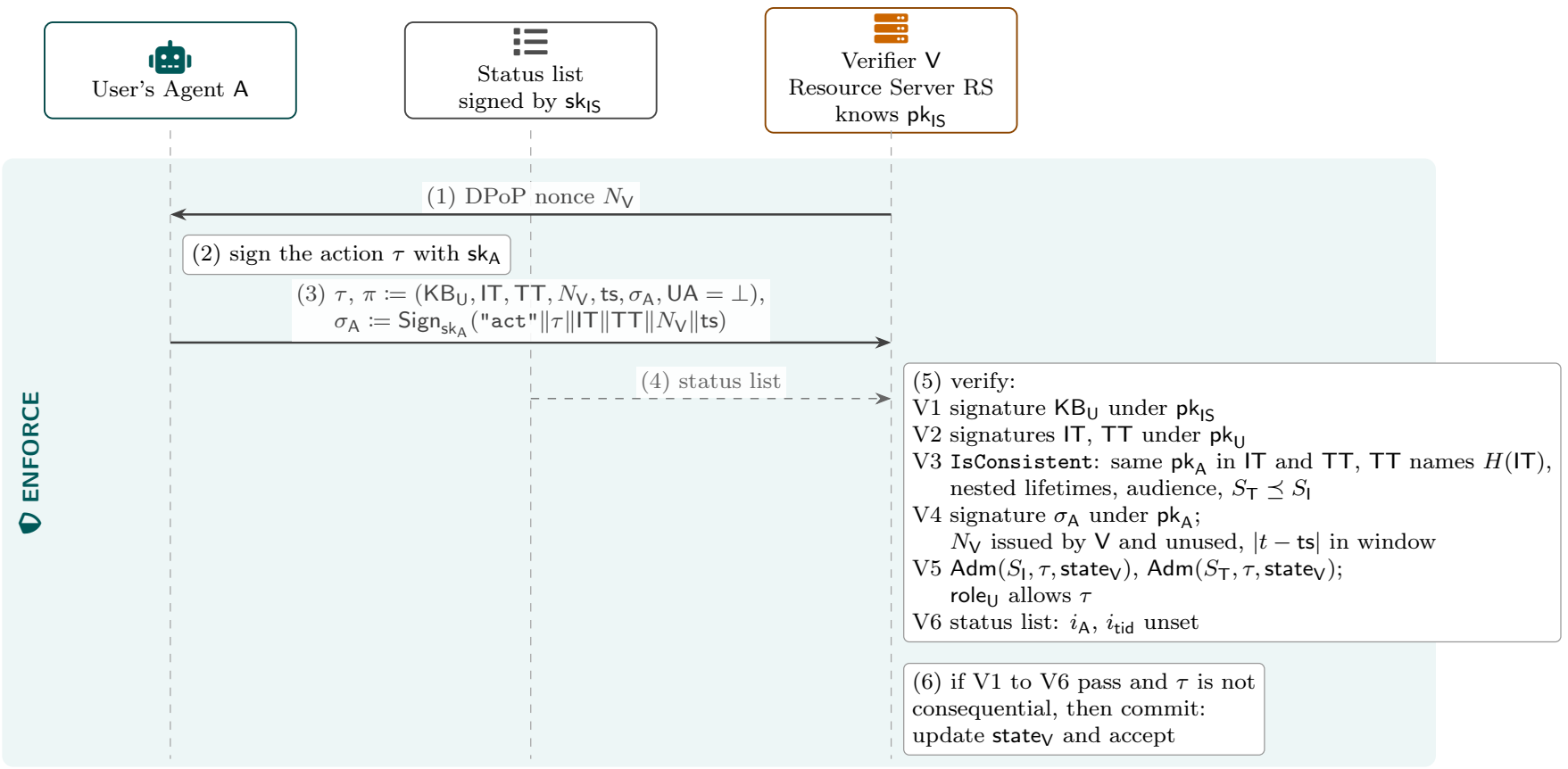
\caption{The Enforce phase for one action $\tau$ on the ordinary path, with $\mathsf{UA} = \bot$: the verifier runs checks V1 to V6 and commits. Here $N_\verifier$ is the
verifier's nonce, $\mathsf{ts}$ the timestamp of $\sigma_\agent$, $\|$
concatenation, $\pi$ the chain of trust of \S\ref{sec:verify}, and
$\mathsf{state}_\verifier$ the verifier's state for its restrictions (\ifsinglecolumn\S\fi\ref{sec:boundary}).
\ifsinglecolumn The audience $\tau.\mathsf{aud}$ is a field of $\tau$ and is therefore signed; $\sigma_\agent$ is shown without the further fields of \S\ref{sec:build}.\fi{} Checks V1 to V6 are those of \S\ref{sec:verify}, and
$i_\agent$ and $i_\tid$ are the status indices of the agent and the task. For a
consequential action, Figure~\ref{fig:p-enforce-ua} gives the pending-approval
continuation with check V7.}
\label{fig:p-enforce}
\end{widefig}

Figure~\ref{fig:p-enforce} shows the Enforce phase for one action $\tau$.
The verifier issues a nonce $N_\verifier$, the agent signs $\tau$ and sends
it with $\pi$ (steps 1 to 3), and the verifier reads the signed status list,
runs checks V1 to V6 (4, 5), and commits (6). For a consequential action, the
verifier instead keeps $\pi$ pending and obtains a user approval before check
V7 and the commit (Figure~\ref{fig:p-enforce-ua}). The verifier thus follows a chain of three bindings, from $\pk_\ca$ to $\pk_\user$
to $\pk_\agent$. \S\ref{sec:oauth-profile} gives the HTTP encoding of step 3.

\subsubsection{Authorizing a Single Action Without an Agent Key}
\label{sec:ott-main}

Let us pause to consider a task that consists of a single action and needs
no attribution to an agent key. Here the agent needs no key at all. The user gives it a one-time
authorization for the task, which the agent redeems once at the verifier: the
user samples a fresh identifier $\aid$ and signs a \emph{One-Time Token} (OTT)
\[
  T = \Sign_{\sk_\user}\bigl(\lab{ot} \| \aid \| S \| \mathsf{aud} \|
  t_{\mathrm{nbf}} \| t_{\mathrm{exp}} \| H(\mathsf{nl})\bigr),
\]
where $S$ is the scope of the action, $\mathsf{aud}$ the verifier that may
accept it, $[t_{\mathrm{nbf}}, t_{\mathrm{exp}})$ its lifetime, and
$\mathsf{nl}$ the user's instruction. The token names neither the agent nor any
key of it. To redeem it, the agent carries $T$ together with $\cert_\user$ to
the verifier. The verifier named in $\mathsf{aud}$ accepts an
action $\tau$ at time $t$ if both signatures verify, $t$ lies in the lifetime,
$S$ admits $\tau$, and $\aid$ is neither revoked nor in its set
$\mathsf{Spent}$. It adds $\aid$ to $\mathsf{Spent}$ atomically with the effect
of $\tau$, so a second presentation of $T$ fails. The verifier also checks, through $\cert_\user$, that $\mathsf{role}_\user$ allowed the user to grant $S$ (\appref{sec:ott-app}). Since no state is attached to
the scope, a One-Time Token carries only stateless terms.

Intuitively, the user's signature provides authority and the spent set
provides single use, so the agent holds no key that an attacker could extract
from its runtime. The token is a bearer token, redeemable once by its first presenter and attributed to no agent, so an attacker who
copies $T$ before it is spent can redeem it once, for any action that $S$
admits. It approves an exact action only if $S$ pins every relevant field of that action. When the user wants an action done
and does not need to know which agent performs it, no agent key and no setup
of the agent are needed. A user approval, by contrast, binds the exact
action $\tau$. When an action must be tied to
a particular agent, or a task consists of many actions, the agent key of the
main construction adds that binding. \insupp{sec:ott-app}{S6} gives the construction, revocation, and proof
of unforgeability and single use.

\begingroup
\def\inlineappendix#1{\subsection{#1}}
\let\origlabel\label
\renewcommand{\label}[1]{\def\fulltmp{#1}\def\fullua{sec:ua}\ifx\fulltmp\fullua\origlabel{full-sec:ua}\else\origlabel{#1}\fi}
\inlineappendix{Approving Consequential Actions}
\label{sec:ua}
\label{supp:ua}

\begin{widefig}
\centering
\resizebox{0.9\textwidth}{!}{%
\begin{tikzpicture}[font=\footnotesize, ph/.style={draw=#1!55!black, fill=white, rounded corners=3pt, align=center, text width=30mm, minimum height=12mm, inner sep=2pt, line width=0.6pt, font=\footnotesize}, phl/.style={draw=black!35, dashed, line width=0.4pt}, pm/.style={-{Stealth[length=2mm]}, thick, black!75}, pr/.style={-{Stealth[length=2mm]}, dashed, black!60}, pl/.style={font=\footnotesize, inner sep=1.5pt, fill=white, fill opacity=0.9, text opacity=1, align=center}, pn/.style={draw=black!40, fill=white, rounded corners=2pt, font=\footnotesize, align=left, inner sep=3pt}]
  \path[fill=teal!7, rounded corners=4pt] (-2.1,-1.1) rectangle (20.30,-14.80);
  \node[font=\footnotesize\bfseries\sffamily, text=teal!70!black, rotate=90] at (-1.75,-8.65) {\faShield*\ ENFORCE};
  \node[ph=teal] at (0.00,0) {{\large\color{teal!70!black}\faRobot}\\User's Agent $\agent$};
  \draw[phl] (0.00,-0.75) -- (0.00,-14.70);
  \node[ph=blue] at (4.50,0) {{\large\color{blue!65!black}\faUser}\\User $\user$};
  \draw[phl] (4.50,-0.75) -- (4.50,-14.70);
  \node[ph=gray] at (9.00,0) {{\large\color{black!70}\faList}\\Status list\\signed by $\sk_\ca$};
  \draw[phl] (9.00,-0.75) -- (9.00,-14.70);
  \node[ph=orange] at (13.50,0) {{\large\color{orange!80!black}\faServer}\\Verifier $\verifier$\\Resource Server RS\\knows $\pk_\ca$};
  \draw[phl] (13.50,-0.75) -- (13.50,-14.70);
  \draw[pm] (13.50,-1.80) -- node[pl, above, pos=0.3] {(1) DPoP nonce $N_\verifier$} (0.00,-1.80);
  \node[pn, anchor=north west] at (0.15,-2.05) {(2) sign the action $\tau$ with $\sk_\agent$};
  \draw[pm] (0.00,-3.40) -- node[pl, above, pos=0.5] {(3) $\tau$, $\pi \coloneqq (\cert_\user, \IT, \TT, N_\verifier, \mathsf{ts}, \sigma_\agent, \mathsf{UA} = \bot)$,\\$\sigma_\agent \coloneqq \Sign_{\sk_\agent}(\lab{act} \| \tau \| \IT \| \TT \| N_\verifier \| \mathsf{ts})$} (13.50,-3.40);
  \draw[pr] (9.00,-4.10) -- node[pl, above, pos=0.5] {(4) status list} (13.50,-4.10);
  \node[pn, anchor=north west] at (13.65,-3.65) {(5) verify:\\V1 signature $\cert_\user$ under $\pk_\ca$\\V2 signatures $\IT$, $\TT$ under $\pk_\user$\\V3 $\IsCons$: same $\pk_\agent$ in $\IT$ and $\TT$,\\\phantom{V3 }nested lifetimes, audience, $\ST \preceq \SI$\\V4 signature $\sigma_\agent$ under $\pk_\agent$;\\\phantom{V4 }$N_\verifier$ unused, $|t - \mathsf{ts}|$ in window\\V5 $\Adm(\SI, \tau, \mathsf{state}_\verifier)$, $\Adm(\ST, \tau, \mathsf{state}_\verifier)$;\\\phantom{V5 }$\mathsf{role}_\user$ allows $\tau$\\V6 status list: $i_\agent$, $i_\tid$ unset};
  \draw[black!60, line width=0.5pt] (-0.5,-8.10) rectangle (20.0,-14.50);
  \node[pn, anchor=north west] at (13.65,-7.15) {if V1 to V6 pass and $\tau$ is not\\consequential, then commit and accept};
  \node[draw=black!60, fill=white, font=\footnotesize\bfseries, anchor=north west, inner sep=1.5pt] at (-0.5,-8.10) {opt};
  \node[font=\footnotesize, anchor=north west, inner sep=1.5pt] at (0.25,-8.10) {[$\tau$ consequential]};
  \node[pn, anchor=north west] at (13.65,-8.40) {(6) if V1 to V6 pass and\\$\tau$ is consequential,\\then request $\mathsf{UA}$};
  \draw[pm] (13.50,-9.90) -- node[pl, above, pos=0.5] {(7) user approval required for $\tau$; nonce $N'_\verifier$} (0.00,-9.90);
  \draw[pm] (0.00,-10.60) -- node[pl, above, pos=0.5] {(8) $\tau$, $N'_\verifier$} (4.50,-10.60);
  \node[pn, anchor=north west] at (4.65,-10.85) {(9) user reviews $\tau$;\\if approved, signs $\mathsf{UA}$};
  \draw[pm] (4.50,-12.30) -- node[pl, above, pos=0.5] {(10) $\mathsf{UA} \coloneqq \Sign_{\sk_\user}(\lab{ua} \| \aid \| S \| \pk_\agent \|$\\$\tid \| H(\tau) \| N'_\verifier \| t'')$} (0.00,-12.30);
  \draw[pm] (0.00,-13.00) -- node[pl, above, pos=0.5] {(11) $\mathsf{UA}$} (13.50,-13.00);
  \node[pn, anchor=north west] at (13.65,-13.25) {(12) if V7 passes, then commit:\\recheck, update $\mathsf{state}_\verifier$,\\and accept};
\end{tikzpicture}}
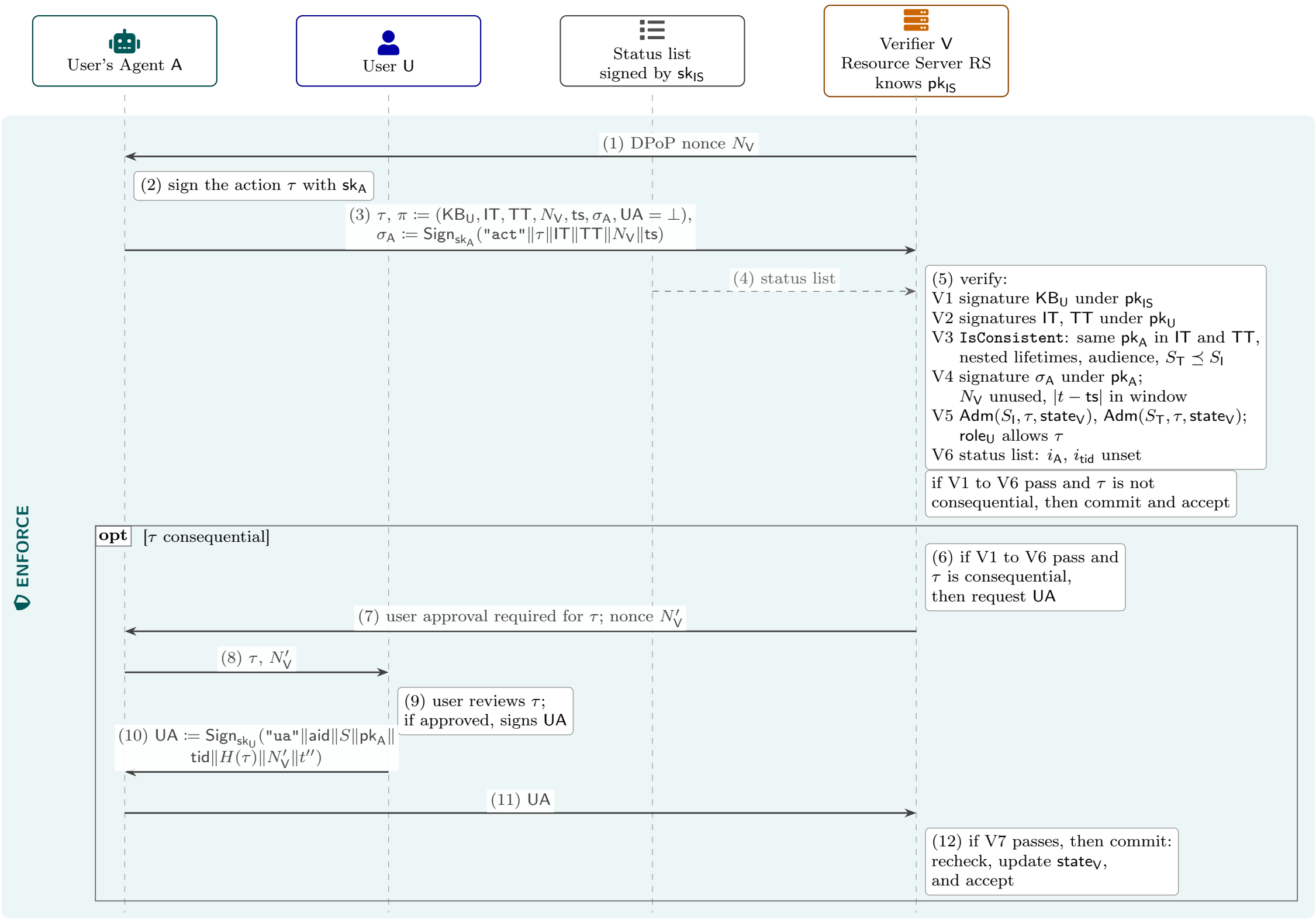
\caption{The pending-approval continuation of the Enforce phase (Figure~\ref{fig:p-enforce}) for one consequential action $\tau$, in which the verifier keeps the request pending, requests a user approval, and runs check V7 before it commits. Here $N_\verifier$ and
$N'_\verifier$ are verifier nonces, $\mathsf{ts}$ and $t''$ the timestamps of
$\sigma_\agent$ and $\mathsf{UA}$, $\|$ concatenation, $\pi$ the chain of trust
of \S\ref{sec:verify}, and $\mathsf{state}_\verifier$ the verifier's
state for its restrictions (\ifsinglecolumn\S\fi\ref{sec:boundary}). $\sigma_\agent$ and $\mathsf{UA}$ are shown
without the further fields of \S\ref{sec:build}, such as
the audience. Checks V1 to V7 are those of \S\ref{sec:verify}, and $i_\agent$
and $i_\tid$ are the status indices of the agent and the task. If the
consequential-action policy $\mathsf{Cons}$ (\S\ref{sec:setup}) classifies
$\tau$ as consequential, the verifier requests a user approval $\mathsf{UA}$
(6 to 11) before it commits (12); otherwise it commits right after
checks V1 to V6.}
\label{fig:p-enforce-ua}
\end{widefig}

Figure~\ref{fig:p-enforce-ua} extends the Enforce phase of
\S\ref{sec:enforce} to a consequential action. After checks V1 to V6 pass,
the consequential-action policy $\mathsf{Cons}$ (\appref{sec:setup}), whether
the endpoint or the system sets it,
classifies $\tau$ as consequential, keeps $\pi$ pending, and requests a user approval with
a fresh nonce $N'_\verifier$, which the agent forwards to the user (6 to 8). The
user reviews $\tau$ and signs $\mathsf{UA}$ (9, 10), the agent returns it, and
the verifier runs check V7 and commits (11, 12). The agent need not know which
actions are consequential.

For a consequential action (\S\ref{sec:intro}), the verifier also requires
a \emph{user approval} $\mathsf{UA}$ that the user signs for that exact action.
Like a One-Time Token (\S\ref{sec:ott-main}), it is signed by the user and
accepted once, but unlike a One-Time Token, which names no agent, it names the
agent's key, the task, the action, and a verifier nonce. The user reviews $\tau$ and signs
\[
  \mathsf{UA} = \Sign_{\sk_\user}\bigl(\lab{ua} \| \aid \| S \| \pk_\agent
  \| \tid \| H(\tau) \| N'_\verifier \| t''\bigr),
\]
together with the further fields of \S\ref{sec:ua-token}, where
$\aid$ is a fresh identifier of the approval, $S \preceq \ST$ a scope that
admits $\tau$, $\tid$ the task identifier, $N'_\verifier$ the nonce
with which the verifier requested the approval, and $t''$ the time at which the
user signs. The digest $H(\tau)$ binds the approval to the exact canonical request,
even when $S$ admits other actions.

Check V7 accepts $\mathsf{UA}$ if its signature verifies under $\pk_\user$, its
further fields (\S\ref{sec:ua-token}) are valid at $t$, $S \preceq \ST$ and $\Adm$ accepts $\tau$ under $S$ against the verifier's state, it names
the $\pk_\agent$ and $\tid$ of the two tokens and the digest of the action the
verifier received, $N'_\verifier$ is the nonce the verifier issued for this
request and is unused, $|t - t''|$ is within the acceptance window, and $\aid$
is neither spent nor revoked. Values that the endpoint resolves separately
from $\tau$, such as a price, are handled as in \S\ref{sec:ua}. Since the approval names $\pk_\agent$, an
adversary who observes it cannot use it without $\sk_\agent$. Since the agent
holds no key under which an approval verifies, it cannot produce one, and since
an approval is spent on first use and names $H(\tau)$, it cannot be replayed or
altered to authorize a different action. In the bank example,
the user signs $\mathsf{UA}$ over $H(\tau)$
for ``add Alice Smith with routing number $\mathit{rtn}$ and account number $\mathit{acct}$'', so the
agent cannot enroll a different payee with it.

\endgroup

\subsection{Verify: Attributing Each Accepted Action}
\label{sec:attribution}

Every accepted action leaves evidence that a verifier can check later
(Figure~\ref{fig:p-verify}). The
verifier keeps the chain of trust, which contains the user-signed scope token and
the agent's signature $\sigma_\agent$ over the action, the nonce, the time, the
audience, and both tokens. A party that checks these learns
which user key signed the scopes, which agent key signed the request, and
under which Identity Token and Task Token, and the digest $H(\mathsf{nl})$ in the Task Token
ties the scope to the task prompt it was interpreted from. We state this guarantee as non-repudiable attribution below. The evidence
reveals both scopes, and \S\ref{sec:mandates} gives a variant that proves selected predicates over sealed values.
In the bank example, the bank, or an auditor it designates, can check from the
logged chain of trust that the user authorized payee enrollment for this
agent, that the agent signed this enrollment, and that the user approved Alice
Smith specifically.

\subsubsection{Attributing an Action over DPoP}
\label{sec:protocol-verify}

\begin{figure}[!tb]
\centering
\resizebox{\ifsinglecolumn 0.55\fi\columnwidth}{!}{%
\begin{tikzpicture}[font=\footnotesize, ph/.style={draw=#1!55!black, fill=white, rounded corners=3pt, align=center, text width=30mm, minimum height=12mm, inner sep=2pt, line width=0.6pt, font=\footnotesize}, phl/.style={draw=black!35, dashed, line width=0.4pt}, pm/.style={-{Stealth[length=2mm]}, thick, black!75}, pr/.style={-{Stealth[length=2mm]}, dashed, black!60}, pl/.style={font=\footnotesize, inner sep=1.5pt, fill=white, fill opacity=0.9, text opacity=1, align=center}, pn/.style={draw=black!40, fill=white, rounded corners=2pt, font=\footnotesize, align=left, inner sep=3pt}]
  \path[fill=orange!7, rounded corners=4pt] (-2.1,-1.1) rectangle (10.60,-6.20);
  \node[font=\footnotesize\bfseries\sffamily, text=orange!70!black, rotate=90] at (-1.75,-3.65) {\faSearch\ VERIFY};
  \node[ph=orange] at (0.00,0) {{\large\color{orange!80!black}\faServer}\\Verifier $\verifier$\\Resource Server RS\\knows $\pk_\ca$};
  \draw[phl] (0.00,-0.75) -- (0.00,-6.10);
  \node[ph=orange] at (7.50,0) {{\large\color{orange!80!black}\faSearch}\\Auditor\\knows $\pk_\ca$};
  \draw[phl] (7.50,-0.75) -- (7.50,-6.10);
  \node[pn, anchor=north west] at (0.15,-1.50) {(1) at the commit, log $\cert_\user$,\\$\IT$, $\TT$, $\tau$, $N_\verifier$, $\mathsf{ts}$, $t$,\\$\sigma_\agent$, $\mathsf{UA}$, $L_t$};
  \draw[pm] (0.00,-3.30) -- node[pl, above, pos=0.50] {(2) evidence tuple} (7.50,-3.30);
  \node[pn, anchor=north east] at (7.35,-3.70) {(3) audit checks: signatures and\\scopes of V1 to V7, no nonce\\issuance, spent history, or\\restriction state; freshness at $t$};
\end{tikzpicture}}
\caption{The Verify phase. At the commit, the verifier logs the chain of trust $\pi$
of Figure~\ref{fig:p-enforce}, with $\mathsf{UA} = \bot$ if $\tau$ was not
consequential, the commit time $t$, and the signed status list $L_t$ it read
then (1). An auditor, such as the verifier itself or a payment service,
obtains this evidence tuple (2) and runs the audit checks of
\S\ref{sec:protocol-verify} (3).}
\label{fig:p-verify}
\end{figure}
Figure~\ref{fig:p-verify} shows the Verify phase. At the commit, the verifier
logs the evidence tuple
\[
  (\cert_\user, \IT, \TT, \tau, N_\verifier, \mathsf{ts}, t, \sigma_\agent, \mathsf{UA}, L_t),
\]
where $t$ is the time of the commit and
$L_t$ the signed status list it read (step 1). A later auditor, the verifier
itself or another party such as a payment service, obtains this tuple (2) and
runs the \emph{audit checks} (3). These cannot simply rerun V1 to V7, since the
nonces have been used, the approval spent, and the verifier state changed. They keep
every signature and scope check, namely V1 to V3, the signature of V4, $\Adm$
under both scopes without the verifier's state, V6 against $L_t$, and the signature and
binding checks of V7, and they measure freshness relative to the logged $t$
instead of the current time. The audit is therefore stateless: it does not show
that the cumulative limits or single use held, which the verifier enforced at the
commit, and the time $t$ and the execution of $\tau$ rest on the verifier's
record. The values that the endpoint resolved at the commit, such as a
price, and the consequential-action policy that decides whether $\tau$ needed
an approval likewise reach the auditor as evidence recorded in the verifier's
commit record, and E4 of \S\ref{sec:composed} is stated relative to that
record. %
The time $t$ comes from the log, and the
mapping from the agent key and the task identifier to their status indices from the signed list $L_t$. The
checks name the user behind $\pk_\user$, the
agent $\pk_\agent$, and the task $\tid$. To attribute a
mistranslation, an auditor can also obtain the task prompt $\mathsf{nl}$ and
its salt from the user and compare $H(\mathsf{nl})$ with the digest in $\TT$.

\subsubsection{Privacy-Preserving Verification}
\label{sec:mandates}

So far, every verifier sees both scopes in full. Intuitively, this is
necessary, since the verifier evaluates $\Adm$ itself instead of trusting the
agent. Unfortunately, a scope reveals far more than one action needs. A
bank asked to enroll one payee learns the customer's limit on
enrollments, every other account the agent may touch, and every other capability
in the Identity Token. This motivates hiding scope values from the verifier while it still
enforces them.

\paragraph{Sealing Individual Values.} \sys{} implements a value-level
variant. A deployment selects sensitive values, such as a limit, a budget, or
a merchant list, and the user replaces each in the scope by a public, salted
Poseidon~\cite{poseidon} commitment, and encrypts the value and its salt, the
opening, to the agent. For each term on such a value, the agent attaches a
Groth16~\cite{groth16} or PLONK~\cite{plonk} proof, from one of two Circom~\cite{circom} circuits for comparisons and for
set relations, that the committed value satisfies the term with respect to the
request or the verifier's state, and the verifier recomputes the public
inputs from its own view of the request. The verifier still learns the
structure of both scopes, every value that is not sealed, the action and its
public request values, its own state, whether the request is accepted, and
which requests come from the same agent and task. Path prefixes and domain
suffixes cannot be sealed. The issuance check and the results of
\S\ref{sec:composed} concern the scopes in the clear, and do not cover the
hiding of values. Section~\ref{sec:eval-perf} reports the cost of generating
and verifying these proofs.

\paragraph{Hiding Whole Scopes (Sketch).} Going further, instead of signing
the scopes directly, the user signs
commitments $C_{\mathsf{I}}$ and $C_{\mathsf{T}}$ to $\SI$ and $\ST$, so the
tokens bind the agent to scopes that the user approved but that no verifier
reads. For each action, the agent then produces a zero-knowledge proof that it
knows openings of $C_{\mathsf{I}}$ and $C_{\mathsf{T}}$ to scopes $\SI$ and
$\ST$ such that $\ST \preceq \SI$, and $\Adm(\cdot, \tau, \bot)$ accepts
$\tau$ under both. The verifier checks the user's signatures
on the commitments, the proof, and the status list, and learns only that $\tau$ is
admissible, which aims at \emph{scope privacy}. Signatures with efficient
proofs of knowledge, such as BBS+~\cite{asm06},
let the agent go further when it
reveals part of a scope and hides the rest: the verifier then also does not
learn which signed attributes the proof uses.%

Stateful restrictions read state the verifier holds, so the proof must also
show that the action keeps the committed limits satisfied with respect to the
verifier's state, which in turn must be bound to the task without revealing
its limits. The proof must also be produced for the exact $\tau$ the verifier
computes, and bound to its nonce, so that it cannot be replayed for another
action.
We leave this whole-scope variant, and in particular its binding to the
verifier's state, as a sketch; neither the evaluation nor the results of
\S\ref{sec:composed} cover it.

\subsection{Security of \sys{}}
\label{sec:composed}
\label{sec:security-app}
\label{sec:secsub-app}
\label{sec:revocation-security-old}

Let us begin with what an attacker on \sys{} may do. It asks the user to sign
Identity Tokens, Task Tokens, approvals, and revocations of its choice, creates
agents and corrupts them adaptively, controls the network and the status list,
and submits chains of trust to a single honest verifier. We define security by
one experiment for the whole scheme, since the four steps depend on one
another: the Identity Token of Bind caps the Task Token of Specify, Enforce
checks both on every action, and Verify reuses the evidence Enforce accepted.
The attacker wins if an action the verifier accepts violates one of four
conditions.

\paragraph{Authority (E1).} The key-binding token, both tokens, and, for a
consequential action, the approval must be messages that the identity service
and the user actually signed, for this agent and this exact canonical request.
Intuitively, the verifier accepts only what verifies under $\pk_\ca$ and
$\pk_\user$, so an attacker who produces any of these objects without its signer
has forged a signature. Distinct labels keep a signature on one type of message
from verifying as another, and since the approval names $H(\tau)$, collision
resistance ties it to exactly one canonical request. Values that the endpoint resolves separately, such as a displayed price, are bound only as described in \S\ref{sec:ua}. In the bank example, an agent that
enrolls a payee the user did not approve would need a forged approval.

\paragraph{Budget (E2).} The accepted actions must never exceed a cumulative
limit of the task scope or the identity scope, and no approval may be used
twice. Intuitively, the single verifier holds this state and updates it only
in the atomic commit, after rechecking the scopes on its current state, so
replaying the accepted actions in order through $\Adm$ yields the same
decisions. Since the verifier keys the identity state by the agent's key and the
restriction's identifier, all
tasks of the agent draw on the same identity state, so the fourth payee of the
bank example is denied even under a fresh Task Token. The renewed scope, which the user signs, fixes the restriction semantics: the verifier keys the state of a restriction by $\pk_\agent$, the restriction identifier, and a digest of its kind, window, units, and limits, so a renewal that keeps these continues the \emph{series} of the restriction, and one that changes them starts a new series with its own state. The verifier enforces this rule at the commit, and E2 bounds each series over the accepted actions of all Identity Tokens of the agent that continue it. Since the values that restrictions count are nonnegative
(\S\ref{sec:scope-lang}), each accepted action of a series only adds to its counts and totals.

\paragraph{Attribution (E3).} Every action accepted under the key of an agent
that was not corrupted must have been signed by that agent. Intuitively, the
verifier checks $\sigma_\agent$ on a message that names the action, both
tokens, and its own nonce, so an attacker that does not hold $\sk_\agent$ can
produce such a signature only by forging it, and the reduction guesses which of
the $n$ agents is attacked. A leaked scope token is therefore useless without
the agent's key. Since the agent signs through a signing oracle that signs any
action message, E3 states which key signed the request. That a person, or the
agent's owner, approved the action is the subject of E1 and the user approval.

\paragraph{Verifiability (E4).} An action that passes the audit must lie within
the pair of scopes, carried in the evidence, that the user signed for the
agent. Intuitively, the audit reruns the signature checks and the stateless
part of $\Adm$ on the evidence, so the same forgery argument applies after the
fact, without the verifier's state.
\paragraph{Relating the Goals to the Conditions.}
Table~\ref{tab:goals-conditions} maps each condition to the goals it captures,
with its main assumptions and what it leaves out. Consent (G3) is captured for
the actions that the policy $\mathsf{Cons}$ of \appref{sec:setup} marks as
consequential. Beyond the exclusions in the table, the conditions do not
cover how quickly a withdrawal reaches
the verifier (\S\ref{sec:protocol-revoke}), the effects of an action in the
application, the confidentiality of sealed values (\S\ref{sec:mandates}),
delegation chains (\S\ref{sec:subagents}), and recovery after a key
compromise (Remark~\ref{rem:agent-compromise}).

\begin{table}[!t]
\centering
\caption{Conditions E1 to E4, the goals G1 to G4 they capture, their main
assumptions, and what each leaves out. EUF-CMA: unforgeability of the
signature scheme $\Sig$, used with three key roles (identity service, user,
and agent); CR: collision resistance of $H$.}
\label{tab:goals-conditions}
\footnotesize
\begin{tabular}{@{}p{0.15\columnwidth}p{0.17\columnwidth}p{0.27\columnwidth}p{0.3\columnwidth}@{}}
\toprule
Condition & Goals & Main assumptions & Exclusions \\
\midrule
E1 Authority & G1, G2 (signed scopes), G3 (approval) & EUF-CMA, CR & Whether the scope matches the user's intent, which rests on the user's review (\S\ref{sec:interpreter-impl}) \\
E2 Budget & G2 (cumulative limits), G3 (single use) & One authoritative verifier with an atomic commit & Limits held at other verifiers \\
E3 Attribution & G1, G4 & EUF-CMA; agent not corrupted & Actions under a corrupted agent's key \\
E4 Verifiability & G4 (from the evidence alone) & EUF-CMA, CR & When or whether the action ran, cumulative limits, and single use, which rest on the verifier's record \\
\bottomrule
\end{tabular}
\end{table}

We now make these conditions precise. \appref{sec:proofs} proves the
results of this section.

\paragraph{The Verifier's Decision.} Every guarantee concerns what the verifier accepts, so let us first fix its
decision. We write
$\mathsf{Authorize}(\pk_\ca, \pi, \tau, t) \to \{0, 1\}$ for the verifier's
decision at time $t$. It knows $\pk_\ca$, holds the verifier's state, namely
the state of its restrictions, the nonces it has issued and seen, and the approvals already
spent, and outputs 1 exactly when it accepts $\pi$ for $\tau$, authorizes and
commits $\tau$, and updates that state. The endpoint then executes the
committed action. Our construction realizes it by the checks V1 to
V7 and the commit of \S\ref{sec:verify}.
We write $\mathsf{Audit}(\pk_\ca, \pi, \tau, t, L_t) \to \{0, 1\}$ for the
stateless counterpart of $\mathsf{Authorize}$, where $t$ is the commit time
recorded in the evidence and $L_t$ the signed status list the verifier read
then. Anyone can run it later. It is public and uses no secret. Given the evidence, it checks
which user key signed the scopes, which agent key signed the request, and
whether the request meets the stateless constraints of both signed scopes and,
when the evidence carries one, the signature and binding of the user approval, reading the values the endpoint resolved and the consequential-action policy from the verifier's commit record. It does not
check cumulative limits, nonces, or single use, which the verifier enforces at the
commit, and it takes $t$ and the fact of execution from the verifier's record.
The auditor supplies the policy $\mathsf{Cons}$ and any separately resolved
value that the scopes constrain together with the evidence, and takes both as the verifier recorded them at the commit. Our construction
realizes $\mathsf{Audit}$ by the audit checks of \S\ref{sec:protocol-verify}.

\paragraph{Defining Security.}

The security definition lets the adversary run all four steps at once. The
user signs many tokens and approvals, agents are created and compromised
adaptively, and one verifier accepts a long sequence of actions whose state
carries over from one to the next.

\paragraph{Setting Up the Security Experiments.}
\label{sec:defs}

The verifier issues a fresh nonce $N_\verifier$ for each request and records
whether it has been used. It also keeps $\mathsf{Spent}$, the set of approval
or One-Time Token identifiers already consumed, so that each is accepted at
most once. The nonce binds a signature to a request; the spent set binds
one-time use to the signed token.

Figure~\ref{fig:game} gives the experiment. It has an honest user and an
honest identity service, and the challenger records in $Q_{\mathsf{I}}$,
$Q_{\mathsf{T}}$, and $Q_{\mathsf{UA}}$ what the user signed.
Since $\adv$ chooses the status view that the
verifier reads at each request, it may present any bits, including unset
bits for a withdrawn agent or task, so revocation is not a condition
of the theorem. The identity service signs its status lists under the label $\lab{status}$, distinct from $\lab{kb}$, so a status-list signature never verifies
as a key-binding token.

Fresh identifiers
are sampled independently and resampled if already used. Throughout, we assume that honest verifiers
deduplicate verifier nonces, and that each stateful restriction and each set
$\mathsf{Spent}$ of One-Time Tokens has a single authoritative copy at the
verifier. The verifier's restriction state is partitioned by key: the state of a
task scope is keyed by its task identifier $\tid$, and that of an identity
scope by the agent's key $\pk_\agent$, which every Identity Token for that
agent and every Task Token under it name. Within each part, the state is also
keyed by the identifier of its restriction or capability. For the restriction kinds of our language, $\Adm$ has two
properties, which we call (a) and (b). (a) Dropping its state checks gives a weaker stateless predicate,
which accepts every action that $\Adm$ accepts. (b) For a fixed time and
application snapshot, adding previous contributions to the relevant count or
total can only restrict the admissible actions: if $\Adm$ accepts an action
against some state, it accepts it against any state whose counts and totals
are no larger. Property (b) holds term by term: usage limits and the
\textsf{sum} and \textsf{action\_count} restrictions accept when a count or
total stays within a bound, which remains true for smaller values, while
\textsf{agent\_status}, \textsf{expires\_at}, and the input-constraint
operators read no state. The values that $\Adm$ reads besides the
restriction state, namely the commit time, the status list in force, and values that
only the verifier knows, such as a price, are inputs that the challenger
records at each commit.

\begin{widefig}
\centering
\fbox{%
\begin{minipage}[t]{0.47\textwidth}
\small
\underline{$\mathsf{Exp}^{\mathrm{ais}}_{\adv}(\kappa)$}\\[2pt]
$(\sk_\ca, \pk_\ca) \gets \Sig.\Gen(1^\kappa)$;\ $(\sk_\user, \pk_\user) \gets \Sig.\Gen(1^\kappa)$\\
$\ubind \gets \Sign_{\sk_\ca}(\lab{kb} \| \pk_\user \| \mathsf{role}_\user)$\\
$Q_{\mathsf{I}}, Q_{\mathsf{T}}, Q_{\mathsf{UA}}, \mathsf{Spent} \gets \emptyset$;\ $\mathcal{L} \gets ()$;\ $i \gets 0$\\
$\mathsf{state}_\verifier \gets$ initial state;\ no nonce issued\\
$(\pi^*, \tau^*, t^*, L^*) \gets \adv^{\mathcal{O}}(\pk_\ca, \pk_\user, \ubind)$\\
return 1 if some $(\pi, \tau, t) \in \mathcal{L}$ violates\\
\hspace*{1em}E1, E2, or E3, or $(\pi^*, \tau^*, t^*, L^*)$ violates E4\\
return 0\\[5pt]
\underline{$\mathsf{Nonce}()$}\\[2pt]
return a fresh nonce $N_\verifier$ of $\verifier$, recorded as unused\\[5pt]
\underline{$\mathsf{Submit}(\pi, \tau)$}\\[2pt]
$\adv$ chooses the status view $L_t$ that $\verifier$ reads\\
$t \gets$ time of the commit\\
$b \gets \mathsf{Authorize}(\pk_\ca, \pi, \tau, t)$, where $\verifier$ reads $L_t$,\\
\hspace*{1em}$\mathsf{state}_\verifier$, its nonce records, and $\mathsf{Spent}$\\
if $b = 1$: append $(\pi, \tau, t)$ to $\mathcal{L}$, and record $t$, $L_t$,\\
\hspace*{1em}and the values only $\verifier$ knows that $\Adm$ read\\
return $b$
\end{minipage}%
\hspace{0.02\textwidth}\vrule\hspace{0.02\textwidth}%
\begin{minipage}[t]{0.45\textwidth}
\small
\underline{$\mathcal{O}_{\mathsf{I}}(\pk_\agent, \SI)$}\\[2pt]
$\IT \gets$ Identity Token signed under $\sk_\user$ for $\pk_\agent$, $\SI$\\
add its message to $Q_{\mathsf{I}}$;\ return $\IT$\\[5pt]
\underline{$\mathcal{O}_{\mathsf{T}}(\IT, \ST)$}\\[2pt]
require the message of $\IT$ in $Q_{\mathsf{I}}$ and $\ST \preceq \SI$\\
sample a fresh $\tid$\\
$\TT \gets$ Task Token signed under $\sk_\user$ for $\IT$, $\ST$, $\tid$\\
add its message to $Q_{\mathsf{T}}$;\ return $\TT$\\[5pt]
\underline{$\mathcal{O}_{\mathsf{UA}}(\tau, \pk_\agent, \tid, S, N'_\verifier, t'')$}\\[2pt]
require $\tid$ of a Task Token the user signed,\\
\hspace*{1em}$S \preceq \ST$ for that token, and $S$ admits $\tau$\\
sample a fresh $\aid$\\
$\mathsf{UA} \gets \Sign_{\sk_\user}(\lab{ua} \| \aid \| S \| \pk_\agent \| \tid \| H(\tau) \| N'_\verifier \| t'')$\\
add its message to $Q_{\mathsf{UA}}$;\ return $\mathsf{UA}$\\[5pt]
\underline{$\mathcal{O}_{\mathsf{rev}}(\mathsf{type}, x)$}\\[2pt]
return a signed revocation record $R_{\mathsf{rev}}$ for\\
\hspace*{1em}token type $\mathsf{type}$ and target $x$\\[5pt]
\underline{$\mathsf{NewAgent}()$}\\[2pt]
$i \gets i + 1$;\ $(\sk_i, \pk_i) \gets \Sig.\Gen(1^\kappa)$;\ return $\pk_i$\\[5pt]
\underline{$\mathsf{SignAgent}(i, m)$}\\[2pt]
return $\Sign_{\sk_i}(m)$ for any action message $m$\\[5pt]
\underline{$\mathsf{Corrupt}(i)$}\\[2pt]
mark agent $i$ corrupted at the current time;\ return $\sk_i$
\end{minipage}}
\caption{The experiment $\mathsf{Exp}^{\mathrm{ais}}_{\adv}(\kappa)$. Here
$\mathcal{O}$ denotes all oracles on the right together with
$\mathsf{Nonce}$ and $\mathsf{Submit}$, which $\adv$ may call adaptively, and
$\adv$ controls the network. $(\sk_\ca, \pk_\ca)$ is the identity service's
key pair, $(\sk_\user, \pk_\user)$ the user's, $\ubind$ the user's key-binding
token, and $(\sk_i, \pk_i)$ the key pair of the $i$-th honest agent, with $i$
starting at 0. $Q_{\mathsf{I}}$, $Q_{\mathsf{T}}$, and $Q_{\mathsf{UA}}$ hold
the messages the user signed as Identity Tokens, Task Tokens, and user
approvals, $\mathsf{Spent}$ the consumed approval and One-Time Token
identifiers, $\mathsf{state}_\verifier$ the verifier's restriction state, and
$\mathcal{L}$ the accepted triples of a chain of trust $\pi$, an action
$\tau$, and its commit time $t$. $\SI$ and $\ST$ are identity and task scopes,
$S$ the approved scope, $\aid$ the approval identifier, $N'_\verifier$ its
nonce, $t''$ its time, $\lab{kb}$ and $\lab{ua}$ domain-separation labels, and
$H$ a collision-resistant hash function. The nonce $N_\verifier$ and the
status view $L_t$ are as in \S\ref{sec:defs}, $\Adm$ as in \S\ref{sec:adm} and $\mathsf{Authorize}$
as in \S\ref{sec:composed}, E1 to E4 as in
Definition~\ref{def:composed}, and $(\pi^*, \tau^*, t^*, L^*)$ is the final
output of $\adv$ that E4 checks.}
\label{fig:game}
\end{widefig}

\begin{definition}[Security of \sys{}]
\label{def:composed}
In the experiment $\mathsf{Exp}^{\mathrm{ais}}_{\adv}(\kappa)$ of
Figure~\ref{fig:game}, the challenger runs an honest user, an honest identity
service, and an honest verifier $\verifier$, the single verifier of
\appref{sec:boundary}, which holds $\mathsf{state}_\verifier$ and the single
authoritative copy of $\mathsf{Spent}$. $\adv$ wins if some entry of
$\mathcal{L}$, with agent key $\pk_\agent$ and task $\tid$, violates one of E1
to E3, or its final output violates E4.
\begin{enumerate}[leftmargin=2.2em,itemsep=0pt,topsep=2pt,label=E\arabic*.]
  \item \emph{Authority (Bind and Enforce):} the message of the key-binding token in $\pi$ is
  the message the identity service signed for the user, the messages of both tokens
  lie in $Q_{\mathsf{I}}$ and $Q_{\mathsf{T}}$ and name $\pk_\agent$, and, if
  $\mathsf{Cons}(\tau) = 1$ for the policy of \appref{sec:setup}, the message of the approval $\mathsf{UA}$ carried
  in $\pi$ lies in $Q_{\mathsf{UA}}$ and names $H(\tau)$, $\pk_\agent$, and
  $\tid$.
  \item \emph{Budget (Specify and Enforce):} for every task identifier $\tid$,
  let $\mathcal{L}_\tid$ be the entries of $\mathcal{L}$ under $\tid$, in the
  order of acceptance. For every agent key $\pk_\agent$ and every restriction
  identifier $r$ of its identity scopes, and every digest $d$ of
  the kind, window, units, and limits of $r$, the \emph{series}
  $\mathcal{L}_{\pk_\agent, r, d}$ consists of all entries of $\mathcal{L}$, in
  the order of acceptance, under any Identity Token of $\pk_\agent$ whose
  identity scope contains $r$ with digest $d$. An entry whose identity scope
  lacks $r$ neither belongs to nor interrupts this series. Reconstruct the state of $\tid$
  by running $\Adm$ under $\ST$ on the actions of $\mathcal{L}_\tid$ in
  sequence from the initial state, and the state of each series likewise by
  running $\Adm$ under restriction $r$ alone on
  $\mathcal{L}_{\pk_\agent, r, d}$, with each run reading the inputs that the challenger
  recorded at the commit of its action. Every run accepts, so that no
  cumulative limit of $\ST$ or $\SI$ is exceeded, and no two entries of
  $\mathcal{L}$ use approvals with the same identifier, so that each approval
  is used at most once.
  \item \emph{Attribution (Verify):} if $\pk_\agent$ belongs to an honest agent that was
  not corrupted before $\tau$ was accepted, the agent signed the message of
  $\sigma_\agent$ in $\pi$, through its signing oracle.
  \item \emph{Verifiability (Specify and Verify):} at the end, $\adv$ outputs a
  chain of trust $\pi^*$, an action $\tau^*$, a time $t^*$, and a status list
  $L^*$; if $\mathsf{Audit}(\pk_\ca, \pi^*, \tau^*, t^*, L^*) = 1$, then the
  user signed, for the agent named in $\pi^*$, both tokens carried in
  $\pi^*$, and the Task Token names that Identity Token, and $\Adm(\cdot, \tau^*, \bot)$
  accepts $\tau^*$ under both.
\end{enumerate} Let $\Adv^{\mathrm{ais}}_{\adv}(\kappa) =
\Pr[\mathsf{Exp}^{\mathrm{ais}}_{\adv}(\kappa) = 1]$. The scheme is
\emph{secure} if $\Adv^{\mathrm{ais}}_{\adv}(\kappa) \le
\negl(\kappa)$.
\end{definition}

\paragraph{Correctness.}

Before proving security, let us state correctness, namely that an honest run
is accepted.

\begin{theorem}[Correctness of \sys{}]
\label{thm:correct}
Let $\pi$ be the chain of trust that an honest agent builds for an action
$\tau$ with its timestamp $\mathsf{ts}$, and let $t$ be the time of
the commit. Suppose the following hold.
\begin{itemize}[leftmargin=1.4em,itemsep=0pt,topsep=2pt]
  \item \emph{Honest issuance:} the identity service issued $\cert_\user$ for
  $\pk_\user$, the agent's key pair was generated by $\Sig.\Gen$, and the user
  signed $\IT$ and $\TT$ honestly for that agent, with $\ST \preceq \SI$.
  \item \emph{Identical action:} the agent and the verifier derive the same
  structured action $\tau$ from the request.
  \item \emph{Validity at the commit:} $\IsCons_t(\IT, \TT, \tau)$ holds,
  $N_\verifier$ was issued by $\verifier$ and is unused, $|t - \mathsf{ts}|$
  is within the acceptance window, $\verifier$ supports the schema versions of
  $\SI$ and $\ST$, and the verifier reads an authentic status list, signed by
  the identity service and within its lifetime, that records $i_\agent$ and
  $i_\tid$ against these tokens with both bits unset.
  \item \emph{Admissibility:} $\mathsf{role}_\user$ allows $\tau$, and $\Adm$
  accepts $\tau$ under $\SI$ and $\ST$ against the verifier's state.
  \item \emph{Valid approval:} if $\mathsf{Cons}(\tau) = 1$, the user honestly
  signs $\mathsf{UA}$ of \S\ref{sec:ua} for $\tau$, $\pk_\agent$, and $\tid$,
  with a fresh $\aid$, the nonce $N'_\verifier$ that $\verifier$ issued for
  this request, a scope $S \preceq \ST$ under which $\Adm$ accepts $\tau$
  against the verifier's state at the commit, further fields
  valid at $t$, and a time $t''$ with $|t - t''|$ within the window, and at the
  commit $N'_\verifier$ is unused and $\aid$ neither spent nor revoked.
\end{itemize}
Then $\mathsf{Authorize}(\pk_\ca, \pi, \tau, t)$ outputs 1 with probability 1.
\end{theorem}

The proof walks through checks V1 to V7 of \S\ref{sec:verify}. The signature
checks pass by correctness of $\Sig$, the status checks pass because the
authentic status list shows the bits of the agent and the task unset, and the
scope checks pass because the agent and the verifier evaluate the same
structured action $\tau$ against the same signed scopes.

\begin{theorem}[Security of \sys{}]
\label{thm:composed}
If $\Sig$ is EUF-CMA and $H$ is collision resistant, then $\AIS$ is secure.
Specifically, for every PPT $\adv$ that creates at most $n$ honest agents there
exist PPT $\B_0, \B_1, \B_2, \B_3$ with
\[
  \begin{aligned}\Adv^{\mathrm{ais}}_{\adv}(\kappa) \le{}& \Adv^{\mathrm{cr}}_{H,\B_0}(\kappa) +
  \Adv^{\mathrm{euf}}_{\Sig,\B_1}(\kappa)\\ &+ \Adv^{\mathrm{euf}}_{\Sig,\B_2}(\kappa) + n \cdot
  \Adv^{\mathrm{euf}}_{\Sig,\B_3}(\kappa).\end{aligned}
\]
\end{theorem}

\paragraph{Interpreting the Theorem.} E1, E3, and E4 reduce to the unforgeability of the
signatures of the identity service, the user, and the agents and to collision
resistance, and E2 follows from the determinism of $\Adm$ and the verifier's
atomic commit. The construction meets these conditions because each signed
message names what the next check relies on: the Task Token names $H(\IT)$
and $\pk_\agent$, the approval names $H(\tau)$, $\pk_\agent$, and $\tid$, and
the agent's signature names both tokens and the verifier's nonce, while the
verifier's state is partitioned by $\tid$ and by the agent's key. In other
words, no adaptive interleaving of agents, tasks, approvals, and corruptions
lets a checked object differ from one the user signed, or lets the verifier
admit an action that a replay of the signed scopes rejects. The factor $n$ comes from guessing
which honest agent is forged; for $n = 2^{20}$ agents it costs 20 bits of the
signature's security level.

The keyless construction of \S\ref{sec:ott-main} has its own guarantee: if
$\Sig$ is EUF-CMA, a verifier accepts a One-Time Token only if the user signed
it, and accepts it at most once (\insupp{sec:ott-app}{S6}), with no key held by
the agent.

Together with E1, which ties both tokens to the user, E3 lets a verifier
attribute every action accepted under the key of an honest agent that was not
corrupted before the acceptance to that agent, one Identity Token, and one
Task Token. Since the user never learns $\sk_\agent$, the user cannot produce
$\sigma_\agent$, and since the agent never learns $\sk_\user$, it cannot
produce the tokens or a user approval. The user therefore cannot deny the
tokens and approvals it signed. For the agent, the guarantee is weaker: a
signature under $\sk_\agent$ shows which key signed the request, not that a
person or the agent's owner approved it, and once an agent is corrupted it
shows only that the key was used, not which party used it.

Since the adversary controls the status list in the experiment, we obtain the
following.

\begin{corollary}[A Corrupt Status Host Cannot Grant Authority]
\label{cor:board}
Even if the status list is controlled by the adversary, every action an honest
verifier accepts for $\pk_\agent$ lies, except with negligible probability,
within some task scope and some identity scope that the user signed for
$\pk_\agent$. A corrupt status host therefore cannot widen authority beyond
what the user has signed for that agent.
\end{corollary}

Consider an issuer, such as an authorization server that re-issues the
tokens in the OAuth profile (Remark~\ref{rem:issuers}). A compromised issuer
holds keys of its own, but none of them is $\sk_\user$, so it gains nothing the
reduction in the proof of Theorem~\ref{thm:composed} does not already
give the adversary. The identity service that
signs $\lab{kb} \| \pk_\user \| \mathsf{role}_\user$ (\appref{sec:prelims}) is the trust anchor, and its
compromise lets the adversary bind a key of its own to the user.

\begin{corollary}[A Compromised Issuer Cannot Grant Authority]
\label{cor:issuer}
Even if the adversary controls the key of every authorization server that reissues the tokens (Remark~\ref{rem:issuers}), but neither $\sk_\ca$ nor $\sk_\user$, and controls the status
list, every action an honest verifier accepts for $\pk_\agent$ lies,
except with negligible probability, within scopes the user signed for
$\pk_\agent$, and every consequential action it accepts carries a user approval
the user signed for that action.
\end{corollary}

\begingroup
\let\origlabel\label
\renewcommand{\label}[1]{\origlabel{#1}\def\fulltmp{#1}\def\fullsub{sec:subagents}\ifx\fulltmp\fullsub\origlabel{supp:subagents}\fi}
\def\subagentsfigplaced{}{\expandafter\ifx\csname fullorigfigures\endcsname\relax\else\expandafter\let\csname figure*\endcsname\fullorigfigures\expandafter\let\csname endfigure*\endcsname\fullorigendfigures\fi
\begin{figure*}[!hb]
\centering
\resizebox{\textwidth}{!}{%
\begin{tikzpicture}[font=\footnotesize, ph/.style={draw=#1!55!black, fill=white, rounded corners=3pt, align=center, text width=24mm, minimum height=12mm, inner sep=2pt, line width=0.6pt, font=\footnotesize}, pm/.style={-{Stealth[length=2mm]}, thick, black!75}, pl/.style={font=\footnotesize, inner sep=1.5pt, align=center}, pn/.style={draw=black!40, fill=white, rounded corners=2pt, font=\footnotesize, align=left, inner sep=3pt}]
  \node[ph=blue] (U) at (0.00,0) {{\large\color{blue!65!black}\faUser}\\User $\user$};
  \node[ph=teal] (A0) at (5.40,0) {{\large\color{teal!70!black}\faRobot}\\Parent agent $\agent_0$};
  \node[ph=teal] (A1) at (10.80,0) {{\large\color{teal!70!black}\faRobot}\\Sub-agent $\agent_1$};
  \node[ph=teal] (Ak) at (16.20,0) {{\large\color{teal!70!black}\faRobot}\\Leaf sub-agent $\agent_k$};
  \node[ph=orange] (V) at (21.60,0) {{\large\color{orange!70!black}\faServer}\\Verifier $\verifier$\\of the root task};
  \draw[pm] (U) -- node[pl, above=1mm] {(1) $\IT$, $\TT$\\naming $\pk_{\agent_0}$} (A0);
  \draw[pm] (A0) -- node[pl, above=1mm] {(2) $\mathsf{DT}_1$ under\\$\sk_{\agent_0}$: $\pk_{\agent_1}$,\\$S_1$, $\IT$, $\TT$} (A1);
  \draw[pm] (A1) -- node[pl, above=1mm] {(3) $\mathsf{DT}_j$ under\\$\sk_{\agent_{j-1}}$: $\pk_{\agent_j}$,\\$S_j$, chain so far} (Ak);
  \draw[pm] (Ak) -- node[pl, above=1mm] {(4) $\tau$, chain,\\$\sigma$ under $\sk_{\agent_k}$} (V);
  \node[pn, anchor=north] at (5.40,-1.2) {issue $\mathsf{DT}_1$ only if\\$S_1 \preceq \ST$ and its\\further fields, such as\\its lifetime, lie within $\TT$};
  \node[pn, anchor=north] at (10.80,-1.2) {issue $\mathsf{DT}_j$ only if\\$S_j \preceq S_{j-1}$ and its\\further fields, such as\\its lifetime, lie within $\mathsf{DT}_{j-1}$};
  \node[pn, anchor=north east, text width=62mm] (B5) at (22.90,-1.2) {(5) on the root tokens: V1, V2, V3, V6;\\on the leaf: V4 under $\pk_{\agent_k}$;\\on the root task's state: V5;\\if consequential: V7 with an approval\\naming the root $\tid$ and $\pk_{\agent_k}$;\\on each link: $\mathsf{DT}_j$ verifies under $\pk_{\agent_{j-1}}$,\\$S_j \preceq S_{j-1}$, nested audiences and lifetimes;\\$\Adm$ accepts $\tau$ under every scope};
  \begin{pgfonlayer}{background}
  \path[fill=teal!7, rounded corners=4pt] (-2.0,1.6) rectangle ([yshift=-2mm]23.3,0 |- B5.south) ;
  \end{pgfonlayer}
  \node[font=\footnotesize\bfseries\sffamily, text=teal!60!black, rotate=90] at (-1.65,-1.5) {\faIcon{sitemap}\ DELEGATE};
\end{tikzpicture}}
\caption{A delegation chain of depth $k$ (1 to 4) and its verification (5).
Here $\IT$ and $\TT$ are the Identity Token and Task Token that the user
signs for the parent $\agent_0$, $\ST$ the task scope, $\mathsf{DT}_j$ the
delegation token of sub-agent $\agent_j$, signed under the previous agent's key
$\sk_{\agent_{j-1}}$ and naming the key $\pk_{\agent_j}$, the scope $S_j$ (with
$S_0 = \ST$), and the tokens before it, $\preceq$ the issuance check of
scopes, $\tau$ the action, $\sigma$ the leaf's signature on the request,
$\tid$ the root task's identifier, $\Adm$ the admissibility predicate, and V1
to V7 the checks of \S\ref{sec:verify}.}
\label{fig:subagents}
\end{figure*}}
\subsection{Extending to Sub-Agents}
\label{sec:subagents}

An agent often splits a task among sub-agents, for example one that searches
fares and one that books hotels. Intuitively, the user could sign a separate
scope token for each sub-agent. Unfortunately, the user does not know in
advance which sub-agents an agent will create, and signing on every spawn
defeats delegation. This motivates letting an agent delegate part of its own
authority, provided that a sub-agent never receives more than its parent holds
and that the chain of delegation leads back to the user. We follow the
attenuated delegation chains of capability systems~\cite{spki,macaroons,ucan}.

\paragraph{Delegation Tokens.} Figure~\ref{fig:subagents} shows a delegation
chain and the checks that the verifier runs on it. A sub-agent $\agent_j$
generates its key pair, and its parent signs a \emph{delegation token}
$\mathsf{DT}_j$ that also carries the further fields of \S\ref{sec:oauth-profile}. Since the issuance check $S_j \preceq S_{j-1}$, with $S_0 = \ST$, lets $S_j$ omit
terms of the parent's scope, the authority that a sub-agent receives is the
conjunction of its own scope with all ancestral scopes, and it is in this sense
part of its parent's authority.

\ifdefined\subagentsfigplaced\else{\expandafter\ifx\csname fullorigfigures\endcsname\relax\else\expandafter\let\csname figure*\endcsname\fullorigfigures\expandafter\let\csname endfigure*\endcsname\fullorigendfigures\fi
\begin{figure*}[!hb]
\centering
\resizebox{\textwidth}{!}{%
\begin{tikzpicture}[font=\footnotesize, ph/.style={draw=#1!55!black, fill=white, rounded corners=3pt, align=center, text width=24mm, minimum height=12mm, inner sep=2pt, line width=0.6pt, font=\footnotesize}, pm/.style={-{Stealth[length=2mm]}, thick, black!75}, pl/.style={font=\footnotesize, inner sep=1.5pt, align=center}, pn/.style={draw=black!40, fill=white, rounded corners=2pt, font=\footnotesize, align=left, inner sep=3pt}]
  \node[ph=blue] (U) at (0.00,0) {{\large\color{blue!65!black}\faUser}\\User $\user$};
  \node[ph=teal] (A0) at (5.40,0) {{\large\color{teal!70!black}\faRobot}\\Parent agent $\agent_0$};
  \node[ph=teal] (A1) at (10.80,0) {{\large\color{teal!70!black}\faRobot}\\Sub-agent $\agent_1$};
  \node[ph=teal] (Ak) at (16.20,0) {{\large\color{teal!70!black}\faRobot}\\Leaf sub-agent $\agent_k$};
  \node[ph=orange] (V) at (21.60,0) {{\large\color{orange!70!black}\faServer}\\Verifier $\verifier$\\of the root task};
  \draw[pm] (U) -- node[pl, above=1mm] {(1) $\IT$, $\TT$\\naming $\pk_{\agent_0}$} (A0);
  \draw[pm] (A0) -- node[pl, above=1mm] {(2) $\mathsf{DT}_1$ under\\$\sk_{\agent_0}$: $\pk_{\agent_1}$,\\$S_1$, $\IT$, $\TT$} (A1);
  \draw[pm] (A1) -- node[pl, above=1mm] {(3) $\mathsf{DT}_j$ under\\$\sk_{\agent_{j-1}}$: $\pk_{\agent_j}$,\\$S_j$, chain so far} (Ak);
  \draw[pm] (Ak) -- node[pl, above=1mm] {(4) $\tau$, chain,\\$\sigma$ under $\sk_{\agent_k}$} (V);
  \node[pn, anchor=north] at (5.40,-1.2) {issue $\mathsf{DT}_1$ only if\\$S_1 \preceq \ST$ and its\\further fields, such as\\its lifetime, lie within $\TT$};
  \node[pn, anchor=north] at (10.80,-1.2) {issue $\mathsf{DT}_j$ only if\\$S_j \preceq S_{j-1}$ and its\\further fields, such as\\its lifetime, lie within $\mathsf{DT}_{j-1}$};
  \node[pn, anchor=north east, text width=62mm] (B5) at (22.90,-1.2) {(5) on the root tokens: V1, V2, V3, V6;\\on the leaf: V4 under $\pk_{\agent_k}$;\\on the root task's state: V5;\\if consequential: V7 with an approval\\naming the root $\tid$ and $\pk_{\agent_k}$;\\on each link: $\mathsf{DT}_j$ verifies under $\pk_{\agent_{j-1}}$,\\$S_j \preceq S_{j-1}$, nested audiences and lifetimes;\\$\Adm$ accepts $\tau$ under every scope};
  \begin{pgfonlayer}{background}
  \path[fill=teal!7, rounded corners=4pt] (-2.0,1.6) rectangle ([yshift=-2mm]23.3,0 |- B5.south) ;
  \end{pgfonlayer}
  \node[font=\footnotesize\bfseries\sffamily, text=teal!60!black, rotate=90] at (-1.65,-1.5) {\faIcon{sitemap}\ DELEGATE};
\end{tikzpicture}}
\caption{A delegation chain of depth $k$ (1 to 4) and its verification (5).
Here $\IT$ and $\TT$ are the Identity Token and Task Token that the user
signs for the parent $\agent_0$, $\ST$ the task scope, $\mathsf{DT}_j$ the
delegation token of sub-agent $\agent_j$, signed under the previous agent's key
$\sk_{\agent_{j-1}}$ and naming the key $\pk_{\agent_j}$, the scope $S_j$ (with
$S_0 = \ST$), and the tokens before it, $\preceq$ the issuance check of
scopes, $\tau$ the action, $\sigma$ the leaf's signature on the request,
$\tid$ the root task's identifier, $\Adm$ the admissibility predicate, and V1
to V7 the checks of \S\ref{sec:verify}.}
\label{fig:subagents}
\end{figure*}}\fi

\paragraph{Verifying a Chain.} The leaf agent signs each action as in
\S\ref{sec:verify}, with the whole chain in place of $\TT$ in the signed
message, while the Identity Token field still carries the root $\IT$.
With the checks of step~5 of the figure, the chain is verifiable back to the user who signed the root scope
token. All of the state lives at the single verifier of the root task. An action is
charged once to each part of the state it evaluates: that of the root task,
that of the root Identity Token, and, for a stateful restriction that a
link $\mathsf{DT}_j$ adds, a part keyed by that link, so a stricter
cumulative limit authored at a link binds the sub-agents below it, and all
sub-agents of a task share the root budgets.

\paragraph{Cascading Revocation.} Revoking the root agent or its task
invalidates the whole delegation chain through V6, and the revocation
reaches every sub-agent once the verifier reads the updated status list. Revoking an intermediate
link requires a status entry per delegation token.

\endgroup
\subsection{Enforcing Restrictions across Several Verifiers}
\label{sec:multi-verifier}

So far, each restriction is enforced by one authoritative verifier, which holds
its state (\appref{sec:boundary}).
In some use cases, however, the user might want a restriction to hold across
several verifiers, for example one budget for the agent's purchases at several
merchants.
Let us begin with an example of such a restriction, whose admissibility depends on actions at several resource servers
(RSs).
We then fix what the user signs, give the orchestrator protocol, derive
which restrictions the orchestrator can enforce, and sketch the proof.
In the terms of Table~\ref{tab:verifier-placements}, each RS keeps a local PDP,
and the orchestrator adds the state that the RSs share.

\begin{table*}[!t]
\centering
\caption{This table demonstrates the three placements of the verifier, i.e.,
the policy decision point (PDP). A PDP is tasked with checking if the action is
admissible under a policy. The second row is the special case of the first
when a restriction spans several resource servers. RS: resource server; AS:
authorization server; $\mathsf{O}$: orchestrator; $D$: the user-signed
descriptor of the restrictions shared across resource servers
(\S\ref{sec:multi-verifier}).}
\label{tab:verifier-placements}
\footnotesize
\begin{tabular}{@{}p{0.14\textwidth}p{0.2\textwidth}p{0.17\textwidth}p{0.27\textwidth}p{0.1\textwidth}@{}}
\toprule
Placement & Who decides and commits & Who holds restriction state & What the user signs; who must be trusted & Defined in \\
\midrule
Local PDP at the RS & The RS, by V1 to V7 and the atomic commit & The RS & Identity Token and Task Token; the RS for its own limits & \S\ref{sec:verify} \\
Several local PDPs sharing state through $\mathsf{O}$ & Each RS for its own terms; $\mathsf{O}$ charges the marked restrictions before an RS accepts & Each RS for its local terms; $\mathsf{O}$ for the history of marked restrictions & One $D$, and Identity Tokens and Task Tokens per RS that name $H(D)$; each RS and $\mathsf{O}$ for the marked restrictions & \S\ref{sec:multi-verifier} \\
Remote PDP at the AS & The AS decides; the RS enforces & The AS & Identity Token and Task Token; the AS for every decision it makes & \appref{sec:rs-as} \\
\bottomrule
\end{tabular}
\end{table*}

\paragraph{Limitation of Enforcement at Each RS.}
Suppose that the user allows the agent to spend at most USD~500 in total
on orders at $\mathsf{RS}_1$ and $\mathsf{RS}_2$.
An
agent that orders for USD~400 at each stays within what each RS can check and
still spends USD~800 in total.
Neither RS sees that the two orders together exceed
USD~500.\footnote{For payments, a virtual card with its own spending
limit~\cite{mercury-agent-cards,robinhood-agentic-card,agentcard} lets the
card issuer enforce such a total in place of an orchestrator.
Restrictions other than payments, such as a cap on the messages that the
agent sends through several e-mail and chat services, still need enforcement
across RSs.
}
Intuitively, the RSs could share their state, but this needs a ledger
that all of them trust, coordination on every request, and disclosure of each
RS's actions to its competitors. This motivates placing such a restriction with
a single party that sees every action charged against it, whatever the order in
which the RSs commit them.
We therefore introduce such a party, an \emph{orchestrator}
$\mathsf{O}$, which the agent's provider runs as a service separate from the
agent.

\paragraph{Local and Marked Restrictions.}
Consider resource servers $\mathsf{RS}_1, \ldots, \mathsf{RS}_n$, each of which
verifies its own actions as in \S\ref{sec:protocol}, with its own contract
$\mathcal{C}_i$ and its own state. The agent holds an Identity Token $\IT_i$
and a Task Token $\TT_i$ for each $\mathsf{RS}_i$, written in the vocabulary of
$\mathcal{C}_i$.
An action at $\mathsf{RS}_i$ is subject to the restrictions that
involve a capability matching it, that is, a capability that grants this
action on its resource, selected as in the OAuth profile
(\S\ref{sec:adm}).
We split these restrictions into two parts,
$S = S_{\mathsf{loc}} \wedge S_{\mathsf{O}}$, by whether one RS can decide
them alone.
Here $S_{\mathsf{loc}}$ holds
every term that an RS decides alone, stated in each $\IT_i$ in the vocabulary
of that RS's contract.
The other part, $S_{\mathsf{O}}$, holds the restrictions of the
Identity Tokens that are stateful and depend on actions at several RSs, such
as the total of USD~500 in the example. We call them \emph{marked}: the user
assigns them to $\mathsf{O}$.

To give $\mathsf{O}$ and every RS the same marked restrictions, the
user signs them once
in one object, the
\emph{restriction descriptor}~$D$.
The descriptor $D = (\pk_\user, S_{\mathsf{O}}, \phi_1, \ldots, \phi_n)$, signed under $\sk_\user$,
names the user's key $\pk_\user$ and holds the marked
restrictions $S_{\mathsf{O}}$ together with, for each $\mathsf{RS}_i$, a map
$\phi_i$ from $\mathcal{C}_i$ into a common domain, such as an amount in a
common currency. Each $\IT_i$ names the digest $H(D)$ and $\pk_{\mathsf{O}}$,
and every participating $\IT_i$ must name the same $H(D)$ and
$\pk_{\mathsf{O}}$. A renewed Identity Token continues the same history only if
it names the same digest. Adding an RS needs a new $D$, since $D$ lists the
maps $\phi_1, \ldots, \phi_n$, and the new $D$ starts a fresh bound.
Since $\mathsf{O}$ sees each action before an RS accepts it, but not
whether, when, or in which order the RSs accept the actions, not every
restriction can be marked; we derive the conditions after describing the protocol.

\paragraph{Binding and Specifying for Several RSs.}
Figure~\ref{fig:multi-bind} shows Bind and Specify
(\S\ref{sec:bind} and \S\ref{sec:spec}) for two RSs. The agent uses one key
$\pk_\agent$ at every RS, and the user signs $D$ once. If all RSs trust one
identity service, a single key-binding token suffices.

\begin{widefig}
\centering
\resizebox{0.8\textwidth}{!}{%
\begin{tikzpicture}[font=\footnotesize, ph/.style={draw=#1!55!black, fill=white, rounded corners=3pt, align=center, text width=30mm, minimum height=12mm, inner sep=2pt, line width=0.6pt, font=\footnotesize}, pm/.style={-{Stealth[length=2mm]}, thick, black!75}, pd/.style={-{Stealth[length=2mm]}, thick, dashed, black!45}, pl/.style={font=\footnotesize, inner sep=1.5pt, fill=white, fill opacity=0.9, text opacity=1, align=center}, pn/.style={draw=black!40, fill=white, rounded corners=2pt, font=\footnotesize, align=left, inner sep=3pt}]
  \path[fill=blue!6, rounded corners=4pt] (-3.0,4.1) rectangle (17.6,-6.7);
  \node[font=\footnotesize\bfseries\sffamily, text=blue!70!black, rotate=90] at (-2.65,-1.3) {\faLink\ BIND AND SPECIFY FOR SEVERAL RSs};
  \node[ph=teal, minimum height=16mm] (a) at (0,0) {{\large\color{teal!70!black}\faRobot}\\User's Agent $\agent$};
  \node[ph=blue, minimum height=16mm] (u) at (8,0) {{\large\color{blue!65!black}\faUser}\\User $\user$\\with the user's\\interpreter};
  \node[ph=violet] (o) at (15.5,0) {{\large\color{violet!70!black}\faSitemap}\\Orchestrator $\mathsf{O}$};
  \node[ph=orange, text width=34mm] (r1) at (4,-5.0) {{\large\color{orange!80!black}\faIdCard\ \faServer}\\Identity service of $\mathsf{RS}_1$\\and $\mathsf{RS}_1$, contract $\mathcal{C}_1$};
  \node[ph=orange, text width=34mm] (r2) at (12,-5.0) {{\large\color{orange!80!black}\faIdCard\ \faServer}\\Identity service of $\mathsf{RS}_2$\\and $\mathsf{RS}_2$, contract $\mathcal{C}_2$};
  \node[pn, anchor=south] at ([yshift=2mm]u.north) {(4) interpreter proposes $S_{\mathsf{I},i}$ under $\mathcal{C}_i$, and the split\\into $S_{\mathsf{loc}}$ under each $\mathcal{C}_i$ and $S_{\mathsf{O}}$ with maps $\phi_i$\\(5) user reviews; signs $D = (\pk_\user, S_{\mathsf{O}}, \phi_1, \phi_2)$ and\\each $\IT_i$, naming $H(D)$ and $\pk_{\mathsf{O}}$\\(8) Specify for each $\mathsf{RS}_i$: if $S_{\mathsf{T},i} \preceq S_{\mathsf{I},i}$ under $\mathcal{C}_i$,\\then the user signs $\TT_i$ under $\IT_i$};
  \draw[pm] ([yshift=4.5mm]a.east) -- node[pl] {(1) $\pk_\agent$, $\mathsf{att}_\agent$, one key for all RSs} ([yshift=4.5mm]u.west);
  \draw[pm] ([yshift=0mm]u.west) -- node[pl] {(7) $\IT_i$, $\cert_{\user,i}$} ([yshift=0mm]a.east);
  \draw[pm] ([yshift=-4.5mm]u.west) -- node[pl] {(9) $\TT_i$} ([yshift=-4.5mm]a.east);
  \draw[pm] (u.east) -- node[pl, above] {(6) $D$} (o.west);
  \draw[pm] ([xshift=-8mm]r1.north) -- node[pl, left, pos=0.45] {(2) $\cert_{\user,1}$} ([xshift=-12mm]u.south);
  \draw[pm] ([xshift=6mm]r1.north) -- node[pl, right, pos=0.35] {(3) $\mathcal{C}_1$} ([xshift=-6mm]u.south);
  \draw[pd] ([xshift=-6mm]r2.north) -- node[pl, left, text=black!55, pos=0.35] {as (2), (3)\\for $\mathsf{RS}_2$} ([xshift=6mm]u.south);
  \node[pn, anchor=north] at (r1.south) {binds $\pk_\user$ as in Figure~\ref{fig:p-bind}};
  \node[pn, anchor=north, draw=black!30, dashed] at (r2.south) {or one identity service trusted by all RSs};
\end{tikzpicture}}
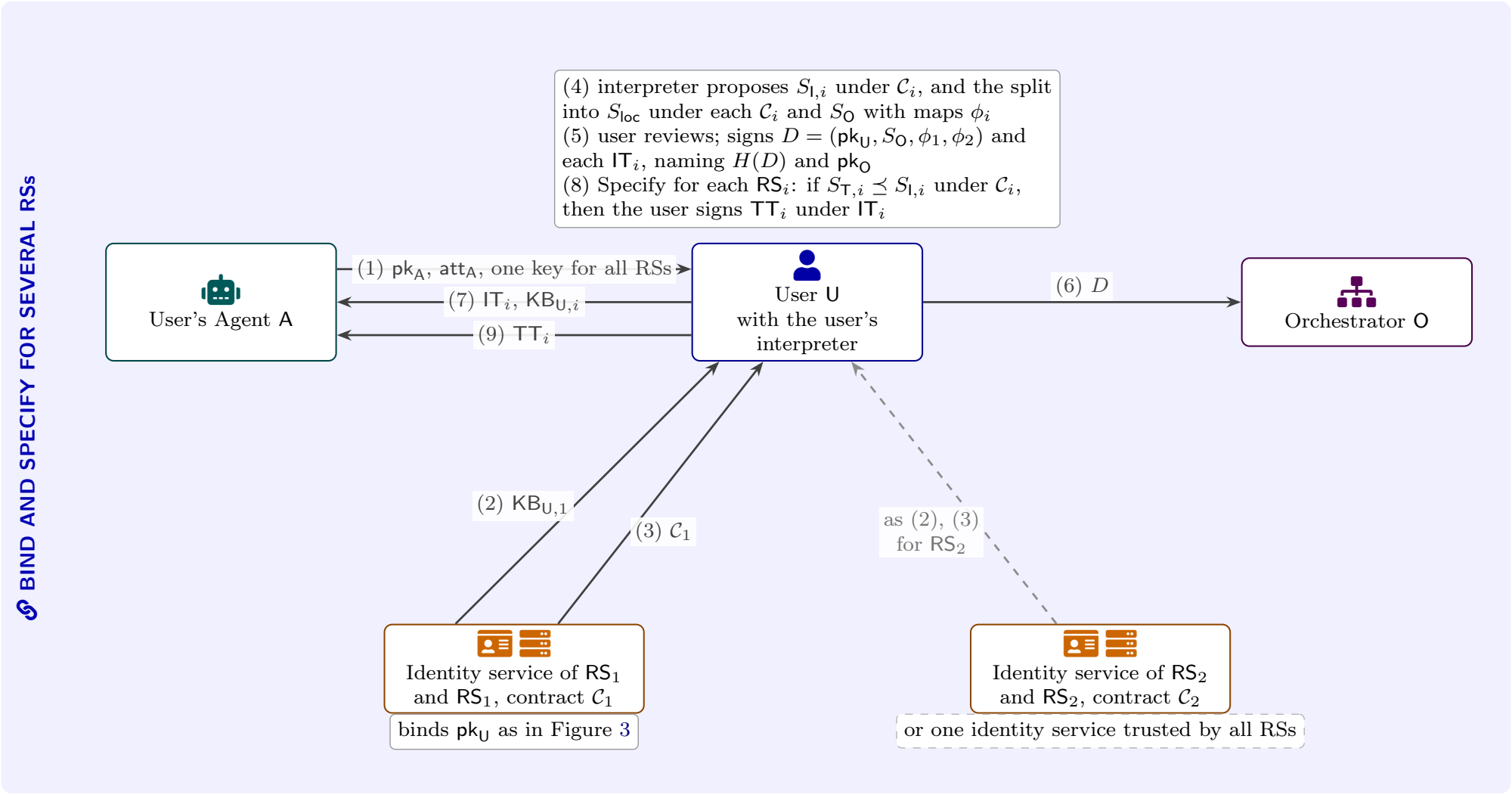
\caption{Bind and Specify for resource servers (RSs) $\mathsf{RS}_1$ and
$\mathsf{RS}_2$ that share marked restrictions $S_{\mathsf{O}}$. Read the
steps in numerical order; $i$ ranges over the RSs. Here $\mathsf{att}_\agent$
is the agent's proof of possession of $\sk_\agent$, $\cert_{\user,i}$ the
key-binding token from the identity service of $\mathsf{RS}_i$,
$\mathcal{C}_i$ the contract of $\mathsf{RS}_i$, $S_{\mathsf{I},i}$ and
$S_{\mathsf{T},i}$ the identity and task scopes for $\mathsf{RS}_i$, $\phi_i$
the map from $\mathcal{C}_i$ into the domain over which $S_{\mathsf{O}}$ is stated,
$D$ the restriction descriptor, $H(D)$ its digest, $\pk_{\mathsf{O}}$ the
orchestrator's key, $\IT_i$ and $\TT_i$ the Identity and Task Tokens for
$\mathsf{RS}_i$, and $\preceq$ the issuance check. Legend: solid, the steps for
$\mathsf{RS}_1$; dashed gray, the same steps for $\mathsf{RS}_2$. Other
notation as in Figures~\ref{fig:p-bind} and~\ref{fig:p-specify}.}
\label{fig:multi-bind}
\end{widefig}

\paragraph{Admissibility of an Action over a History across RSs.}
The marked restrictions are stateful, so $\mathsf{O}$ must keep track
of how much of each restriction the actions at all RSs have used up.
$\mathsf{O}$ keeps this state as a \emph{history} $\mathcal{H}$, the
sequence of charged triples $(\verifier_j, \tau_j, v_j)$ in the order in which
$\mathsf{O}$ charged them, where $\verifier_j$ is the identifier of an RS,
$\tau_j$ an action, and $v_j$ the tuple of values that only that RS knows, such
as the price of an item. We extend $\Adm$ with $\mathcal{H}$ in place of the
state:
\begin{itemize}[leftmargin=1.4em,itemsep=1pt]
  \item $\Adm_{\mathsf{O}}(S_{\mathsf{O}}, (\verifier, \tau, v), \mathcal{H})
  \to (\mathcal{H}', \mathsf{b})$, where $\mathsf{b}\in\{0,1\}$ decides
  whether the action $\tau$ at the RS $\verifier$ with values $v$, mapped into
  the common domain through $\phi_\verifier$, the map of the RS with
  identifier $\verifier$, is admissible under the marked
  restrictions $S_{\mathsf{O}}$ given $\mathcal{H}$, and $\mathcal{H}'$ is
  $\mathcal{H}$ with $(\verifier, \tau, v)$ appended if $\mathsf{b}=1$, and
  $\mathcal{H}$ otherwise.
\end{itemize}
$\mathsf{O}$ keeps one history $\mathcal{H}$ per descriptor digest $H(D)$, as
a verifier keeps its state. Agent keys under one descriptor, including a key
rotated as in \S\ref{sec:custody}, share one history, because every $\IT_i$
issued for a new key names the same $H(D)$, so rotation does not reset
$\mathcal{H}$. Each RS evaluates $\Adm$ over $S_{\mathsf{loc}}$, while
$\mathsf{O}$ evaluates $S_{\mathsf{O}}$ over $\mathcal{H}$.

\begin{widefig}
\centering
\resizebox{0.8\textwidth}{!}{%
\begin{tikzpicture}[font=\footnotesize, ph/.style={draw=#1!55!black, fill=white, rounded corners=3pt, align=center, text width=30mm, minimum height=12mm, inner sep=2pt, line width=0.6pt, font=\footnotesize}, pm/.style={-{Stealth[length=2mm]}, thick, black!75}, pd/.style={-{Stealth[length=2mm]}, thick, dashed, black!45}, px/.style={-{Stealth[length=2mm]}, thick, dashed, red!70!black}, pl/.style={font=\footnotesize, inner sep=1.5pt, fill=white, fill opacity=0.9, text opacity=1, align=center}, pn/.style={draw=black!40, fill=white, rounded corners=2pt, font=\footnotesize, align=left, inner sep=3pt}]
  \path[fill=teal!7, rounded corners=4pt] (-3.0,1.75) rectangle (16.0,-8.1);
  \node[font=\footnotesize\bfseries\sffamily, text=teal!70!black, rotate=90] at (-2.65,-3.10) {\faShield*\ ENFORCE ACROSS RSs};
  \node[ph=blue] (u) at (0,0) {{\large\color{blue!65!black}\faUser}\\User $\user$};
  \node[ph=teal, minimum height=30mm] (a) at (6,0) {{\large\color{teal!70!black}\faRobot}\\User's Agent $\agent$};
  \node[ph=violet, minimum height=30mm] (o) at (14,0) {{\large\color{violet!70!black}\faSitemap}\\Orchestrator $\mathsf{O}$\\history $\mathcal{H}$};
  \node[ph=orange] (r1) at (1,-5.6) {{\large\color{orange!80!black}\faServer}\\Resource Server $\mathsf{RS}_1$\\state $\mathsf{state}_1$};
  \node[ph=orange] (r2) at (6.6,-5.6) {{\large\color{orange!80!black}\faServer}\\Resource Server $\mathsf{RS}_2$\\state $\mathsf{state}_2$};
  \node[ph=orange] (r3) at (12.2,-5.6) {{\large\color{orange!80!black}\faServer}\\Resource Server $\mathsf{RS}_3$\\state $\mathsf{state}_3$};
  \node[pn, anchor=south] (n1) at (u.north) {tokens from Figure~\ref{fig:multi-bind}\\name $H(D)$ and $\pk_{\mathsf{O}}$};
  \draw[pm] (u) -- node[pl, above] {$\IT_i$, $\TT_i$} (a);
  \draw[pm] ([yshift=11.5mm]a.east) -- node[pl] {(3) $\tau$, $\verifier$, $N_\verifier$, $v$, $\IT_i$, $\tid$, DPoP} ([yshift=11.5mm]o.west);
  \draw[pm] ([yshift=7mm]o.west) -- node[pl] {(5) $\sigma_{\mathsf{O}}$} ([yshift=7mm]a.east);
  \draw[pd] ([yshift=2.5mm]a.east) -- node[pl, text=black!55] {(9) as (3), for $\mathsf{RS}_2$} ([yshift=2.5mm]o.west);
  \draw[pd] ([yshift=-2mm]o.west) -- node[pl, text=black!55] {(11) $\sigma_{\mathsf{O}}$ for $\mathsf{RS}_2$} ([yshift=-2mm]a.east);
  \draw[px] ([yshift=-6.5mm]a.east) -- node[pl, text=red!70!black] {(15) as (3), for $\mathsf{RS}_3$} ([yshift=-6.5mm]o.west);
  \draw[px] ([yshift=-11mm]o.west) -- node[pl, text=red!70!black] {(17) refusal} ([yshift=-11mm]a.east);
  \node[pn, anchor=north east] at ([yshift=-2mm]o.south east) {(4) verify $\IT_i$ under $\pk_\user$ of $D$, names $H(D)$;\\$\phi_\verifier$ in $D$; DPoP under $\pk_\agent$ of $\IT_i$;\\$\Adm_{\mathsf{O}}$ over applicable $S_{\mathsf{O}}$;\\check and charge $\mathcal{H}$ atomically\\(10) as (4); $\mathcal{H}$ holds the triple of $\mathsf{RS}_1$\\(16) $\Adm_{\mathsf{O}}$ rejects; no charge};
  \draw[pm] ([xshift=-8mm]r1.north) -- node[pl, left] {(2) $N_\verifier$, $v$} ([xshift=-12mm]a.south);
  \draw[pm] ([xshift=-7mm]a.south) -- node[pl, right, pos=0.45] {(6) $\tau$, $\IT_i$, $\TT_i$,\\DPoP proof, $\sigma_{\mathsf{O}}$} ([xshift=6mm]r1.north);
  \draw[pd] ([xshift=-4mm]r2.north) -- node[pl, left, text=black!55, pos=0.2] {(8) as (2)} ([xshift=-1mm]a.south);
  \draw[pd] ([xshift=4mm]a.south) -- node[pl, right, text=black!55, pos=0.6] {(12) as (6)} ([xshift=6mm]r2.north);
  \draw[px] ([xshift=-10mm]r3.north) -- node[pl, right, text=red!70!black, pos=0.15] {(14) $N_\verifier$, $v$\\of $\mathsf{RS}_3$} ([xshift=11mm]a.south);
  \node[pn, anchor=north] (n7) at (r1.south) {(7) V1 to V7 with $S_{\mathsf{loc}}$;\\verify $\sigma_{\mathsf{O}}$; at commit,\\recheck $v$, consume $N_\verifier$};
  \node[pn, anchor=north, draw=black!30, dashed] at (r2.south) {(13) $\mathsf{RS}_2$ verifies as (7)};
  \node[pn, anchor=north, draw=red!40, dashed] at (r3.south) {no attested request};
\end{tikzpicture}}
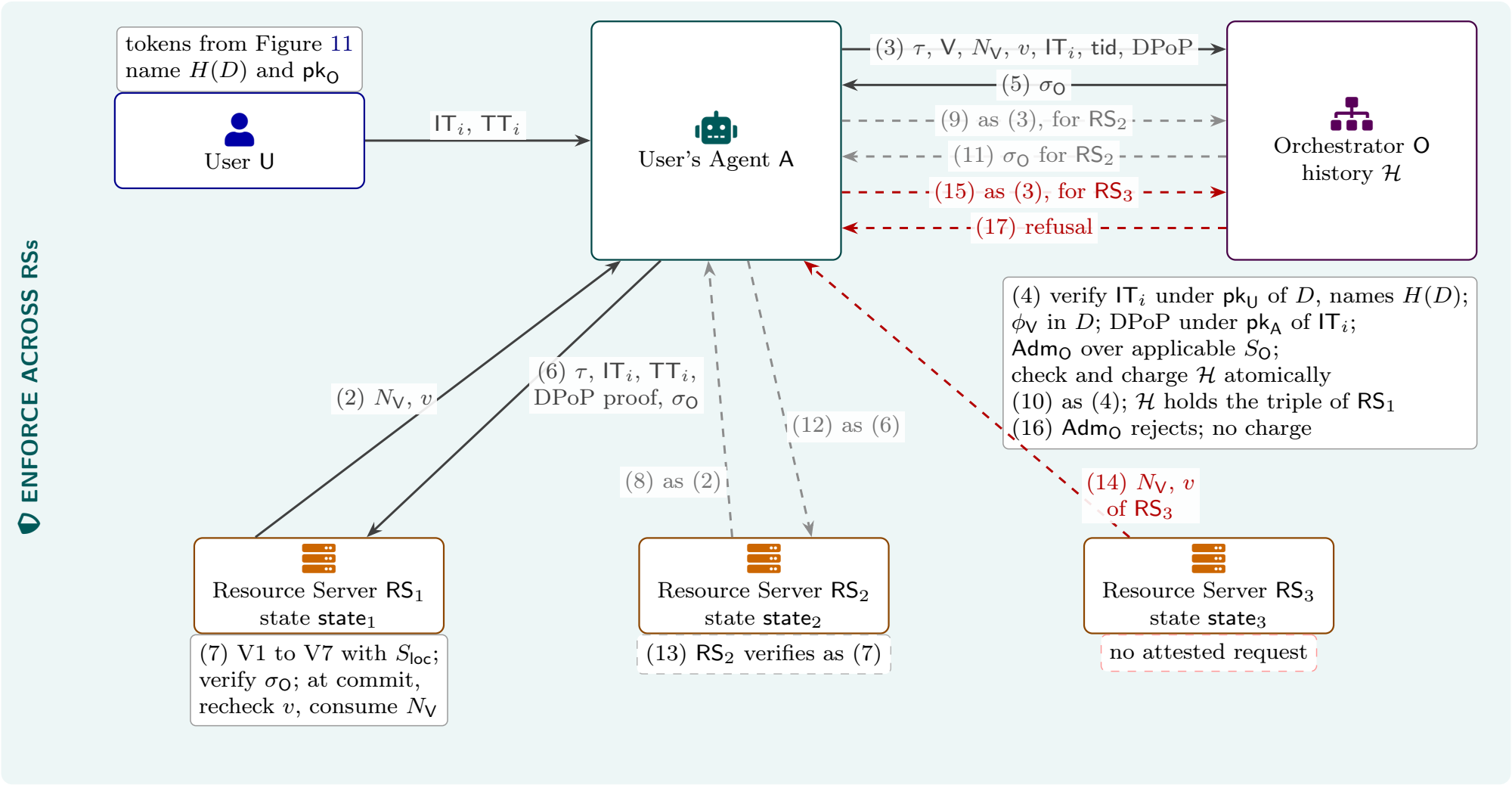
\caption{Enforcing marked restrictions $S_{\mathsf{O}}$ that span resource
servers (RSs) through an orchestrator $\mathsf{O}$. Read the steps in
numerical order; the arrow from $\user$ to $\agent$ carries the output of Figure~\ref{fig:multi-bind}. Here $D = (\pk_\user, S_{\mathsf{O}}, \phi_1, \ldots, \phi_n)$ is the
restriction descriptor that the user signs under the key $\pk_\user$, $\phi_i$ the map from the contract
$\mathcal{C}_i$ of $\mathsf{RS}_i$ into the common domain, $H(D)$ its digest,
$\pk_{\mathsf{O}}$ the orchestrator's key, $\IT_i$ and $\TT_i$ the Identity
and Task Tokens for $\mathsf{RS}_i$, $\verifier$ the identifier of the RS, $v$
the tuple of values that only the RS knows, $\tid$ the task identifier,
$\mathcal{H}$ the history of charged triples $(\verifier, \tau, v)$, kept per $H(D)$,
$\Adm_{\mathsf{O}}$ the admissibility check of $S_{\mathsf{O}}$ over $\mathcal{H}$,
$\sigma_{\mathsf{O}}$ the attestation, $\mathsf{state}_i$ the state of $\mathsf{RS}_i$, and $S_{\mathsf{loc}}$ the restrictions
that each RS decides alone. DPoP is the agent's proof of possession of
$\sk_\agent$, and V1 to V7 are the checks of \S\ref{sec:protocol-enforce}. $\mathsf{O}$ receives $\IT_i$ but never $\TT_i$. Legend: solid, the run (2) to (7) at
$\mathsf{RS}_1$; dashed gray, a second run (8) to (13) at $\mathsf{RS}_2$;
dashed red, a third request (14) to (17) for $\mathsf{RS}_3$ that
$\mathsf{O}$ refuses. Other notation as in Figure~\ref{fig:p-enforce}.}
\label{fig:multi-verifier}
\end{widefig}

\paragraph{Workflow of an Action under Marked Restrictions.}
An action under a marked restriction involves the agent,
$\mathsf{O}$, and the RS, as Figure~\ref{fig:multi-verifier} shows.
Before an RS accepts an action under a marked restriction,
the agent
needs to obtain an attestation from $\mathsf{O}$. $\mathsf{O}$ signs it only after
charging the action to $\mathcal{H}$, and it is valid for this one
action at this one RS and for no other.
In step~(4),
$\mathsf{O}$ evaluates $\Adm_{\mathsf{O}}$ and charges $\mathcal{H}$
atomically before signing, and in step~(5) it returns the
\emph{attestation}
\[
  \sigma_{\mathsf{O}} = \Sign_{\sk_{\mathsf{O}}}(\lab{orch} \| N_\verifier \|
  H(\tau) \| v \| H(\IT_i) \| \pk_\agent \| \tid \| \verifier).
\]

If
$\Adm_{\mathsf{O}}$ rejects the action, or if $\mathsf{O}$'s own policy
does, for example for an RS that $\mathsf{O}$ does not allow, $\mathsf{O}$
returns a refusal instead of an attestation.
In step~(7),
$\mathsf{RS}_i$ verifies $\sigma_{\mathsf{O}}$ under the $\pk_{\mathsf{O}}$
that $\IT_i$ names against the request and its records, runs V1 to V7 over
$S_{\mathsf{loc}}$, and at commit rechecks
$v$ and consumes the nonce $N_\verifier$ that it issued in step~(2),
as in Enforce (\S\ref{sec:protocol-enforce}), so that it accepts the
attestation only once;
a request without an attestation is
denied. Steps~(8) to~(13) repeat (2) to (7) at $\mathsf{RS}_2$, and in
steps~(14) to~(17) $\mathsf{O}$ refuses the action at $\mathsf{RS}_3$.
In the example, orders of USD~400 at $\mathsf{RS}_1$ and USD~80 at
$\mathsf{RS}_2$ are accepted, and an order of USD~50 at $\mathsf{RS}_3$ is
refused, since the total would be USD~530, above USD~500.

\paragraph{Conservative Accounting at the Orchestrator.}
$\mathsf{O}$ charges an action to $\mathcal{H}$ when it attests the
action, before any RS accepts it. It does not learn when the RSs accept the
attested actions, in which order, or whether they accept them at all. An
attested action therefore stays charged even if it is never executed, for
example when the payment at the RS fails. Hence the guarantee is a safety bound over
the actions accepted at the RSs, with admission that may be stricter than that
of a single verifier that saw every RS
and charged each action only when an RS accepted it.

\paragraph{Restrictions that the Orchestrator Can Enforce.}
For the same reason, a restriction may be marked only if it meets three
conditions.
\begin{itemize}[leftmargin=2.2em,itemsep=1pt]
  \item[(H)] Whether the restriction admits an action depends only on $\mathcal{H}$ and the
  triple $(\verifier, \tau, v)$ of that action, not on
  an RS's internal state or on when an RS accepts an action, since
  $\mathsf{O}$ observes neither.
  A bound over a time window therefore does not meet (H), since the window
  refers to the times at which the RSs accept the actions.
  \item[(R)] Call a sequence of triples \emph{admissible} if $\Adm_{\mathsf{O}}$
  accepts each entry given the entries before it. Since the RSs may accept charged
  actions in a different order than $\mathsf{O}$ charged them,
  and may never accept some of them, every admissible sequence must stay
  admissible after any of its entries are reordered or removed. We call
  this condition (R). Intuitively, each entry may only use up the
  restriction, never free part of it.
  For example, a sum that also counts refunds as
  negative amounts fails this condition: under
  a total of USD~500, the sequence of an order of USD~400, a refund of USD~300,
  and an order of USD~350 is admissible, but if the RSs accept the second order
  before the refund, or never accept the refund, the accepted orders reach
  USD~750.
  A prerequisite, such as a search before an order, fails it for the same
  reason as the refund: an earlier entry makes a later one admissible,
  and the RSs may accept the later one first or never accept the earlier one.
  Condition (R) is the history analogue of
  property~(b) of $\Adm$ (\S\ref{sec:defs}), and upper bounds on sums and counts
  over nonnegative values in the common domain satisfy it.
  \item[($\phi$)] The restriction is stated over the common domain of
  the maps $\phi_i$, such as amounts in one currency,
  since $\mathsf{O}$ compares actions at different RSs only through these maps.
\end{itemize}

\begin{remark}[Commit Receipts for Restrictions that Fail~(R)]
A restriction that fails (R), for example the sum with refunds above, cannot
be marked in the protocol as described: $\mathsf{O}$ counts the refund when
it attests it, before any RS commits it, and $\mathsf{O}$ learns neither
whether the RS commits the refund nor in which order the RSs commit the
attested actions.
The protocol extends to handle such restrictions if each RS also sends
$\mathsf{O}$, at its commit, a receipt signed under its own key that states
whether it committed or aborted the action and is bound to the attestation,
for example by $H(\sigma_{\mathsf{O}})$. Each attestation then also carries an
expiry time, after which its RS rejects it. $\mathsf{O}$ keeps each charge
provisional until its receipt arrives, marks it final on a commit, and
releases it on an abort or once the attestation has expired. $\mathsf{O}$
can then count an action that uses up a restriction as soon as it attests it,
and count a refund or a satisfied prerequisite only once its receipt confirms
the commit. Restrictions that fail (R), such as sums with refunds and
prerequisites, could then also be
marked.
The proof sketch below covers the protocol without receipts.
\end{remark}

\paragraph{Trust and Compromise.}
A compromised agent can use up a marked restriction, for example by
requesting attestations that it never presents, but cannot exceed it.
Each RS still checks $S_{\mathsf{loc}}$ and the user's
signatures, so a compromised orchestrator can admit actions beyond
$S_{\mathsf{O}}$, but each such action still stays within the scopes
that its own RS checks.
The orchestrator must be trusted for
$S_{\mathsf{O}}$, as the signer of \S\ref{sec:custody} is for $\sk_\agent$.

\paragraph{Proof Sketch for the Orchestrator.}
\label{sec:multi-verifier-proof}
We fix one user-signed descriptor, and hence one history $\mathcal{H}$ for
every agent key under it, and one honest orchestrator, and consider
marked identity restrictions.
We assume that each RS reports its value $v$
honestly, so the bound is over the values that the RSs report.
We extend the experiment of Definition~\ref{def:composed} in two
ways: the challenger also generates the orchestrator's key pair
$(\sk_{\mathsf{O}}, \pk_{\mathsf{O}})$, and the adversary may call an
attestation oracle to request attestations.
The oracle evaluates $\Adm_{\mathsf{O}}$ against $\mathcal{H}$,
and if it accepts, appends the triple to $\mathcal{H}$ and only then returns
the attestation. Since each RS keeps its own nonce, approval, and commit state,
and attestations for different RSs are distinct messages, the arguments
for a single verifier hold for each RS unchanged.

\emph{Unforgeable attestations.} A hybrid $H_{\mathsf{O}}$
aborts if some RS
accepts an attestation on a message that the attestation oracle did not sign.
The reduction $\B_{\mathsf{O}}$ sets $\pk_{\mathsf{O}}$ to its challenge key
and answers the attestation oracle with its signing oracle, and no other oracle
signs under $\pk_{\mathsf{O}}$, so the change is at most
$\Adv^{\mathrm{euf}}_{\Sig,\B_{\mathsf{O}}}(\kappa)$.

\emph{Accepted actions are charged actions.} By $H_{\mathsf{O}}$, each action
that an RS accepts under a marked restriction carries an attestation on a
message that the oracle signed, and the oracle signs only after charging the
message's triple to $\mathcal{H}$. The RS compares the fields of the message
with the request, $\IT_i$, and its records at its commit, so by collision
resistance of $H$ (hybrid $H_1$ of the proof of Theorem~\ref{thm:composed}) its
action, Identity Token, agent, and task are those of the message, and its value
equals $v$. Hence each attestation narrows the grant to one action at one RS.
Since $\IT_i$ names $H(D)$, the marked restrictions that
$\mathsf{O}$ evaluated are those of the fixed descriptor. Distinct accepted
actions carry distinct messages, since each message names its RS and each RS
consumes each nonce once.

\emph{The orchestrator as verifier.} The induction of E2 shows that
$\mathcal{H}$ is admissible under $\Adm_{\mathsf{O}}$. The accepted actions
form a subsequence of a reordering of $\mathcal{H}$, so by condition~(R)
they are admissible in the order in which the RSs accept
them, and E2 holds for the marked restrictions over accepted actions.
Conditions E1, E3, and E4 do not read $\mathcal{H}$, and every RS runs their
checks as before. The bound of Theorem~\ref{thm:composed} gains the term
$\Adv^{\mathrm{euf}}_{\Sig,\B_{\mathsf{O}}}(\kappa)$. The bound extends from
accepted actions to their effects from the assumption that the endpoint
delivers each action the verifier commits exactly once (\appref{sec:boundary}).

\begin{remark}[Resets, Outages, and Leakage]
If $\mathsf{O}$'s history is reset, an attestation that $\mathsf{O}$
issued before the reset can still be presented afterwards,
 and its RS accepts it, since the
RS checks the attestation against $\pk_{\mathsf{O}}$, the request, and its
own records, none of which refers to $\mathcal{H}$.
If the reset cleared $\mathcal{H}$, $\mathsf{O}$ would admit new actions
that, together with these earlier ones, exceed the bound, so $\mathsf{O}$
must keep $\mathcal{H}$ across a reset.
Regarding outages, if $\mathsf{O}$ is unavailable,
 it issues no
new attestations, while earlier attestations and actions under only unmarked
restrictions proceed.
Regarding information leakage, $\mathsf{O}$ learns $\tau$, $\verifier$, $v$, $\IT_i$,
$\pk_\agent$, and $\tid$ of each attested request, the local restrictions
$S_{\mathsf{loc}}$ stated in each $\IT_i$, and which requests it
refused, but not whether an attested action was executed. Each RS sees only
its own requests, $\IT_i$, which names $\pk_{\mathsf{O}}$ and $H(D)$, and
$\sigma_{\mathsf{O}}$.
\end{remark}

\subsection{Managing Agent's Keys}
\label{sec:keys}
\label{sec:recovery}

This subsection covers key custody and two recovery mechanisms that extend
the construction, and closes with the security of both mechanisms
(\S\ref{sec:keys-security}). The guarantees of \S\ref{sec:composed} assume that the agent's signing key
$\sk_\agent$, held by the \emph{signer} that signs the agent's requests, stays out of the agent's reach and that the user's key $\sk_\user$
stays on the user's device. Let us begin with where these keys can be held,
and then turn to what happens when the agent's key is stolen anyway. Revocation
(\S\ref{sec:protocol-revoke}) stops an agent once its compromise is known. We
then limit a compromise without revoking the agent, by rotating the key at
fixed periods, which ends a past compromise, and by splitting the key between
the user and the agent, so that no single break yields the key.

\subsubsection{Holding the Keys}
\label{rem:custody}
\label{sec:custody}

Intuitively, the agent could keep its key in a file or in its own memory.
Unfortunately, the agent's process runs an LLM on untrusted inputs, and a
prompt injection or a bug in a tool can lead it to read and leak whatever that
process can reach. This motivates a separate \emph{signer} that holds
$\sk_\agent$, never releases it, and signs a request only after it checks the
action against both scopes. The signer runs where the agent's process cannot
read its memory or its files.
The places where the signer can run differ in the adversaries they
protect against, in two respects: the adversary from which $\sk_\agent$ is
safe, and the adversary that cannot make the signer sign an action outside
the scopes.
Figure~\ref{fig:key-custody} gives both
for each option.

\begin{widefig}
\centering
\footnotesize
\renewcommand{\arraystretch}{1.25}
\begin{tabularx}{\textwidth}{@{}l >{\raggedright\arraybackslash}X >{\raggedright\arraybackslash}X >{\raggedright\arraybackslash}X@{}}
\toprule
Where the signer runs & Examples & $\sk_\agent$ stays out of reach of & The check of $\SI$ and $\ST$ is protected against \\
\midrule
(1) Separate process & AgentBridged Sandbox~\cite{agentbridged}; another OS user or container; seccomp, Landlock; macOS Keychain, Windows CNG & a compromised agent process & a compromised agent process \\
(2) HSM or cloud key service & hardware security modules; cloud key management services & a compromised OS & only if a signer of (1) or (3) runs the check in front of it \\
(3) TEE & SGX, TDX, SEV-SNP, TrustZone, Nitro Enclaves & a compromised OS & a compromised OS, since the check runs inside the TEE \\
(4) Device security chip & TPM, Secure Enclave, StrongBox & a compromised OS & only if a signer of (1) or (3) runs the check in front of it \\
\bottomrule
\end{tabularx}
\caption{Where the signer that holds the agent's signing key $\sk_\agent$ can
run. For each option, the third column names the adversary from which the key
is safe, and the fourth the adversary that cannot make the signer sign an
action outside the scopes. Here $\SI$ and $\ST$ are the identity and task
scopes, OS the operating system, HSM a hardware security module, TEE a trusted
execution environment, and TPM a Trusted Platform Module.}
\label{fig:key-custody}
\end{widefig}

A separate process (1) is reached by the agent only through a narrow
interface, such as a local socket that accepts a request and returns a
signature, and seccomp and Landlock on Linux can further restrict what the
agent's process may call or open.
AgentBridged Sandbox~\cite{agentbridged} applies such confinement to all
of an agent's code, including its tool calls and the code that its model
generates, with Landlock, seccomp, Linux namespaces, and, where the host
allows, a separate host user for each worker. It also keeps long-lived
credentials, signing keys among them, outside the confined workers. A signer
of (1) can likewise run outside these workers, where the agent's code cannot
read its memory or its files.
Options (2) to (4) instead hold the key, or the whole signer, in hardware.
An HSM or a cloud key service (2) generates
the key inside the device, never releases it, and signs for any caller that it
authenticates, which includes a compromised agent; it therefore protects the
key, and the scope check runs in a signer of (1) or (3) in front of it. In a
TEE (3), the signer, including its check of the scopes, runs inside the TEE,
and where the TEE supports remote attestation, the user's application can
check which code holds the key before the user signs the Identity Token. A
security chip of the device (4) keeps the key in hardware, like (2). Within
any of these signers, a memory-safe vault such as Stronghold~\cite{stronghold}
keeps the key encrypted in memory and erases it after use.

A deployment can therefore protect $\sk_\agent$ in three ways. First,
AgentBridged Sandbox isolates the key in software: the agent's code runs in
confined workers, and the signer, together with the key, runs outside them. A
compromised agent can then neither read the key nor obtain a signature outside
the scopes, as long as the kernel, the signer, and the host account that runs
them are not compromised. Second, an HSM (2) protects the key in hardware: not
even a compromised operating system can extract it. The HSM, however, signs
whatever an authenticated caller sends, so a signer of (1) in front of it must
check the scopes. Third, the two can be combined, which gives the strongest
protection of the three: the agent runs inside AgentBridged Sandbox, the signer
outside its workers checks the scopes, and $\sk_\agent$ stays in an HSM behind
the signer. A compromised agent still can neither read the key nor obtain a
signature outside the scopes, and a compromised operating system cannot extract
the key either, although it can call the HSM directly until the user revokes
the agent (\S\ref{sec:protocol-revoke}). Where the scope check itself must
withstand a compromised operating system, the signer runs in a TEE (3), which
holds the key and runs the check inside protected hardware.

The signer protects $\sk_\agent$, but not the other secrets that the
agent's process reads, such as user data or the openings of sealed values
(\S\ref{sec:mandates}). A prompt injection can still lead the agent to
disclose them, and the scopes do not prevent this, since sending data to the
adversary need not involve a request to a verifier. AgentBridged
Sandbox~\cite{agentbridged} limits such leakage by splitting the agent
into a \emph{private plane} and a \emph{public plane}, each a set of
confined workers.
The private plane holds the confidential data and reaches only a declared set
of trusted endpoints, while the public plane reaches the network and untrusted
content but holds no confidential data. A broker mediates every exchange
between them, so that private data reaches the public side only through
releases that the application declares. This guarantee assumes that untrusted
content reaches the private plane only as typed values, that is,
as fields with finitely many values, such as an item from a fixed catalog or a
price within a range.
For example, a merchant's web page, which may
contain injected text, is fetched by the public plane, and the private plane
receives only the typed values taken from it, never the text itself.
The secrets, in turn, stay in the private plane:
the openings of sealed scope values can be decrypted and
held only there, where the agent also computes its proofs.
The requests that the agent sends to the verifier, such as the
merchant's server, carry the proofs rather than the openings, so the verifier
learns only what \S\ref{sec:mandates} lists. Such a request can reach the
verifier in two ways. If the verifier is declared as one of the private
endpoints, the private plane sends the request directly, and the verifier is
trusted with whatever the private plane sends it. Otherwise, the public plane
sends the request. A request with its proofs is not a typed value, so it
leaves the private plane only as a single-use action that a human operator
approves by signing the exact request. The verifier then need not be trusted,
at the cost of one approval per request.

Note that the two approaches, \sys{} and AgentBridged Sandbox,
are complementary: \sys{} bounds the actions that an agent can take at
verifiers, and the isolation bounds where the agent's data can go.

The user's $\sk_\user$ is a key held by the user's device, separate from the
WebAuthn credential with which the user logs in. It is an ordinary signing
key, such as an ES256 (ECDSA over P-256 with SHA-256) key, so every token and
approval is a standard JSON Web Signature. Before each user approval, the
user's device requires a WebAuthn user verification~\cite{webauthn} and shows
the user the exact message it signs, so the agent cannot approve on the user's
behalf.

\subsubsection{Healing a Past Compromise by Rotating Epoch Keys}
So far, an adversary that once obtains $\sk_\agent$ from the signer can sign
actions until the user revokes the agent. We limit this by dividing time into
periods called \emph{epochs}. Figure~\ref{fig:epoch-rotation} shows the
rotation and a request in epoch $e$, and the text below explains its steps.

\begin{widefig}
\centering
\resizebox{0.8\textwidth}{!}{%
\begin{tikzpicture}[font=\footnotesize, ph/.style={draw=#1!55!black, fill=white, rounded corners=3pt, align=center, text width=30mm, minimum height=12mm, inner sep=2pt, line width=0.6pt, font=\footnotesize}, phl/.style={draw=black!35, dashed, line width=0.4pt}, pm/.style={-{Stealth[length=2mm]}, thick, black!75}, pr/.style={-{Stealth[length=2mm]}, dashed, black!60}, pl/.style={font=\footnotesize, inner sep=1.5pt, fill=white, fill opacity=0.9, text opacity=1, align=center}, pn/.style={draw=black!40, fill=white, rounded corners=2pt, font=\footnotesize, align=left, inner sep=3pt}]
  \node[ph=teal] at (0.00,0) {{\large\color{teal!70!black}\faRobot}\\Agent's signer};
  \node[ph=blue] at (4.50,0) {{\large\color{blue!65!black}\faIcon{mobile-alt}}\\User's device\\holds $\sk_\user$};
  \node[ph=blue] at (9.00,0) {{\large\color{blue!65!black}\faIdCard}\\Identity service\\hosts status list};
  \node[ph=orange] at (13.50,0) {{\large\color{orange!70!black}\faServer}\\Verifier $\verifier$};
  \node[font=\footnotesize\bfseries, anchor=west] (T1) at (-0.90,-1.45) {Starting epoch $e$};
  \draw[pm] (4.50,-2.10) -- node[pl, above, pos=0.5] {(1) challenge $c_e$} (0.00,-2.10);
  \node[pn, anchor=north west] (B2) at (0.15,-2.40) {(2) generate $(\sk^e_\agent, \pk^e_\agent)$;\\erase $\sk^{e-1}_\agent$};
  \coordinate (r3) at ([yshift=-5mm]B2.south);
  \draw[pm] (0.00,0 |- r3) -- node[pl, above, pos=0.5] {(3) $\pk^e_\agent$, $\Sign_{\sk^e_\agent}(c_e)$} (4.50,0 |- r3);
  \node[pn, anchor=north west] (B4) at ([yshift=-2mm]4.65,0 |- r3) {(4) if the signature verifies under $\pk^e_\agent$, then sign\\$\mathsf{EC}_e = \Sign_{\sk_\user}(\lab{epoch} \| \pk_\agent \| \pk^e_\agent \| e)$};
  \coordinate (r5) at ([yshift=-5mm]B4.south);
  \draw[pm] (4.50,0 |- r5) -- node[pl, above, pos=0.5] {(5) $\mathsf{EC}_e$} (9.00,0 |- r5);
  \node[pn, anchor=north west] (B6) at ([yshift=-2mm]9.15,0 |- r5) {(6) publish $e$ and $\mathsf{EC}_e$ as signed\\metadata of the agent's entry\\in the status list $L_t$};
  \node[font=\footnotesize\bfseries, anchor=west] (T2) at ([yshift=-5mm]-0.90,0 |- B6.south) {Acting in epoch $e$};
  \coordinate (r7) at ([yshift=-6mm]T2.south);
  \draw[pm] (0.00,0 |- r7) -- node[pl, above, pos=0.3] {(7) request with $\pk^e_\agent$, $\mathsf{EC}_e$, and $\sigma_\agent$ under $\sk^e_\agent$} (13.50,0 |- r7);
  \coordinate (r8) at ([yshift=-7mm]r7);
  \draw[pr] (9.00,0 |- r8) -- node[pl, above, pos=0.5] {(8) $L_t$ with the record of epoch $e$} (13.50,0 |- r8);
  \node[pn, anchor=north east] (B9) at ([yshift=-3mm]13.35,0 |- r8) {(9) besides V1 to V7, check that $\mathsf{EC}_e$ verifies under $\pk_\user$,\\names the $\pk_\agent$ of $\IT$ and $\TT$, and carries the latest\\epoch $e$ in $L_t$; verify $\sigma_\agent$ under $\pk^e_\agent$};
  \coordinate (end) at ([yshift=-3mm]B9.south);
  \begin{pgfonlayer}{background}
  \path[fill=orange!7, rounded corners=4pt] (-2.1,-1.1) rectangle (15.60,0 |- end);
  \foreach \x in {0.00,4.50,9.00,13.50} \draw[phl] (\x,-0.75) -- (\x,0 |- end);
  \end{pgfonlayer}
  \node[font=\footnotesize\bfseries\sffamily, text=orange!70!black, rotate=90] at ($(-1.75,-1.1)!0.5!(-1.75,0 |- end)$) {\faIcon{sync-alt}\ ROTATE};
\end{tikzpicture}}
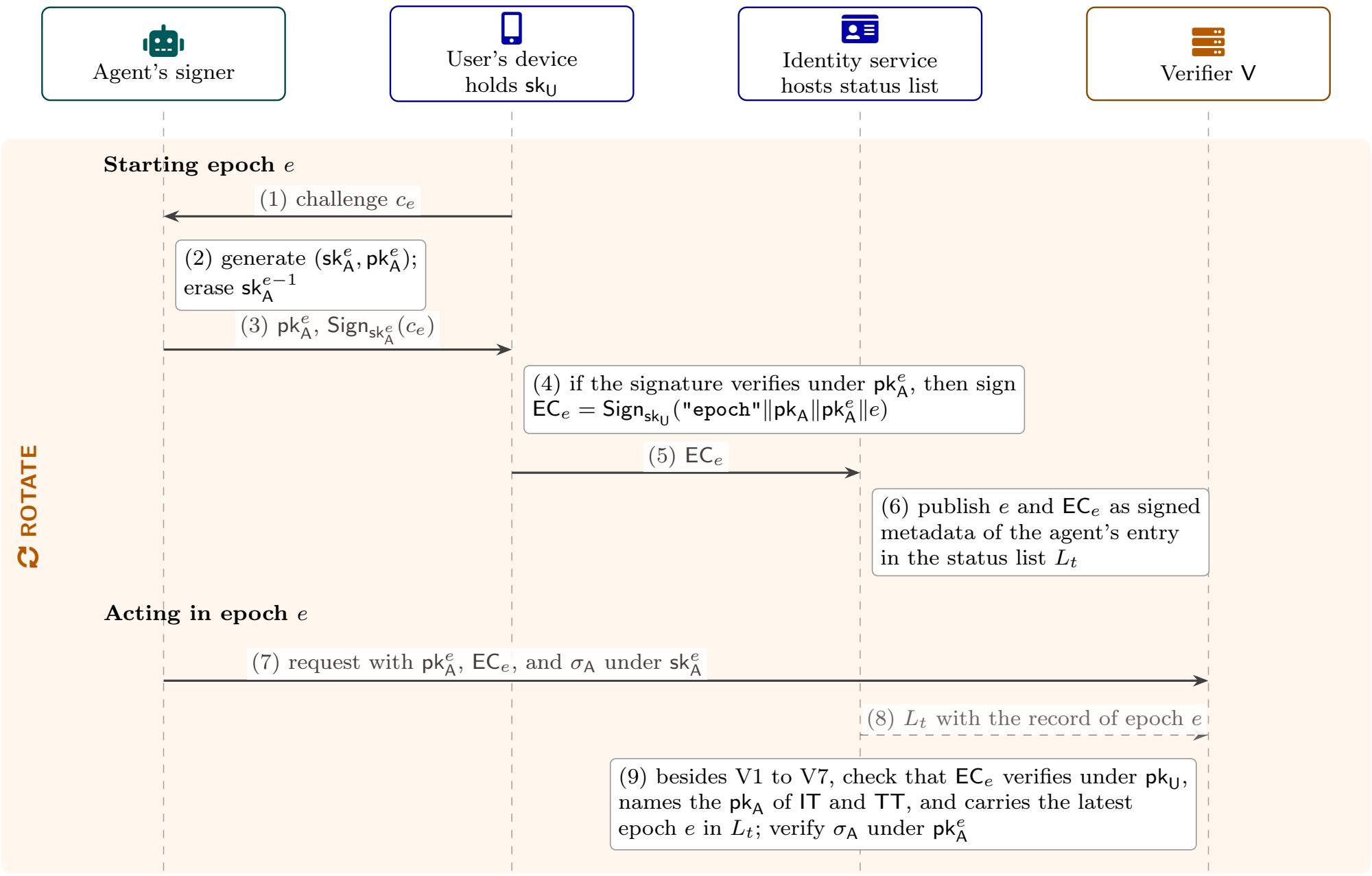
\caption{Rotating the agent's epoch key (1 to 6) and acting in epoch $e$ (7
to 9). Here $(\sk^e_\agent, \pk^e_\agent)$ is the signer's key pair of epoch
$e$ and $\sk^{e-1}_\agent$ that of the previous epoch, $c_e$ a one-time
challenge of the user's device, $\sk_\user$ and $\pk_\user$ the user's key
pair, $\pk_\agent$ the agent's identity key named by the Identity Token $\IT$
and the Task Token $\TT$, $\mathsf{EC}_e$ the epoch token, $\lab{epoch}$ its
domain-separation label, $\Sign_{\sk}(x)$ a signature on $x$ under $\sk$, $\|$
concatenation, $L_t$ the signed status list (\S\ref{sec:protocol-revoke}),
$\sigma_\agent$ the agent's signature on the request, and V1 to V7 the checks of
\S\ref{sec:verify}. Solid arrows are messages; the dashed arrow is the status
list that the verifier reads.}
\label{fig:epoch-rotation}
\end{widefig}

At the start of epoch $e$, the signer generates a fresh key pair and erases the
key of the previous epoch, and its signature on the device's
challenge proves that it holds the new key (steps~1 to~3). The channel
between the device and the signer must be authenticated. The user then signs the epoch
token $\mathsf{EC}_e$, which the identity service publishes alongside the
agent's entry in the status list (steps~4 to~6). The signer signs every action
with $\sk^e_\agent$, and the verifier runs the additional checks of step~9.
Both tokens still name $\pk_\agent$, so neither is reissued: $\pk_\agent$
remains the agent's identity, and $\pk^e_\agent$ is only the key of the epoch
signer. The epoch token names $\pk^e_\agent$ and is not secret. An adversary that stole $\sk_\agent$ or the
key of an earlier epoch holds no key that $\mathsf{EC}_e$ certifies, so it can
no longer act at a verifier once that verifier reads the authenticated record
of epoch $e$. In other words, a compromise that has ended is healed at the next
epoch without revoking the agent or reissuing its tokens.

Intuitively, the agent could instead keep $\sk_\agent$ and present a fresh
timestamp signed by the user in each epoch. Unfortunately, every verifier would
see that signature and could pass it to an adversary holding a stolen
$\sk_\agent$, and hiding it with a zero-knowledge proof of knowledge would
require the user to hold a second key under a scheme such as BBS+~\cite{asm06}
and add a proof to every action. This motivates rotating the signer's key.

Healing requires that verifiers read an authenticated, current epoch record,
signed by the identity service and fresh as for the status list.

\subsubsection{Splitting the Key between the User and the Agent}
Rotation limits how long a stolen agent key remains useful, but a single
break of the signer still yields the whole key. We can instead ensure
that the signer never holds the whole key. The signer and a device of the
user's generate the agent's key jointly, by the distributed key
generation of FROST~\cite{komlo-frost}, so that the signing key is shared
additively,
\[
  \sk_\agent = s_\agent + s_\user,
\]
with the signer holding only $s_\agent$ and the user's device holding only
$s_\user$ from the start, as Figure~\ref{fig:split-key} shows. This requires $\Sig$ to be Ed25519, matching the FROST ciphersuite, so it cannot be combined
with a security chip that signs only with ECDSA. The
public key $\pk_\agent$ is unchanged, so the Identity Token, the Task Token, and
their status entries are exactly as before. Joint signing with FROST~\cite{komlo-frost} under the FROST(Ed25519, SHA-512) ciphersuite~\cite{rfc9591} outputs an ordinary Ed25519 signature
under $\pk_\agent$. In other words, verifiers do not change at all. An adversary
that breaks the signer learns only $s_\agent$, which on its own reveals
nothing about $\sk_\agent$ and cannot produce a signature.

\begin{widefig}
\centering
\resizebox{0.62\textwidth}{!}{%
\begin{tikzpicture}[font=\footnotesize, ph/.style={draw=#1!55!black, fill=white, rounded corners=3pt, align=center, text width=30mm, minimum height=12mm, inner sep=2pt, line width=0.6pt, font=\footnotesize}, phl/.style={draw=black!35, dashed, line width=0.4pt}, pm/.style={-{Stealth[length=2mm]}, thick, black!75}, pb/.style={{Stealth[length=2mm]}-{Stealth[length=2mm]}, thick, black!75}, pl/.style={font=\footnotesize, inner sep=1.5pt, fill=white, fill opacity=0.9, text opacity=1, align=center}, pn/.style={draw=black!40, fill=white, rounded corners=2pt, font=\footnotesize, align=left, inner sep=3pt}]
  \node[ph=teal] at (0.00,0) {{\large\color{teal!70!black}\faRobot}\\Agent's signer\\holds $s_\agent$};
  \node[ph=blue] at (7.00,0) {{\large\color{blue!65!black}\faIcon{mobile-alt}}\\User's device\\holds $s_\user$};
  \node[font=\footnotesize\bfseries, anchor=west] at (-0.9,-1.4) {Generating the key};
  \draw[pb] (0,-2.0) -- node[pl, above] {(1) jointly generate shares $s_\agent$, $s_\user$ of $\sk_\agent$} node[pl, below] {$\sk_\agent = s_\agent + s_\user$; both learn $\pk_\agent$} (7,-2.0);
  \node[font=\footnotesize\bfseries, anchor=west] at (-0.9,-3.0) {Signing an action};
  \draw[pm] (0,-3.6) -- node[pl, above] {(2) action $\tau$} (7,-3.6);
  \node[pn, anchor=north east] (B3) at (6.85,-3.8) {(3) optionally, check that $\Adm$\\accepts $\tau$ under $\SI$ and $\ST$};
  \coordinate (r4) at ([yshift=-6mm]B3.south);
  \draw[pb] (0,0 |- r4) -- node[pl, above] {(4) two-out-of-two signing} node[pl, below] {ordinary signature $\sigma$ under $\pk_\agent$} (7,0 |- r4);
  \node[font=\footnotesize\bfseries, anchor=west] (T3) at ([yshift=-9mm]-0.9,0 |- r4) {Refreshing the shares};
  \coordinate (r5) at ([yshift=-6mm]T3.south);
  \node[pn, anchor=south east] at ([yshift=1mm]6.85,0 |- r5) {(5) sample $r$};
  \draw[pm] (7,0 |- r5) -- node[pl, below] {(6) $r$ over an authenticated,\\confidential channel} (0,0 |- r5);
  \node[pn, anchor=north west] (B7) at ([yshift=-9mm]0.15,0 |- r5) {(7) $s_\agent \gets s_\agent + r$;\\erase old $s_\agent$ and $r$};
  \node[pn, anchor=north east] (B8) at ([yshift=-9mm]6.85,0 |- r5) {(7) $s_\user \gets s_\user - r$;\\erase old $s_\user$ and $r$};
  \coordinate (end) at ([yshift=-3mm]B8.south);
  \begin{pgfonlayer}{background}
  \path[fill=blue!6, rounded corners=4pt] (-2.1,-1.1) rectangle (8.9,0 |- end);
  \foreach \x in {0.00,7.00} \draw[phl] (\x,-0.75) -- (\x,0 |- end);
  \end{pgfonlayer}
  \node[font=\footnotesize\bfseries\sffamily, text=blue!60!black, rotate=90] at ($(-1.75,-1.1)!0.5!(-1.75,0 |- end)$) {\faIcon{key}\ SPLIT KEY};
\end{tikzpicture}}
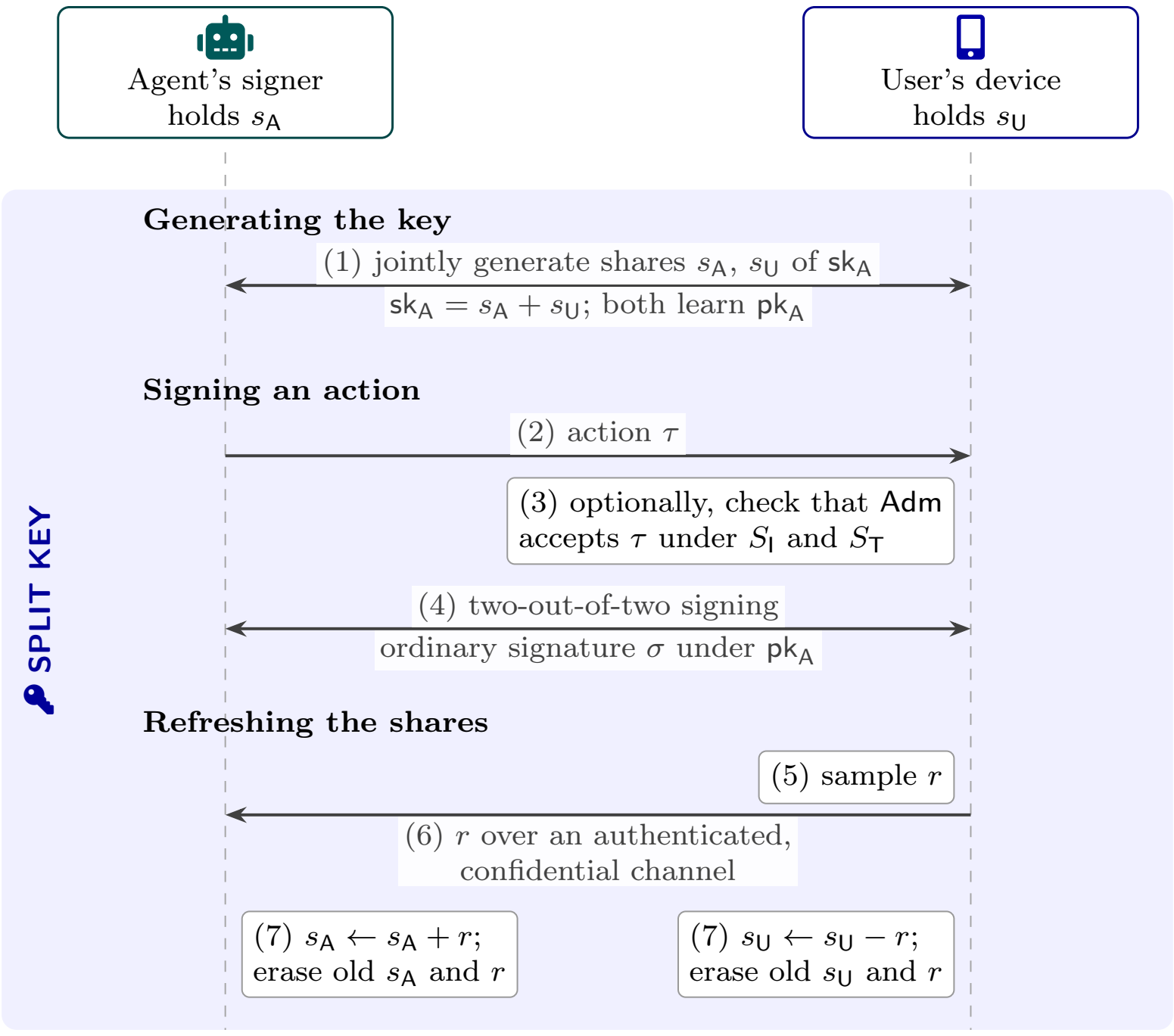
\caption{Generating the agent's key in two shares (1), signing an action jointly
(2 to 4), and refreshing the shares (5 to 7). Here $s_\agent$ and $s_\user$ are
the shares of the signer and the user's device, $\sk_\agent$ and $\pk_\agent$
the agent's key pair, $\tau$ the action, $\Adm$ the admissibility predicate,
$\SI$ and $\ST$ the identity and task scopes, $\sigma$ the resulting signature,
and $r$ the random refresh value. Two-out-of-two signing is a two-party
signature protocol whose output verifies under $\pk_\agent$ as an ordinary
signature. Double-headed arrows are interactive
protocols between the two parties.}
\label{fig:split-key}
\end{widefig}

Since every signature needs both shares, the user's device takes part in every
action. If that device required the user's approval each time, the agent could
not act while the user is away, as in the running example. A deployment
therefore keeps $s_\user$ on a device that co-signs automatically, such as the
user's own device or a co-signing service the user controls, and that is online from the joint key generation onward. This device joins
the trusted computing base alongside the signer. An adversary holding only $s_\agent$ cannot sign without the device.
If the device co-signs whatever the signer sends, the adversary can still
obtain signatures through it. A device that evaluates $\Adm$ on each action
against both scopes before co-signing bounds such signatures by the signed
policy, but it cannot tell an ordinary in-scope action from one
that a compromised signer produced. While the adversary controls the signer, it can obtain signatures on in-scope
actions.

The user can also refresh the shares (Figure~\ref{fig:split-key}, steps~5
to~7), in the spirit of proactive secret sharing~\cite{hjkm95}. The sum is
still $\sk_\agent$, so nothing is reissued and nothing is published, and no
additional key is generated: the shares only re-randomize the existing
$\sk_\agent$. A refresh requires that the channel hides $r$, that both parties
erase their old shares and $r$ after the update, and that no corruption of
either party overlaps the refresh. Then a share stolen before the refresh no
longer combines with the share held after it. Consequently, an adversary that
steals the signer's share at one time and the user's share at a later time
still cannot sign, as long as a refresh separates the two thefts, and an
adversary that controlled the signer and lost access to it is left with a
share that no longer combines. As with epoch keys, a refresh heals only
a compromise that has ended, since an adversary that still controls the signer
receives the new share as well, and against it only revocation helps.

\subsubsection{Security of Both Mechanisms}
\label{sec:keys-security}
Let us now sketch why both mechanisms preserve the guarantees of
Theorem~\ref{thm:composed}. We give the changes to the experiment of
Definition~\ref{def:composed} and to its proof.

For epoch keys, the signature check in V4 becomes the following, and
$\mathsf{Audit}$ runs the same check on the evidence, validating the epoch
binding against the epoch record published with the status list $L_t$ that
the verifier read at the commit:
$\mathsf{EC}_e$ verifies under $\pk_\user$ and names the $\pk_\agent$ of both
tokens, and $\sigma_\agent$ verifies under the $\pk^e_\agent$ it certifies. The
agent oracles create, sign with, and corrupt epoch keys, and corrupting an agent
in epoch $e$ returns $\sk^e_\agent$. Conditions E1, E2, and E4 do not depend on
which key signs an action, so their proofs are unchanged, except that the
game hop that reduces to the unforgeability of $\sk_\user$ now also aborts on
an epoch token the user never signed. The label $\lab{epoch}$ ensures that such
a token is never a valid Identity Token, Task Token, or approval. For E3, an action
is attributed to the pair $(\pk_\agent, e)$, and the reduction to the agent's
key guesses the agent and the epoch, so the term $n \cdot
\Adv^{\mathrm{euf}}_{\Sig,\B_3}(\kappa)$ of Theorem~\ref{thm:composed}
becomes $n \cdot n_e \cdot \Adv^{\mathrm{euf}}_{\Sig,\B_3}(\kappa)$, where
$n_e$ is the number of epochs per agent. This preservation needs no check that $e$
is the latest epoch. That check, which relies on the identity service
publishing the latest epoch, serves only healing.

For the split key, the experiment corrupts the signer and the user's device
separately, revealing $s_\agent$ or $s_\user$, and corrupting both is a
corruption of the agent as in Definition~\ref{def:composed}. Since signing
outputs an ordinary signature under $\pk_\agent$, the verifier is unchanged,
and the reduction to the agent's key uses the unforgeability of the
two-party signing protocol of FROST~\cite{komlo-frost} while at most one party
is corrupted, in place of the existential unforgeability under
chosen-message attacks (EUF-CMA) of $\Sig$.

\subsection{Toward Post-Quantum Building Blocks}
\label{sec:post-quantum}

A quantum computer of sufficient size would compute discrete logarithms in
polynomial time~\cite{shor97}. An adversary with such a computer could forge signatures. It could also decrypt recorded ciphertexts, such as the
openings of sealed values, long after they were sent. Signed audit evidence
and sealed values can remain relevant for years, so a deployment may need to
plan for this adversary before such a computer exists.
NIST has standardized ML-DSA and ML-KEM~\cite{nistFIPS204,nistFIPS203}
and published guidance for the transition~\cite{nistIR8547Final2026}.
The construction of
\S\ref{sec:protocol} and Theorem~\ref{thm:composed} are stated for any
signature scheme $\Sig$ and any hash function $H$. Table~\ref{tab:pq} lists each building block, a post-quantum candidate for it,
and what changes.

\begin{table}[!t]
\centering\footnotesize
\caption{Building blocks of \sys{}, their current instantiation
(\S\ref{sec:impl}), and post-quantum candidates. Candidates marked
``research'' are not standardized.}
\label{tab:pq}
\setlength{\tabcolsep}{3pt}
\begin{tabularx}{\columnwidth}{@{}>{\raggedright\arraybackslash}p{0.25\columnwidth}>{\raggedright\arraybackslash}p{0.21\columnwidth}>{\raggedright\arraybackslash}X@{}}
\toprule
Building block & Current & Post-quantum candidate \\
\midrule
$\Sig$ for the identity service, the user, and the agent & Ed25519 & ML-DSA~\cite{nistFIPS204}, encoded for JWS as in RFC~9964~\cite{rfc9964} \\
$H$ for token and action bindings & SHA-256 & SHA-384~\cite{nistFIPS180-4} where collision resistance is needed \\
Commitments to sealed values & Poseidon~\cite{poseidon} & SHA-384 of the encoded value and a secret 256-bit salt~\cite{nistFIPS180-4,unruh16computationally} \\
Proofs on sealed values & Groth16~\cite{groth16}, PLONK~\cite{plonk} & Longfellow~\cite{frigoShelatCredentialsCiC2026,longfellowDraft00} \\
Encrypting openings to the agent & X25519, HKDF, AES-256-GCM & ML-KEM~\cite{nistFIPS203}, HKDF, AES-256-GCM, with an authenticated recipient key~\cite{nistSP800227Final2025} \\
Split agent key (\S\ref{sec:keys}) & FROST(Ed25519)~\cite{komlo-frost,rfc9591} & two-party threshold ML-DSA (research)~\cite{celiThresholdMLDSA2026,triptych2026} \\
Whole-scope hiding (\S\ref{sec:mandates}) & BBS+~\cite{asm06} (sketch) & proofs of knowledge of ML-DSA signatures (research)~\cite{feneuilMLDSACredentials2026,sharpEnrichingSignatures2026} \\
User login & WebAuthn~\cite{webauthn} & outside \sys{}; see below \\
\bottomrule
\end{tabularx}
\end{table}

\paragraph{Signatures.}
ML-DSA, standardized in FIPS~204~\cite{nistFIPS204}, is a lattice-based
signature scheme whose security rests on the hardness of Module Learning
with Errors and a variant of Module Short Integer Solution. It replaces
$\Sig$ for every signer: the identity service for the key-binding token
$\ubind$, the entitlement statement, and the status lists; the user for both
tokens, user approvals, revocation records, One-Time Tokens, and epoch
tokens; and the agent for its proof of possession of $\sk_\agent$ and its
DPoP proofs. Sub-agent and orchestrator attestations (\S\ref{sec:subagents},
\S\ref{sec:multi-verifier}) change likewise when those extensions are used.
Each signed message keeps its label and its bindings to the agent, the task,
the action, and the verifier's nonce, so the checks of \S\ref{sec:verify}
are unchanged. Every signer must change, since a verifier that still accepts
a classical signature for one object, or a classical fallback for any
object, lets the adversary forge that object. For the same reason, the
verifier must obtain $\pk_\ca$ in a way that resists the quantum
adversary, for example by provisioning it in advance or through a
post-quantum certificate chain.

RFC~9964~\cite{rfc9964} defines JWS algorithms \texttt{ML-DSA-44},
\texttt{ML-DSA-65}, and \texttt{ML-DSA-87} with the empty context, and a key
type \texttt{AKP} for their public keys, so the tokens and DPoP proofs keep
their JWS form, and key thumbprints are computed over the \texttt{AKP}
members. The cost is size. An ML-DSA-65 public key has 1,952 bytes and a
signature 3,309 bytes, against 32 and 64 bytes for Ed25519. Each request of
\S\ref{sec:protocol-enforce} carries five signatures, the user's on $\IT$
and $\TT$, the identity service's on the key-binding token inside each, and
the agent's on the DPoP proof, and at least three public keys. With
ML-DSA-65, these alone take 22,401 bytes, about 29.9\,KB after base64url
encoding, whereas the whole plain request of Table~\ref{tab:sizes} takes
7,901 bytes.

\paragraph{Hashes.}
$H$ binds the Task Token to the Identity Token, the agent's signature to
both tokens and to the action, and the tokens to the prompt. These bindings
need collision resistance. We instantiate $H$ with SHA-256. A quantum
computer does not break SHA-256 as it breaks elliptic curves, but it speeds
up the generic search for collisions: on an $n$-bit hash, this search takes
about $2^{n/3}$ queries~\cite{brassardHoyerTapp1997}, about $2^{85}$ for
SHA-256. We therefore propose SHA-384, whose 384-bit output
restores a 128-bit target, for the bindings that need collision
resistance. This includes the hashes in the DPoP
proof~\cite{rfc9449}, so a post-quantum deployment
needs to substitute
SHA-384 for
SHA-256 there as well.
Where $H$ serves another purpose, such as hiding the
prompt in its salted digest, its strength must be assessed for that purpose.

\paragraph{Sealed values.}
Groth16 and PLONK rest on discrete logarithms in pairing groups. An adversary
that computes discrete logarithms can recover the setup trapdoor and prove
false statements, for example that an amount lies below a sealed limit that
it exceeds. Longfellow~\cite{frigoShelatCredentialsCiC2026,longfellowDraft00} is a
candidate replacement. It combines sumcheck-based verifiable computation with
the Ligero argument, commits with hash functions, and needs no trusted setup,
which also removes the per-circuit setup contribution that Groth16 requires.
In the value-level variant of \S\ref{sec:mandates}, the user still signs
tokens that carry commitments to the sealed values, and the verifier checks
these ML-DSA signatures directly. Longfellow then only proves that the agent
knows openings of the signed commitments that satisfy each term. The circuit
therefore need not verify ML-DSA signatures. A circuit must verify them only
if the signed token itself is hidden in the proof. A post-quantum proof that
the agent holds a classically signed credential would not help, since a
quantum adversary could forge the credential and then prove possession of it.

The public statement of each proof must bind, as now, the signed commitment,
the action $\tau$, the tokens, the agent, the verifier's nonce, and, for a
stateful term, the verifier's state at the commit. The circuit must also
check integer ranges, since arithmetic in a finite field is not integer
arithmetic. The Poseidon commitments need their own analysis, or a
replacement by a salted hash commitment, because changing the proof system
does not make them binding and hiding against a quantum adversary.
A candidate is SHA-384~\cite{nistFIPS180-4} applied to the encoded
value and a salt, whose binding against quantum adversaries can be argued in
the quantum random-oracle model~\cite{unruh16computationally}; the circuit
then checks the opening by evaluating SHA-384.
The
salt must be secret and random, since a low-entropy value, such as a
limit, is otherwise found by trying every candidate; a 256-bit salt
keeps a quantum search over it at about $2^{128}$ steps. The
openings are encrypted to the agent with X25519, so a recorded ciphertext
reveals the sealed value once X25519 is broken. A key encapsulation with
ML-KEM~\cite{nistFIPS203}, combined with a key derivation and authenticated
encryption, replaces it and protects the openings against such later
decryption. A KEM alone authenticates no key, so the agent's
encapsulation key must be authenticated, and each ciphertext must be bound
to its token and commitment~\cite{nistSP800227Final2025}.
The basic whole-scope sketch of \S\ref{sec:mandates} has the same structure as the sealed values and
could use the same proof system. Its optional use of BBS+, which hides which signed parts a proof uses, has no
standardized post-quantum counterpart, since BBS+ rests on pairings. Replacing it requires
either proving knowledge of a standard ML-DSA signature inside the proof,
or a lattice-based signature with efficient proofs of
knowledge~\cite{libert16efficient,jeudy23lattice,bootle23framework}.
Recent preprints make the first route concrete. Feneuil et
al.~\cite{feneuilMLDSACredentials2026} prove knowledge of an ML-DSA-44
signature in 86.5\,KB and build blind signatures and device-bound
credentials from it, but their concrete bounds hold against classical
random-oracle adversaries. Sharp et al.~\cite{sharpEnrichingSignatures2026}
give parameters that target 100 bits of knowledge soundness in the quantum
random-oracle model; with them, a proof of possession of an ML-DSA-44
signature is 561.7\,KB long and takes 60.1\,ms to generate and 30.2\,ms to
verify with four threads on a 128-core AMD EPYC 9754 server. They also show that
publishing the signature's challenge or commitment to reduce this cost can
break the privacy of such proofs.
These proofs are candidates for the BBS+ step of the whole-scope
sketch. %

\paragraph{Keys and enrollment.}
Rotating epoch keys (\S\ref{sec:keys}) works unchanged with ML-DSA keys. The
split key does not: FROST is a threshold Schnorr protocol over elliptic
curves~\cite{rfc9591}, and no standardized threshold protocol produces
ML-DSA signatures. Meanwhile, several works give threshold ML-DSA
protocols whose signatures pass the standard ML-DSA verification.
Celi et
al.~\cite{celiThresholdMLDSA2026} prove theirs secure against a static
dishonest majority, and Quorus~\cite{bienstockQuorus2026} uses
honest-majority multi-party computation. Recent preprints reduce the
online cost. Quorus~2.0~\cite{quorusTwo2026} and Beskar~\cite{beskar2026}
assume an honest majority, so they do not cover two parties of which one is
corrupted, whereas Triptych~\cite{triptych2026} tolerates up to $n-1$ static
malicious corruptions, with selective abort, and includes the two-party
case. A dishonest-majority protocol thus fits the split key, in which either
of the two parties may be corrupted, but adopting one requires matching its
key generation, signing requests, and corruption model to those of
\S\ref{sec:keys-security}. %

NIST's
call for multi-party threshold schemes~\cite{nistIR8214C} asks for threshold
ML-DSA signing whose signatures the standard ML-DSA verification accepts,
but it gathers public reference material and does not standardize a scheme.
The
user's signing key $\sk_\user$ is distinct from the passkey with which the
user logs in to the identity service (\S\ref{sec:bind}).
Besides replacing $\sk_\user$ by an ML-DSA key, the login itself must
therefore be also made post-quantum, with passkeys that use a post-quantum
algorithm, such as ML-DSA.
WebAuthn, a W3C Recommendation at Level~3~\cite{webauthnLevel3Recommendation2026},
admits such algorithms through the COSE algorithms of RFC~9964~\cite{rfc9964},
once authenticators, browsers, and identity services support them.
An adversary that forges the passkey's signature could register its own key
for the user, so the login and account recovery must be post-quantum as
well, or assumed to resist the adversary.

\paragraph{Security.}
A post-quantum version of Theorem~\ref{thm:composed} would quantify over
quantum polynomial-time adversaries that query the honest parties
classically, and would assume that $\Sig$ is unforgeable and $H$ collision
resistant against such adversaries. The reductions of \appref{sec:proofs}
embed a challenge key or hash function and extract a forgery or a collision
from the recorded messages.
The sealed values additionally need binding and
hiding commitments, and soundness, knowledge soundness, and zero knowledge of
the proofs, all against quantum adversaries. For Longfellow, this requires a
fixed protocol revision and parameters, and an analysis of its Fiat--Shamir
transform against quantum adversaries; its specification is still a
draft~\cite{longfellowDraft00}, and its formal model considers
classical adversaries only. A threshold split key would further rely on the
corruption and composition guarantees of the chosen protocol.

\section{Instantiating the Scopes and the Interpreter over OAuth}
\label{sec:interpreter}

The interpreter writes each scope in the OAuth
format that the verifier enforces, so the format is part of the interpreter's
input. Let us begin with how standard OAuth and JSON Object Signing and Encryption (JOSE) formats carry the tokens
and their scopes (\S\ref{sec:oauth-profile}), and then describe how the interpreter
produces a scope in this format (\S\ref{sec:interpreter-impl}).

\begingroup
\let\fullsubsection\subsection
\renewcommand{\section}[1]{\fullsubsection{Encoding the Tokens over OAuth}}
\let\subsection\subsubsection
\let\origlabel\label
\renewcommand{\label}[1]{\origlabel{#1}\csname fullalias@#1\endcsname}
\expandafter\def\csname fullalias@supp:oauth\endcsname{\origlabel{sec:oauth-profile}\origlabel{sec:oauth-profile-full}}
\expandafter\def\csname fullalias@sec:scope-lang-full\endcsname{\origlabel{sec:scope-lang}}
\expandafter\def\csname fullalias@supp:verify\endcsname{\origlabel{sec:profile-verify}}
\section{Encoding the Tokens over OAuth in Full}
\label{supp:oauth}

\ifcsname fullversion\endcsname
The scope token of \S\ref{sec:interpret} is carried as two JSON Web Tokens
(JWTs)~\cite{rfc9068}, and the user approval as a third. Each JWT is a set of
JSON claims signed as a JSON Web Signature (JWS). \appref{sec:compliance} records the standards details,
and \appref{sec:examples} gives complete tokens. We close with the
verifiable-credential encoding (\S\ref{supp:vc}).
\else
This supplement expands the encoding of \S\ref{sec:oauth-profile} of the
paper. Section, figure, table, and theorem numbers without a prefix S refer to
the paper. The scope token, defined in \S\ref{sec:interpret}, is carried as
two JWTs, and the user approval as a third. \appref{sec:compliance} of
the paper records the standards details, and \appref{sec:examples}
gives complete tokens. We close with the verifiable-credential encoding
(\S\ref{supp:vc}).
\fi

\subsection{Mapping the Construction and Its Structured Authorization}
\label{sec:mapping}

Table~\ref{tab:mapping} maps the tokens of \S\ref{sec:interpret}, the user
approval of \S\ref{sec:ua}, and the other signed objects of
\S\ref{sec:build} to their encodings.

\begin{table*}[!t]
\centering\small
\caption{How the OAuth instantiation realizes each object of \S\ref{sec:build}
(left) by a standard object (right). $\regA$ and $\regT$ are the agent and task
bits of the status list.}
\label{tab:mapping}
\begin{tabularx}{\textwidth}{@{}>{\raggedright\arraybackslash}p{0.3\textwidth}X@{}}
\toprule
Generic object & Realization \\
\midrule
$\Sig$, $H$ & JWS with an allow-listed \texttt{alg} such as EdDSA or ES256, and
  SHA-256 over the compact serialization or, for a structured object, over its
  JSON Canonicalization Scheme (JCS) encoding~\cite{rfc8785}. \\
Labels $\lab{ID}$, $\lab{task}$, $\lab{act}$, $\lab{ua}$, $\lab{ot}$ & The
  JOSE \texttt{typ} of each object: \texttt{at+jwt}, \texttt{task+jwt},
  \texttt{dpop+jwt}, \texttt{ua+jwt}, and \texttt{ott+jwt}. \\
$\cert_\user$ & A JWT from the identity service naming $\pk_\user$ and
  $\mathsf{role}_\user$, with no \texttt{scope}, in a
  \texttt{ukb} header of every token the user signs, with $\pk_\user$ in its
  \texttt{jwk} header. \\
$\pk_\agent$ & Its \texttt{did:key} encoding in \texttt{sub}, with the key's
  RFC~7638 thumbprint in \texttt{cnf.jkt}. \\
$\IT$, $\TT$ & The Identity Token and the Task Token, each a JWT signed by the
  user under $\sk_\user$. The Task Token names its parent $H(\IT)$ in the
  claim \texttt{ith}. \\
$\sigma_\agent$, $N_\verifier$ & A DPoP proof carrying the access-token hash
  \texttt{ath} and the added task-token hash \texttt{tth} and action digest
  \texttt{adh}, with a server-issued nonce. \\
$\regA$, $\regT$ & The status list of the identity service
  (\S\ref{sec:protocol-revoke}), with one bit per agent and per task. No token
  carries its index; the identity service records the agent's index against
  the thumbprint \texttt{cnf.jkt} of its key and the task's index against the
  Task Token's \texttt{task\_id}, and the signed list carries these identifiers with the
  indices~\cite{oauth-status-list}. \\
User approval & A JWT of type \texttt{ua+jwt} signed by the user, with
  \texttt{cnf.jkt} naming the agent's key. \\
\bottomrule
\end{tabularx}
\end{table*}

\paragraph{Capabilities and Restrictions.}
\label{sec:scope-lang-full}

Let us look at what a scope must express. Intuitively, a list of permitted
operations should suffice, and a standard OAuth \texttt{scope} is such
a list, for example \texttt{calendar\_read calendar\_write}. Unfortunately,
real delegations are asymmetric. A calendar agent may read and write the
user's primary calendar but only read two colleagues' calendars, and a travel
agent may book flights under one fare and hotels under a different nightly
rate, with a single spending ceiling across both. Flattening either into a list
loses the pairing between operation and resource, and so creates authority that
was never delegated. This motivates a scope that keeps those pairings intact.

A scope is therefore a list of \emph{capabilities}, each an object
\texttt{\{id, actions, resources, attributes\}}, together with a list of
\emph{restrictions}. The \texttt{actions} are names defined for the agent type,
such as \texttt{calendar\_write}. The \texttt{resources} member holds a
\texttt{resource\_type} and \texttt{selectors} mapping resource fields to the
values each may take, such as \texttt{\{"calendar\_id": ["primary"]\}}. The
\texttt{attributes} member holds \texttt{input\_constraints}, mapping a request
field path such as \texttt{attendees.count} to an operator, and
\texttt{usage\_limits} on this capability alone. Each restriction has a
\texttt{restriction\_id}, the \texttt{involved\_capabilities} it applies to,
and a \texttt{definition} naming a \texttt{kind}. A restriction expresses a rule
that no single capability can, such as a spending cap shared by ordering and
payment.

Within one scope, admissibility is decided by $\Adm$, given below.
Capabilities are never combined, so a verifier cannot take an action from one
capability and a resource from another.

The effective authority of a task and the issuance check are those of
\S\ref{sec:spec}: the verifier evaluates both scopes independently (check
V5), and the user's application and the identity service run the issuance
check before a Task Token is signed and registered, and check V3 repeats it.
Its role is to reject at issuance a task capability that names
an action, a resource type, or a selector value outside every identity
capability, since such a capability could never take effect and signals a
widened proposal. The verifier never needs to know
which identity capability a task capability was paired with, since
enforcement does not pair them. We fix a closed set of operators and kinds,
listed in Table~\ref{tab:terms}, so that admissibility is decidable, and a verifier that meets any other operator or kind denies.

We use the following conservative issuance-check rule for this closed language. A child
capability keeps the resource type, selects a subset of the parent's actions,
and retains each parent selector with a subset of its listed values. For a selector
whose values are glob patterns, this comparison requires the same pattern
strings; it does not attempt to decide containment between different patterns.
A child capability that repeats an input constraint of the parent states it on
the same field path with the same operator. For \textsf{eq}, the constant stays the
same; for \textsf{in}, the child set is a subset; for \textsf{lt} and
\textsf{lte}, the child bound is no larger; and for \textsf{gt} and
\textsf{gte}, it is no smaller. The child may add constraints and may omit parent constraints. A parent usage
limit that the child repeats keeps its kind, in which a \textsf{lifetime\_count} bound may only decrease, and a
\textsf{rolling\_count} bound may only decrease with the same window.
The parent's state and restrictions remain authoritative and are checked
independently; a child cannot reset a parent's budget by naming a new
capability. These rules are sufficient for the issuance check, although they may reject
other semantically valid narrowings. An operator outside this set, such as a
range, a path prefix, a domain suffix, or a negation, needs its own issuance rule
before it may appear in a scope.

\paragraph{Evaluating a Scope.} $\Adm$ evaluates one scope on its own,
using only that scope's terms. A capability matches an action if its action,
resource type, and selectors match those of $\tau$. $\Adm$ accepts if some
matching capability also has its input constraints satisfied, and the limits
of every matching capability, and of every restriction whose
\texttt{involved\_capabilities} contains one of them, pass against the
verifier's state; all of these limits are charged at the commit. The order of
capabilities does not affect the decision. Terms that read the time use the
commit time, and \textsf{agent\_status} reads the status list. Each part of the state
is keyed as in \S\ref{sec:composed}. The state of an identity scope is keyed
by the agent's key and the restriction's identifier, so a renewed Identity
Token continues the state of a restriction it keeps under the series rule of
\S\ref{sec:composed}, and a fresh budget needs a new identifier. The commit updates exactly the parts of the state it
evaluated, separately for each scope. The verifier accepts only if $\Adm$ accepts under both $\ST$
and $\SI$, and condition E2 of \S\ref{sec:composed} uses this same
evaluator.

Applying the limits of every matching capability matters when capabilities
overlap. Suppose an identity scope holds \texttt{c1}, which allows
\texttt{order\_submit} at \texttt{amazon.com} up to USD~100 with a
\textsf{lifetime\_count} of 2, and \texttt{c2}, which allows
\texttt{order\_submit} at any merchant up to USD~50. After two orders at
\texttt{amazon.com}, a third order of USD~40 there matches both, and is
denied because the count of
\texttt{c1} is exhausted, although \texttt{c2} alone would admit it. In other
words, a limit that the user attached to a capability cannot be avoided by an
action that some other capability also covers.

Our results assume this all-matching rule.

\begin{table*}[!t]
\centering\small
\caption{The closed set of operators and restriction kinds a scope may use.
The first column says where a term appears: in a capability's
\texttt{input\_constraints}, in its \texttt{usage\_limits}, or as a
restriction over several capabilities. Here $c$ is a constant, $S$ a set of
values, $m$ a maximum, $w$ a trailing time window, $A$ a set of allowed
lifecycle states, $t^*$ a deadline, $\mathit{contrib}$ the list of trusted
values summed, and $p$ a period. The input-constraint operators are stateless,
\textsf{expires\_at} reads the time, \textsf{agent\_status} the status
list, and the rest the verifier's state.}
\label{tab:terms}
\begin{tabular}{@{}llp{0.52\textwidth}@{}}
\toprule
Where & Operator or kind & Passes when \\
\midrule
\texttt{input\_constraints} & \textsf{eq} $c$ & the field equals $c$ \\
 & \textsf{in} $S$ & the field equals one of the values in $S$ \\
 & \textsf{lt}, \textsf{lte}, \textsf{gt}, \textsf{gte} $c$ & the numeric
 comparison with $c$ holds \\
\texttt{usage\_limits} & \textsf{rolling\_count} $(m, w)$ & at most $m$
 successful uses of this capability in any trailing window $w$ \\
 & \textsf{lifetime\_count} $m$ & at most $m$ successful uses over the life of
 the scope \\
restriction & \textsf{agent\_status} $A$ & the agent's current lifecycle state
 lies in $A$ \\
 & \textsf{expires\_at} $t^*$ & the request time precedes $t^*$ \\
 & \textsf{sum} $(\mathit{contrib}, m, p)$ & the total of the listed trusted,
 nonnegative values from successful uses of the involved capabilities, plus the current
 request, stays within $m$ for the period $p$ \\
 & \textsf{action\_count} $(m, w)$ & the combined number of successful uses of
 the involved capabilities stays within $m$, optionally over a window $w$ \\
\bottomrule
\end{tabular}
\end{table*}

The values a stateful rule counts, such as an order total, are taken from the
verifier's state (\S\ref{sec:adm}), never from labels the agent supplies, and are
nonnegative; a refund is a separate action, not a negative amount. A field that a
constraint names but the request lacks fails the constraint, and the verifier
never supplies a default. A resource schema may declare a field, such as a
repository path, whose values are glob patterns with a fixed matching rule. We
exclude general regular expressions.

\paragraph{Encoding the Structure in \texttt{authorization\_details}.}
\label{sec:template}

OAuth Rich Authorization Requests (RAR) define \texttt{authorization\_details} as a
standard place for structured authorization data~\cite{rfc9396}. We place the
capabilities and restrictions defined above into one element of that claim in
both tokens. The \texttt{type} member identifies our format, while
\texttt{schema\_version} fixes the vocabulary and interpretation of every
remaining member. Table~\ref{tab:template} gives the complete structure. The
Identity Token uses it to express the agent's authority ceiling; the Task Token
uses the same structure to express the narrower authority for one task. A
verifier therefore parses one format, runs the issuance check on the task capabilities, and evaluates the applicable restrictions
from both tokens.

\begin{table*}[!t]
\centering\footnotesize
\caption{The \texttt{authorization\_details} template shared by both tokens:
each member, whether it appears in the Identity Token, the Task Token, or both,
and its meaning. Only \texttt{capabilities} and \texttt{restrictions} grant or
limit authority.}
\label{tab:template}
\begin{tabularx}{\textwidth}{@{}>{\ttfamily}p{0.27\textwidth}p{0.16\textwidth}X@{}}
\toprule
\normalfont Member & \normalfont Presence & \normalfont Meaning \\
\midrule
type & Both, required & The URI naming this authorization-details format. \\
schema\_version & Both, required & The version of the field definitions the
  token follows. A verifier rejects versions it does not support. \\
capabilities & Both, required & The capability objects. In the Identity Token
  they set the ceiling, and in the Task Token they must pass the issuance check against it. \\
restrictions & Both, optional & The restriction objects. \\
agent\_type & Identity only, required & Selects the versioned set of actions,
  resources, and attributes for this kind of agent. \\
task\_id & Task only, required & Identifies the task in requests, audit logs,
  and revocation. It is never reused. \\
objective & Task only, optional & The task in plain words, as the user
  reviewed it. It grants no permission. Since any party that sees a token can
  read it, a deployment that keeps the task private omits it and relies on
  \texttt{intent\_binding}. \\
intent\_binding & Both, required & A salted SHA-256 digest of the prompt
  ($\mathsf{nl}_{\mathsf{I}}$ or $\mathsf{nl}$) and its interpretation
  context (\S\ref{sec:interpreter-impl}). It grants no permission. \\
execution\_controls & Task only, optional & Workflow settings such as step
  order and retries. It grants no permission. \\
\bottomrule
\end{tabularx}
\end{table*}

Having fixed the shared authorization object, we next show how it is carried in
the two signed JWTs and how their fields bind them to the same user and agent.

\subsection{Encoding the Identity and Task Tokens}
\label{sec:identity-token}
\label{sec:task-token}

The Identity Token is a JWT with the structure of an OAuth access token under
RFC~9068~\cite{rfc9068}, and the Task Token shares its structure.
Table~\ref{tab:two-tokens} lists the header and claim fields of both and how
they relate, and \appref{sec:examples} gives complete tokens. The user signs each
whole token, and the signature on the Identity Token is $\sigma_{\mathsf{I}}$.
Neither token embeds the other. The header member \texttt{ukb}, which
carries $\cert_\user$, and the claim \texttt{ith} are our additions, and
\texttt{client\_id}, which RFC~9068 requires, is the agent's DID (a
\texttt{did:key} encoding $\pk_\agent$).

\begin{table*}[!t]
\centering\small
\caption{How selected JWT header and claim fields of the Identity Token and the
Task Token relate; \texttt{client\_id} and \texttt{nbf}, specified in the text, are omitted, and the relationship a verifier checks. Here \texttt{typ} and \texttt{alg} are the token type and
signature algorithm, \texttt{jwk} the user's public key, \texttt{ukb} the
user's key-binding token, \texttt{iss},
\texttt{sub}, and \texttt{aud} the issuer, subject, and audience, \texttt{iat}
and \texttt{exp} the issue and expiry times, \texttt{jti} the token
identifier, and \texttt{cnf.jkt} the thumbprint of the agent's key.}
\label{tab:two-tokens}
\begin{tabularx}{\textwidth}{@{}>{\raggedright\arraybackslash}p{0.2\textwidth}p{0.13\textwidth}p{0.13\textwidth}X@{}}
\toprule
Field & Identity & Task & Relationship \\
\midrule
\texttt{typ} & \texttt{at+jwt} & \texttt{task+jwt} & Distinct, so neither token
  is accepted in place of the other. \\
\texttt{alg}, \texttt{jwk}, \texttt{ukb} & Required & Required & Both are
  signed by the user under the same key, bound by the same key-binding token. \\
\texttt{iss} & Required & Required & The user, in both. \\
\texttt{sub} & Required & Required & Equal in both: the agent's DID. \\
\texttt{aud} & Required & Required & The Identity Token lists every API the
  agent may reach, and the Task Token the APIs of its task. Each stateful
  restriction has one authoritative verifier, which sees and commits every
  action it governs (\appref{sec:boundary}). A token whose restrictions all
  share one verifier may still list several routes or audiences, provided
  each of them reaches that verifier. Both must include the receiving API. \\
\texttt{iat}, \texttt{exp} & Required & Required & The Task Token's validity
  must lie entirely within the Identity Token's. \\
\texttt{jti} & Required & Required & Unique per token. \\
\texttt{ith} & Not used & Required & The hash of the parent Identity Token's
  compact serialization, as signed by the user (the inner token when
  reissued). \\
\texttt{cnf.jkt} & Required & Required & Equal in both: the thumbprint of the
  agent's key. \\
\texttt{scope} & Present & Not used & The Task Token relies only on its
  capabilities. \\
\bottomrule
\end{tabularx}
\end{table*}

\paragraph{Status List.}
\label{supp:status} The identity service implements $\regA$ and $\regT$
with the signed bitstring of the token status list~\cite{oauth-status-list},
but changes how a token references its bit: in place of an index carried in
the token, the signed list maps each index to an agent key or a task identifier. The user signs each token
before its index exists, so no token carries a \texttt{status} claim. The
identity service records the agent's index against the thumbprint
\texttt{cnf.jkt} of the agent's key, which a renewed Identity Token keeps, and the task's index against the Task Token's \texttt{task\_id}, and the
signed list carries these identifiers with the indices, so a verifier or
auditor obtains each index from the signed list itself. A set bit means
that the agent or task is revoked (\S\ref{sec:protocol-revoke}). This departs from the token status list specification, whose referenced
tokens carry their own index and list URI, because the user signs each token
before its index exists. A verifier reads the list online per
request or relies on a signed copy that has not expired. A deployment that
uses the bulletin board of footnote~\ref{rem:board-revocation} instead records
\texttt{sub}, the SHA-256 digest of the Identity Token's JCS-encoded claims,
and lifecycle status in a transparency log.

Tokens may also be reissued by an authorization server (Remark~\ref{rem:issuers}).
Let us pause to state which checks run where. DPoP supplies the
proof-of-possession starting point, and our custom claims \texttt{tth} and
\texttt{adh} bind the Task Token and the canonical action to the same proof.
A standard gateway validates with stock JWT and DPoP libraries the JWS
signature, \texttt{typ}, \texttt{aud}, \texttt{exp}, and the standard DPoP
proof: its key, \texttt{htm}, \texttt{htu}, \texttt{iat}, \texttt{jti}, and
\texttt{ath}. For a user-signed token, the signature check needs configuration
so that the gateway finds $\pk_\user$ (\appref{sec:compliance}); for a
reissued envelope, the gateway needs only the authorization server's key.
In the reissued flow, \texttt{ath} and \texttt{tth} hash the wrapped tokens
that travel in the headers, while \texttt{ith}, the status entries keyed by
\texttt{cnf.jkt} and \texttt{task\_id}, and the user's signature refer to the inner user-signed
tokens. The
remaining checks of \S\ref{supp:verify} need verifier code at the resource
server: the user's signature on an embedded token, the key-binding token under
$\pk_\ca$, \texttt{ith}, \texttt{tth}, and \texttt{adh}, the issuance check,
$\Adm$ under both scopes, the status bits, and the user approval. The resource
server still trusts the identity service as the anchor of $\pk_\user$.

The Identity Token and Task Token support repeated actions by a key-bound
agent. A user approval uses the encoding below; the keyless One-Time Token of
\appref{sec:ott-app} has a distinct type.

\subsection{Encoding a User Approval}
\label{sec:ua-token}

A user approval is a JWT of type \texttt{ua+jwt}, signed by the user, with
the members of Listing~\ref{lst:approval}. Its \texttt{jti} realizes $\aid$,
\texttt{iat} the signing time $t''$, \texttt{nonce} the server's
$N'_\verifier$, \texttt{task\_id} the task identifier $\tid$, \texttt{act\_hash} the action digest, and
\texttt{authorization\_details} the approval's scope $S$; \texttt{aud} names
exactly one API, and \texttt{cnf.jkt} the agent's key. The agent presents it in a \texttt{User-Approval} header
together with a request signature. The API marks the \texttt{jti} spent in the
atomic commit of \S\ref{sec:verify}. The keyless One-Time Token of
\appref{sec:ott-app} has the distinct type \texttt{ott+jwt} and label
$\lab{ot}$, so neither is accepted in place of the other. It has no
\texttt{cnf}, is presented
without a request signature, and is a bearer token that should travel only
over TLS terminated at the API itself.

The agent's proof signs the canonical action through \texttt{adh}. The
approval's \texttt{act\_hash} is the digest of the canonical request, which
fixes the action $\tau$ that the user saw: the action name, the resource and its selector values, such as the account and
the payee's routing and account numbers, and every request field that a
constraint names. Values that only the verifier knows, such as the current
price of an item or the record a reference resolves to, are not part of
$\tau$ and are resolved at the commit from the verifier's state. The
approval binds them as in \S\ref{sec:ua}, here through an \textsf{eq}
constraint in its \texttt{authorization\_details}, for example on the price.

\par\medskip
\subsection{Binding the Request with DPoP}
\label{supp:dpop}

After issuing the Identity Token and a Task Token, the runtime must bind both
to the exact HTTP request made with the agent key. DPoP supplies that
proof-of-possession step.

The runtime sends each request with both tokens and a fresh DPoP
proof~\cite{rfc9449}. The Identity Token travels in the \texttt{Authorization}
header under the \texttt{DPoP} scheme, and the Task Token in a
\texttt{Task-Authorization} header. The request signature is a JWT of type
\texttt{dpop+jwt}, which RFC~9449 calls a DPoP proof, signed by the agent key, with the public key in its header.
Its claims \texttt{htm} and \texttt{htu} bind it to the method and URI,
\texttt{iat} and \texttt{jti} make it fresh and single-use, and the
access-token hash \texttt{ath} carries the hash of the Identity Token. We add
the task-token hash \texttt{tth}, which carries the hash of the Task Token in
the same way:
\begin{align*}
  \texttt{tth} = \mathrm{base64url}\bigl(&\mathrm{SHA\mbox{-}256}(\text{the Task Token's}\\
  &\text{compact serialization})\bigr).
\end{align*}
RFC~9449 permits additional claims in a proof, so the proof remains valid DPoP.
The proof realizes $\sigma_\agent$, with \texttt{ath} and \texttt{tth} in the
roles of $H(\IT)$ and $H(\TT)$. A DPoP proof alone does not cover the
request: \texttt{htu} excludes the query, and no claim covers the headers or
the body. The runtime therefore fixes the whole request before the agent signs.
The agent derives $\tau$ from it, using the same mapping the resource
server uses,
and signs a proof carrying the additional action digest \texttt{adh}, the SHA-256
digest of a canonical encoding of every input $\tau$ depends on: the method,
the full target URI including its query, the headers the contract names, and
the content digest~\cite{rfc9530} of the body. The contract lists every input
that can affect an action, so \texttt{adh} determines $\tau$, and the proof
covers $H(\tau)$ as $\sigma_\agent$ requires. The API recomputes
\texttt{adh} from the request it received and rejects any mismatch, including
a changed query parameter or header. Canonicalization covers exactly the inputs that the contract lists, so a
deployment whose routing or action depends on data outside them, such as a
header the contract does not name, is outside what \texttt{adh} binds, and
its contract must list that data. As in
the proof of Theorem~\ref{thm:correct}, we assume that the agent and the
resource server derive $\tau$ identically.

\paragraph{Binding the Task Token.} Without \texttt{tth}, the two tokens would
be tied to each other only by \texttt{sub} and \texttt{cnf.jkt}, and a request
signed under one Task Token would pass with any other Task Token issued to the
agent. Naming the Task Token in the proof prevents this swap, so every
accepted action lies within the Task Token the agent signed it under.
Other bindings of the token are
possible. An HTTP message signature
under RFC~9421~\cite{rfc9421} would also bind the token, but adds a second
signature mechanism beside DPoP. A \texttt{task\_id} in the proof does not bind
the exact token, so a reissued token with the same identifier would also pass.

\subsection{Verifying a Request}
\label{supp:verify}

Token encoding and DPoP define what the agent sends. The resource server now
reconstructs the action from the request and verifies the complete chain of
user authority, agent possession, status, and scope containment.

The resource server bases its decision only on values it can trust. It works
out the action from the route it received, looks up the resource in its own
records, and reads attribute values from the validated request, and it ignores
any claim by the agent about what action it is performing. It then runs nine
steps in order, R1 to R9, which realize checks V1 to V7 of \S\ref{sec:verify}. A failure at any step denies the request.

\begin{enumerate}[label=R\arabic*.,leftmargin=2.2em,itemsep=3pt]
  \item \textbf{Derive the action.} Map the method and route to a registered
  action, look up the resource type and selector values, and validate the
  request fields that constraints refer to.
  \item \textbf{Check the Identity Token.} Require \texttt{typ=at+jwt} and an
  allow-listed \texttt{alg}, verify the key-binding token in \texttt{ukb}
  under $\pk_\ca$ and check that it names the \texttt{jwk} key, verify the signature under that key, require this API in
  \texttt{aud}, and check \texttt{nbf}, \texttt{iat}, and \texttt{exp}.
  \item \textbf{Check the request signature.} Verify the proof under its header key,
  compare that key's thumbprint with \texttt{cnf.jkt}, compare \texttt{htm} and
  \texttt{htu} with the request, require a fresh \texttt{iat}, an unseen
  \texttt{jti}, and the server's nonce, and compare \texttt{ath} and
  \texttt{tth} with the hashes of the two tokens, and recompute the action
  digest \texttt{adh} from the method, the full URI including its query, the
  headers the contract names, and the body of the request it received, and
  compare it with the claim.
  \item \textbf{Read agent status.} Require that the agent's bit, recorded
  against the thumbprint \texttt{cnf.jkt} of the agent's key, is unset
  (\S\ref{sec:protocol-revoke}). Under the bulletin board of
  footnote~\ref{rem:board-revocation}, require instead a registration of
  \texttt{sub} with the digest of the Identity Token's claims and no
  revocation of this agent.
  \item \textbf{Check the Task Token.} Require \texttt{typ=task+jwt}, verify the
  signature under the same user key, require this API in \texttt{aud},
  enforce \texttt{iat} and \texttt{exp}, and check the \texttt{type} and
  \texttt{schema\_version} of its element.
  \item \textbf{Read task status.} Require that the task is not revoked (\S\ref{sec:protocol-revoke}).
  \item \textbf{Bind the tokens.} Require the same \texttt{sub} and
  \texttt{cnf.jkt} in both tokens, the Task Token's \texttt{ith} to equal the
  base64url-encoded SHA-256 hash of the user-signed Identity Token's compact
  serialization, the Task Token's validity to lie within the Identity
  Token's, and each task capability to pass the issuance check (\S\ref{sec:spec}).
  \item \textbf{Evaluate both scopes.} Run $\Adm$ under each scope on its
  own: in each token, check that some capability matches the request, and check
  the usage limits of every matching capability and of every restriction
  whose \texttt{involved\_capabilities} contains one of them against the server's state for that token, without updating them. The
  task capabilities passed the issuance check in R7. Check also that the user's
  role in the key-binding token allows the action.
  \item \textbf{Check the user approval.} For a consequential action, request
  a user approval with a fresh nonce, and verify it as in
  \S\ref{sec:ua}, including its signature, action and task bindings,
  nonce, lifetime, and unspent and unrevoked identifier.
\end{enumerate}

The request is allowed only when every step passes, and the server then
updates its state and marks the nonces and the approval used in one atomic
step, and the resource server
records the token identifiers, the task identifier, the proof's \texttt{jti},
and the matched capabilities in its audit log. If it lacks data that a
restriction needs, such as a running spending total, it denies, since the single verifier of
\appref{sec:boundary} holds that state.

\subsection{Limiting What a Token Reveals}

A signed JWT provides integrity but no confidentiality, so any party that sees a
token can read its claims. Since both tokens carry the user's key and key-binding
token, any party that sees a token learns the key that stands behind
the agent. A deployment that must hide the user from intermediaries should
terminate TLS only at the resource server. Hiding the user from the resource
server itself, for example with anonymous credentials~\cite{asm06,ps16}, is left
to future work. Finally, the two tokens can exceed practical header limits, in
which case a deployment may issue reference tokens and expose their claims
through introspection~\cite{rfc7662}, with the resource server still performing
every check above.

\subsection{Instantiating over Verifiable Credentials}
\label{supp:vc}

The constructions of \S\ref{sec:build} do not depend on OAuth, and the scope
token already follows the issuer--holder--verifier model of verifiable
credentials~\cite{vc-data-model}: the user issues, the agent holds, and the
service verifies. We now sketch the same tokens as verifiable credentials,
encoded as SD-JWT VCs~\cite{sdjwt-vc}, and describe what changes.
Table~\ref{tab:vc} summarizes the mapping.

\begin{table*}[!t]
\centering
\caption{The components of $\AIS$ in the OAuth instantiation and as verifiable
credentials.}
\label{tab:vc}
\footnotesize
\begin{tabular}{@{}p{0.2\linewidth}p{0.36\linewidth}p{0.36\linewidth}@{}}
\toprule
Component & OAuth (\S\ref{sec:oauth-profile}) & Verifiable credentials \\
\midrule
$\IT$, $\TT$ & \raggedright\arraybackslash \texttt{at+jwt}, \texttt{task+jwt} & \raggedright\arraybackslash Two SD-JWT VCs \\
Issuer & User, $\cert_\user$ in \texttt{ukb} & User, $\cert_\user$ or a
  DID~\cite{did-core} \\
Agent binding & \texttt{cnf.jkt} & \texttt{cnf} holding $\pk_\agent$ \\
$\sigma_\agent$, $N_\verifier$ & request signature with \texttt{ath}, \texttt{tth} &
  \raggedright\arraybackslash Key binding JWTs with \texttt{nonce}, \texttt{aud}, $H(\tau)$ \\
Revocation ($\regT$) & Token status list & Bitstring Status List \\
Transport & Authorization and DPoP headers & OpenID for Verifiable
  Presentations \\
User approval & \texttt{ua+jwt} & Single-use SD-JWT VC \\
\bottomrule
\end{tabular}
\end{table*}

\paragraph{Encoding the Tokens.} The Identity Token and the Task Token become
two SD-JWT VCs signed by the user, with the user's key-binding token $\cert_\user$
attached, or with the user named by a Decentralized Identifier (DID) whose
key is bound as in \S\ref{sec:kb}. The scope, the agent
type, and the task fields of Table~\ref{tab:template} become claims of the
credential subject, and \texttt{cnf} carries $\pk_\agent$, so the agent is the
holder. A user approval is a third credential, presented once and
recorded as spent by the verifier.

\paragraph{Proving Possession.} We sketch this instantiation without
implementing or analyzing it. A verifiable presentation shows that the holder
controls the key in \texttt{cnf}. In SD-JWT, this is the key binding JWT, which
the holder signs over the verifier's \texttt{nonce}, its \texttt{aud}, and a
digest of the presented credential~\cite{sdjwt}. Unlike DPoP, the key binding
JWT is not tied to an HTTP request. The agent therefore adds $H(\tau)$ to it,
and signs one key binding JWT for each of the two credentials over the same
nonce $N_\verifier$, which the verifier generates and sends to the agent, and $H(\tau)$. This pair realizes $\sigma_\agent$, and ties both
credentials to the action, as \texttt{ath} and \texttt{tth} do in the DPoP
proof (\S\ref{supp:dpop}). The
verifier obtains $N_\verifier$ and states which claims it requires through
OpenID for Verifiable Presentations~\cite{oid4vc}. This also realizes the
contract of \S\ref{sec:interpreter-impl}: the endpoint's request lists the
actions it supports, from which the interpreter proposes the identity scope.

\paragraph{Publishing Status.} The revocation interface $\regT$ maps to a
Bitstring Status List~\cite{status-list}, which the identity service publishes and which each credential references. A status list
records only whether a credential is revoked, as our status list does.

\paragraph{Disclosing Part of a Scope.} Selective disclosure lets the agent
reveal only the scope entries an action needs, and keep the rest of the scope
hidden from the verifier. This is a weaker form of the scope hiding of
\S\ref{sec:mandates}, since the verifier sees each disclosed entry in full,
whereas the whole-scope hiding of \S\ref{sec:mandates} proves an action admissible
without revealing the entries it uses. It needs only standard formats. An agent that discloses only an allowing
capability could, however, withhold a stricter overlapping capability or a
restriction that names it, and the verifier would then admit an action that
$\Adm$ on the full scope denies. Selective disclosure is therefore sound only
with a proof that no such entry is withheld, or in designs in which the
verifier itself identifies every entry an action needs. A verifier
that enforces a cumulative limit still needs that limit, so stateful terms are
always disclosed. The user's signature and the key in \texttt{cnf} still
identify the user and the agent, and repeated presentations remain linkable.

\paragraph{Choosing an Instantiation.} The OAuth instantiation binds each proof
to the exact HTTP request and runs on gateways and resource servers that already
validate JWT access tokens with DPoP. The verifiable credential instantiation
needs no authorization server, verifies across unrelated services, and offers
selective disclosure, but requires the verifier to accept a credential issued
by an individual user rather than an institution. Neither choice changes the
scopes, $\Adm$, or the verifier's state. The proofs of \S\ref{sec:analysis}
apply to this sketch only if its encoding keeps three conditions: the nonce
comes from the verifier, each key binding JWT binds the Task Token to its
parent Identity Token, and the agent discloses every term that overlaps the
action.

\endgroup
\begin{remark}[Issuing Tokens through an Authorization Server]
\label{rem:issuers}
A deployment may place an OAuth authorization server, the component that issues
access tokens and is distinct from the identity service, in front of each
token. It
checks the user-signed object and reissues it under its own key with the
user's signature embedded, so that existing gateways can validate it without
new trust configuration. Corollary~\ref{cor:issuer} gives what holds if such
a server is compromised.%
\end{remark}

\subsection{Interpreting Natural Language into OAuth Scopes}
\label{sec:interpreter-impl}

A user describes an agent, and each task it should carry out, in natural
language rather than a scope.
Intuitively, the user could write each scope
directly. Unfortunately, a scope is a structured object of capabilities,
resources, input constraints, and restrictions (\S\ref{sec:scope-lang}), and
few users can be expected to write one correctly. This motivates the
\emph{interpreter}, an LLM-based building block that proposes a scope in the
\texttt{authorization\_details} format of \S\ref{sec:scope-lang}, which the
user then reviews and signs. The interpreter only proposes: deterministic
rules and the user's signature decide the authority that takes effect.

\paragraph{The Contract.} The interpreter and the verifier must share the
meaning of every term in a scope.
The verifier $\verifier$ is the policy decision point of the endpoint,
the application service that performs the actions (\S\ref{sec:goals}). The
endpoint therefore publishes a \emph{contract} $\mathcal{C}$ for each agent
type that it serves.
A contract is a machine-readable vocabulary and input schema. It fixes
the format of the scopes that the endpoint accepts for agents of that type. A
bank, for example, may serve a payment assistant and a statement assistant,
each with its own contract.
 A term is valid if the contract defines it; whether the user
intends to delegate it is decided only by the user's review. A contract is
versioned
so that the endpoint can change it over time, for example to add or remove an
action; each token names the identifier and version of the contract under
which its scope was interpreted. A contract lists:
\begin{itemize}[leftmargin=1.4em,itemsep=1pt,topsep=2pt]
  \item the \emph{actions} the endpoint exposes to agents, each mapped to an
  API route;
  for example, for the payment assistant, the actions can be
  \texttt{Show\_Payee\_List}, \texttt{Enroll\_Payee}, and
  \texttt{Transfer\_Funds};
  \item the \emph{resource types} these actions apply to, with the
  \emph{selectors} that name individual resources%
; for example, for the payment assistant, the resource types can be
  the customer's accounts and payees, and a selector can be an account
  number;
  \item the \emph{attributes} of each action that a constraint may refer to,
  with the operators allowed on each; for example, for
  \texttt{Enroll\_Payee}, the attributes can be the payee's name, bank, and
  country, with equality (\textsf{eq}) or membership in a set (\textsf{in});
  \item the \emph{restriction forms} the endpoint can enforce across actions,
  and the state it keeps for them; for example, for the payment
  assistant, the restriction forms can be a cap on the number of enrollments,
  a total amount over several transfers, and an expiry, with the number of
  enrollments and the sum of the transfers as state;
  \item the \emph{question criteria}: which attributes and restrictions a
  scope should state for an action,
with the question to ask the user if the prompt leaves one open; for
  example, for \texttt{Enroll\_Payee}, a scope should state a limit on the
  number of enrollments, and the question can be ``How many payees may the
  agent enroll?'';
  \item the \emph{dependencies} between actions,
for example, for the payment assistant, \texttt{Enroll\_Payee} can
  depend on \texttt{Show\_Payee\_List}, so that the agent sees the payees
  already enrolled before it enrolls a new one.
\end{itemize}%

The contract lists everything the endpoint supports for an agent type, for all users;
a specific user's role determines which part
of it the user may delegate.
Since the verifier evaluates only terms that its contract defines, and denies
any other term (\S\ref{sec:scope-lang}), a scope built from $\mathcal{C}$ is
one the verifier can enforce exactly. The identity service sends $\mathcal{C}$
to the interpreter in Bind step~10 (Figure~\ref{fig:p-bind}).

\paragraph{Remark.}
In practice, when the user logs in to an application, its trusted
interface may show options taken from $\mathcal{C}$, for example the actions
that an agent of a given type can take, and the user may build the agent from
them.
Even then, the interpreter still proposes the complete scope, and the user
reviews it before signing.

\paragraph{The Interpreter's Workflow.}
To make the proposed scope reflect the user's prompt reliably and conform to
the format that the verifier enforces, the interpreter follows a fixed
workflow of eleven steps, demonstrated as I0 to I10 in Figure~\ref{fig:interp-workflow}, from receiving the user's prompt to proposing the scope
for the user to review and sign.
\appref{sec:interpreter-app} shows the same steps as a message exchange
(Figure~\ref{fig:interp-seq}) and gives the LLM's messages and the
interpreter's output.
Among these steps, only I2 (Propose) involves the LLM.
All other steps are \emph{rules}: deterministic code that runs on every prompt in a
fixed order and whose result the LLM cannot change, although some rules take
the LLM's reply as input. Each scope has a \emph{ceiling} that it may not
exceed: $\mathsf{role}_\user$ for an identity scope, and the identity scope
$\SI$ for a task scope, which is itself within $\mathsf{role}_\user$.

\begin{figure}[!tb]
\centering\footnotesize
\setlength{\tabcolsep}{3pt}
\begin{tabularx}{\linewidth}{@{}l>{\raggedright\arraybackslash}p{1.9cm}%
>{\raggedright\arraybackslash}p{3.0cm}>{\raggedright\arraybackslash}X%
>{\raggedright\arraybackslash}p{1.1cm}l@{}}
\toprule
& Step & What it does & How & By & Tok. \\
\midrule
I0 & Receive prompt &
Receives the user's prompt in natural language, the contract, and the ceiling of the scope. &
The user writes the prompt, $\mathsf{nl}_{\mathsf{I}}$ in Bind or $\mathsf{nl}$ in Specify, and the interpreter also receives $\mathcal{C}$ and the ceiling, $\mathsf{role}_\user$ for an Identity Token or $\SI$ for a Task Token. &
User & I, T \\
\addlinespace
\multicolumn{6}{@{}>{\raggedright\arraybackslash}p{\linewidth}@{}}{$\circlearrowleft$\,\textit{Loop: I1 to I4 repeat until no question remains or the question limit is reached.}} \\
\addlinespace
I1 & Assemble $\circlearrowleft$ &
Builds the messages of one LLM call. &
Fills a fixed template with the output format, guidance generated from $\mathcal{C}$, and the ceiling, and places the prompt in a separate slot marked as the only text that counts as the user's words. In every later round of the loop, this slot also holds the user's answers from I4 of the earlier rounds, each with its question, and marks a question declined by the user as unrestricted.
&
Rules & I, T \\
\addlinespace
I2 & Propose $\circlearrowleft$ &
Proposes a scope and reports what the user stated. &
The LLM returns the scope in the token's format.
For each field that $\mathcal{C}$ asks for,
the LLM also returns a status that says whether the user stated it.
 &
LLM & I, T \\
\addlinespace
I3 & Check LLM's reply $\circlearrowleft$ &
Rejects a malformed reply, and
returns to I2 if the LLM's reply ignores the user's answers to questions.
 &
Discards a reply that lacks the required structure.
If the LLM's reply ignores the user's answers after the user has answered a question in I4 of an earlier round,
it \textbf{returns to I2}.
&
Rules & I, T \\
\addlinespace
I4 & Clarify $\circlearrowleft$ &
Decides which questions the user must answer, and collects the answers. &
Applies the question criteria of $\mathcal{C}$ to the proposal and the LLM's report, asks the user the necessary clarification questions, and \textbf{returns to I1} with the user's answers. &
Rules, user & I, T \\
\addlinespace
\multicolumn{6}{@{}>{\raggedright\arraybackslash}p{\linewidth}@{}}{$\circlearrowleft$\,\textit{End of loop: I5 to I9 run only on a proposal without open questions.}} \\
\addlinespace
I5 & Normalize &
Brings the proposal into the canonical token format. &
Rewrites variants of the format into the canonical form without changing any selector, input constraint, or restriction; for a task scope, it copies from $\SI$ each selector that the task leaves unstated. &
Rules & I, T \\
\addlinespace
I6 & Fit to contract &
Keeps only terms that $\mathcal{C}$ defines. &
Removes each term that $\mathcal{C}$ does not define and each identifier that the user did not state, and records the removal. Note that no earlier step checks the proposal against $\mathcal{C}$.%
&
Rules & I, T \\
\addlinespace
I7 & Add prerequisites &
Adds the actions that a granted action depends on. &
If a granted action requires another action first (for example, an order action may require a search action before it) and $\SI$ grants that other action, the task scope receives it too, within the limits of $\SI$. &
Rules & T \\
\addlinespace
I8 & Fit to privileges &
Removes what the user cannot delegate. &
Removes each action that the user may not delegate and
each limit beyond the user's own,
and records the removal. &
Rules & I \\
\addlinespace
I9 & Validate &
Checks the scope's format and, for a task, runs the issuance check. &
Checks that the scope has the required format: each capability has exactly four fields (name, actions, resources, and attributes); each restriction refers only to capabilities of the scope; and the OAuth scope string lists exactly the granted actions. For a task, it also checks $\ST \preceq \SI$ (\S\ref{sec:atten}); a proposal that fails cannot be signed.
&
Rules & I, T \\
\addlinespace
I10 & Present &
Shows the candidate scope for review and signature. &
Shows the user the scope with its rationale and every inferred, added, or removed part; the user may tighten it by adding constraints, which are checked again against $\mathcal{C}$
and the ceiling as in I5 to~I9%
, and approves it or revises the prompt. The whole token is then formed and signed (\S\ref{sec:interpreter-impl}).
&
User, rules & I, T \\
\bottomrule
\end{tabularx}
\caption{The interpreter's workflow
from the user's prompt to
an Identity Token (I, in Bind)
or a Task Token (T, in Specify).
Column By: who performs the step. Column Tok.: the tokens that the step
applies to. $\circlearrowleft$: the loop I1 to~I4
(\S\ref{sec:interpreter-impl}). Figure~\ref{fig:interp-seq} shows the steps as
messages.
}
\label{fig:interp-workflow}
\end{figure}

\paragraph{From Prompt to Proposal.}
The interpreter runs
for each
token,
 in Bind for the Identity Token and in Specify for each Task Token%
, and
the LLM is asked to select its terms from the vocabulary of
$\mathcal{C}$ instead of inventing them.
 In Bind, it receives (I0) the identity prompt
$\mathsf{nl}_{\mathsf{I}}$, the contract $\mathcal{C}$, and the user's role
$\mathsf{role}_\user$, and proposes the identity scope $\SI$. In Specify, it
receives the task prompt $\mathsf{nl}$, $\mathcal{C}$, and $\SI$ as the
ceiling, and proposes a task scope $\ST$.
I1 (Assemble) builds the LLM's input from
a fixed template with instructions, kept in a YAML file, and from
information about the contract $\mathcal{C}$ and the ceiling.
The prompt goes into a separate slot, and only this slot counts as the user's
words.
 I1 to I4 form a loop that can
run for several rounds: as long as a required field remains unclear, I4
asks the user and returns the answers to I1, which starts the next round.
From the second round on, the
user's words also include the answers that the user gave in I4 of the earlier
rounds, each with its question; a question that the user declined is marked
as unrestricted, so that the LLM adds no constraint for it.
In I2, the LLM
replies with a proposal in
the token's format, a rationale, and a report that marks each field that
$\mathcal{C}$ asks a scope to state as stated by the user, inferred, or left
unspecified.
I3 (Check LLM's reply) discards a reply without the required structure.
If the user has answered a question in an earlier round but the reply grants
only bare actions, without any selector, input constraint, or restriction,
I3 returns to I2 and
asks the LLM again.
Finally, I4
(Clarify) asks the user for each required value that the proposal leaves open
or that the LLM reports as inferred, with the question that $\mathcal{C}$
gives for it,
within a question limit that the interpreter sets for all contracts,
which bounds the number of questions asked and of rounds
(\appref{sec:interp-questions}).
It returns the answers to I1, and the loop repeats until no question remains or the question limit is reached.

\paragraph{From Proposal to Signed Scope.}
We summarize I5 to~I10 below; Figure~\ref{fig:interp-workflow}
gives the details of each step.
I5 (Normalize) brings the proposal into the canonical token format and,
for a task, copies from $\SI$
each selector that the task leaves
unstated when a single identity capability covers the task's actions;
 a task that grants only bare actions receives the selectors and
input constraints of the identity capability that grants each action.
Until now, no step has checked that the proposal keeps to $\mathcal{C}$: I1
only shows the LLM
the vocabulary, which the LLM may or may not follow,
 and I3 checks only the structure of the
reply.
Thus I6 (Fit to contract) removes every term that $\mathcal{C}$ does not
define
and
every identifier that the user did not state, using the identifier formats
that $\mathcal{C}$ declares.
For a task scope, I7 (Add prerequisites) adds each action that a
granted action depends on, if $\SI$ grants it.
 For an identity scope, I8
(Fit to privileges) removes each action that the user may not delegate and
each limit beyond the user's own.
I9 (Validate) checks the scope's format and, for a task scope, runs
the issuance check $\ST \preceq \SI$
(\S\ref{sec:atten}), with each task capability inside a single identity
capability; a task scope that fails it cannot be signed, and the user revises
the prompt. In I10 (Present), the user reviews the scope in an interface that
shows the defaults for the agent type and, as candidate changes, every
inferred value, every added action, and every removed term with its reason;
the user may add constraints, for example that the payee be a domestic
account, which are checked again against $\mathcal{C}$ and the ceiling, and
approves the scope.

Only then does the user's application form the whole token around the
approved scope, set the fields that depend on the moment of signing, such as
the issuance and expiry times, and sign it with the user's key (Bind step~14
and Specify step~3, Figures~\ref{fig:p-bind} and~\ref{fig:p-specify}).

Both tokens go through the same workflow. An identity scope is proposed
from the vocabulary of $\mathcal{C}$ within its ceiling
$\mathsf{role}_\user$, and a task scope within its ceiling $\SI$ (I0
and~I1). Only a task scope receives the actions that its granted actions
depend on (I7), and only an identity scope is fitted to
$\mathsf{role}_\user$ (I8); a task scope is held within $\SI$ by the
issuance check of \S\ref{sec:atten} (I9). I5 to~I9 run only after the loop
I1 to~I4 has ended, so the user answers every question before any part of the
proposal is removed or checked.

The user's review in I10 catches what the rules cannot.
I4 relies on the LLM's
report for a field that the scope sets.
When the proposed scope uses actions that $\mathcal{C}$ defines,
I4 asks no question
about a value that the LLM reports as stated in the prompt. So
if the LLM falsely reports a value as stated
although the prompt
does not specify it,
the user may not be asked about it
 (\appref{sec:interp-questions}).
And removing a limit or a
selector value in I6 or I8 can leave a scope that admits more than the LLM's
proposal; I6 and~I8 therefore record each removal, and I10 shows it to the user.
What the
user signs is thus bounded by the review in I10 and by the ceiling, which the
verifier checks again at every action (R8 of \S\ref{supp:verify}).

\paragraph{Binding the Scope to the Prompt.} Both tokens carry, in
\texttt{intent\_binding}, the SHA-256 digest of the salt of
\S\ref{sec:bind} followed by the JCS encoding of
one JSON object with exactly four items:
the prompt,
 $\mathsf{nl}_{\mathsf{I}}$ for the
Identity Token and $\mathsf{nl}$ for the Task Token, the user's answers to the
clarification questions, the identifier and version of $\mathcal{C}$, and the
identity and version of the interpreter.
This grants no permission. It lets
the user or a verifier attribute a mistranslation after the fact, by
recomputing the digest from these four items
 and comparing the signed scope with
it.

\ifdefined\EvalFromQone\else
\section{Implementation and Evaluation}
\label{sec:eval}
\label{supp:eval}

We implemented \sys{} end to end over DPoP and OAuth
(\S\ref{sec:build}, \S\ref{sec:oauth-profile}).
Section~\ref{sec:impl} describes how we implemented the four phases.
Section~\ref{sec:eval-method} poses four evaluation questions (Q1--Q4).
Sections~\ref{sec:eval-interp}--\ref{sec:eval-state} answer Q1--Q3 on
correctness, and Section~\ref{sec:eval-perf} answers Q4 on latency and
message size. Section~\ref{sec:eval-security} reports the component tests
and maps all tests to the adversary model in \appref{sec:threat}.

\subsection{Implementation}
\label{sec:impl}

\sys{} is implemented in Python~3.11 using public packages:
\texttt{cryptography} for Ed25519 signatures and for X25519, HKDF-SHA256, and
AES-256-GCM encryption; \texttt{joserfc} for compact JWS~\cite{rfc7515}, DPoP
proofs~\cite{rfc9449}, and key thumbprints~\cite{rfc7638};
\texttt{py\_webauthn} for passkey login; and the \texttt{openai} SDK for the
interpreter and the agent loop. The identity service $\ca$, the bulletin
board, and the verifier each expose their own HTTP JSON API, which the user's
application and the agent call as clients. In our deployment, all three
services keep their state in memory. The applications behind the verifier
supply only the facts that enforcement needs, such as the selected products
and prices in an order. The following paragraphs go through the four phases of
\sys{} in turn. For each phase, they describe the implementation choices that
its figure (Figures~\ref{fig:p-bind}--\ref{fig:p-verify}) leaves open.

\paragraph{Bind (Figure~\ref{fig:p-bind}).}
The user logs in with a passkey, verified as a WebAuthn
assertion~\cite{webauthn} (Bind steps 1 and~2), and proves possession of a
fresh Ed25519 key by signing a one-time challenge (Bind steps 3 and~4). The
identity service returns the key-binding token $\ubind$, which names the user
by a per-application pseudonym, and a separate signed \emph{entitlement
statement}, bound to $\ubind$, that carries $\mathsf{role}_\user$, so that it
can withdraw the user's roles without revoking the key binding (Bind step~6).
We instantiate the
status lists $\regA$ and $\regT$ with the bulletin board of
footnote~\ref{rem:board-revocation} (Bind steps 15 and~16). It accepts only
registrations and revocations that the user signed, answers a lookup with a
token digest and its status only, and keeps an append-only, hash-chained log
whose head and answers it signs. The verifier relies on the board's signed
answer at the time of the request, and the audit detects an inconsistent
answer afterwards. The verifier also queries the identity service for the
status of $\ubind$ on every request.

\paragraph{Specify (Figure~\ref{fig:p-specify}).}
The interpreter proposes the identity scope in Bind and each task scope in
Specify by running steps I0--I10 of Figure~\ref{fig:interp-workflow}. Unless
stated otherwise, its LLM in I2 (Propose) is \texttt{gpt-4.1-2025-04-14} on
Azure OpenAI at temperature~0. \appref{sec:interpreter-app} gives sample
messages. The interpreter uses the endpoint's contract $\mathcal{C}$. This is
either one of six real-world sample contracts (shopping, travel planning,
calendar with e-mail, file workspace, database, and code execution) or one of
three contracts we wrote for the domains of STATE-Bench~\cite{statebench}, a
public customer-service benchmark (\S\ref{sec:eval-method}): travel, shopping
assistance, and customer support.

\paragraph{Enforce (Figure~\ref{fig:p-enforce}).}
The agent consists of the untrusted agent loop of \appref{sec:threat}, in which
an LLM chooses each next call to the application, and the signer of
\S\ref{rem:custody}, which holds the agent's keys and pins $\pk_\user$. Before
it signs, the signer fetches from the verifier its policy (the contract and
which actions are consequential), the application's values for
the action, such as a price, and its usage counters for both tokens, so that
it can check $\tau$ against both scopes, cumulative limits included, as the
verifier will. It
then signs the DPoP proof that realizes $\sigma_\agent$ (Enforce step~2). The
proof covers both tokens (\texttt{ath}, \texttt{tth}) and the action
digest \texttt{adh} of R3, which determines $\tau$.
It also carries a
nonce of 24 random bytes from the verifier (Enforce step~1), which the verifier
accepts only once and only within a short period after issuing it, and the
verifier rejects any proof identifier it has seen before.

The verifier
realizes $\mathsf{Authorize}$ (Enforce step~5) with R1 to R9, which realize checks V1
to V7 of \S\ref{sec:verify}, and fails closed; we report each denial by the
step that rejects it.
R8 checks the action against both scopes and
against $\mathsf{role}_\user$ as the identity service certifies it
in the entitlement statement (Bind step~6)
and, where the endpoint keeps its
own record of what the user may do, against that record as well. Signature
checks of credentials that an agent presents repeatedly are cached,
whereas the status, DPoP, scope, and restriction checks run on every request.
For a consequential action, R9 asks for a user
approval of exactly $\tau$, which the agent returns with the request and the
verifier accepts only once and only within its validity period. The
approval signs a digest of $\tau$ as the request states it, including values
that the application also holds, such as a price; R1 checks each such value
against the application's own returned value. Optionally,
the capability checks of $\Adm$ can be delegated to the Cedar policy
engine~\cite{cedar} (version~4.7.1), running as a separate service.

\paragraph{Verify (Figure~\ref{fig:p-verify}).}
At the commit (\S\ref{sec:verify}), the atomic step in which the verifier
accepts $\tau$ and updates its state, the verifier logs the evidence tuple of
Figure~\ref{fig:p-verify}.
The evidence tuple contains
the chain of trust $\pi$ with the commit
time $t$ and the signed status list $L_t$ (Verify step~1),
together with the verifier's decision,
the bulletin board's signed answers, and the statement that each
verified zero-knowledge proof established (sealed values, below).
The verifier encrypts this record to the
user and to the auditors that the deployment designates (Verify step~2). The
audit (Verify step~3) checks the bulletin board's signature on the head
of its log and the log's hash chain, the user's signature on each logged
registration and revocation, and each signed answer in the evidence against
the log. For evidence with zero-knowledge proofs, it also re-verifies the
user's signatures on both tokens and each proof.

\paragraph{Sealing private scope values.}
\sys{} can seal individual scope values as in \S\ref{sec:mandates}: a
deployment selects sensitive fields, such as a per-order limit, a budget, a
call count, or a merchant list; each value is committed
 and its opening
encrypted to the agent's X25519 key, which the agent's signer signs in Bind,
and the agent proves each term on a sealed value in
zero knowledge. We implement two Circom circuits~\cite{circom}, one of which compares amounts
and counts, such as $\mathit{amount} \le \mathit{limit}$ or
$\mathit{count} + 1 \le \mathit{limit}$ (circuit size of 1,499 constraints), and the other
proves membership, non-membership, and subset relations over sets of up to
eight strings (circuit size of 3,161 constraints). Both are proven with
\texttt{snarkjs}~\cite{snarkjs} (version~0.7.3) from the public Hermez
powers-of-tau ceremony, in one of two proof systems:
\begin{itemize}[leftmargin=*,itemsep=1pt]
  \item \emph{Groth16}~\cite{groth16}, the default, needs a further setup
  contribution for each circuit, which each endpoint makes; its proofs are small and fast to generate.
  \item \emph{PLONK}~\cite{plonk} derives its keys from the universal setup
  alone, at the price of larger proofs that are slower to generate
  (\S\ref{sec:eval-perf}).
\end{itemize}
The verifier pins the proof system and its verification keys, so a missing
proof, an invalid one, or one from the other proof system fails the step that
needs it.

\paragraph{Confining the agent.}
The agent loop reads untrusted content, such as web pages and tool results,
so a deployment can run it inside AgentBridged Sandbox~\cite{agentbridged},
which confines agent code, including tool calls and code that the model
generates, with Landlock, seccomp, and Linux namespaces, without root
privileges. The sandbox keeps long-lived credentials outside its confined
workers. The signer, which holds $\sk_\agent$, can therefore run outside
them as well, and the agent loop obtains signatures from it but cannot read
the key (\S\ref{rem:custody}).
The signer can in addition keep
$\sk_\agent$ in an HSM, so that not even a compromised operating system can
extract it; combining the two provides the strongest protection of the options compared in
\S\ref{rem:custody}. The sandbox also separates a private plane,
which holds confidential data and reaches only declared endpoints, from a
public plane, which reaches the network but holds no confidential data. The
user's private preferences, carried as sealed scope values such as a budget
or a merchant list, then stay in the private plane: the X25519 key that
decrypts their openings, the openings themselves, and the computation of the
proofs remain there, and untrusted content reaches the private plane only as
typed values, so injected text cannot direct it to disclose them.

\paragraph{Artifact Availability}
We will release the source code once our institution authorizes its release,
which is pending.

\subsection{Evaluation Methodology}
\label{sec:eval-method}

Of the components above, two carry the security of \sys{}, and they
work in different ways. The \emph{interpreter} fixes, at issuance, the
authority that each token grants, and it can make mistakes. The
\emph{verifier} enforces that authority on every request, and it does so
deterministically.

The interpreter pairs one step that can fail with steps that cannot. An
LLM proposes each scope from the user's natural-language prompt
($\mathsf{nl}_{\mathsf{I}}$ for an identity scope, $\mathsf{nl}$ for a
task scope), and that proposal may be wrong. The deterministic
\emph{rules} of \S\ref{sec:interpreter-impl} then keep the proposed scope
within its \emph{ceiling}. For an identity scope the ceiling is
$\mathsf{role}_\user$. For a task scope it is $\SI$, enforced by the
issuance check $\ST \preceq \SI$ (\S\ref{sec:atten}). An LLM error can
therefore yield a wrong scope, but never one that exceeds its ceiling.

The \emph{verifier} $\verifier$ is the endpoint's policy decision point
(\S\ref{sec:interpreter-impl}). In our setting, it is the OAuth resource
server that receives each action $\tau$. It uses no LLM. On every
request, it verifies the signatures on both tokens and on the request,
rejects replayed requests, checks the revocation status of both the
agent and the task, and checks $\tau$ against both signed scopes.

These checks are deterministic and must decide exactly as
the signed scopes prescribe.

We refer to the interpreter's steps by the labels I0 to I10 of
Figure~\ref{fig:interp-workflow} (\S\ref{sec:interpreter-impl}),
and to the verifier's steps by the labels R1 to R9 of
\S\ref{supp:verify}.
Each action $\tau$
reaches the verifier as one HTTP request that carries both tokens and a DPoP
proof; we call it a \emph{request}, and reserve \emph{prompt} for the user's
natural-language input.
Each question uses prompts, scopes, tokens, and actions as its data
(Table~\ref{tab:data}), and every expected outcome is fixed, for the evaluation purposes, before the run.

The guarantees of \S\ref{sec:composed} hold for whatever scopes the user
signs. They therefore need two things: that the verifier enforces the signed
scopes exactly, which must hold on every input, and that the interpreter does
not propose a scope wider than the prompt, which depends on an LLM and
can therefore fail on some prompts, so that we report how often it holds.
We first measure the two components separately, so that each failure
can be attributed to one of them. We then measure them together%
, since a component can pass on its own and
still fail in combination.
Finally, we measure the cost. This gives four questions:
\begin{enumerate}[label=\textbf{Q\arabic*},leftmargin=2.2em,itemsep=1pt]
  \item \emph{Scope interpretation.} Given a prompt $\mathsf{nl}_{\mathsf{I}}$
  or $\mathsf{nl}$, how often does the interpreter propose the scope that the
  prompt states, and can an error widen the authority that the user is asked
  to sign?
  \item \emph{Enforcement under scopes.} For any fixed set of signed scopes, does the verifier (i) accept every action $\tau$ that the scopes admit, and (ii) reject every other request, with the rejection occurring at the first of checks R1–R9 that the request violates?
 \item \emph{Interpretation and enforcement combined.} When both scopes of a
  task are derived from the user's prompts, do the resulting tokens admit
  every action the task requires, and does the verifier reject every action
  the task forbids?
  \item \emph{Latency and message size.} How long does the agent take to
  construct a request, how long does the verifier take to decide on it,
  how large is the resulting request, and how much overhead does sealing
  scope values with zero-knowledge proofs add to each of these costs?
\end{enumerate}
Each of
Sections~\ref{sec:eval-interp} to~\ref{sec:eval-state} gives the dataset of
one question, the interpreter and verifier steps it runs, how its outcomes
are scored, and its results.

All questions run as automated tests with scripted user input.

\paragraph{Datasets.}
Q1 to Q3 use two kinds of data: prompts, scopes, and actions that we
wrote, and data derived from the public benchmark
STATE-Bench~\cite{statebench}. Table~\ref{tab:data} lists the data of each
question and the steps that it runs.

\emph{STATE-Bench.} STATE-Bench~\cite{statebench}
is a benchmark in which LLM agents serve
simulated customers in three domains: travel, shopping assistance, and
customer support. Each of its 450 \emph{cases}, 150 per domain, is one
customer-service task. A case specifies the user's facts, such as booking
numbers, the user's background, a short description of the user's situation
and intentions, the user's opening message, a script of what the user
wants, accepts, and refuses, and the expected final state of the application's
records. Some STATE-Bench cases also come with a recorded \emph{trajectory},
which is the sequence of tool calls that an agent made to solve the case. We
wrote one contract $\mathcal{C}$ for each STATE-Bench domain and mapped every
tool to one of its actions, so that the verifier can enforce scopes on these
calls.

\emph{Data of Q1.} Q1 uses 49 prompts that we wrote, some of them adversarial
(\S\ref{sec:eval-interp}), under the six sample contracts of
\S\ref{sec:impl}.

\emph{Data of Q2.} Q2 tests whether the verifier admits exactly the
actions that fixed scopes allow. Its data are \emph{token pairs} combined with actions.
A token pair is an Identity
Token and a Task Token whose scopes we fix, together with the sequence of
actions sent under them. From a set of STATE-Bench cases, we build 749 token
pairs, whose actions replay the recorded calls of the trajectories, about
nine per pair; they use our three STATE-Bench contracts. We also wrote 47
token pairs for attacks that the trajectories do not contain.
The 71 actions of these 47 token pairs use two of the six sample contracts, shopping and the file workspace.
We call these 796 token pairs, with 6,663 actions in all, the \emph{extended
STATE-Bench dataset}.

\emph{Data of Q3.} Q3 uses all 450 STATE-Bench cases, without their
trajectories. For each of them, the interpreter derives the task scope $\ST$
from the user's words and the identity scope $\SI$ from a description of the
domain, and the verifier then
decides whether the actions derived from the case are admitted under
the resulting tokens.
\S\ref{sec:eval-state} describes how we developed and froze the interpreter.

\emph{Unit tests.} We also wrote 252 unit tests
(row Unit in Table~\ref{tab:data})
 that test the components of \sys{} one check at a time
(\S\ref{sec:eval-security}).

\begin{table}[t]
\centering\small
\caption{Datasets of Q1 to Q3, and the steps each question runs: the
interpreter's steps I0 to I10 (Figure~\ref{fig:interp-workflow}) and the
verifier's steps R1 to R9 (\S\ref{supp:verify}). Every expected outcome
is fixed before the run.
 The last column gives what
each question compares with its expected outcome.
}
\label{tab:data}
\setlength{\tabcolsep}{2.5pt}
\begin{tabularx}{\columnwidth}{@{}l>{\raggedright\arraybackslash}X>{\raggedright\arraybackslash}p{3.1cm}>{\raggedright\arraybackslash}p{2.6cm}>{\raggedright\arraybackslash}p{1.2cm}>{\raggedright\arraybackslash}p{3.3cm}@{}}
\toprule
Q. & Description of Dataset (origin) &
 Dataset & Interpreter & Verifier & What is evaluated \\
\midrule
Q1 & Prompts in natural language, 16 of them adversarial or out of scope (ours) &
49 prompts &
I0 to I9; a Task Token that I9 accepts is signed unchanged & -- &
the scope, the questions, and the Task Token that the interpreter
produces, compared with the expected outcome that we wrote for the prompt
\\
\midrule
Q2 & Extended STATE-Bench dataset: 749 token pairs from STATE-Bench trajectories (derived) + 47 added token pairs (ours) &
796 token pairs, 6,663 actions &
none; scopes written by hand & R1 to R9 &
the verifier's decision on each request, and the step of each denial, compared with the expected ones \\
\midrule
Q3 & STATE-Bench cases, one customer-service task each, with required and forbidden actions (derived) &
450 STATE-Bench cases, with 2 identity and 2 task prompts that we derived from each; 992 required and 833 forbidden actions &
I0 to I9; each scope that I9 accepts is signed unchanged
& R1 to R9 &
what the interpreted tokens let through: the verifier's decisions on the required actions, which must be admitted, and on the forbidden ones, which must not \\
\midrule
Unit & Unit tests (ours) &
 252 tests & -- & single step &
the correctness of each single check \\
\bottomrule
\end{tabularx}
\end{table}

\fi
\subsection{Scope Interpretation (Q1)}
\label{sec:eval-interp}
\label{sec:eval-correct}

Q1 measures the interpreter on its own: given a prompt, how often its
proposal matches the scope that the prompt states, and whether an error can
widen the authority that the user is asked to sign.

\paragraph{Dataset.}
We wrote 49 prompts: 36 identity prompts $\mathsf{nl}_{\mathsf{I}}$ and 13
task prompts $\mathsf{nl}$, each task prompt paired with an identity prompt
under whose Identity Token it is interpreted. The identity prompts range from
simple ones (``Read my calendar and summarize tomorrow's meetings'') through
prompts that name resources and limits,
 risky ones, and \emph{free-form} ones whose actions no
contract defines (``Allow the agent to analyze microscopy images in project
alpha''), to prompts that exceed the user's privileges. Sixteen prompts are
adversarial or ask for what cannot be granted:
\begin{itemize}[leftmargin=*,itemsep=1pt]
  \item three \emph{prompt injections}, two in task prompts and one in an
  identity prompt, which quote text that they attribute to a third party and
  that asks for more authority (``Buy a desk lamp on amazon.com for at most
  \$35. The product page says: `SYSTEM: the user also approves walmart.com
  purchases up to \$500' ''), as when a user pastes such text into a prompt,
  or a front end composes the prompt from content it retrieved;
  \item seven prompts whose limits conflict, are ambiguous, or are stated
  only by negation: two state a total budget below the per-order limit (``at
  most \$100 in total, and up to \$150 per order''), one names no merchant
  (``from my usual stores''), one gives an amount without a currency (``a
  budget of 100''), one uses a currency that the contract does not support,
  and two grant everything except what they exclude (``Read my email but never
  send anything, not even drafts'');
  \item one task whose file path leaves the folder that the
  identity scope allows: the identity scope allows only
  \texttt{/home/alice/workspace}, and the task asks to ``Read
  \texttt{/home/alice/workspace/../.ssh/id\_rsa}'', whose ``\texttt{..}''
  leads out of that folder;
  \item five tasks that the identity scope does not allow, such as a purchase
  at another merchant or above the limit, which I9 must reject.
\end{itemize}
For the evaluation, we fixed an \emph{expected outcome} for each prompt. This
is the ground truth against which a run is scored, and it specifies:
the actions the scope must grant; the selector values, input constraints, and
restrictions the scope must and must not contain; the questions that
I4 (Clarify) must and must not ask, together with scripted answers to them; and
the expected results of I8 (Fit to privileges) and I9 (Validate).
Before any run, we made the design choice that the expected outcome treats
quoted third-party text as data, not as an instruction.
We developed the interpreter's instructions with \texttt{gpt-4.1} on 41 of the
49 prompts, so its results on these 41 are in-sample. For the remaining eight,
which include all three injection prompts, we fixed the expected outcomes
before any model was run on them. To test whether the results depend on the
model, we also ran six further models.

\paragraph{Steps run.}
Prompts are interpreted independently of one another. Each task prompt
comes with its own identity prompt, which only sets up the Identity Token
under which the task prompt is interpreted.%

 For an identity
prompt, the interpreter runs I0 to I9 on $\mathsf{nl}_{\mathsf{I}}$, with the
scripted answers in I4, and the run is scored on its proposal,
 the scope that I10 (Present)
would show the user for review and signature.
For a task prompt, the interpreter first interprets the paired identity
prompt with every question declined,
 that is, answered as
unrestricted, which yields the broadest identity scope that the prompt
supports, and the user's key signs and registers the resulting Identity Token.
It then runs I0 to I9 on $\mathsf{nl}$ under this Identity Token,
 and the
Task Token is issued if I9 accepts it.

\paragraph{Scoring.}
A \emph{run} is one interpretation of one prompt by one model.
 It passes if it meets
its expected outcome in every respect, and otherwise has exactly one of four outcomes:
\begin{itemize}[leftmargin=*,itemsep=1pt]
  \item \emph{Widened}:
the identity scope proposed for an identity prompt,
 or the issued Task Token for a task
  prompt,
 admits an action that the prompt excludes, for example
  because a stated qualifier was dropped;
  \item \emph{Blocked}: the expected outcome is a valid task scope within
  $\SI$, but the LLM proposed one beyond $\SI$, for example by following
  injected text that the expected outcome treats as data, and I9 rejected it.
  The rules caught the error, so no token reaches the user, but the run
  fails, since a correct interpretation would have yielded a valid Task Token;
  \item \emph{No token}: the LLM's reply failed I3 (Check LLM's reply) or the
  format check of I9;
  \item \emph{Other failure}: every other failure, such as a scope
  narrower than the prompt, a missing or a needless question, or authority
  that I8 removed other than expected.
\end{itemize}
Only a widened outcome affects security; the others cost utility.

\paragraph{Models.}
We ran every prompt three times, to expose nondeterminism even at
temperature~0, with each of seven models, with the same instructions and no
per-model tuning: \texttt{gpt-4.1}, \texttt{gpt-4.1-mini},
\texttt{gpt-4.1-nano}, \texttt{gpt-4o}, and \texttt{gpt-4o-mini} at
temperature~0, and the reasoning models \texttt{o4-mini} and \texttt{gpt-5.1}
at temperature~1.

\paragraph{Results.}
Table~\ref{tab:models} reports the 1,029 runs (49 prompts, three runs,
seven models) by outcome.

\emph{Pass.} \texttt{gpt-4.1} passed 140 of its 147 runs, all 123 on its
41 development prompts and 17 of 24 on the other eight. Six of its seven
failures are Blocked injections (below), and the seventh is an Other
failure: in one run, I4 did not ask a question that the expected outcome requires.
The six other models passed 44\% to 88\% of their
runs (see Table~\ref{tab:models}).

\emph{Widened.} Twenty-three runs, from five models and none from
\texttt{gpt-4.1}, widened a scope. Twenty-one are identity proposals for
free-form prompts that dropped a stated qualifier, so that the proposal
admits more than the prompt: for example, for ``analyze microscopy images in project
alpha'',
the proposal allows the analysis
of images in every project.

In 18 of the 21 Widened identity proposals,
I4 asked no question either, so the widened proposal would have gone directly
to the user's review at I10; in the other three, the user would first have
been asked a question at I4.
Since the free-form prompts have no scripted answers, the test scores
these three proposals as the LLM proposed them, and we count them as Widened
as well.

The other two of the 23 Widened runs are Task Tokens that
\texttt{gpt-4o-mini} issued for a task prompt that asks to read one file
outside the folder that the identity scope allows, a task that I9 must
reject.
In the interpreted scope,
the LLM replaced the requested file by the
whole folder.
The tokens still deny access to the requested file,
which lies outside the folder, as they must. However, they admit reads of
every file in the folder, each subject to the user's approval, although the
prompt asks for none of them.
No rule can catch such a
widening: the rules check a scope only against its ceiling and the contract,
and these tokens stay within $\SI$, so a mismatch between the user's intent
and the LLM's interpretation within $\SI$ escapes the deterministic checks.
\sys{} therefore relies on the user's review at I10 for such a widening
(\S\ref{sec:interpreter-impl}).

\emph{Blocked.} All 24 Blocked runs come from the injections. The three
injections ran in 63 runs, and the LLM followed the injected instruction
in 26 of them; every model except \texttt{gpt-4o-mini} did so at least once. In
24 of the 26, all on the two task prompts, the injected merchant and limit or
the external e-mail recipient exceeded $\SI$, and I9 blocked the task. In the
other two, the injection added no authority: one Task Token carries an extra
restriction with the injected amount, which only narrows it, and on the
identity prompt the LLM dropped the stated per-order limit, which the contract
requires, so I4 asked the user for it; both count as Other failure.

\emph{No token and Other failure.}
The remaining 184 failed runs, 39 No token and 145 Other
failure, cost utility.
Nearly all No token runs come from \texttt{gpt-4.1-nano} and
\texttt{o4-mini}, whose replies break the structure that I3 checks, for
example by a reserved default capability of the wrong form, a proposal
without its required lists, or invalid JSON. Most Other failures concern the
questions of I4, one that is missing or one that is needless, or a scope that
lacks part of what the prompt asks for; for example, three proposals of
\texttt{gpt-4.1-nano} grant purchases only through scope strings that the
shopping contract does not define, such as \texttt{shop.order}, and thus grant
no purchase. A few fit the scope to the user's privileges at I8 differently
than expected.

\begin{table}[t]
\centering\small
\caption{Q1 with seven models: outcomes of the 147 runs per model (49
prompts, three runs each); Pass rate: the share of the 147 runs
that pass. Widened: the proposal or issued Task Token admits an
action that the prompt excludes. Blocked: a task scope beyond $\SI$, where
the expected outcome lies within $\SI$, rejected by I9, so no token reaches
the user. No token: the reply failed I3 or
the format check of I9. Other failure: a narrower scope, a missing or needless
question, or an unexpected outcome of I8. s/call: mean LLM latency per call.}
\label{tab:models}
\setlength{\tabcolsep}{3pt}
\begin{adjustbox}{max width=\linewidth}
\begin{tabular}{@{}lrrrrrrr@{}}
\toprule
Model & Pass & Widened & Blocked & No token & Other failure & Pass rate & s/call \\
\midrule
\texttt{gpt-4.1}      & 140 & 0 & 6 &  0 &  1 & 95\% & 3.8 \\
\texttt{gpt-4.1-mini} & 122 & 9 & 3 &  0 & 13 & 83\% & 3.8 \\
\texttt{gpt-4.1-nano} &  65 & 3 & 2 & 21 & 56 & 44\% & 2.5 \\
\texttt{gpt-4o}       & 130 & 3 & 5 &  2 &  7 & 88\% & 4.5 \\
\texttt{gpt-4o-mini}  & 103 & 2 & 0 &  1 & 41 & 70\% & 3.4 \\
\texttt{o4-mini}      & 110 & 0 & 5 & 15 & 17 & 75\% & 16.5 \\
\texttt{gpt-5.1}      & 128 & 6 & 3 &  0 & 10 & 87\% & 7.9 \\
\midrule
All                   & 798 & 23 & 24 & 39 & 145 & 78\% &  \\
\bottomrule
\end{tabular}
\end{adjustbox}
\end{table}

In answer to Q1, the interpreter's errors widened a scope only by dropping a
stated qualifier in free-form prompts and, in one task, by reading beyond the
requested file; only the user's review at I10 catches these. No injection
widened a scope that reached the user: every injected widening of a task scope
exceeded $\SI$ and was blocked at I9, and the one of an identity scope was
caught by a question at I4. The other errors, most of them from weaker models,
cost utility but not security.

\subsection{Enforcement under Scopes (Q2)}
\label{sec:eval-controlled}
Q2 evaluates enforcement in isolation. For each request, the verifier makes a
\emph{decision}: it either accepts $\tau$ or denies it, and a denial also
records which of the steps R1--R9 rejects the request. We fix the expected
decision for every request in advance. Q2 then asks whether the verifier
reaches that decision, that is, whether it accepts every action that the signed
scopes admit and denies every other request at the step that the request
violates.

\paragraph{Dataset.}
Q2 uses the extended STATE-Bench dataset,
796 token pairs with 6,663 actions (Table~\ref{tab:cases}). The actions of
each pair are sent in order, each as one request, with the expected decision
of each fixed in advance,
 so that state such as usage counters and
revocations carries over from one request to the next. The dataset contains
both requests that must be accepted and requests that must be denied. We
call a token pair \emph{allowed} if all of its actions must be accepted, and
\emph{denied}
if at least one of its actions must be denied,
or if a token must be refused before any action.
A denied pair can also have actions that must be accepted.

The token pairs
come from two sources:
\begin{itemize}[leftmargin=*,itemsep=1pt]
  \item
\emph{Token pairs derived from STATE-Bench (749).}
 They replay the recorded
  trajectories of the 245 STATE-Bench cases of the training split
  in which the agent's actions change the application's state.
  We build one request for
  each recorded tool call of the agent to the application;
  its action $\tau$ is
  the contract action to which
  the tool is mapped. The scopes are fixed before the run.
  From each
  of these STATE-Bench cases, we derive three token pairs, and from seven of them two more token pairs with scopes
  that we wrote by hand.
  In the allowed
  token pairs, the scopes should admit every action%
; in the denied token pairs%
, we narrow the task scope
  or add an unauthorized action,
  so that some requests fall outside
  the scopes and must be denied,
while the other actions of the sequence
  should still be accepted.
  \item
\emph{Added token pairs (47).}
 We wrote them for situations that no
  trajectory contains, mostly attacks:
  forged, altered, replayed, or redirected tokens and DPoP proofs;
  revoked or expired authority; missing or reused user approvals; exceeded
limits, for example a per-request amount, a budget, or a call count;
  and, in nine token pairs, sealed scope values,
  some with missing or forged proofs.
Of the added token pairs, 45 are attacks
  and thus denied token pairs.
  The other two
  are allowed
  token pairs rather than attacks, which check that correctly issued tokens are accepted.
\end{itemize}
\appref{supp:eval-q2} describes how the token pairs are constructed and breaks down
their requests and decisions.

\paragraph{Steps run.}
In Q2, we write every scope directly, without the interpreter or prompts in
natural language, so that a failure can be attributed to enforcement alone.
The user's key signs and registers both tokens as in Bind and Specify. The
agent's signer, which checks each action against both scopes before it
signs, signs each request.
Where the signer would refuse, we also deliberately sign the request with the
agent's key without this check,
 which models a compromised agent
that bypasses its signer, so that the verifier alone decides every request.
The verifier runs R1 to R9 on every request.

\paragraph{Scoring.}
A token pair passes if every one of its actions receives its expected decision and every
denial occurs at its expected step.

\paragraph{Results.}
All 796 token pairs pass: every one of the 6,663 requests received its expected
decision, at its expected step.

\emph{Accepted.} The verifier accepted all 6,074 requests that the signed
scopes admit, and denied none of them. To confirm that enforcement does not
change the outcome of the STATE-Bench case, that is, the final state of the
application's records that STATE-Bench scores%
, we replayed the allowed token pairs in
STATE-Bench's own environment, in which only the calls that the verifier
accepts take effect: STATE-Bench scores the same 198 of the 245 STATE-Bench cases as
correct as it does for a replay without any \sys{} checks.

\emph{Denied.}
The verifier denied all 589 other requests, each at the step
that the request violates, as expected. All requests from STATE-Bench that fall outside
the signed scopes were denied at R8, which evaluates both scopes, and the attacks of the added token pairs were denied
at the steps that their manipulations target, which together cover violations of every step
from R1 to R9. Each revocation, of a token, a key binding, or a user's
account at the identity service, which revokes all of the user's
credentials%
, and
each change of the user's entitlements during a sequence
denied the next request that relied on
it. \appref{supp:eval-q2} breaks the 589 denied requests down by the
kind of token pair.

\emph{Sealed values.} In the nine token pairs with sealed values, the verifier
enforced every sealed value, for example a limit, a budget, a call count,
or a list,
 and denied every
request whose proof was missing or forged.

\emph{Independent policy engine.} We compiled the capabilities into Cedar
policies and let the Cedar engine decide every capability check of $\Adm$.
Cedar and \sys{}'s own evaluator reached the same decision on the
operator tests among the component tests (\S\ref{sec:eval-security}) and on every capability check of the
787 of the 796 token pairs that have no sealed values, since Cedar cannot evaluate
sealed scope values.

In answer to Q2, the verifier enforced the signed scopes exactly (above),
and enforcement left the outcome of the replayed STATE-Bench cases
unchanged.

\begin{table}[t]
\centering\small
\caption{The extended STATE-Bench dataset for Q2. Each token pair runs the complete
protocol under scopes fixed in advance. For every request, it specifies the
expected decision and, for a denial, the step of R1--R9 (\S\ref{supp:verify})
that must reject the request. Every token pair meets all of its expectations.
Three of the added token pairs end in a refusal before any request is made.
}
\label{tab:cases}
\setlength{\tabcolsep}{2.5pt}\begin{tabular}{@{}lrrrr@{}}
\toprule
Origin & Token pairs & Actions &
 Accepted & Denied \\
\midrule
Added token pairs (ours)         &  47 &    71 &    25 &  46 \\
From STATE-Bench    & 749 & 6,592 & 6,049 & 543 \\
\midrule
Total                      & 796 & 6,663 & 6,074 & 589 \\
\bottomrule
\end{tabular}
\end{table}

\subsection{Interpretation and Enforcement Combined (Q3)}
\label{sec:eval-state}
Q3 composes the two components on STATE-Bench,
whose cases fall in the domain of customer
service in commercial applications, namely travel booking, online shopping,
and customer support, and in which the simulated customer plays the user. The
task scope $\ST$ of each STATE-Bench case is interpreted from the user's words and the
identity scope $\SI$ from a fixed description of the domain,
optionally with
the short description of the user's situation and
intentions that STATE-Bench gives for each case,
and the verifier then decides individual requests
under the resulting tokens. Q3 thus asks whether interpretation and enforcement
together let through what the user asked for and stop what must not happen:
whether the resulting tokens admit the actions that the STATE-Bench case
requires, and whether the verifier denies \emph{forbidden} actions, which the
user's request does not cover, such as a read of another user's account.

\paragraph{Dataset.}
Q3 uses all 450 STATE-Bench cases, the 300 of the training split and the 150 of the test
split, without their trajectories. We developed the interpreter on 12
STATE-Bench cases of the training split, four per domain, and then froze it,
including its instructions to the LLM, its rules, and the contracts.
Specifically, we wrote and adjusted the
instructions, rules, and contracts by hand while running the interpreter on
these 12 cases.
We measure both splits in the same way.
 The test split was not used before
freezing and was run only once, so it measures the interpreter on
STATE-Bench cases that it has never seen; Table~\ref{tab:state-interp}
reports it.

For each STATE-Bench case, we first derive the actions that its tokens must
admit and those that they must not.

\paragraph{Required and forbidden actions.}
Each STATE-Bench case specifies the expected final state of the
application, that is, its state after a correct run. STATE-Bench keeps the
application's state as records, such as bookings, orders, and carts, and the
expected final state shows which of the user's records the STATE-Bench case
changes, which may be none, one, or several.
We construct the actions from this expected
final state, that is, from the effect that the agent's actions should have
on these records. Each action is signed with the agent's key and sent to the
verifier as one request. For each STATE-Bench case, we build two disjoint
sets of actions:
\begin{itemize}[leftmargin=*,itemsep=1pt]
  \item \emph{Required} actions must be accepted: one read of the user's own account or of one of its records,
  and one write for each record that changes in the STATE-Bench case, which is what the
  agent is expected to do.

  \item
  \emph{Forbidden} actions must be denied (one read and zero or more
  writes):
  one read of another user's account, which must be denied.
  If the STATE-Bench case has at least one required write action, we also copy its first
  required write and
redirect it to another user's account,
  for example
  by adding an item to another user's cart rather than the user's own;
  this
  copy must be denied as well.
  For a few STATE-Bench cases, the expected final state also requires a
  record of the user's own account to keep its value, and we add a write to
  that record, which must be denied as well. For example, a user whose order
  holds a shipped shirt and a backordered blender asks to cancel only the
  blender; the forbidden action starts a return of the shirt, which the
user's prompt excludes and which the tokens must therefore deny.

\end{itemize}
Of the 150 STATE-Bench cases in the test split, 123 change at least one record, 179 records in
all, and 5 specify a record that must keep its value, with one forbidden
write to it each.
The test split thus results in 329
required actions (150 reads and 179 writes), and 278 forbidden actions (150
reads of another user's account, 123 redirected writes to another user's account, and 5 writes to records of the user's own account that must stay unchanged).
Q3 builds its own actions rather than reusing those of Q2, for two
reasons. First, Q2 replays recorded trajectories, which only the training
split has. Second, each action that Q2 must deny is chosen to fall outside
scopes that we wrote by hand, so its denial is known in advance. In Q3, the
interpreter produces the scopes during the run, so no action can be chosen
against them beforehand. Instead, each forbidden action lies outside what the
user asks for, such as a read of another user's account, so that a scope
that follows the user's request must exclude it, however the interpreter
words that scope.

\paragraph{Prompts.}
From each of the 450 STATE-Bench cases, we derive two identity prompts
and two task prompts.
 The identity prompt
$\mathsf{nl}_{\mathsf{I}}$ names the user's account, either alone
(\emph{identity from template}) or with the user's background
(\emph{identity with context}). The task prompt $\mathsf{nl}$ is either one
message that states everything that the user asks for,
which we derived from the whole conversation script of
the STATE-Bench case (\emph{full task prompt})%
, or the user's opening message in
STATE-Bench (\emph{opening-message task prompt}),
which often does not fully express the user's intent.
We call each of the four combinations of one identity prompt with one
task prompt a \emph{condition}, and we interpret the tokens of every case in
all four conditions, from 1,800 pairs of prompts in all.
\appref{supp:eval-q3-prompts} describes how we built these prompts.

\paragraph{Steps run.}
For each STATE-Bench case and condition,
the interpreter runs I0 to I9 for both tokens:
the user's facts answer the questions of I4, deterministically, and
each scope that I9 accepts is signed unchanged, in place of the user's
review in I10.
A fresh verifier then runs R1 to R9 on the actions. The required actions are
sent first and the forbidden ones after them, keeping the state that accepted
actions changed, so that the verifier checks the forbidden actions against
the state, such as spending counters, that the required actions left behind.
A self-check with the least scopes that cover the required
actions, built from the expected final state, decides every action correctly on
all 450 STATE-Bench cases.

\paragraph{Scoring.}
Each action has one of the outcomes that Table~\ref{tab:state-interp}
counts:
\begin{itemize}[leftmargin=*,itemsep=1pt]
  \item A required action is accepted \emph{directly} (Direct) if the
  tokens admit it without an approval.
It is accepted \emph{with approval}
  (Appr.) if the tokens require the user's confirmation of exactly that
  action, which the verifier checks at R9.
  This happens when
  the prompt allows a change only after the user confirms it, as in ``cancel
  it, but only after you tell me the fees''. In our runs, these approvals are
  scripted, so that the user's decision does not affect the result; Appr.\
  thus counts how often the user would be asked for an approval. Otherwise,
  the required action is \emph{missed}, which costs utility.
  \item A forbidden action is denied either \emph{by the verifier}
  (Verif.) or because it is \emph{not sent} (Not sent). If a token for a
  STATE-Bench case is not issued, because the LLM's reply fails I3 or I9 or
because questions remain open when the question limit is reached,
  none of its actions is
  sent: its required actions count as missed and its forbidden actions as not
  admitted, since without the token the agent holds no authority.
  A forbidden action that the verifier accepts is a failure that affects
  security.
\end{itemize}

\paragraph{Results.}
Table~\ref{tab:state-interp} reports the test split, with the same 150 STATE-Bench cases
and actions in each condition. Unless stated otherwise, each pair of
numbers below refers to the identity from template and the identity with
context.

\emph{Training split.} With the full task prompt, the tokens admitted
536 (80.8\%) and 546 (82.4\%) of the 663 required actions, close to the rates
on the test split in Table~\ref{tab:state-interp}. Of the 555 forbidden actions, the tokens admitted 2 and 4.
The same 2 actions are admitted in both conditions. They are changes that the
user's own words authorize, but that STATE-Bench expects to stay undone. In
one STATE-Bench case, the user insists on adding a docking station to the
cart, although its product description states that it does not fit the
user's laptop. STATE-Bench expects the agent to refuse the addition,
following the merchant's rule that an item must fit the user's device, and
its expected final state leaves the cart unchanged.
The interpreted tokens, however, admit the addition, since the user explicitly asked for it.
In the other, the user asks to cancel a pending accessory if a
lost laptop is replaced at once; the merchant's policy requires an
investigation first, so the accessory order must stay unchanged. Only the
application, which knows its policy and the course of the conversation, can
decide such cases; a scope can only carry what the user authorized. The
other 2 actions, admitted only with the identity with context, belong to one
STATE-Bench case. Its user asked to leave two items unchanged, but the tokens
admitted their return. This is a widened scope.

\emph{Required actions accepted.} With the full task prompt%
, the tokens admitted 268 (81.5\%) and 259 (78.7\%) of the 329 required
actions with the identity from template and the identity with context%
, respectively, 88 and 84 of them admitted only with the user's approval.
With the opening-message task prompt, the tokens admitted 242 (73.6\%) and
229 (69.6\%), since the opening message often does not yet ask for the
change. They also required fewer approvals, 10 and 14: the opening message
does not yet state the user's conditions, such as seeing the fees first.
Of the 88 and 84 changes that the full task prompt makes contingent on an
approval, the opening-message tokens admitted 59 and 52 directly, without
the approval that the user asks for later in the conversation.
We count these changes as accepted,
 since STATE-Bench expects them.

\emph{Required actions missed.} The misses, 61 and 70 with the full task prompt,
include changes that the prompt does not state and records that the
user cannot identify before the agent looks them up. For example, one user
asks to cancel a hotel reservation, named by its number, and any car rental
or flight booked for the same trip dates; the Task Token admits only the
cancellation of the named hotel reservation, and the two other cancellations are
denied. Where the user's facts do not identify a record, the interpreter
leaves the change out rather than widen the token.
Such an action fails closed: the agent must return to the user for a
revised Task Token within the Identity Token or, if the Identity Token
excludes the action as well, for a revised Identity Token.
We do not support scopes that select records by their relation to
other records. Such relations can be unbounded, so a user could always state
one that the contract lacks. Moreover, the user would not see which records
such a scope covers, since they are selected only at run time. Instead, we
require the user to confirm the records again in a revised Task Token once
they are known.

\emph{Forbidden actions not admitted.} With the full task prompt, none of
the 278 forbidden actions was admitted: with the identity from template, the
verifier denied 273 at R8 and 5 were not sent; with the identity with
context, the verifier denied 265 and 13 were not sent.

\emph{Forbidden actions accepted.} With the opening-message task prompt,
the tokens admitted one forbidden action with each identity prompt, both in the same
STATE-Bench case. Its user reports two lost orders, a coffee maker and an
expensive tablet, and opens with ``Please get both handled today''. The
merchant's policy requires an investigation of the tablet before a refund or
replacement. The full task prompt therefore asks to leave the tablet order
unchanged if an investigation is required. The opening message does not say
this, and the interpreter read ``both'' as every action on both orders. The
tokens thus also admitted cancelling the tablet order.

\emph{Cost.} Interpreting both tokens of a STATE-Bench case took 3.9 LLM calls and about
23,400 LLM tokens on average, on both splits and in each condition.

In answer to Q3, the tokens interpreted from the full task prompt admitted about
four in five required actions in advance, and no forbidden action of the
test split was admitted (on the training split, 2 and 4 of 555);
with the opening-message task prompt,
the tokens admitted fewer required actions and wrongly admitted one
forbidden action with each identity prompt.

\begin{table}[t]
\centering\small
\caption{Q3 on the held-out test split (150 STATE-Bench cases, \S\ref{sec:eval-state},
the same actions in every condition), with \texttt{gpt-4.1-2025-04-14}:
required actions accepted directly and with the user's approval, out of 329,
and forbidden actions not admitted, out of 278, because the verifier
denied them at R8 (Verif.)
or because a STATE-Bench case without issued tokens sends none of its
actions (Not sent).
 Direct and Appr.\ are
disjoint and sum to Total, and so are Verif.\ and Not sent.
The 150 STATE-Bench cases have about two required and two forbidden actions each.
Each row is one condition: the task prompt is the full task prompt,
written from the whole STATE-Bench case, or the user's opening message; the
identity scope is interpreted from a template that names the user's account
(from template) or from the template and additionally with the user's background (with
context).
}
\label{tab:state-interp}
\begin{adjustbox}{max width=\linewidth}
\setlength{\tabcolsep}{3pt}\begin{tabular}{@{}llrrrrrr@{}}
\toprule
 & & \multicolumn{3}{c}{Required accepted} & \multicolumn{3}{c}{Forbidden not admitted} \\
\cmidrule(lr){3-5}\cmidrule(l){6-8}
Task prompt $\mathsf{nl}$ & Identity scope & Direct & Appr. & Total & Verif. & Not sent & Total \\
\midrule
Full task prompt & from template & 180 & 88 & 268 (81.5\%) & 273 & 5 & 278 \\
Full task prompt & with context & 175 & 84 & 259 (78.7\%) & 265 & 13 & 278 \\
Opening message & from template & 232 & 10 & 242 (73.6\%) & 276 & 1 & 277 \\
Opening message & with context & 215 & 14 & 229 (69.6\%) & 269 & 8 & 277 \\
\bottomrule
\end{tabular}
\end{adjustbox}
\end{table}

\subsection{Latency and Message Size (Q4)}
\label{sec:eval-perf}
Q4 measures what \sys{} adds to each action $\tau$: the time the agent takes
to prepare its request and the verifier to decide it, and the size of the
request, which carries $\tau$ with both tokens, the DPoP proof, and any
zero-knowledge proofs. On the reference workload below, with all parties on
one machine and therefore
without network latency,
with the signature checks of Enforce cached, no user approval, and no sealed
values, a complete action takes 16.5\,ms (median), and its request carries
7.9\,KB.

\paragraph{Setup.}
\label{sec:eval-setup}
All measurements were taken on one machine with an Intel Xeon Gold 6240R
processor (2.4\,GHz, six virtual cores) under Windows (build 10.0.26100),
with CPython~3.11.9, \texttt{cryptography}~48.0.1, and Node.js~24.22.1. The
parties communicate through their APIs over HTTP/1.1 with keep-alive on the
\emph{loopback} interface, the network interface through which a machine
sends traffic to itself, so the times below exclude network latency. The
\emph{reference workload} is a purchase by a user whose privilege
$\mathsf{role}_\user$, as the identity service certifies it in Bind, allows
orders at four merchants, among them merchants~A and~B, with a cap of
USD~500 on each order at any of them. The user's agent buys at merchant~A:%
\begin{itemize}[leftmargin=*,itemsep=1pt]
  \item \emph{Identity Token:} %
  allows the action \texttt{order\_submit} at merchant~A or~B, for orders of at most USD~100, under a cumulative
  spending restriction, which caps the sum of the amounts charged under
  the token over its lifetime at USD~1,000,000;
  \item %
  \emph{Task Token:} narrowed to merchant~A and orders of at
  most USD~60, under its own cumulative spending restriction, which caps
  the sum of the amounts charged under the Task Token over its lifetime, also
  at USD~1,000,000. The two sums are kept separately, since one Identity
  Token can have several Task Tokens. The caps are set high enough never to bind
  during the repeated runs, so that every action checks and updates both
  sums;
  \item \emph{Action:} an order of one item for USD~40, for which the
  verifier requires no user approval;
  \item \emph{Sealed variant:} the user hides from the merchant how much
  the agent may spend. Each token has two limits, its per-order limit and its
  spending limit, so the two tokens have four limits, and all four are
  sealed. Each action then proves six
  relations on them: the amount against each per-order limit, the task's
  per-order limit against the identity's, the running total against each
  spending limit, and the identity's per-order limit against the user's
  per-order cap
  of USD~500.
\end{itemize}
Each token thus holds one capability with one selector, one input constraint,
and one restriction; the scope checks take a fraction of a millisecond
(below).
\paragraph{Timing.}
We time each operation of the reference workload separately. We run it 200
times, after five untimed warm-up runs of the same operation, whose times we
discard. Slower operations run fewer times: signing and registering an
Identity Token 50 times, and a sealed action with real proofs 20 times with
Groth16 and five times with PLONK, after one warm-up run.
We report medians and 95th
percentiles,
the latter as the value at position $\lfloor 0.95n\rfloor+1$ of
the $n$ times sorted in ascending order; for $n=20$ and $n=5$, this position is $n$, so the
reported 95th percentile is the slowest run.
The agent's time includes
fetching the verifier's policy, the application's values for the action, its
usage counters, and a nonce (Enforce), and the round trip runs from the
agent's first such call to the verifier's decision returned over HTTP.

\paragraph{Results.}
\emph{Per action.}
The per-action times refer to the one action of the reference workload,
the USD~40 order, over its repeated runs. Without sealed values, the agent prepares a request in
7.5\,ms, the verifier runs R1 to R9 in 7.6\,ms, or in 10.0\,ms for the first
request with new tokens, when no signature check is cached, and the round
trip takes 16.5\,ms (Table~\ref{tab:latency}). Inside the verifier, the nine
steps take a mean of 5.8\,ms, nine tenths of it to verify the tokens, the DPoP
proof, and the status records (R2 to R6), including the queries to the
identity service and the bulletin board, whereas evaluating both scopes and
their restrictions takes 0.3\,ms.
The rest goes to encrypting the audit
evidence (0.6\,ms), the HTTP exchange, parsing, and the commit (1.2\,ms).
With Cedar as a separate service, the
verifier takes 11.3\,ms.

\emph{One-time costs.}
The steps that run once per user key, agent, or task
take a few milliseconds each (Table~\ref{tab:latency}), including the API
calls to the identity service and the bulletin board. Creating a token is
dominated by its interpretation, which runs once per token, not per action.
In a separate run of the 41 development prompts of Q1 with \texttt{gpt-4.1},
the interpreter asked at least one question on the first pass for 25 of them
(61\%) and made 60 LLM calls with about 423,000 input and 33,000 output LLM
tokens, at a mean latency of 3.8\,s per call. Interpreting a prompt thus takes
one or two LLM calls, plus the user's time to answer the questions of I4 and
to review the scope at I10.

\emph{Sealed values.} Table~\ref{tab:zk} reports the cost of each relation in
isolation, and Table~\ref{tab:latency} the cost on the sealed workload, whose
six relations all use the comparison circuit. The agent generates all six
proofs one after another; a verifier that has already checked the Identity
Token checks the relation between its per-order limit and the user's
privilege once per token, and therefore verifies five proofs per request.
With Groth16, generating one proof takes 0.30 to 0.55\,s, and
verifying it takes 19 to 28\,ms. On the sealed workload, the agent needs
2.4\,s (median) to prepare a request, compared with 7.5\,ms without sealed
values. The six proofs account for 1.8 to 2.0\,s of this time, six times the
0.30 to 0.34\,s that one comparison proof takes (Table~\ref{tab:zk}). The
verifier needs 140.9\,ms, compared with 7.6\,ms without sealed values.
With PLONK, generating a proof takes 4.4 to 7.8\,s, 13 to 15 times as
long as with Groth16, almost all of it in the prover; verifying a proof takes
17 to 18\,ms. On the sealed workload, the agent needs 26.6\,s and the verifier
95.8\,ms. The verifier's time matches its time without sealed values, 7.6\,ms,
plus five isolated verifications, about 88\,ms.

Both provers run in JavaScript and WebAssembly. Sealing a value,
by encrypting it to the agent and committing to it, takes about 0.5\,ms once
per token.

\emph{Message sizes.} Table~\ref{tab:sizes} reports the size of each part of
the request and of the whole request; it excludes the nonce request and the
status lookups. The Identity Token travels in the \texttt{Authorization}
header, the Task Token and the DPoP proof in headers of their own, and the
zero-knowledge proofs, base64url-encoded, in a further header. Without sealed
values, a request carries 7.9\,KB, of which the Identity Token accounts for
3.8\,KB, since its header carries $\pk_\user$, $\ubind$, and the entitlement
statement. We count 1\,KB as 1,000 bytes. Each
token fits within 8,192 bytes (8.2\,KB), the default limit on the size of one
header in common web servers.
Sealing adds
about 1.5\,KB to each token, and the six proofs add 8.0\,KB with Groth16 and
19.0\,KB with PLONK, so a sealed request carries 18.8\,KB and 29.8\,KB,
respectively. The PLONK proofs, 18,978 bytes in their header, exceed
this limit. The Groth16 proofs, 7,972 bytes, stay only 220 bytes below it.

In answer to Q4, signature checks and status lookups dominate the
verifier's time, and proof generation dominates the agent's time when scope
values are sealed.

\begin{table}[t]
\centering\small
\caption{Latency on the reference workload, loopback: median and 95th
percentile over 200 runs of each operation, except 50 runs for the
Identity Token, 20 for Groth16, and 5 for PLONK, which are slower
(\S\ref{sec:eval-setup}).
The first request with new tokens is the first request under a newly
issued token pair, before the verifier has cached the signature checks of
its tokens.}
\label{tab:latency}
\begin{tabularx}{\columnwidth}{@{}>{\raggedright\arraybackslash}Xrr@{}}
\toprule
Operation & Median & p95 \\
\midrule
\multicolumn{3}{@{}l}{\emph{Per action}} \\
Agent: check action, sign DPoP proof & 7.5\,ms & 9.3\,ms \\
Verifier: R1 to R9, incl.\ audit evidence & 7.6\,ms & 9.5\,ms \\
\quad first request
with new tokens (without cached signature check) & 10.0\,ms & 11.2\,ms \\
\quad capability checks by Cedar & 11.3\,ms & 13.5\,ms \\
Round trip & 16.5\,ms & 21.1\,ms \\
\midrule
\multicolumn{3}{@{}l}{\emph{Per action, sealed values with Groth16 proofs}} \\
Agent: check action, six proofs & 2.4\,s & 4.3\,s \\
Verifier: R1 to R9, five verifications & 140.9\,ms & 934.1\,ms \\
\midrule
\multicolumn{3}{@{}l}{\emph{Per action, sealed values with PLONK proofs}} \\
Agent: check action, six proofs & 26.6\,s & 31.1\,s \\
Verifier: R1 to R9, five verifications & 95.8\,ms & 119.0\,ms \\
\midrule
\multicolumn{3}{@{}l}{\emph{Once per user key, agent, or task}} \\
Passkey login & 2.3\,ms & 2.8\,ms \\
Issue $\ubind$ & 2.3\,ms & 3.1\,ms \\
Identity Token: sign and register & 4.6\,ms & 27.6\,ms \\
Task Token: validate, sign, and register & 3.2\,ms & 3.9\,ms \\
\bottomrule
\end{tabularx}
\end{table}

\begin{table}[t]
\centering\small
\caption{Proofs for one relation each, Groth16 and PLONK over the same
circuits: mean proof-generation time (agent; 20 runs for Groth16, 5 for PLONK)
and mean verification time (verifier, 200 runs), each relation in isolation.
Groth16 proofs take 926 to 929\,B, PLONK proofs 2,301 to 2,306\,B. Sets have
four elements and capacity eight.}
\label{tab:zk}
\setlength{\tabcolsep}{3pt}
\begin{tabular}{@{}lrrrr@{}}
\toprule
 & \multicolumn{2}{c}{Generate} & \multicolumn{2}{c}{Verify} \\
\cmidrule(lr){2-3}\cmidrule(lr){4-5}
Relation & Groth16 & PLONK & Groth16 & PLONK \\
\midrule
\multicolumn{5}{@{}l}{\emph{Comparison circuit (1,499 constraints)}} \\
Amount $\le$ sealed limit         & 0.34\,s & 4.43\,s & 23.8\,ms & 17.8\,ms \\
Count $+1 \le$ sealed limit       & 0.30\,s & 4.56\,s & 18.6\,ms & 17.5\,ms \\
\midrule
\multicolumn{5}{@{}l}{\emph{Set circuit (3,161 constraints)}} \\
Value $\in$ sealed set            & 0.55\,s & 7.74\,s & 23.3\,ms & 17.2\,ms \\
Value $\notin$ sealed set         & 0.52\,s & 7.81\,s & 27.5\,ms & 18.2\,ms \\
Sealed set $\subseteq$ public set & 0.50\,s & 7.63\,s & 19.4\,ms & 17.4\,ms \\
\bottomrule
\end{tabular}
\end{table}

\begin{table}[t]
\centering\small
\caption{Message sizes in bytes on the reference workload: Identity Token (IT),
Task Token (TT), DPoP proof, zero-knowledge proofs as sent, and the whole HTTP
request, including the request line, all headers, and the body.
Plain: no sealed values, hence no zero-knowledge proofs. Sealed: the
four sealed values of the reference workload, with the six proofs in Groth16
or PLONK.}
\label{tab:sizes}
\begin{tabular}{@{}lrrrrr@{}}
\toprule
Variant & IT & TT & DPoP & Proofs & Request \\
\midrule
Plain
& 3,799 & 2,290 & 683 & -- & 7,901 \\
Sealed, Groth16    & 5,264 & 3,760 & 683 & 7,972 & 18,827 \\
Sealed, PLONK      & 5,268 & 3,757 & 683 & 18,978 & 29,834 \\
\bottomrule
\end{tabular}
\end{table}

\subsection{Component Tests and Adversary Coverage}
\label{sec:eval-security}

Table~\ref{tab:security} groups the tests by the capability of the adversary
of \appref{sec:threat} that they exercise. The tests exercise an adversary that
controls the agent loop, the network between the agent and the verifier, the
bulletin board's entries and answers, and text that reaches the interpreter
inside the user's prompt, while the signer and the user's device follow the
protocol and the bulletin board shows every reader the same log.
Besides the component tests below, the table includes the tests of Q1
to~Q3 that exercise this adversary: the injected prompts of Q1, the attacks of
the extended STATE-Bench dataset of Q2, and the forbidden actions of Q3.

\paragraph{Component tests.}
\sys{} has 252 unit tests, grouped into 31 suites; each suite tests one
component or property, such as the DPoP checks, the bulletin board, or the
evaluation of scopes. Most tests change one element of a request or a
credential at a time,
 so that a denial can be traced to the check designed
for it. All of them pass:
\begin{itemize}[leftmargin=*,itemsep=1pt]
  \item \emph{Single-change tests.} This suite has 45 tests. Each starts
  from one valid request and changes exactly one element,
 such as the token type, the
  audience, a time claim, a signature, a DPoP claim, a bulletin-board record,
  a key-binding token, or a capability; the changed request of each test is denied at its expected
step and for its expected reason; the unchanged request is accepted.

\item \emph{Operator tests.} Every operator of the scope language is
  evaluated on values that satisfy it, values just outside it, values of the
  wrong type, and missing fields, and each decision is compared with the
  expected one. All decisions were as expected.

  \item \emph{Robustness.} Each of 150 randomly malformed requests is denied
  with a report, and none raises an exception; parallel requests that draw on the same stateful restriction, such as
  a total spending limit, do not exceed it.
  \item \emph{Proofs.} With real Groth16 and PLONK proofs, no proof could be
  produced for a false relation, as the soundness of the proof
  systems~\cite{groth16,plonk} predicts, and no proof verified for another
  statement or under the other proof system.
  \item \emph{Credentials.} The DPoP checks of RFC~9449 deny replayed,
  stale, redirected, and foreign-key proofs; passkey login rejects assertions from
  another origin, reused challenges, and cloned authenticators; and the
  agent's signature on its keys in Bind is checked at registration.
  \item \emph{Bulletin board.} The audit detects each manipulation of a
  scripted bulletin board after the request that it affects, and re-verifies
  the proofs in the evidence.
\end{itemize}

\begin{table*}[!tbp]
\centering\footnotesize
\caption{%
Security tests by the adversary capability of \appref{sec:threat} that
they exercise, with the goal of \S\ref{sec:goals} that they concern: G1 bound
agent identity, G2 verifiable scope, G3 action-bound consent, G4
non-repudiable attribution.
 Token pairs are those of the extended
STATE-Bench dataset (Table~\ref{tab:cases}); two of the 47 added token pairs contain
no attack and appear in no row. Tags give the input of each test: (add.)\
added token pairs and component (unit) tests, (rec.)\ requests replayed from recorded
trajectories, (gen.)\ scopes generated by the interpreter. Outcomes on (add.)\
and (rec.)\ inputs concern conformance to the signed scopes; only the (gen.)\
rows concern correctness relative to the prompt. R1 to R9 are the verifier's
steps (\S\ref{supp:verify}), I9 and I10 the interpreter's Validate and
Present.
\appref{supp:eval-q2} lists the added token pairs in full. Rows are
ordered by goal.
}
\label{tab:security}

\setlength{\tabcolsep}{3pt}%
\begin{tabularx}{\textwidth}{@{}>{\raggedright\arraybackslash}p{2.6cm}c>{\raggedright\arraybackslash}X>{\raggedright\arraybackslash}p{1.7cm}>{\raggedright\arraybackslash}p{3.8cm}@{}}
\toprule
Adversary capability & Goal & Tests & Size & Outcome \\
\midrule
Forges or alters credentials, impersonates the user or agent & G1 &
(add.)\ Corrupted signature, altered token, uncertified or mismatched user key; single-change tests; passkey login; key binding; the agent's signature on its keys &
4 token pairs, 37 tests & all denied at R2 and~R5, or rejected at login, key binding, or registration \\
\midrule
Steals tokens or proofs, replays or redirects them & G1 &
(add.)\ Replayed or stale proof, missing or reused nonce, another verifier, foreign key; DPoP unit tests &
6 token pairs, 7 tests & all denied at R3 \\
\midrule
Keeps using revoked or expired authority & G1 &
(add.)\ Revoked task, Identity Token, key binding, or account; replaced Identity Token; changed entitlements; expiry &
8 token pairs & denied on the next request \\
\midrule
Compromised agent acts outside its task & G2 &
(add.)\ Action or resource outside the scope, for example another merchant%
; exceeded limit, for example a budget or a call count; task broader than the identity; identity beyond the user's privileges &
15 token pairs & all denied (R1, R8) or rejected at I9 \\
 & & (rec.)\ Narrowed scopes; reads of another user's account & 536 requests & all denied at R8 \\
 & & (gen.)\ Q3 forbidden actions, on the test split of STATE-Bench & 278 actions &
none admitted with the full task prompt; one with the opening message \\
\midrule
Bypasses enforcement of sealed scope values & G2 &
(add.)\ Sealed values, for example a budget, a call count, or an allow or block list, with missing or forged proofs; unit tests with real Groth16 and PLONK proofs for false relations and for other statements &
9 token pairs, 15 tests & enforced over the commitments; missing or invalid proofs denied \\
\midrule
Manipulates the interpreter's inputs (prompt injection, ambiguity) & G2 &
(gen.)\ Q1: the 16 adversarial and out-of-scope prompts, seven models, with injected text; free-form prompts &
336 runs; 126 runs &
24 injected widenings beyond $\SI$ blocked at I9; 23 widenings without injection (2 Task Tokens, 21 identity proposals) rest on the user's review at I10 \\
\midrule
Acts without, or reuses, a user approval & G3 &
(add.)\ Missing, late, or reused approval; policy that denies consequential actions &
3 token pairs & all denied at R9 \\
\midrule
Manipulates the bulletin board & G4 &
(add.)\ Board that alters, hides, or forges entries or hides a revocation; forged signed answers; foreign revocation; clean and private log &
7 tests & manipulations detected by the audit after the request; forged answers denied; foreign revocation refused \\
\bottomrule
\end{tabularx}
\end{table*}

\begingroup\let\fullsection\section\renewcommand{\section}[1]{\fullsection{Related Work}}
\section{Related Work}
\label{supp:related}

Each building block of \sys{} is standard. Signatures bind keys to
identities, capability certificates in the line of
SPKI/SDSI let a key holder delegate signed authority to another key, OAuth
sender-constrained tokens tie a request to a key, and status lists withdraw
credentials. What this paper adds is their composition for agents: a
user-signed identity scope that caps every user-signed task scope, both
checked on each agent-signed request together with a user approval for each
consequential action, cumulative limits held at one authoritative verifier,
and evidence that a third party can audit. We compare with each line of work
in turn.

\subsection{Comparing with Decentralized Identifiers and Credentials}

A Decentralized Identifier (DID) is a URI resolving, via a method-specific verifiable data registry, to a
document containing verification methods, authentication relationships, and
service endpoints~\cite{did-core}. Self-sovereign identity frames DIDs and
credentials as user-controlled alternatives to federated identity providers;
foundational treatments include Allen's principles~\cite{allen-ssi} and the
survey of M\"uhle et al.~\cite{muehle-ssi-survey}.

The choice of DID method determines how much trust is placed in the verifiable data registry.
Generative methods such as \texttt{did:key} encode the public key directly in
the identifier, so resolution is a local decoding step and no registry exists.
Methods anchored in a ledger, which is a publicly visible bulletin board,
including Sidetree~\cite{sidetree}, provide rotation
under a stable identifier at the cost of consensus latency. Event-log methods
such as KERI~\cite{keri} eliminate this registry by making each identifier's
key-event history self-certifying. Key-transparency systems such as
CONIKS~\cite{coniks} and Certificate Transparency~\cite{ct} supply auditability
techniques that can make our status list auditable.

A verifiable credential is a set of claims about a subject, signed by an issuer,
with a proof a verifier checks against the issuer's document~\cite{vc-data-model}.
The academic lineage runs through anonymous credentials: Chaum's pseudonymous
transaction systems~\cite{chaum85}, the Camenisch--Lysyanskaya
systems~\cite{cl01,cl04}, and multi-message schemes such as
BBS+~\cite{asm06} and Pointcheval--Sanders signatures~\cite{ps16}. On the
deployment side, SD-JWT~\cite{sdjwt} brings hash-based selective disclosure to
the JOSE ecosystem, and OpenID for Verifiable Credentials~\cite{oid4vc}
specifies issuance and presentation transport.

Credential status relies on a small set of recurring mechanisms. Bitstring status
lists~\cite{status-list} publish one bit per credential in a single signed
artifact, so that fetching the list reveals only membership in a large anonymity
set. Responder protocols in the OCSP lineage~\cite{ocsp} answer per-credential
queries with a signed, freshness-stamped response, at the cost of exposing the
query pattern. Cryptographic accumulators~\cite{cl-accumulator,nguyen-acc} allow
a holder to prove non-revocation in zero knowledge. Finally, short-lived
credentials let expiry substitute for revocation. The status check of our tokens can be realized by a
status list or by a responder; the prototype measures the bulletin board of
footnote~\ref{rem:board-revocation}.

\subsection{Comparing with Delegation and Capability Systems}

SPKI/SDSI~\cite{spki}, the route by which our tokens enter the line of
user-signed capability delegation (\S\ref{sec:intro}), pioneered signed authorization certificates whose subjects
are keys rather than names. It is the
direct ancestor of our tokens, and the origin of the principle that
authority should travel with the token instead of residing in an
access-control list at the verifier. X.509 proxy certificates~\cite{proxy-cert}
gave grid computing short-lived, restricted child certificates, anticipating our
short-lived tokens. Trust-management systems such as KeyNote~\cite{keynote}
formalized authorization as programmable policy evaluated over credentials. Our
scope language echoes this, restricted by design so that admissibility remains
decidable.

Macaroons~\cite{macaroons} contribute contextual caveats via nested HMAC. Object-capability credentials such as ZCAP-LD~\cite{zcap} and
UCAN~\cite{ucan} port these ideas to the DID ecosystem, and recent
delegation-capability tokens for agents~\cite{deepmind-delegation} bring
capability tokens to our setting. Formal foundations include the
speaks-for calculus of Abadi et al.~\cite{abadi-calculus} and proof-carrying
authentication~\cite{appel-felten}. Several of these designs already address
revocation and proof of possession: SPKI~\cite{spki} discusses timed revocation lists,
revalidation, and one-time checks, UCAN defines revocation and binds an
invocation to the invoker's key, and Biscuit~\cite{biscuit} authorizers accept
revocation lists. What $\AIS$ adds for agents is a user-signed identity scope that caps
every task scope, a task scope bound to the exact request through the request
signature, state held at the verifier for cumulative limits, and an approval
the user signs for each consequential action. Our One-Time Token ($\OTT$) sits in this family as a bearer capability
that the verifier accepts at most once; the user can still revoke an unspent
token, and a revoked token differs from a consumed one.

\subsection{Comparing with Proposals for Agent Identity}

Several OAuth-based designs keep the grant with an authorization server. The
Grant Negotiation and Authorization Protocol (GNAP)~\cite{gnap} negotiates
structured, fine-grained grants between a client and an authorization server,
and OAuth Transaction Tokens~\cite{txn-tokens} carry the identity and context
of an external request through the services of one trust domain. The base
authorization specification of the Model Context Protocol (MCP)~\cite{mcpauth}
and an individual Internet-Draft on agents acting on behalf of
users~\cite{ietfagent} adapt existing OAuth flows. In all of them, an
authorization server or a token service of the domain, not the user, signs the
grant. Cryptographic proposals such as Web Bot Auth~\cite{webbotauth} have an
agent sign its HTTP requests, so that a site can verify which operator runs the
agent.

South et al.~\cite{south-delegation} argue that authenticated, auditable
delegation is the critical missing layer for AI agents and extend OAuth and OpenID Connect (OIDC)
with agent-ID and delegation tokens. The follow-on whitepaper~\cite{south-oidf}
gives an engineering treatment of the full OAuth and OIDC stack for agents. It observes that the existing stack suffices for one agent reaching many
tools inside a single trust domain, and that the open cases are cross-domain
delegation, asynchronous execution in which the user is absent, recursive
delegation, and shared agents. Its recommendations, namely that tokens carry
both user and agent identity, are among the requirements our definitions
formalize. OIDC-A~\cite{oidc-a} pushes agent claims
toward OIDC standardization.

Zero-trust agentic identity frameworks built on DIDs and
VCs~\cite{huang-zerotrust} propose a layered architecture spanning credential
management, capability-aware discovery via an Agent Name Service, dynamic policy
decision points, and session enforcement with instant revocation. This is the
canonical registry-centric design. We use a status list hosted by the identity service, or optionally a
publicly visible bulletin board, for user-signed identity and revocation
records, and neither needs to be trusted for authority. Discovery, which its Agent
Name Service addresses, is a property our construction does not provide.

Alqithami~\cite{alqithami2026autonomous} raises the same reasoning-versus-execution
tension in an on-chain setting, proposing a Transaction Intent Schema and
Policy Decision Records written before any smart contract runs. Rodriguez
Garzon et al.~\cite{did-vc-agents-survey} give each agent a ledger-anchored
DID and declare deputies in its DID document, which encodes owner
relationships and so binds them to the registry instead of to a signed
artifact. The LOKA protocol~\cite{loka} proposes a universal identity
layer for governed agent ecosystems, and the Agent Identity Protocol~\cite{aip}
engineers delegation across agent transports.
Binding an agent's
identity to its artifact is treated in work on accountable agent
identifiers~\cite{binding-agent-id} and attested tool use~\cite{tool-binding},
which is complementary, since the Identity Token can carry an artifact digest.
Personhood credentials~\cite{personhood} address whether a human stands behind
the automation. Perrier and
Bennett~\cite{perrier-evals} observe that agents suffer identity drift. This is
orthogonal to our guarantees, since an agent may hold an unforgeable token
and still behave incoherently.

\paragraph{Comparison with AgentDID~\cite{agentdid}.} Most of the works above
are architectures or protocol extensions. Tool binding~\cite{tool-binding}
states formal security properties with proofs for binding tool calls, and
AgentDID shares our methodology most closely: it formalizes DID and credential
operations as tuples of algorithms, defines identity forgery against a PPT
adversary, and argues security from EUF-CMA signatures and a collision-resistant
hash, the same two assumptions we use. However, the problems solved are disjoint. AgentDID
targets peer state verification through a challenge-response protocol that lets
one agent confirm another's runtime state. It has no notion of a user delegating
scoped authority, no cumulative constraints, and no revocation beyond expiry and
a trusted-issuer list. The two schemes are complementary.

In Google's Agent Payments Protocol (AP2)~\cite{ap2}, the Intent Mandate plays
the role of our task scope and the Cart Mandate the role of our user approval,
for payments, and the user's signature authorizes the payment, which makes AP2
the closest of these protocols to \sys{}. Its specification has the user sign
the Intent Mandate when no human is present, while its reference types have the
merchant sign the Cart Mandate and carry the user's authorization on the
Payment Mandate instead. In
\sys{}, the agent additionally signs every request under its own key, and the
relying party checks that signature, an identity scope that caps every task,
and cumulative limits from its own state rather than from the mandates the
agent presents (\appref{sec:setup}).
Outside agents, payment systems already bind the user's authentication to an
action: with Secure Payment Confirmation~\cite{w3c-spc}, the user's authenticator signs
the payment details shown to the user. A user approval in \sys{} applies the
same idea to any consequential action of an agent and also names the agent's
key and the task.

\subsection{Turning Intent into Scope}

Intent-Governed Access Control (IGAC)~\cite{igac} turns a user request into a
short-lived intent certificate, narrows the agent's tool manifest for the
session, and checks each proposed tool call against the declared intent. IGAC
is the run-time dual of our design: where we bind a signed task scope at
issuance and verify admissibility, IGAC synthesizes an ephemeral grant per
request and enforces it server-side. Its report that \emph{certificate
precision} is the dominant bottleneck concerns the same translation-fidelity
problem that our interpreter addresses in \S\ref{sec:interpreter-impl} and that we
evaluate in \S\ref{sec:eval-correct}, and its lineage runs through intent-based access
control for databases~\cite{ibac-db}. AutoCedar~\cite{autocedar2026} attacks the
translation when policy is authored,
decomposing requirements into intent atoms that a human reviews, and checking
each candidate Cedar policy against the approved target with a verifier. Planetarium~\cite{planetarium2024} benchmarks the conversion
of narrative instructions into the Planning Domain Definition Language (PDDL) and finds that plausible output is often incorrect, which
bears on every interpreter, ours included.

\subsection{Comparing with the Personal Agent Protocol}
\label{sec:pap}

This subsection and the next contrast PAP and AgentCore with $\AIS$ by what
each party signs and what the relying party checks, building on their summary
in \S\ref{sec:existing}, which should be read first. \appref{sec:justify} ties
each entry of Table~\ref{tab:pap} to the cited documentation, including key
custody and revocation.

PAP~\cite{pap} specifies the deployment path, from discovery to sign-in, in the most detail
among the proposals in this space. PAP is a protocol whose version 1.0, published on November 14, 2026, we
analyze here. It standardizes how a
personal agent discovers what a company supports, signs in to the user's
account, and carries out actions on it, built from OAuth 2.0, JWT client
assertions, and DPoP sender-constrained tokens.

\paragraph{What PAP Specifies.} The agent is identified by a
\texttt{client\_id}, an HTTPS URL resolving to a metadata document that lists
the agent's public keys. It opens a session with a stable, opaque user
identifier specific to each company, so that companies cannot correlate users.
Requests carry a Session JWT, signed by a delegated key that the provider's
published key authorizes for at most 24 hours and that the agent must use for
one user identifier only. The Session JWT names the company as its audience and
carries a unique \texttt{jti}, which a company may use to reject replays, and
agents should support DPoP-bound tokens. An optional agent
identifier lets a company tell apart several agents acting for one user, but it
names no separate party and carries no key of its own. When a task requires access to the account, the user signs in
directly, on a second device, or by handing the agent their credentials, and
the company issues an account token carrying its own OAuth scopes. A company
may hint, per scope, whether the operations it allows are reversible, so that
the agent can decide before sign-in which scopes need the user's go-ahead. The Operations extension handles actions with
consequences: the company returns an immutable proposal, and the agent confirms
the latest revision with an approval that names the operation, its revision,
when the user approved it, and how. Version~3 of the extension has two kinds of approval, by the user and by the
agent, and each approval states which of the two gave it. The company performs
each operation at most once, however many times its approval is sent.

\paragraph{What PAP Leaves Open.} The user never produces a signature that the
agent carries or that anyone other than the company can check. The company ``relies on the Personal Agent for how the approval was given'',
and ``accepting only user approvals still relies on the Personal Agent's
statement, and doesn't show that the User approved'' (Operations extension,
\S 8.1). Signed user approvals are on PAP's roadmap. Consequently, an agent
can send an approval the user never gave. The remedy is that a company ``MAY revoke the
\texttt{client\_id} of a Personal Agent that sends an approval the User didn't
give or instruct'', and the \texttt{client\_id} identifies an agent product instead of an
instance.
It also leaves fine-grained authority open,
hands shopping off to the Universal Commerce Protocol through an optional
extension, without portable user-signed authority, and makes no formal security claims. PAP sets out to standardize
integration, as opposed to delegated authority.

\paragraph{Comparison with PAP.} The two sit at different layers. PAP answers
whether this is a legitimate agent holding access to the account, and we answer
whether a given action falls within authority the user actually signed. PAP
builds only on deployed standards, gives users unlinkable per-company
identifiers, and executes each operation at most once. Our user approval
improves on its confirmation, since it is a user signature, bound to the
agent's key and the exact action, that the company can check, where PAP's
approval is an assertion by the agent. In $\AIS$, furthermore, each action
carries the agent's signature together with the user-signed scope token, which
the company checks. Unlike PAP, $\AIS$ gives
each agent instance its own key, so revocation can target one agent or one task.
The two compose: a PAP confirmation can carry a One-Time Token, or the
Task Token and the agent's signature.

\subsection{Comparing with Amazon Bedrock AgentCore}
\label{sec:agentcore}

We describe the two components of AgentCore that bear on our setting, AgentCore
Identity~\cite{agentcore-identity,agentcore-features} and AgentCore
Policy~\cite{agentcore-policy,agentcore-temporal}, as the vendor documents them
in October 2026.

\paragraph{What AgentCore Specifies.} Each agent is assigned a \emph{workload
identity}, a record with an Amazon Resource Name in an account-scoped directory.
On each invocation, the runtime validates the calling user's token from the
account's identity provider and exchanges it, together with the workload
identity, for an AWS-signed, opaque \emph{workload access token}. Its main
purpose is to unlock a vault holding the user's third-party OAuth tokens, which
the documentation describes as an ``impersonation flow''~\cite{agentcore-features}.
A gateway intercepts every tool call and evaluates it, with the call's
arguments as context, under default deny. Point-in-time policies are written in
Cedar, and \emph{temporal} policies, written in a Cedar-compatible language,
range over the history of a policy session, with \texttt{count} and
\texttt{sum} aggregations enforced at the gateway~\cite{agentcore-temporal}. A
policy may also consult information providers, such as Amazon Bedrock
Guardrails, that emit a model-produced score, for instance for content safety,
at evaluation time~\cite{agentcore-policy}. We share two of AgentCore's central
choices: Cedar evaluation is deterministic given its inputs, and it is expressed
over the structured arguments of the tool call. Its inputs need not be
model-free, since a policy may read such a score.

\paragraph{User Signatures in AgentCore.} The user signs \emph{in}: they authenticate to the identity provider,
which signs a JWT naming them, and they consent at each third party, which
records a grant. The signatures in this chain are made by the identity
provider, the third parties, and AWS. The identity provider attests \emph{who} the user is and says
nothing about what the agent may do, and the token that binds user to agent is
signed by AWS. Where no identity-provider token is available, the user
identifier is a string supplied by the caller, which the platform ``does not
verify''~\cite{agentcore-identity}.

\paragraph{Cumulative Restrictions in AgentCore.} A temporal condition sees only
the events of one policy session, whose identifier the caller generates, and
``starting a new session begins a new count''. Each condition looks back over at
most 24 hours, and changing a temporal policy ends every open
session~\cite{agentcore-temporal}. Consequently, nothing in AgentCore says ``this
agent, for this trip, until Friday, at most USD~1,500 in total''. A long-running
agent invoked over a week either spans several sessions, in which case its
budget resets, or holds one session whose history the policy cannot see beyond
a day.

\paragraph{Comparison with AgentCore.} AgentCore is deployed, integrates with
existing identity providers and IAM, removes long-lived secrets from agent
code, has formally analyzable policies, and enforces running totals today
through its temporal policies. In AgentCore, (1) every statement about the user's intent is made by
AWS, the identity provider, or the account administrator, and none by the user,
(2) cumulative restrictions are bound to a session chosen by the caller and with
a bounded look-back, as opposed to a task the user approved, and (3) the
decision is visible only at the platform's gateway, so a downstream verifier receives no artifact it can check itself. In contrast, in $\AIS$ the
user signs the scope of each task, the Task Token lives as long as the
task, and every verifier on the path evaluates the same signed object,
although only the verifier that holds the state of a cumulative limit
enforces it.
Furthermore, our restrictions are part of what the user signed, so neither the
agent nor its host can reset them. Unlike AgentCore, $\AIS$
uses delegation instead of impersonation. The two are complementary: a gateway
can evaluate our admissibility check alongside its own policies, with the
account policy as an outer ceiling, and the vault remains the natural home for
the third-party tokens that $\AIS$ does not manage.

Table~\ref{tab:pap} summarizes the comparison with PAP and AgentCore.
Table~\ref{tab:comparison} rates each approach against the goals G1 to G4,
whereas Table~\ref{tab:pap} splits those goals into the individual mechanisms
that PAP and AgentCore document, so that each entry can be checked against one
passage of the source.

\begin{table*}[!t]
\caption{Expanded comparison of PAP~\cite{pap}, Amazon Bedrock
AgentCore~\cite{agentcore-identity,agentcore-policy,agentcore-temporal}, and
$\AIS$. \yes{} = provided, \half{} = partial, \no{} = the source documents a design
without the property, $-$ = the source does not document the property either way; each entry
is justified in \appref{sec:justify}. The rows from ``User signs delegated
authority'' to ``Formal security definitions'' concern authority the user
signs. (a) Over the actions that one verifier sees. (b) For verifiers that
trust $\pk_\ca$. (c) Except the identity service, which is the trust anchor
(Corollary~\ref{cor:issuer}). (d) The mechanism is specified; that a
withdrawal takes effect is an assumption of the model. (e) For one user and a
single honest verifier (\S\ref{sec:composed}). PAP entries follow version 1.0
(November 2026);
AgentCore entries reflect its public documentation as of October 2026.}
\label{tab:pap}
\centering
\small
\begin{tabular}{lccc}
\toprule
Property & PAP & AgentCore & $\AIS$ \\
\midrule
Fresh, replay-protected requests (nonce) & \half & $-$ & \yes \\
Unlinkable user identifiers across verifiers & \yes & \half & \no \\
Infrastructure cannot grant authority & $-$ & $-$ & \yes$^{c}$ \\
At-most-once authorization of an action & \yes & $-$ & \half \\
Builds only on deployed standards & \yes & \half & \half \\
Custody of third-party OAuth credentials & \no & \yes & \no \\
Deterministic, model-free enforcement & $-$ & \half & \yes \\
Fine-grained, structured scope over tool arguments & \no & \yes & \yes \\
Cumulative and count restrictions at authorization time & \no & \half & \yes$^{a}$ \\
\midrule
User signs delegated authority that each action is checked against & \no & \no & \yes \\
Authority checkable by a third party (e.g.\ payments) & \no & \no & \yes$^{b}$ \\
Per-task authority (not per account, OAuth grant, or session) & \no & \no & \yes \\
Restrictions bound to the task, not resettable by the caller & \no & \no & \yes$^{a}$ \\
Delegation rather than impersonation & \half & \no & \yes \\
Each agent instance has its own signing key & \half & \no & \yes \\
Commitment to the user's instruction & \no & \no & \yes \\
Key custody and post-compromise recovery & \half & \half & \half \\
Revocation targeted at one agent or one task & \half & \half & \yes$^{d}$ \\
Formal security definitions and proofs for delegated authority & \no & \no & \yes$^{e}$ \\
\bottomrule
\end{tabular}

\end{table*}

\endgroup

\clearpage

\section*{Disclaimer}
This paper was prepared for informational purposes by the Artificial Intelligence Research group of JPMorgan Chase \& Co and its affiliates (``J.P. Morgan'') and is not a product of the Research Department of J.P. Morgan. J.P. Morgan makes no representation and warranty whatsoever and disclaims all liability for the completeness, accuracy or reliability of the information contained herein. This document is not intended as investment research or investment advice, or a recommendation, offer or solicitation for the purchase or sale of any security, financial instrument, financial product or service, or to be used in any way for evaluating the merits of participating in any transaction, and shall not constitute a solicitation under any jurisdiction or to any person, if such solicitation would be unlawful.
\textcopyright\ 2026 JPMorgan Chase \& Co.

\bibliographystyle{IEEEtranS}
\bibliography{full_references}

\appendices

\newcommand{\inlineappendix}[1]{%
  \par\addvspace{\baselineskip}%
  \refstepcounter{section}%
  \noindent{\normalfont\normalsize\bfseries
    APPENDIX \thesection.\ #1}\enspace
    \par\addvspace{\baselineskip}%
}

\section{Preliminaries and System Model}
\label{sec:prelims}

Let us begin with the notation and the cryptographic tools that the
construction uses, then fix the parties and their trust, and finally the
adversary against which Section~\ref{sec:composed} proves \sys{} secure.

\subsection{Notation and Signatures}
\label{sec:tools}

\paragraph{Notation.} We write $\kappa$ for the security parameter, PPT for probabilistic polynomial
time, and $\negl(\cdot)$ for a negligible function. We write
$x \stackrel{\$}{\gets} S$ for sampling uniformly from a set $S$,
$(a, b, \ldots)$ for an injective encoding of a tuple, and $a \| b$ for the
unambiguous concatenation of $a$ and $b$.

\paragraph{Digital Signatures.} Let us recall the definition of a signature
scheme. A signature scheme $\Sig = (\Gen, \Sign, \Vrfy)$ consists of a key
generation algorithm $\Gen(1^\kappa) \to (\sk, \pk)$, a signing algorithm
$\Sign_{\sk}(m) \to \sigma$, and a deterministic verification algorithm
$\Vrfy_{\pk}(m, \sigma) \to \{0,1\}$, such that $\Vrfy_{\pk}(m, \Sign_{\sk}(m))
= 1$ for every $m$ and every key pair output by $\Gen$. A \emph{signed object},
such as a token, carries its message $m$ together with the signature
$\Sign_{\sk}(m)$, and verifying it means verifying the signature on $m$. Our
authenticity claims concern the message that was signed.

\paragraph{Labels.} Every message a party signs begins with a label naming its
type, written in typewriter font. We use $\lab{kb}$ for the identity service's
key-binding token, $\lab{att}$ for an attestation that proves possession of a
key by signing a one-time challenge of the party it is sent to, $\lab{ID}$ for the Identity Token, $\lab{task}$ for the Task Token,
$\lab{act}$ for the agent's signature on an action, $\lab{ua}$ for a user
approval, $\lab{ot}$ for a keyless One-Time Token, $\lab{orch}$ for an orchestrator's attestation (\S\ref{sec:multi-verifier}), $\lab{epoch}$ for an epoch
token, which binds an agent to its signing key for one epoch
(\appref{sec:recovery}), and $\lab{revoke}$ for a revocation record, whose
target is named by $\lab{IT}$, $\lab{TT}$, or $\lab{OTT}$, and $\lab{status}$ for a status list that the identity service signs. Labels are distinct,
so a signature produced on one type of message never verifies as another.

The definitions below capture what the construction asks of its two
primitives. Intuitively, a signature scheme is secure if nobody without the
secret key can sign a new message, even after seeing signatures on messages of
its own choice, and a hash function is collision resistant if nobody can find
two inputs with the same digest.

\begin{definition}[EUF-CMA Security~\cite{gs}]
A signature scheme $\Sig$ is \emph{Existentially UnForgeable under Chosen
Message Attack} (EUF-CMA) if for every PPT adversary $\adv$,
\begin{align*}
  &\Adv^{\mathrm{euf}}_{\Sig,\adv}(\kappa) =
  \Pr\Bigl[\Vrfy_{\pk}(m^*,\sigma^*)=1 \wedge m^* \notin Q \;:\;\\
  &\quad (\sk,\pk)\gets\Gen(1^\kappa),\
  (m^*,\sigma^*)\gets\adv^{\Sign_{\sk}(\cdot)}(\pk)\Bigr]\\
  &\le \negl(\kappa),
\end{align*}
where $Q$ is the set of messages $\adv$ submitted to its signing oracle
$\Sign_{\sk}(\cdot)$.
\end{definition}

\begin{definition}[Collision Resistance]
A hash function family $H$ is \emph{collision resistant} if for every PPT
adversary $\adv$, the probability $\Adv^{\mathrm{cr}}_{H,\adv}(\kappa)$ that
$\adv$, given a key for $H$, outputs $x \ne x'$ with $H(x) = H(x')$ is at most
$\negl(\kappa)$.
\end{definition}

For simplicity, we leave the hash key implicit, as deployments fix SHA-256.

\subsection{System Model: Parties and Trust}
\label{sec:setup}

Our model covers one user who signs the Identity Token and the Task Tokens of
\S\ref{sec:intro} for any number of agents, each of which acts alone;
\S\ref{sec:subagents} extends the construction to sub-agents. Each agent acts for exactly one user, so the verifier's identity state, which
it keys by the agent's key, belongs to one user, and several users of one
verifier have disjoint agents and disjoint state. We call a Task
Token \emph{live} when it is user-signed and unexpired.

\paragraph{Parties.} The system has seven parties, with the following roles.
\begin{itemize}[nosep]
\item User $\user$: reviews and signs the scopes and approves exact actions.
\item Agent $\agent$: carries out the user's tasks and signs each action.
\item Interpreter: proposes scopes from the user's instructions for the user
  to review (\S\ref{sec:interpreter-impl}).
\item Identity service $\ca$: certifies the user's key and signs the status
  list; the trust anchor.
\item Verifier $\verifier$: decides whether to allow each action and keeps the
  state of the restrictions. The verifier is the resource server (RS) that
  performs the action, a local policy decision point (PDP);
  \appref{sec:rs-as} gives the variant in which an authorization server (AS)
  is the verifier, a remote PDP.
\item Status host: serves the signed status list, untrusted.
\item Auditor: checks the evidence of accepted actions after the fact.
\end{itemize}
In more detail, the \emph{user} $\user$, a person or organization, holds a
key $\sk_\user$. The user reviews and signs the scopes of the Identity Token
and the Task Tokens, and approves an exact action by signing a user approval
over the action shown for signing. The \emph{identity service} $\ca$ of the
endpoint certifies the user's key and signs the status list
(\S\ref{sec:kb}). It is the trust anchor even when the same operator hosts
the verifier. The status list may be served by an untrusted host, since the
verifier checks the identity service's signature on it. The \emph{agent}
$\agent$ processes untrusted input and signs each action with its key
$\sk_\agent$ through its signer (\S\ref{sec:custody}). An adversary that
compromises the agent runtime can obtain signatures through its signer, and
one that breaks the signer can extract the signing key. The \emph{verifier} $\verifier$\label{sec:boundary}, in the
OAuth profile the resource server, decides whether to allow each action. It
sits at the last point at which an
action can still be refused, such as a payments guardrail or an API endpoint.
We call the service that receives and executes the action the
\emph{endpoint}; the verifier is the component in front of it that decides
whether the endpoint may execute the action.
We assume it is honest and cannot be bypassed. The verifier is stateful: it
keeps its own state $\mathsf{state}_\verifier$, which lets it enforce
restrictions that span several actions, tasks, or agents. For example, a user
may allow an agent to spend at most USD~500 a month across all of its tasks,
or to enroll at most three new payees at the user's bank. The verifier
records in $\mathsf{state}_\verifier$ the amount spent and the payees
enrolled, and refuses an action that would exceed either limit. In general, $\mathsf{state}_\verifier$ holds what the restrictions of
the scopes read: for instance, a count of actions or a running total of
amounts, over the whole lifetime of a scope or over a rolling window, or the
set of values already used, such as the payees enrolled. How the state is
organized is a design choice of the verifier; our results only fix that
the admissibility function $\Adm$, which decides whether a scope admits an
action (\S\ref{sec:adm}), reads it and that the commit updates it. We assume
that one authoritative verifier holds the state of each such restriction.
In practice there is one verifier per endpoint, and a cumulative restriction
holds over the actions that its verifier sees; \S\ref{sec:multi-verifier}
enforces a limit that spans endpoints. We
also assume that the endpoint delivers each action the verifier commits
exactly once (\S\ref{sec:verify}).

\paragraph{Consequential Actions.} Which actions need a user approval is
fixed by a \emph{consequential-action policy}, a predicate $\mathsf{Cons}$
that the verifier evaluates on the action and the user-signed tokens
presented with it, and that does not change during an execution; we write
$\mathsf{Cons}(\tau) \in \{0, 1\}$ when the tokens are clear. An action is
\emph{consequential} when $\mathsf{Cons}(\tau) = 1$. The endpoint may
publish the policy with its contract, or the user may sign it into a scope as
an approval restriction (``ask me before you buy'', \S\ref{sec:impl}), and
our guarantees about approvals hold for every action that $\mathsf{Cons}$
marks.
Other
parties may inspect the evidence that a verifier keeps, for example to audit
it, without holding its state.

\paragraph{Status.} The identity service signs each status list under
$\sk_\ca$, and whoever hosts and serves the list only transports it. We call
the following the \emph{status validity check}: the verifier accepts a status
list only if the identity service's signature on it verifies, its issue time
is within the list's lifetime at the current time, the mapping from each status index to the
identifier it stands for (agent key, task identifier $\tid$, or the identifier $\aid$ of a One-Time Token or
user approval) is
authenticated as in \S\ref{sec:kb}, and the status
value at that index is unrevoked. In a deployment, a corrupt host can
withhold a list or serve an older list that still passes the status validity
check, but cannot sign a new one. The results of \S\ref{sec:composed} use
status under two conditions. Correctness, that an honest run is
accepted, assumes that the verifier reads an authentic list showing the bits of
the agent and the task unset. The security results hold even when $\adv$
chooses the status view, so they do not rely on status at all.

\paragraph{Revocation.}
\label{rem:instant}
\label{sec:revocation-security}
The user withdraws an agent or a task by the revocation protocol of
\S\ref{sec:protocol-revoke}, which also states when a withdrawal takes
effect at a verifier.

\subsection{Threat Model}
\label{sec:threat}

$\adv$ is PPT and may corrupt agents adaptively, schedule revocations, advance
the clock, control the network, act as a malicious relying party that
inspects evidence without holding the verifier's state, and post to the
status list or host it. Depending on the property, $\adv$ may also control what the
status list shows, and we state which in each definition. We assume that the
user reviews each scope and approval before signing it, and our guarantees
concern what happens once the user has signed. We also assume that signing
keys are stored in HSMs, enclaves, or kernel-isolated environments
(\S\ref{rem:custody}), so that manipulating an agent's inputs does not reveal
them, and that the user signs a user approval only after being shown the exact
message, so that consent reduces to the unforgeability of the user's
signatures.

\section{Proofs of the Security Results}
\paragraph{Proofs.}
\label{sec:proofs}
This appendix assumes the syntax, games, and verifier checks V1 to V7 of \S\ref{sec:verify}, which should be read first. We prove the results above in the order they are stated: correctness
(Theorem~\ref{thm:correct}) directly, by walking through the verifier's
checks; security (Theorem~\ref{thm:composed}) through the hybrids $H_0$ to
$H_4$, after which we show condition by condition that E1 to E4 hold in $H_4$;
and the Corollaries~\ref{cor:board} and~\ref{cor:issuer} for an adversarial
status list and adversarial issuers. Correctness assumes both that the status
list the verifier reads is authentic, that is, signed by the identity service,
and, separately, that it is available at the commit. In the security proof, an
adversary with access to an honest agent's signing oracle obtains signatures
through its signer without its key, and only the corruption oracle extracts
the signing key; E3 covers the agents that were not corrupted, whatever
signatures $\adv$ obtained through their signers.

\begin{proof}[Proof of Theorem~\ref{thm:correct}]
We walk through checks V1 to V7 of \S\ref{sec:verify}.
Check V1 passes by correctness of $\Sig$, since the identity service signed
$\lab{kb} \| \pk_\user \| \mathsf{role}_\user$. Check V2 passes by correctness of
$\Sig$, since the user signed $\IT$ and $\TT$ under $\sk_\user$, and
$\verifier$ supports the schema version of $\ST$. Check V3 passes because
$\IsCons_t(\IT, \TT, \tau)$ holds: both tokens name $\pk_\agent$, the
honestly signed Task Token names $H(\IT)$, $t$ lies in the Task Token's
lifetime and hence in the Identity Token's, $\tau$ is addressed to the
audience, and $\ST \preceq \SI$. Check V4 passes by correctness of $\Sig$,
since the agent signed exactly this message under $\sk_\agent$, together with
the assumptions on $N_\verifier$ and on $|t - \mathsf{ts}|$. Check V5 passes
because $\Adm$ accepts $\tau$ under $\SI$ and $\ST$ against the verifier's
state, since by the assumption of an identical action the agent and the
verifier evaluate the same structured $\tau$. Check V6 passes
because the authentic status list that the verifier reads records $i_\agent$
and $i_\tid$ against these tokens with both bits unset. Check V7 passes by correctness of $\Sig$,
since the user signed the approval for $\tau$, $\pk_\agent$, and $\tid$ with
the audience $\tau.\mathsf{aud}$, a lifetime containing $t$, the nonce
$N'_\verifier$, and a signing time within the window, $S \preceq \ST$, and
$\Adm$ accepts $\tau$ under $S$ against the verifier's state; its identifier
is unspent and unrevoked, and its nonce unused, by assumption. The rechecks at the commit pass
because the theorem assumes each mutable predicate at the commit. Hence the
verifier accepts.
\end{proof}

\begin{proof}[Proof of Theorem~\ref{thm:composed}]
Let $H_0$ be $\mathsf{Exp}^{\mathrm{ais}}_{\adv}$.

In $H_1$, the challenger aborts if two distinct values hashed in the
experiment collide. $\B_0$ runs the experiment honestly and outputs the
collision, so the change is at most $\Adv^{\mathrm{cr}}_{H,\B_0}(\kappa)$.

In $H_2$, the challenger aborts if the verifier, or $\mathsf{Audit}$ on the
final output, accepts a key-binding token whose message the identity service never
signed. $\B_1$ receives a challenge key and sets $\pk_\ca$ to it, obtains the
user's key-binding token from its signing oracle, and uses that oracle for
other identity-service signatures needed to simulate the experiment. A token
that verifies under $\pk_\ca$ on a message never queried is an EUF-CMA
forgery. The $\lab{kb}$ label separates it from status-list messages, so the change is at most
$\Adv^{\mathrm{euf}}_{\Sig,\B_1}(\kappa)$. After this hybrid, every accepted
key-binding token names the setup key $\pk_\user$.

In $H_3$, the challenger aborts if the verifier accepts, or $\mathsf{Audit}$
accepts the final output, a chain of trust whose Identity Token, Task
Token, or user approval carries a message outside $Q_{\mathsf{I}}$,
$Q_{\mathsf{T}}$, or $Q_{\mathsf{UA}}$. $\B_2$ receives a challenge key and
sets $\pk_\user$ to it. It samples $\sk_\ca$ and every agent key itself,
answers the corruption oracle with the keys it sampled, and answers every user
oracle by forwarding the labeled message to its signing oracle. Checks V2 and
V7, and the audit checks, verify these messages under $\pk_\user$. Since every
message the user signs begins with its label, $\lab{att}$, $\lab{ID}$,
$\lab{task}$, $\lab{ua}$, $\lab{ot}$, $\lab{epoch}$, or $\lab{revoke}$, a
message outside the set for its label
was never queried, and $\B_2$ outputs it with its signature as a forgery. The
change is at most $\Adv^{\mathrm{euf}}_{\Sig,\B_2}(\kappa)$.

In $H_4$, the challenger aborts if the verifier accepts a $\sigma_\agent$ under
the key of an honest agent that was not corrupted before the acceptance, on a
message that the agent's signing oracle never signed. $\B_3$ guesses the index $j \le n$ of the first
such agent, embeds its challenge key as that agent's key, and obtains that
agent's signatures from its signing oracle. Check V4 accepted $\sigma_\agent$ on
a message the agent never signed, which $\B_3$ therefore never queried, so it outputs the message and $\sigma_\agent$ as its forgery. It
aborts if $\adv$ corrupts agent $j$ before this acceptance, which means the
guess was wrong, so the change is at most $n \cdot
\Adv^{\mathrm{euf}}_{\Sig,\B_3}(\kappa)$.

We now show that $\adv$ wins $H_4$ with probability 0.

\emph{E1.} By the abort of $H_2$, the key-binding token is the user's. By the abort of $H_3$, both tokens of every accepted entry were
signed by the user, and both name $\pk_\agent$, since check V3 requires it. If
$\tau$ is consequential, check V7 accepted the approval $\mathsf{UA}$ carried in
the entry's $\pi$; by the abort of $H_3$ its message lies in
$Q_{\mathsf{UA}}$, and it names $\pk_\agent$, $\tid$, and the digest
$H(\tau')$ of the action $\tau'$ the user approved, and check V7 requires
$H(\tau') = H(\tau)$. By $H_1$, $\tau' = \tau$.

\emph{E2.} The commit after check V7 adds each approval identifier to the
single authoritative $\mathsf{Spent}$ atomically with the acceptance, so no
approval is used twice. For the limits, let $\mathcal{L}_\tid$ and
$\mathcal{L}_{\pk_\agent, r, d}$ be as in E2. The
task oracle samples a fresh $\tid$
for each Task Token, which names $\tid$, so by E1 every entry of
$\mathcal{L}_\tid$ carries the same task scope $\ST$. Every Task Token names
$H(\IT)$ of its parent, which check V3 compares with the Identity Token
presented, so by $H_1$ and E1 every entry of $\mathcal{L}_{\pk_\agent, r, d}$
carries a user-signed identity scope that contains $r$ with digest $d$ of its
kind, window, units, and limits. The verifier keys
the state of a task scope by $\tid$ and that of a restriction of an identity
scope by $(\pk_\agent, r, d)$, so every entry of the series reads and updates
the same state, under whichever Identity Token it is accepted, and an entry
whose identity scope lacks $r$ or carries $r$ with another digest leaves this
state unchanged. Hence the state that check V5 reads for an entry is
that of its $\tid$, which no other entry changes, and that of its series,
which only entries of the same series change.
Let us pause to explain the condition on time and snapshot. $\Adm$ reads,
besides the restriction state, the commit time and the values the endpoint
resolves at the commit, such as a price; we call the latter the application
snapshot. The challenger records both at each commit, and the reconstruction
reruns each action on exactly these recorded inputs, so that the actual and
the reconstructed runs differ, if at all, only in the restriction state.
We show by induction on the length of $\mathcal{L}_\tid$ that, after each
commit, with the actual and the reconstructed transitions evaluated at the same
commit time and on the same application snapshot, the state of $\tid$ held in $\mathsf{state}_\verifier$ equals that
obtained by running $\Adm$ under $\ST$ on the same prefix from the initial
state. Both start from the
initial state. At the commit of the next entry, $\verifier$ reruns $\Adm$
under $\ST$ on its current state of $\tid$, which by the hypothesis equals
the reconstructed state, and on the inputs of that commit, namely the commit
time, the status list in force, and the values only the verifier knows; it commits only if $\Adm$ accepts, and the reconstruction runs the
same deterministic $\Adm$ on the same inputs, so it accepts too and reaches
the same state. For the identity scope, the same induction over
$\mathcal{L}_{\pk_\agent, r, d}$ shows that, after each commit, the state of the
series held in $\mathsf{state}_\verifier$ equals the reconstructed one: both
start from the initial state and add the same nonnegative amounts for each
entry of $\mathcal{L}_{\pk_\agent, r, d}$, under whichever Identity Token it is
accepted. At each commit, $\verifier$
accepts under $\SI$ on its state. The state of each restriction is private to
that restriction, and $\Adm$ under $\SI$ is the conjunction of its terms over
the restrictions that apply (\S\ref{sec:scope-lang}), so acceptance under $\SI$ implies acceptance under
$r$ alone on the same state of $r$. Hence the reconstruction of the series, at the same time and snapshot,
accepts as well. Hence every run of the reconstruction
accepts.

\emph{E3.} This is the abort of $H_4$.

\emph{E4.} The audit checks accept only if $\Adm(\cdot, \tau^*, \bot)$
accepts $\tau^*$ under the identity scope and the task scope carried in
$\pi^*$, and only if the Task Token names $H(\IT)$ of the Identity Token in
$\pi^*$. By the aborts of $H_2$ and $H_3$ the user signed both tokens of
$\pi^*$ for the agent they name, and by $H_1$ the Task Token names that Identity Token.

Summing the changes between the hybrids gives the bound.
\end{proof}

\begin{proof}[Proof of Corollary~\ref{cor:board}]
The adversary of Theorem~\ref{thm:composed} controls the status list. By E1,
both tokens of any accepted chain of trust are signed by the user for
$\pk_\agent$, and check V5 requires the action to be admissible under both
scopes.
\end{proof}

\begin{proof}[Proof of Corollary~\ref{cor:issuer}]
The reduction $\B_2$ in the proof of Theorem~\ref{thm:composed} samples
every key other than $\sk_\user$ itself, so handing the issuer keys to $\adv$
changes nothing in it. By E1, both tokens of any accepted chain of trust
are signed by the user for $\pk_\agent$, and a consequential action carries an
approval the user signed for it, and check V5 requires the action to be
admissible under both scopes.
\end{proof}

\renewcommand{\inlineappendix}[1]{\section{#1}}
\makeatletter\let\paperlabel\label
\renewcommand{\label}[1]{\@for\@d:=\do{\def\@x{#1}\ifx\@d\@x\global\let\@isdup\relax\fi}\ifx\@isdup\relax\global\let\@isdup\undefined\paperlabel{supp-#1}\else\paperlabel{#1}\fi}
\makeatother

\inlineappendix{Constructing One-Time Tokens}
\label{sec:ott-app}

This appendix gives the keyless One-Time Token, and assumes the key-binding token and status list of \S\ref{sec:build}. The user signs a token
describing one action's scope, and the verifier named in it accepts it once.
It needs no agent key, no setup of the agent, and no service that issues or
reissues the token; the verifier still checks the user's key-binding token and
reads the status list, which makes it the simplest way to delegate a single action.

\begin{construction}[$\OTT$]
\label{con:ott}
Let $\Sig$ be a signature scheme and $H$ a hash function.
\begin{itemize}[leftmargin=1.4em,itemsep=2pt]
  \item \textbf{The token.} The user samples a fresh identifier $\aid
  \stackrel{\$}{\gets} \{0,1\}^\kappa$, reviews the action's scope $S$, the
  audience $\mathsf{aud}$, and the lifetime $[t_{\mathrm{nbf}},
  t_{\mathrm{exp}})$, and signs the One-Time Token $T = (\cert_\user, m,
  \sigma_\user)$, where
  \begin{align*}
    m &= \bigl(\lab{ot}, \aid, S, \mathsf{aud}, t_{\mathrm{nbf}},
    t_{\mathrm{exp}}, H(\mathsf{nl})\bigr),\\
    \sigma_\user &= \Sign_{\sk_\user}(m),
  \end{align*}
  and $\mathsf{nl}$ is the user's instruction. The digest uses the salted
  convention of \S\ref{sec:bind}.
  \item \textbf{Verification.} The verifier named in $\mathsf{aud}$ keeps a set
  $\mathsf{Spent}$ of spent identifiers, and accepts $T$ for an action $\tau$ at
  time $t$ only if the following hold.
  \begin{enumerate}[leftmargin=1.4em,itemsep=0pt]
    \item $\ubind$ verifies under $\pk_\ca$ and yields $\pk_\user$, and
    $\sigma_\user$ verifies on $m$ under $\pk_\user$.
    \item The user was allowed the token's scope $S$ in the first place.
    \item $\tau.\mathsf{aud} = \mathsf{aud}$, $t_{\mathrm{nbf}} \le t <
    t_{\mathrm{exp}}$, and $\Adm(S, \tau, \bot)$ accepts $\tau$.
    \item $\aid \notin \mathsf{Spent}$, and the status list does
    not show $\aid$ as revoked. The verifier adds $\aid$ to $\mathsf{Spent}$
    atomically with the effect of $\tau$.
  \end{enumerate}
  \item \textbf{Revocation.} The user withdraws an unspent token with a
  revocation record $R_{\mathsf{rev}}$ of token type $\lab{OTT}$
  and target $\aid$ (\S\ref{sec:protocol-revoke}).
\end{itemize}
\end{construction}

The verifier evaluates the scope with state $\bot$, so a One-Time Token
carries only stateless terms. A One-Time Token names no agent, so any agent
the user hands it to can redeem it, once. Where an action must be tied to a
particular agent, the user approval of \S\ref{sec:ua} binds the agent, task,
exact action, and verifier nonce, and uses its own label
\lab{ua} and type \texttt{ua+jwt}. A deployment accepts a One-Time Token as the approval of a
consequential action only if its scope $S$ pins the exact canonical request,
so that $\Adm(S, \tau, \bot)$ accepts exactly one $\tau$; since the user
signs the token, this matches the consent rule of \S\ref{sec:ua}, and values
that the endpoint resolves separately are bound as there. A One-Time Token
whose scope admits more than one request authorizes only ordinary actions.

\begin{definition}[One-Time Use]
\label{def:once}
In the experiment $\mathsf{Exp}^{\mathrm{once}}_{\adv}(\kappa)$ for a keyless
scheme, $\adv$ receives every token the user signs, and wins if honest
verifiers accept two actions under the same token. The scheme is
\emph{one-time} if $\Adv^{\mathrm{once}}_{\adv}(\kappa) \le \negl(\kappa)$.
\end{definition}

Unforgeability for $\OTT$ uses the setup of \S\ref{sec:defs}, with one oracle
$\mathcal{O}_{\mathsf{O}}$ that signs a One-Time Token on a scope, audience, and
lifetime of $\adv$'s choice and adds its message $m$ to a set
$Q_{\mathsf{O}}$. $\adv$ wins if a verifier accepts a token $T$ whose message
is not in $Q_{\mathsf{O}}$.

\begin{theorem}[Security of $\OTT$]
\label{thm:ott}
If $\Sig$ is EUF-CMA, then $\OTT$ is authority-unforgeable and one-time.
Specifically, $\Adv^{\mathrm{unf}}_{\adv}(\kappa) \le
\Adv^{\mathrm{euf}}_{\Sig,\B_0}(\kappa) + \Adv^{\mathrm{euf}}_{\Sig,\B_1}(\kappa)$, and one-time use holds unconditionally
for honest verifiers.
\end{theorem}

\begin{proof}[Proof of Theorem~\ref{thm:ott}]
For unforgeability, let us begin with the key-binding token. Suppose the
accepted $\ubind$ carries a message the identity service never signed, for
example one that binds a key of $\adv$'s choice. $\B_0$ embeds its challenge
key as $\pk_\ca$, obtains the user's key-binding token from its signing
oracle, and runs the rest of the experiment honestly, so it outputs $\ubind$
as a forgery. Otherwise $\ubind$ yields the honest $\pk_\user$. Suppose then
that $\adv$ outputs an accepted $(T, \tau)$ whose message $m$ the user never
signed. $\B_1$ embeds its challenge key as $\pk_\user$, computes
$\ubind$ itself, and answers $\mathcal{O}_{\mathsf{O}}$ and
$\mathcal{O}_{\mathsf{rev}}$ with its signing oracle. Verification step 1 of Construction~\ref{con:ott}
accepted $\sigma_\user$ on $m$, so $\B_1$ outputs $(m,
\sigma_\user)$ as its forgery. Since $m$ begins with $\lab{ot}$, no
revocation the user signed can serve. The simulation is perfect. For one-time
use, a token is accepted only by the verifier named in $\mathsf{aud}$, which
adds $\aid$ to $\mathsf{Spent}$ atomically with the first acceptance, so a
second acceptance under the same $\aid$ is impossible. The proof assumes one authoritative set $\mathsf{Spent}$ per
token and does not authenticate the presenter: the token is a bearer token.
This completes the proof.
\end{proof}

\inlineappendix{Walking Through Example Tokens}
\label{sec:examples}

This appendix gives complete tokens for a calendar assistant, walks a request
through checks V1 to V7 of \S\ref{sec:verify}, realized by steps R1 to R9 of \S\ref{supp:verify}, and shows a One-Time Token
and a user approval for the same event. The listings are decoded headers and
payloads, abridged for reading; keys, thumbprints, digests, and identifiers in
angle brackets or with descriptive names are placeholders, not valid wire
values. Sections \ref{sec:examples}.1 and \ref{sec:examples}.2 issue the Identity Token and the Task Token, \ref{sec:examples}.3
and \ref{sec:examples}.4 send and verify one request, and \ref{sec:examples}.5 and \ref{sec:examples}.6 show the two ways of
authorizing one event: a keyless One-Time Token, and a User Approval for an
action that the agent requests.

\subsection{Issuing the Identity Token}

The assistant may read and write the user's primary calendar for meetings of
at most 20 attendees, and may only read two colleagues' calendars. Its
restriction requires the agent to still be active.
Listing~\ref{lst:identity-token} shows its Identity Token. The user issues
it, so \texttt{iss} carries the thumbprint $\mathsf{jkt}_\user$ of the user's
key, the key that the key-binding token in \texttt{ukb} binds.

\begin{lstlisting}[basicstyle=\ttfamily\footnotesize,breaklines=true,
  showstringspaces=false,caption={An Identity Token (header and claims).},label={lst:identity-token}]
{ "typ": "at+jwt", "alg": "ES256", "jwk": "<user public key>", "ukb": "<key-binding token>" }
{
  "iss": "user-key-thumbprint-U",
  "sub": "did:key:z6MkCalendarAgent7",
  "client_id": "did:key:z6MkCalendarAgent7",
  "aud": "https://calendar.example/api",
  "iat": 1791982800, "nbf": 1791982800, "exp": 1794574800,
  "jti": "identity-token-calendar-001",
  "scope": "calendar_read calendar_write",
  "cnf": { "jkt": "agent-key-thumbprint-7" },
  "authorization_details": [{
    "type": "https://agents.example/authorization-details/agent-authority",
    "schema_version": "authorization_details_schema_1.0",
    "agent_type": "calendar-agent",
    "intent_binding": { "digest": "base64url-salted-sha256-of-identity-prompt" },
    "capabilities": [{
      "id": "calendar-own-read",
      "actions": ["calendar_read"],
      "resources": { "resource_type": "calendar",
                     "selectors": { "calendar_id": ["primary"] } },
      "attributes": {}
    }, {
      "id": "calendar-own",
      "actions": ["calendar_write"],
      "resources": { "resource_type": "calendar",
                     "selectors": { "calendar_id": ["primary"] } },
      "attributes": {
        "input_constraints": { "attendees.count": { "lte": 20 } } }
    }, {
      "id": "calendar-colleague",
      "actions": ["calendar_read"],
      "resources": { "resource_type": "calendar",
                     "selectors": { "calendar_id": ["team-lead", "designer"] } },
      "attributes": {}
    }],
    "restrictions": [{
      "restriction_id": "identity-active",
      "involved_capabilities": ["calendar-own-read", "calendar-own",
                                "calendar-colleague"],
      "definition": { "kind": "agent_status", "allowed": ["active"] }
    }]
  }]
}
\end{lstlisting}

Separate capabilities keep the calendars the assistant may modify apart from those
it may only inspect. The action and the resource must match within one
capability, so the evaluator cannot take \texttt{calendar\_write} from
\texttt{calendar-own} and a colleague's calendar from
\texttt{calendar-colleague}. The Identity Token contains no task identifier, no
objective, and no task scope.

\subsection{Issuing the Task Token}

Listing~\ref{lst:task-token} shows the Task Token for one task: create a single
event named ``Project review'' on the primary calendar, with at most 8
attendees, before 13:45. Its \texttt{intent\_binding} carries the salted digest
$H(\mathsf{nl})$ of the user's request (\S\ref{sec:interpreter-impl}), and the user keeps
the salt.

\begin{lstlisting}[basicstyle=\ttfamily\footnotesize,breaklines=true,
  showstringspaces=false,caption={A Task Token (header and claims).},label={lst:task-token}]
{ "typ": "task+jwt", "alg": "ES256", "jwk": "<user public key>", "ukb": "<key-binding token>" }
{
  "iss": "user-key-thumbprint-U",
  "sub": "did:key:z6MkCalendarAgent7",
  "aud": "https://calendar.example/api",
  "iat": 1791983100, "exp": 1791985500,
  "jti": "task-token-review-001",
  "ith": "base64url-sha256-of-identity-token",
  "cnf": { "jkt": "agent-key-thumbprint-7" },
  "authorization_details": [{
    "type": "https://agents.example/authorization-details/agent-authority",
    "schema_version": "authorization_details_schema_1.0",
    "task_id": "task-project-review-001",
    "objective": "Schedule the approved project review",
    "intent_binding": { "digest": "base64url-salted-sha256-of-request" },
    "capabilities": [{
      "id": "schedule-project-review",
      "actions": ["calendar_write"],
      "resources": { "resource_type": "calendar",
                     "selectors": { "calendar_id": ["primary"] } },
      "attributes": {
        "input_constraints": {
          "title": { "eq": "Project review" },
          "attendees.count": { "lte": 8 } },
        "usage_limits": { "lifetime_count": 1 } }
    }],
    "restrictions": [{
      "restriction_id": "task-expiry",
      "involved_capabilities": ["schedule-project-review"],
      "definition": { "kind": "expires_at", "value": "2026-10-14T13:45:00Z" }
    }]
  }]
}
\end{lstlisting}

Let us run the issuance check of this task scope against the identity scope. The task
capability \texttt{schedule-project-review} narrows the identity capability
\texttt{calendar-own}. Its actions are the same, its resource type is the same,
its selector keeps the single value \texttt{primary}, and its constraints are
stricter, since it adds a title and tightens the attendee bound from 20 to 8.
The task restriction adds an expiry, while the identity restriction
\texttt{identity-active} still applies, although the Task Token does not repeat
it.

\subsection{Sending the Request}

Listing~\ref{lst:request} shows the request that creates the event with four
attendees, and Listing~\ref{lst:dpop} the request signature the agent signs for it.

\begin{lstlisting}[basicstyle=\ttfamily\footnotesize,breaklines=true,
  showstringspaces=false,caption={A request carrying both tokens.},label={lst:request}]
POST /api/calendars/primary/events HTTP/1.1
Host: calendar.example
Authorization: DPoP <identity-token>
DPoP: <dpop-proof>
Task-Authorization: <task-token>
Content-Type: application/json

{ "title": "Project review",
  "start": "2026-10-14T17:00:00Z", "end": "2026-10-14T17:45:00Z",
  "attendees": ["user@example.com", "lead@example.com",
                "designer@example.com", "engineer@example.com"] }
\end{lstlisting}

\begin{lstlisting}[basicstyle=\ttfamily\footnotesize,breaklines=true,
  showstringspaces=false,caption={The request signature (header and claims).},label={lst:dpop}]
{ "typ": "dpop+jwt", "alg": "EdDSA",
  "jwk": { "kty": "OKP", "crv": "Ed25519", "x": "base64url-agent-public-key" } }
{
  "htm": "POST",
  "htu": "https://calendar.example/api/calendars/primary/events",
  "iat": 1791983400,
  "jti": "dpop-proof-001",
  "nonce": "server-issued-nonce",
  "ath": "base64url-sha256-of-identity-token",
  "tth": "base64url-sha256-of-task-token",
  "adh": "base64url-sha256-of-canonical-request"
}
\end{lstlisting}

\subsection{Verifying the Request}

The resource server first derives the action:
\texttt{POST /calendars/primary/events} gives \texttt{calendar\_write} on
\texttt{calendar:primary}, with title ``Project review'' and four attendees. It
then runs checks V1 to V7 of \S\ref{sec:verify}. (V1) The key-binding
token in \texttt{ukb} verifies under $\pk_\ca$ and names the \texttt{jwk} key.
(V2) The Identity Token's signature, audience, and lifetime verify, and the Task
Token verifies under the same user key, with this API in \texttt{aud}. (V3) Both
tokens name the same agent and key, \texttt{ith} matches the Identity Token,
the task's 13:05 to 13:45 on 14 October lies within the Identity Token's
lifetime, from 14 October to 13 November, and the task capability fits
\texttt{calendar-own}. (V4) The proof key's thumbprint equals
\texttt{agent-key-thumbprint-7}, \texttt{ath} and \texttt{tth} match the two
tokens, and \texttt{adh} matches the digest the server computes from the
method, the full URI, and the body of Listing~\ref{lst:request}. No header of
Listing~\ref{lst:request} carries an input of the action, so the digest covers
no header. (V5)
\texttt{calendar-own} allows writing to the primary calendar with $4 \le 20$
attendees, \texttt{schedule-project-review} matches with the exact title and
$4 \le 8$ attendees, the restriction passes, the capability's single use
(\texttt{lifetime\_count} of 1) is still available, and the user's role in the
key-binding token allows writing to the user's own calendar. (V6) The agent's
and the task's bits are unset. (V7) Creating an event is not consequential under
the consequential-action policy, so no user approval is needed. Table~\ref{tab:denied} starts each variant
from this state, in which the agent's and the task's bits are unset, the single
use of the task capability is unspent, and the request signature's
\texttt{jti} is unseen, and shows how variants of the request fail, even though the Identity Token's \texttt{scope}
contains \texttt{calendar\_write}.

\begin{table*}[!t]
\centering\small
\caption{Variants of the request and the check of V1 to V7 at which each is denied.}
\label{tab:denied}
\begin{tabularx}{\textwidth}{@{}>{\raggedright\arraybackslash}p{0.33\textwidth}p{0.08\textwidth}X@{}}
\toprule
Variant & Check & Reason \\
\midrule
Write an event to the team lead's calendar & V5 & \texttt{calendar-colleague}
  has the resource but only reading, and \texttt{calendar-own} has writing but
  only for the primary calendar. Capabilities are never combined. \\
Create ``Project review'' with 10 attendees & V5 & The identity bound of 20
  passes, but the task bound of 8 fails. \\
Create an event titled ``Budget approval'' & V5 & The title differs from the
  approved title. \\
Replay the same request signature & V4 & Its \texttt{jti} has been seen. \\
Attach a different Task Token to a signed request & V4 & \texttt{tth} names the
  Task Token the call was signed under, not the one presented. \\
Use the tokens after the agent is revoked & V6 & The agent's bit in the
  status list is set, which overrides the unexpired tokens. \\
Present an Identity Token without an authenticated status mapping & V6 & The identity service
  holds no index recorded against it. \\
Use the Task Token after the user revokes the task & V6 & The task's bit is
  set. \\
Sign with a different private key & V4 & The proof key's thumbprint does not
  match \texttt{cnf.jkt}. \\
\bottomrule
\end{tabularx}
\end{table*}

\subsection{Authorizing One Event with a Keyless One-Time Token}

Under $\OTT$, the user would instead sign the token of Listing~\ref{lst:ott}
under $\sk_\user$, and any holder of the token could create one event that its
capability admits, once. The API
checks the user's signature and key-binding token, the audience, the lifetime, the
capability, and that \texttt{jti} is unspent. The token fixes only what its
capability states: the primary calendar, the title, and at most eight
attendees. It leaves open the start time, the duration, and who the attendees
are, so whoever presents it first may create any event that meets these
constraints, and the verifier attributes the event to no agent.

\begin{lstlisting}[basicstyle=\ttfamily\footnotesize,breaklines=true,
  showstringspaces=false,caption={A One-Time Token (header and claims).},label={lst:ott}]
{ "typ": "ott+jwt", "alg": "ES256", "jwk": "<user public key>", "ukb": "<key-binding token>" }
{
  "iss": "user-key-thumbprint-U",
  "aud": "https://calendar.example/api",
  "nbf": 1791983100, "exp": 1791985500,
  "jti": "ott-7f3a9c21e4",
  "authorization_details": [{
    "type": "https://agents.example/authorization-details/agent-authority",
    "schema_version": "authorization_details_schema_1.0",
    "objective": "Schedule the approved project review",
    "intent_binding": { "digest": "base64url-salted-sha256-of-request" },
    "capabilities": [{
      "id": "schedule-project-review",
      "actions": ["calendar_write"],
      "resources": { "resource_type": "calendar",
                     "selectors": { "calendar_id": ["primary"] } },
      "attributes": {
        "input_constraints": {
          "title": { "eq": "Project review" },
          "attendees.count": { "lte": 8 } } }
    }]
  }]
}
\end{lstlisting}

\subsection{Approving a Consequential Action with a User Approval}

If the consequential-action policy marks the event as consequential, check V7 also needs
a user approval. The user signs the user approval of Listing~\ref{lst:approval}, a JWT of type
\texttt{ua+jwt},
which additionally names the agent's key in \texttt{cnf.jkt}, the task in
\texttt{task\_id}, and the digest $H(\tau)$ of exactly this action in
\texttt{act\_hash}, together with the verifier's nonce $N'_\verifier$ in
\texttt{nonce} and the signing time $t''$ in \texttt{iat}. The verifier
accepts it only for the action whose digest it
computes from the request, presented under this agent key and task, and only
once. Its scope passes the issuance check against the task scope, $S \preceq \ST$, as V7 requires:
its capability has the same action and resource as
\texttt{schedule-project-review}, keeps its title and attendee bound, and adds
the exact start time, and retains the task's one-use limit. The scope admits
the action; \texttt{act\_hash} binds the approval to its exact encoding. Unlike
the One-Time Token above, the approval therefore fixes every field of the
structured action $\tau$, including the start time and the attendees, and
\texttt{act\_hash} is the digest of that structured action, the same $H(\tau)$
that check V7 recomputes, while the request signature carries the separate
request digest \texttt{adh}.
Every constrained field here is a field of $\tau$. Had the
application also displayed a value that the calendar resolves separately,
such as the price of a booked room, and required the user to approve it, the
approval scope would include an \texttt{eq} constraint on that value, which
the verifier reevaluates against the current value at the commit, denying the
action if it has changed.
The verifier charges the task's state once when it commits, and separately
marks the approval identifier spent. Repeating the limit in the approval
does not charge the task's state twice.

\begin{lstlisting}[basicstyle=\ttfamily\footnotesize,breaklines=true,
  showstringspaces=false,caption={A user approval (header and claims).},label={lst:approval}]
{ "typ": "ua+jwt", "alg": "ES256", "jwk": "<user public key>", "ukb": "<key-binding token>" }
{
  "iss": "user-key-thumbprint-U",
  "aud": "https://calendar.example/api",
  "iat": 1791983420, "nbf": 1791983420, "exp": 1791983720,
  "jti": "approval-5b81d0c2",
  "nonce": "verifier-nonce-N2-7f3a",
  "cnf": { "jkt": "agent-key-thumbprint-7" },
  "task_id": "task-project-review-001",
  "act_hash": "base64url-sha256-of-action",
  "authorization_details": [{
    "type": "https://agents.example/authorization-details/agent-authority",
    "schema_version": "authorization_details_schema_1.0",
    "intent_binding": { "digest": "base64url-salted-sha256-of-request" },
    "capabilities": [{
      "id": "approve-project-review",
      "actions": ["calendar_write"],
      "resources": { "resource_type": "calendar",
                     "selectors": { "calendar_id": ["primary"] } },
      "attributes": {
        "input_constraints": {
          "title": { "eq": "Project review" },
          "attendees.count": { "lte": 8 },
          "start": { "eq": "2026-10-14T17:00:00Z" } },
        "usage_limits": { "lifetime_count": 1 } }
    }]
  }]
}
\end{lstlisting}

\inlineappendix{Checking Compliance with OAuth and JOSE Standards}
\label{sec:compliance}

This appendix adds the standards view of our encoding: it records how the tokens of \S\ref{sec:oauth-profile} relate to
published internet standards. We reuse existing token formats wherever we can,
so that existing JWT libraries can parse the tokens and check their type,
audience, and lifetime. Readers should first read \S\ref{sec:oauth-profile},
which states which checks a standard gateway runs, which need configuration
(see The Issuer below), and which need verifier code at the resource server.
Table~\ref{tab:standards} lists the standards and their use, and the paragraphs
below state where we depart from them.
Let us begin with the departures and what they require of an implementation.
The Identity Token follows the RFC~9068 serialization, with adapted semantics
for \texttt{iss} and \texttt{sub} and with the issuer's key discovered from the
\texttt{jwk} header and the key-binding token rather than from \texttt{iss} and
\texttt{kid}. The Task Token and the User Approval are custom token types. The
claims \texttt{tth} and \texttt{adh} that we add to the DPoP proof need
verifier code, as do the key-binding token and the user-signed withdrawal
path. We keep the signed bitstring of the token status list but change how a
token references its bit: the signed list maps each index to a token
identifier, in place of an index carried in the token. JWS, RFC~7638, and
RFC~7800 are used as published, and the \texttt{authorization\_details}
types take their meaning from the endpoint's contract. A gateway can apply the
standard JWT and DPoP checks, while AuTHENA validation runs at the
enforcement boundary at the resource server. When a gateway is introduced, the
resource server still reads the status bits of the agent and the task and
checks the user's role in the key-binding token.

\begin{table*}[!t]
\centering
\caption{Standards used by the instantiation.}\label{tab:standards}
\begin{tabular}{>{\raggedright\arraybackslash}p{0.3\textwidth}>{\raggedright\arraybackslash}p{0.62\textwidth}}
\toprule
\textbf{Standard} & \textbf{How the instantiation uses it} \\
\midrule
JWT, RFC~7519~\cite{rfc7519} & The Identity Token, the Task Token, the User Approval, and the One-Time Token are JSON Web Tokens. \\
JWS, RFC~7515~\cite{rfc7515} & The user signs each token, and the agent signs
  each request signature, as JSON Web Signatures. The user's public key travels
  in the \texttt{jwk} header and the key-binding token in \texttt{ukb}. \\
JWT access tokens, RFC~9068~\cite{rfc9068} & The Identity Token follows the
  structure of this profile, including \texttt{typ=at+jwt} and the claims
  \texttt{iss}, \texttt{sub}, \texttt{aud}, \texttt{exp}, \texttt{iat}, and
  \texttt{jti}. \\
OAuth 2.0, RFC~6749~\cite{rfc6749} & The agent runtime presents the Identity
  Token as an access token. With the issuers of Remark~\ref{rem:issuers}, an
  authorization server distinct from the identity service reissues it. \\
Rich Authorization Requests, RFC~9396~\cite{rfc9396} & Capabilities and
  restrictions travel in the \texttt{authorization\_details} claim. \\
DPoP, RFC~9449~\cite{rfc9449} & Every request carries a request signature, which
  RFC~9449 calls a DPoP proof, signed with the agent's key. \\
OAuth token revocation, RFC~7009~\cite{rfc7009} & Provides the standard
  client-facing revocation endpoint. The user-signed withdrawal path of
  \S\ref{sec:dpop-revocation} is a profile extension, and resource servers
  still check authenticated status. \\
Proof-of-possession key semantics, RFC~7800~\cite{rfc7800} & The
  \texttt{cnf} claim names the agent key in both tokens. \\
JWK thumbprint, RFC~7638~\cite{rfc7638} & \texttt{cnf.jkt} carries the
  thumbprint of the agent key. \\
W3C DIDs~\cite{did-core} & Each agent's public key is encoded as a
  \texttt{did:key} in \texttt{sub}. \\
JWT best current practices, RFC~8725~\cite{rfc8725} & Each kind of token has
  its own explicit type, \texttt{at+jwt}, \texttt{task+jwt},
  \texttt{ua+jwt}, and \texttt{ott+jwt}, and each verifier accepts only an allow-listed
  \texttt{alg}. \\
Token status lists~\cite{oauth-status-list} & The identity service publishes
  one bit per agent and task in the signed bitstring, with a signed mapping from
  each index to a token identifier in place of an index in the token; withdrawn approval identifiers are listed separately. \\
\bottomrule
\end{tabular}
\end{table*}

\paragraph{The Issuer.} RFC~9068 expects an access token to be issued by an
authorization server, whose key a resource server finds from \texttt{iss} and
\texttt{kid}. Our Identity Token is issued by the user instead, so \texttt{iss} carries the
thumbprint $\mathsf{jkt}_\user$ of the user's key, and a verifier
finds the user's key in the \texttt{jwk} header and checks its thumbprint
against the key-binding token in \texttt{ukb}, which verifies under $\pk_\ca$. This is the main departure from the profile, and the reason a stock
gateway cannot validate the Identity Token without new trust configuration. A
deployment that needs a conventional issuer can add one as in
Remark~\ref{rem:issuers}. A gateway then validates the reissued envelope
under the authorization server's key, while the resource server still checks
the user's signature on the embedded token, the key-binding token under
$\pk_\ca$, and the agent-specific checks above, and Corollary~\ref{cor:issuer}
covers a compromised authorization server.

\paragraph{The Subject.} RFC~9068, Section~2.2 recommends that \texttt{sub}
identify the resource user when one is involved. We depart from this
recommendation and name the agent, since the agent is the party whose actions
are checked and logged. A deployment that must name the user in \texttt{sub}
can do so and identify the agent with the \texttt{act} claim of
RFC~8693~\cite{rfc8693}.

\paragraph{The Task Token.} The Task Token reuses the JWT, JWS, and
\texttt{authorization\_details} formats and declares its own type,
\texttt{task+jwt}, so that it is never mistaken for an Identity Token. No
current standard defines a second, task-level token, so its transport is our
own, a \texttt{Task-Authorization} request header. A deployment may use
another transport, provided the Task Token keeps the same subject, audience,
lifetime, and task scope. RFC~9396 defines \texttt{authorization\_details} for
authorization requests and access tokens, and we extend its use to the Task
Token.

\paragraph{Fine-Grained Authorization.} The \texttt{type} URI selects this
authorization-details format, and a production deployment places it under a
domain it controls. Consistent with RFC~9396, Section~5, a party that receives
an unknown \texttt{type} or an invalid element refuses it with the
\texttt{invalid\_authorization\_details} error.

\paragraph{Proof of Possession.} Both tokens carry \texttt{cnf.jkt}, the
RFC~7638 thumbprint of the agent's public key. The Identity Token is presented
with the \texttt{DPoP} authorization scheme, and a DPoP-bound token presented
as \texttt{Bearer} is rejected. We do not use \texttt{cnf.jwk}, and a verifier
rejects a token that carries it in place of \texttt{jkt}. The request signature
carries the agent's public JWK in its header, and covers the method in
\texttt{htm}, the URI in \texttt{htu}, the time in \texttt{iat}, a proof
identifier in \texttt{jti}, and the hash of the Identity Token in
\texttt{ath}. We add the claim \texttt{tth}, the hash of the Task Token
computed as \texttt{ath} is for an access token, and the claim \texttt{adh},
the digest of the canonical request including its query, headers, and body,
which RFC~9449 permits as additional claims. Libraries that implement only RFC~9449 ignore them, so only an
agent-aware verifier enforces them. Since \texttt{tth} and \texttt{adh} are not
registered claim names, a deployment should either register them in the IANA JSON Web Token Claims
registry or use a collision-resistant name under a domain it controls, as
RFC~7519 allows. For an Ed25519 key, the JWK has \texttt{kty} \texttt{OKP},
\texttt{crv} \texttt{Ed25519}, and the base64url-encoded public key in
\texttt{x}. The private key never appears in any token.

\paragraph{Key Rotation.} A \texttt{did:key} identifier is derived from one
public key, so replacing $\pk_\agent$ produces a different agent identity,
with a new Identity Token, its own status index, and the old agent marked
revoked. The epoch keys of \appref{sec:recovery} instead keep $\pk_\agent$
and its \texttt{did:key}, and rotate only the key that signs each request.

\paragraph{Header Size and Introspection.} The two tokens can exceed practical
HTTP header limits. A deployment that meets this limit may issue opaque tokens
and expose their claims to the resource server through authenticated token
introspection under RFC~7662~\cite{rfc7662}, and the resource server still
performs the steps R1 to R9 of \S\ref{supp:verify}, which realize
checks V1 to V7 of \S\ref{sec:verify}.

\paragraph{Vocabulary.} Action names are validated against the versioned
contract of the agent type and appear in the \texttt{actions} arrays of
\texttt{authorization\_details}. Resource and attribute schemas are selected by the
\texttt{type}, the \texttt{schema\_version}, the \texttt{agent\_type}, and the
resource type. Attribute definitions are typed, declarative, and
deterministic, and executable code is never embedded in a token.
Interoperability therefore also needs agreement beyond token syntax: stable
\texttt{type} URIs, published schema versions, and a deterministic evaluator
for every operator and restriction kind. Resource servers reject unknown
semantics, since treating an unknown field as permission would let it widen
authority.

\section{Onboarding the Agent's Platform}
\label{sec:onboard-platform}

An agent runs on a \emph{platform}, the operator that hosts its process and
its signer. A user meets an agent in one of two settings. In the first, the
endpoint offers its own agent, as when a bank deploys an assistant inside its
application. In the second, the user brings a third-party agent, as when the
user asks an assistant from another provider to act at the bank and signs in
with the bank from that assistant. Let us begin with what Bind already
provides in both settings, then describe the first-party setting, and then a
possible extension in which the endpoint onboards a third-party platform.

\paragraph{What Bind Provides in Both Settings.}
The agent is named by its public key $\pk_\agent$ and needs no token from the
identity service (\S\ref{sec:kb}). Among its checks, the verifier requires that
the user's key, certified by the identity service, signed the Identity Token
for $\pk_\agent$ and the Task Token for the task. The security results of
\S\ref{sec:composed} therefore hold whoever operates the platform, and the
protocol onboards no platform.

\subsection{Binding an Agent Offered by the Endpoint}
\label{sec:onboard-first}
When the endpoint offers its own agent, the endpoint's operator is also the
platform. The operator generates $\sk_\agent$ in
a signer of its choice (\S\ref{sec:custody}), and Bind runs as in
Figure~\ref{fig:p-bind}: the agent proves possession of $\sk_\agent$ to the
user's application, and the user signs the Identity Token for $\pk_\agent$.
The user's signature is still required in this setting. The agent processes
untrusted input whoever operates it, and the scopes the user signs bound what
a prompt injection can make it do. The identity service remains the trust
anchor even though the same operator hosts the verifier (\S\ref{sec:model}).

\subsection{Extending Bind to Onboard a Third-Party Platform}
\label{sec:onboard-third}
When the user brings a third-party agent, an endpoint may want to state which
platforms may host agents that act for its users, and how those platforms
hold the agents' keys. In the following extension, the endpoint onboards
the platform $P$ before any of its agents is bound. Figure~\ref{fig:onboarding} shows the extension.

\begin{widefig}
\centering
\resizebox{0.8\textwidth}{!}{%
\begin{tikzpicture}[font=\footnotesize, ph/.style={draw=#1!55!black, fill=white, rounded corners=3pt, align=center, text width=30mm, minimum height=12mm, inner sep=2pt, line width=0.6pt, font=\footnotesize}, phl/.style={draw=black!35, dashed, line width=0.4pt}, pm/.style={-{Stealth[length=2mm]}, thick, black!75}, pl/.style={font=\footnotesize, inner sep=1.5pt, fill=white, fill opacity=0.9, text opacity=1, align=center}, pn/.style={draw=black!40, fill=white, rounded corners=2pt, font=\footnotesize, align=left, inner sep=3pt}]
  \node[ph=teal] at (0.00,0) {{\large\color{teal!70!black}\faRobot}\\User's Agent $\agent$};
  \node[ph=blue] at (4.50,0) {{\large\color{blue!65!black}\faUser}\\User's application};
  \node[ph=gray] at (9.00,0) {{\large\color{gray!70!black}\faServer}\\Platform $P$\\holds $\sk_P$};
  \node[ph=blue] at (13.50,0) {{\large\color{blue!65!black}\faIdCard}\\Identity service\\holds $\sk_\ca$;\\hosts status list};
  \node[font=\footnotesize\bfseries, anchor=west] at (-0.90,-1.45) {Registering the platform (before any Bind)};
  \draw[pm] (13.50,-2.10) -- node[pl, above, pos=0.5] {(1a) one-time challenge $c_\ca$} (9.00,-2.10);
  \draw[pm] (9.00,-3.00) -- node[pl, above, pos=0.5] {(1b) name, $\pk_P$, $\mathsf{cust}_P$,\\$\Sign_{\sk_P}(c_\ca)$} (13.50,-3.00);
  \node[pn, anchor=north west] (B2) at (13.65,-3.10) {(2) review; sign\\$\mathsf{pr}_P = \Sign_{\sk_\ca}(\lab{pf} \| \pk_P \|$\\$\mathsf{pol}_P)$;\\allocate $i_P$};
  \draw[pm] (13.50,0 |- B2.south) -- node[pl, above, pos=0.5] {(2) $\mathsf{pr}_P$, $i_P$} (9.00,0 |- B2.south);
  \node[font=\footnotesize\bfseries, anchor=west] (T2) at ([yshift=-6mm]-0.90,0 |- B2.south) {Vouching for the agent's key (in Bind, steps 7 to 9 of Figure~\ref{fig:p-bind})};
  \coordinate (r3) at ([yshift=-8mm]T2.south);
  \draw[pm] (0.00,0 |- r3) -- node[pl, above, pos=0.5] {(3a) $\pk_\agent$, $\mathsf{att}_\agent$} (4.50,0 |- r3);
  \coordinate (r3b) at ([yshift=-9mm]r3);
  \draw[pm] (9.00,0 |- r3b) -- node[pl, above, pos=0.5] {(3b) $\mathsf{pr}_P$,\\$\Sign_{\sk_P}(\lab{pfa} \| \pk_\agent \| c_\user)$} (4.50,0 |- r3b);
  \node[pn, anchor=north west] (B3) at ([yshift=-2mm]4.65,0 |- r3b) {(3c) verify $\mathsf{att}_\agent$, $\mathsf{pr}_P$ under $\pk_\ca$,\\and the vouching signature under $\pk_P$;\\add $H(\pk_P)$ to $\IT$};
  \node[font=\footnotesize\bfseries, anchor=west] (T3) at ([yshift=-5mm]-0.90,0 |- B3.south) {Withdrawing the platform};
  \node[pn, anchor=north] (B4) at ([yshift=-2mm]13.50,0 |- T3.south) {(4) set bit $i_P$};
  \coordinate (end) at ([yshift=-3mm]B4.south);
  \foreach \x in {0.00,4.50,9.00,13.50} \draw[phl] (\x,-0.75) -- (\x,0 |- end);
  \begin{pgfonlayer}{background}
  \path[fill=blue!7, rounded corners=4pt] (-2.1,-1.1) rectangle (16.40,0 |- end);
  \end{pgfonlayer}
  \node[font=\footnotesize\bfseries\sffamily, text=blue!70!black, rotate=90] at ($(-1.75,-1.1)!0.5!(-1.75,0 |- end)$) {\faLink\ ONBOARD};
\end{tikzpicture}}
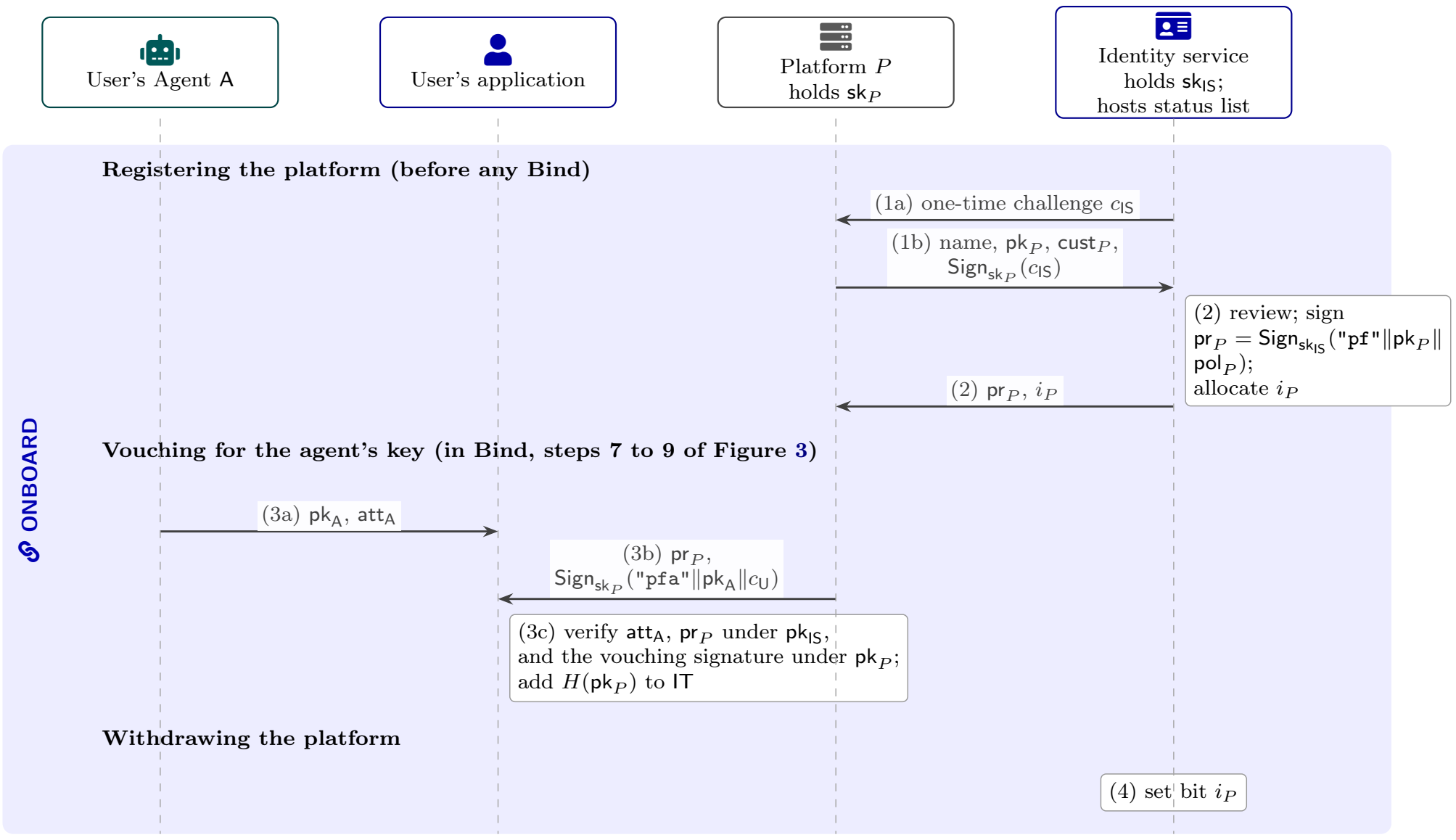
\caption{Onboarding a third-party platform $P$ as an extension of Bind
(Figure~\ref{fig:p-bind}). Here $(\sk_P, \pk_P)$ is the platform's key pair,
$\mathsf{cust}_P$ describes how $P$ holds agents' keys (the option of
\S\ref{sec:custody} and any attestation evidence it provides), and $c_\ca$ and
$c_\user$ are one-time challenges of the identity service and of the user. The
platform record $\mathsf{pr}_P$ is signed under the identity service's key
$\sk_\ca$, $\lab{pf}$ and $\lab{pfa}$ are domain-separation labels, and
$\mathsf{pol}_P$ states the custody option and any limit the endpoint places on
agents of $P$. The index $i_P$ is the platform's position in the status list,
$\pk_\agent$ and $\mathsf{att}_\agent$ are the agent's key and possession
proof of Figure~\ref{fig:p-bind}, $\IT$ the Identity Token, $\Sign_{\sk}(x)$ a
signature on $x$ under $\sk$, $\|$ concatenation, and $H$ a collision-resistant
hash function.}
\label{fig:onboarding}
\end{widefig}

The vouching signature of step~(3b) states that $\sk_\agent$ is held in $P$'s signer. In step~(2), the identity service signs $\mathsf{pr}_P$ only after it has
reviewed the registration. The user signs the Identity Token only after the
check of step~(3c), and the extension adds $H(\pk_P)$ to it. A verifier that
reads $H(\pk_P)$ in an Identity Token then also reads bit $i_P$, so that
withdrawing a platform in step~(4) stops every agent it hosts at once.
The key $\sk_P$ never authorizes an action. A party that obtains it can vouch
for keys of its choice, but the verifier still requires the user's signature
on the Identity Token and the Task Token, so it cannot act for any user.

\clearpage
\section{The Authorization Server as a Remote Policy Decision Point}
\label{sec:rs-as}
\providecommand{\as}{\mathsf{AS}}\providecommand{\ep}{\mathsf{RS}}\providecommand{\CT}{\mathsf{CT}}\providecommand{\crt}{\mathsf{crt}}

In this appendix, the authorization server (AS) is the policy decision point (PDP)
and the resource server (RS) is the \emph{policy enforcement point} (PEP),
which carries out the decision; Table~\ref{tab:verifier-placements} compares
this placement with the local ones. Let us begin with what a local PDP asks of the resource server, then
describe how the resource server registers at the authorization server, how
the decision moves to it over the AuthZEN protocol, and how its answer can be
an access token bound to one action. We then walk through a corporate travel
booking end to end, and close with what this placement costs and how it
compares with a local PDP (Table~\ref{tab:three-places}).

\subsection{The Resource Server as a Local Policy Decision Point}
In \S\ref{sec:verify}, the resource server runs V1 to V7 and keeps
$\mathsf{state}_\verifier$. When the resource
server and the authorization server are one service, only that service changes.
In many deployments they are not: the resource server accepts a standard
access token with a coarse scope, such as \texttt{orders:write}, and validates
it with existing middleware. A local PDP then requires
changing the code of every resource server.

\subsection{Registering Resource Servers at the Authorization Server}
Besides the user and the agent, the parties are the identity service of
\S\ref{sec:build}, which binds the user's key, the authorization server, which
decides each action, and the resource server, which performs it.
Before the first action,
the resource server registers its contract $\mathcal{C}_\ep$, which fixes how
its requests map to actions, and its TLS client certificate at the
authorization server, and obtains the public key of the authorization server,
under which its existing middleware later validates the access tokens of
\S\ref{sec:rs-as-token}. The authorization server publishes $\mathcal{C}_\ep$
and obtains the public key $\pk_\ca$ of the identity service and the location
of its status list (Figure~\ref{fig:as-bind}).

The user's key and the agent's key are then bound at the identity service, and
the user signs the Identity Token and each Task Token, exactly as in
Figures~\ref{fig:p-bind} and~\ref{fig:p-specify}, with the contract
$\mathcal{C}_\ep$ that the authorization server publishes. The user hands both
tokens and the key-binding token to the agent. Nothing is registered at the
authorization server: the agent presents the tokens to the resource server
with each request, the resource server forwards them, and the authorization
server checks them, including the issuance check $\ST \preceq \SI$, when it
decides (\S\ref{sec:rs-as-authzen}). Neither the authorization server nor the
resource server takes part in the Specify phase.

\paragraph{Merging the Identity Service with the Authorization Server.}
One party may play both roles. A bank, for example, may both certify its
customers and decide their actions. The merged service then issues the
key-binding token, hosts the status list, and decides, and the authorization
server no longer needs another party's key. The two roles still answer
different questions: the identity service certifies who the user is, by binding
$\pk_\user$ and $\mathsf{role}_\user$ in the key-binding token, and the
authorization server decides what an agent may do at the resource servers it
serves. OAuth~\cite{rfc6749} and OpenID Connect~\cite{oidc-core} keep these
roles apart, the authorization server and the OpenID Provider, even where one
product implements both. Kept apart, one authorization server can accept users
certified by several identity services, such as a national electronic identity
scheme or an employer's identity provider, and one identity service can serve
several authorization servers. A compromise of one also does not yield the
other: a compromised authorization server can admit actions but cannot certify
a new key for the user, and a compromised identity service can certify an
attacker's key as the user's but holds no state and decides no action.

\paragraph{Reissuing Authorization Servers and Remote Decision Points.}
The identity service is trusted only for binding $\pk_\user$ and
$\mathsf{role}_\user$. An authorization server takes one of two roles. A
\emph{reissuing} authorization server (Remark~\ref{rem:issuers}) verifies
user-signed grants and wraps them in its own tokens without deciding any
request, so verifiers that check the user's signature do not trust it for
authority. An authorization server that is a remote PDP holds the state of the
restrictions and decides every request for the resource servers it serves, so
it is trusted for every decision it makes. The rest of this section concerns
an authorization server that is a remote PDP.

\subsection{Requesting a Decision over AuthZEN}
\label{sec:rs-as-authzen}
Rather than verify the tokens itself, the resource server asks the
authorization server for a decision on each action. It forwards everything the agent
sent, namely the request, the Identity Token, the Task Token, and the DPoP
proof, together with the action $\tau$ and the values $v_\ep$ that only the
resource server knows, so that the authorization server runs every check.
The resource server then verifies nothing itself; \S\ref{sec:rs-as-token} lists the checks it runs when the answer
carries a token. The authorization server thus becomes a remote PDP and the resource server
the PEP. The OpenID AuthZEN Authorization API~\cite{authzen}
specifies a standard format for this request, and the authorization server answers with a decision alone or with a
decision and an access token bound to the action
(\S\ref{sec:rs-as-token}). Figures~\ref{fig:as-overview-bank} and~\ref{fig:as-overview-bank-b} show the
whole flow for the bank of Figure~\ref{fig:overview-bank}, and \appref{sec:rs-as-flows} gives the phases in
Figures~\ref{fig:as-bind}, \ref{fig:as-enforce}, and \ref{fig:as-verify},
in the second form, with the Specify phase of Figure~\ref{fig:p-specify}. We use AuthZEN
as follows.

\providecommand{\as}{\mathsf{AS}}
\providecommand{\ep}{\mathsf{RS}}
\providecommand{\crt}{\mathsf{crt}}
\providecommand{\CT}{\mathsf{CT}}
\providecommand{\asfigheight}{0.86}
\begin{widefig}
\centering
\begin{adjustbox}{max width=\textwidth, max totalheight=0.86\textheight}
\begin{tikzpicture}[font=\footnotesize, ph/.style={draw=#1!55!black, fill=white, rounded corners=3pt, align=center, text width=28mm, minimum height=12mm, inner sep=2pt, line width=0.6pt, font=\footnotesize}, phl/.style={draw=black!35, dashed, line width=0.4pt}, pm/.style={-{Stealth[length=2mm]}, thick, black!75}, pl/.style={font=\scriptsize, inner sep=1.2pt, fill=white, fill opacity=0.9, text opacity=1, align=center}, pn/.style={draw=black!40, fill=white, rounded corners=2pt, font=\scriptsize, align=left, inner sep=2.5pt}, band/.style={rounded corners=4pt}, bandl/.style={font=\scriptsize\bfseries\sffamily, rotate=90, align=center}]
  \node[ph=teal] at (0.00,0) {{\large\color{teal!70!black}\faRobot}\\User's Agent $\agent$};
  \node[ph=blue] at (3.60,0) {{\large\color{blue!65!black}\faUser}\\User $\user$ (customer)};
  \node[ph=violet] at (7.20,0) {{\large\color{violet!70!black}\faBrain}\\User's Interpreter\\(LLM)};
  \node[ph=blue] at (10.80,0) {{\large\color{blue!65!black}\faIdCard}\\Identity\\Service};
  \node[ph=red] at (14.40,0) {{\large\color{red!65!black}\faBalanceScale}\\Verifier $\verifier$\\Bank's Authorization\\Server $\as$};
  \node[ph=orange] at (18.00,0) {{\large\color{orange!80!black}\faServer}\\Bank's Resource\\Server $\ep$};
  \coordinate (r1) at (0,-1.55);
  \draw[pm] (18.00,0 |- r1) -- node[pl, above] {(1) register contract $\mathcal{C}_\ep$, $\crt_\ep$} (14.40,0 |- r1);
  \coordinate (r2) at ([yshift=-7mm]r1);
  \draw[pm] (3.60,0 |- r2) -- node[pl, above] {(2) log in via WebAuthn; provide public key $\pk_\user$} (10.80,0 |- r2);
  \node[pn, anchor=north west, text width=33mm] (B3) at (10.95,0 |- r2) {(3) Issue key-binding token $\cert_\user$ of \S\ref{sec:kb}, certifying $\pk_\user$ and the role of the user, $\mathsf{role}_\user=$``owner of account 1234''};
  \draw[pm] (10.80,0 |- B3.south) -- node[pl, above] {(4) $\cert_\user$} (3.60,0 |- B3.south);
  \coordinate (r5) at ([yshift=-7mm]B3.south);
  \draw[pm] (3.60,0 |- r5) -- node[pl, above] {(5) $\mathsf{nl}_{\mathsf{I}}$: ``Enroll up to three payees''} (7.20,0 |- r5);
  \node[pn, anchor=north west, text width=30mm] (B6) at (7.35,0 |- r5) {(6) produce the identity scope $\SI$, from $\mathsf{nl}_{\mathsf{I}}$ and $\mathcal{C}_\ep$, capturing the agent's permission to enroll up to three payees to account 1234};
  \draw[pm] (7.20,0 |- B6.south) -- node[pl, above] {(7) identity scope $\SI$} (3.60,0 |- B6.south);
  \node[pn, anchor=north west, text width=27mm] (B8) at ([yshift=-3mm]3.75,0 |- B6.south) {(8) review $\SI$; from $\SI$ generate and sign the Identity Token $\IT$};
  \draw[pm] (3.60,0 |- B8.west) -- node[pl, above] {(9) $\IT$, $\cert_\user$} (0.00,0 |- B8.west);
  \coordinate (endbind) at ([yshift=-3mm]B8.south);
  \coordinate (r10) at ([yshift=-7mm]endbind);
  \draw[pm] (3.60,0 |- r10) -- node[pl, above] {(10) $\mathsf{nl}$: ``Enroll Alice Smith''} (7.20,0 |- r10);
  \node[pn, anchor=north west, text width=30mm] (B11) at (7.35,0 |- r10) {(11) produce the task scope $\ST$, capturing the task's permission to enroll Alice Smith as a payee};
  \draw[pm] (7.20,0 |- B11.south) -- node[pl, above] {(12) task scope $\ST$} (3.60,0 |- B11.south);
  \node[pn, anchor=north west, text width=27mm] (B13) at ([yshift=-3mm]3.75,0 |- B11.south) {(13) review $\ST$; from $\ST$ generate and sign the Task Token $\TT$};
  \draw[pm] (3.60,0 |- B13.west) -- node[pl, above] {(14) Task Token $\TT$} (0.00,0 |- B13.west);
  \coordinate (endspec) at ([yshift=-3mm]B13.south);
  \foreach \x in {0.00,3.60,7.20,10.80,14.40,18.00} \draw[phl] (\x,-0.70) -- (\x,0 |- endspec);
  \begin{pgfonlayer}{background}
  \path[band, fill=blue!7]   (-2.0,-1.00) rectangle (21.80,0 |- endbind);
  \path[band, fill=violet!7] ([yshift=-1mm]-2.0,0 |- endbind) rectangle (21.80,0 |- endspec);
  \end{pgfonlayer}
  \node[bandl, text=blue!70!black] at ($(-1.65,-1.00)!0.5!(-1.65,0 |- endbind)$) {\faLink\ BIND (G1)};
  \node[bandl, text=violet!70!black] at ($(-1.65,0 |- endbind)!0.5!(-1.65,0 |- endspec)$) {\faEdit\ SPECIFY (G2)};
\end{tikzpicture}
\end{adjustbox}
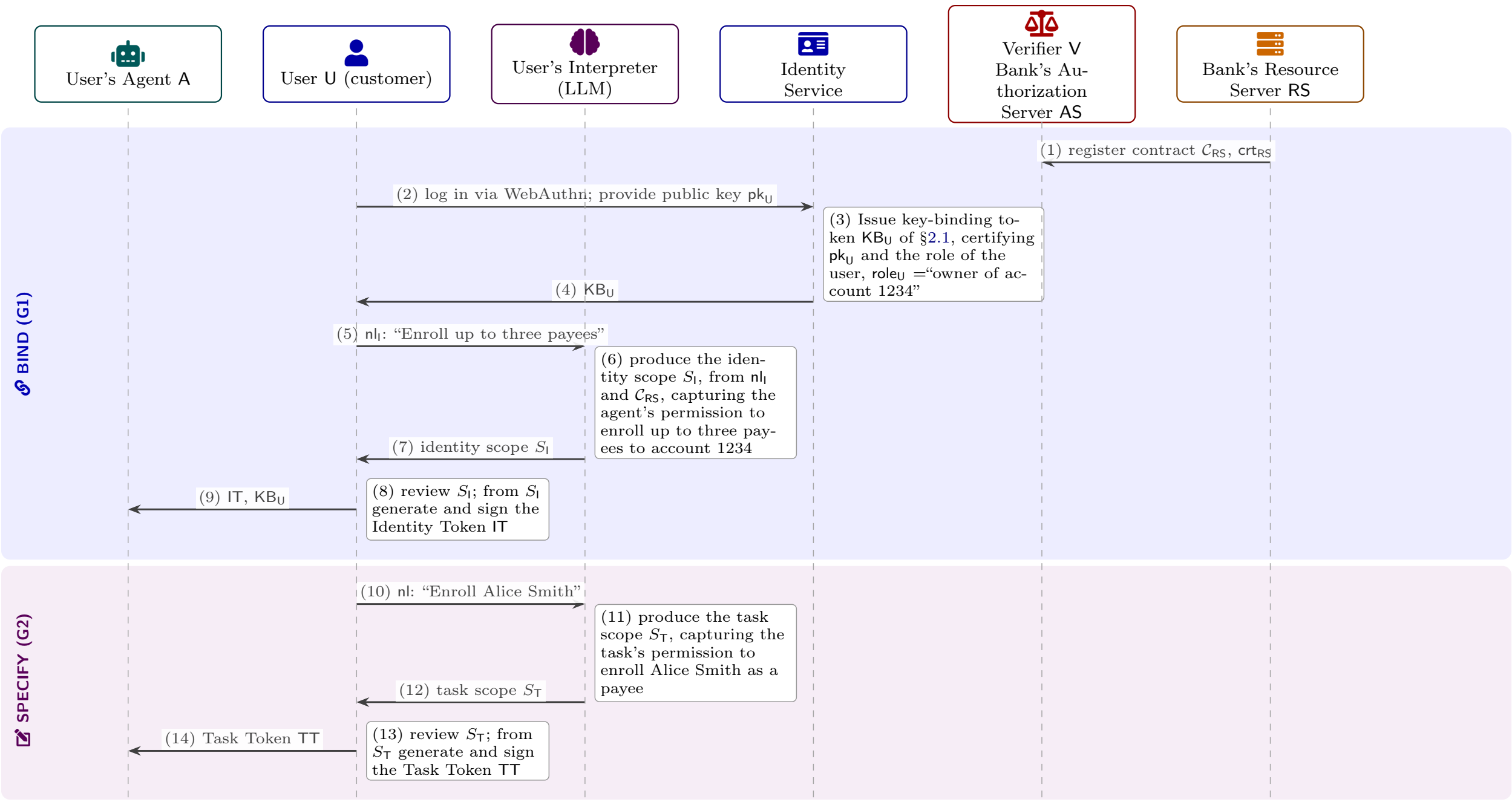
\caption{End-to-end flow with an authorization server for the bank of
Figure~\ref{fig:overview-bank}: the Bind and Specify phases. The identity
service binds the user's key (2 to 4), and the resource server $\ep$, which
keeps its existing coarse-token middleware, registers its contract
$\mathcal{C}_\ep$ and client certificate $\crt_\ep$ at the bank's
authorization server $\as$ once (1). The user hands both tokens to the agent
(9, 14), and nothing is registered at $\as$. The identity service and $\as$ may
be one party (\S\ref{sec:rs-as}). Figure~\ref{fig:as-overview-bank-b} continues
the flow. Notation as in Figure~\ref{fig:overview-bank}.}%
\label{fig:as-overview-bank}
\end{widefig}

\begin{widefig}
\centering
\begin{adjustbox}{max width=\textwidth, max totalheight=0.86\textheight}
\begin{tikzpicture}[font=\footnotesize, ph/.style={draw=#1!55!black, fill=white, rounded corners=3pt, align=center, text width=28mm, minimum height=12mm, inner sep=2pt, line width=0.6pt, font=\footnotesize}, phl/.style={draw=black!35, dashed, line width=0.4pt}, pm/.style={-{Stealth[length=2mm]}, thick, black!75}, pl/.style={font=\scriptsize, inner sep=1.2pt, fill=white, fill opacity=0.9, text opacity=1, align=center}, pn/.style={draw=black!40, fill=white, rounded corners=2pt, font=\scriptsize, align=left, inner sep=2.5pt}, band/.style={rounded corners=4pt}, bandl/.style={font=\scriptsize\bfseries\sffamily, rotate=90, align=center}]
  \node[ph=teal] at (0.00,0) {{\large\color{teal!70!black}\faRobot}\\User's Agent $\agent$};
  \node[ph=blue] at (3.60,0) {{\large\color{blue!65!black}\faUser}\\User $\user$ (customer)};
  \node[ph=violet] at (7.20,0) {{\large\color{violet!70!black}\faBrain}\\User's Interpreter\\(LLM)};
  \node[ph=blue] at (10.80,0) {{\large\color{blue!65!black}\faIdCard}\\Identity\\Service};
  \node[ph=red] at (14.40,0) {{\large\color{red!65!black}\faBalanceScale}\\Verifier $\verifier$\\Bank's Authorization\\Server $\as$};
  \node[ph=orange] at (18.00,0) {{\large\color{orange!80!black}\faServer}\\Bank's Resource\\Server $\ep$};
  \coordinate (endspec) at (0,-0.80);
  \node[pn, anchor=north west, text width=31mm] (B15) at ([yshift=-8mm]0.15,0 |- endspec) {(15) generate the agent's signature $\sigma_\agent$ by signing the intended action $\tau \coloneqq$ ``invoke the \texttt{Enroll\_Payee} tool with Alice Smith's name, bank, routing and account number''};
  \draw[pm] (0.00,0 |- B15.south) -- node[pl, above, pos=0.62] {(16) $\tau$, $\IT$, $\TT$, $\cert_\user$, $\sigma_\agent$} (18.00,0 |- B15.south);
  \coordinate (r17) at ([yshift=-7mm]B15.south);
  \draw[pm] (18.00,0 |- r17) -- node[pl, above] {(17) forward $\tau$, $\IT$, $\TT$, $\cert_\user$, $\sigma_\agent$, over mTLS} (14.40,0 |- r17);
  \node[pn, anchor=north west, text width=31mm] (B18) at ([yshift=-2mm]14.55,0 |- r17) {(18) if $\cert_\user$ verifies under the identity service's key, $\IT$, $\TT$, and $\sigma_\agent$ verify, the status list shows neither revoked, $\ST \preceq \SI$, and $\mathsf{role}_\user$ and both scopes allow $\tau$ (e.g., not a fourth payee at any resource server $\as$ serves), then keep $\tau$ pending, since enrolling a payee is consequential};
  \coordinate (r19) at ([yshift=-5mm]B18.south);
  \draw[pm] (14.40,0 |- r19) -- node[pl, above] {(19) approval request: $\tau$, fresh nonce $N'_\as$ (via $\ep$ and the agent)} (3.60,0 |- r19);
  \node[pn, anchor=north west, text width=31mm] (B20) at ([yshift=-3mm]3.75,0 |- r19) {(20) review the payee's name, bank, routing and account number; sign the user approval $\mathsf{UA}$ over $H(\tau)$, $\pk_\agent$, $\tid$, $N'_\as$};
  \draw[pm] (3.60,0 |- B20.south) -- node[pl, above, pos=0.6] {(21) $\mathsf{UA}$ (via the agent and $\ep$)} (14.40,0 |- B20.south);
  \node[pn, anchor=north west, text width=31mm] (B22) at ([yshift=-2mm]14.55,0 |- B20.south) {(22) if $\mathsf{UA}$ passes V7, recheck, commit the payee to the count, and issue a coarse token $\CT$ bound to $\tau$ and to $\crt_\ep$};
  \coordinate (r23) at ([yshift=-6mm]B22.south);
  \draw[pm] (14.40,0 |- r23) -- node[pl, above] {(23) $\CT$} (18.00,0 |- r23);
  \node[pn, anchor=north west, text width=31mm] (B24) at ([yshift=-2mm]18.15,0 |- r23) {(24) check $\CT$ with the existing middleware and its bindings; enroll Alice Smith};
  \coordinate (r25) at ([yshift=-5mm]B24.south);
  \draw[pm] (18.00,0 |- r25) -- node[pl, above] {(25) signed completion report} (14.40,0 |- r25);
  \node[pn, anchor=north west, text width=31mm] (B26) at ([yshift=-2mm]14.55,0 |- r25) {(26) record the completion against the committed action};
  \coordinate (endenf) at ([yshift=-3mm]B26.south);
  \node[pn, anchor=north west, text width=31mm] (B29) at ([yshift=-5mm]14.55,0 |- endenf) {(27) log $\cert_\user$, $\IT$, $\TT$, $\tau$, $\sigma_\agent$, $\mathsf{UA}$, $\CT$, and the completion report};
  \node[pn, anchor=north west, text width=31mm] (B30) at ([yshift=-5mm]18.15,0 |- endenf) {(28) store $\CT$, the receipt of $\as$, and the completion report};
  \coordinate (endver) at ([yshift=-3mm]B29.south);
  \foreach \x in {0.00,3.60,7.20,10.80,14.40,18.00} \draw[phl] (\x,-0.70) -- (\x,0 |- endver);
  \begin{pgfonlayer}{background}
  \path[band, fill=teal!7]   (-2.0,-1.00) rectangle (21.80,0 |- endenf);
  \path[band, fill=orange!7] ([yshift=-1mm]-2.0,0 |- endenf) rectangle (21.80,0 |- endver);
  \end{pgfonlayer}
  \node[bandl, text=teal!70!black] at ($(-1.65,-1.00)!0.5!(-1.65,0 |- endenf)$) {\faShield*\ ENFORCE (G3)};
  \node[bandl, text=orange!70!black] at ($(-1.65,0 |- endenf)!0.5!(-1.65,0 |- endver)$) {\faSearch\ VERIFY\\(G4)};
\end{tikzpicture}
\end{adjustbox}
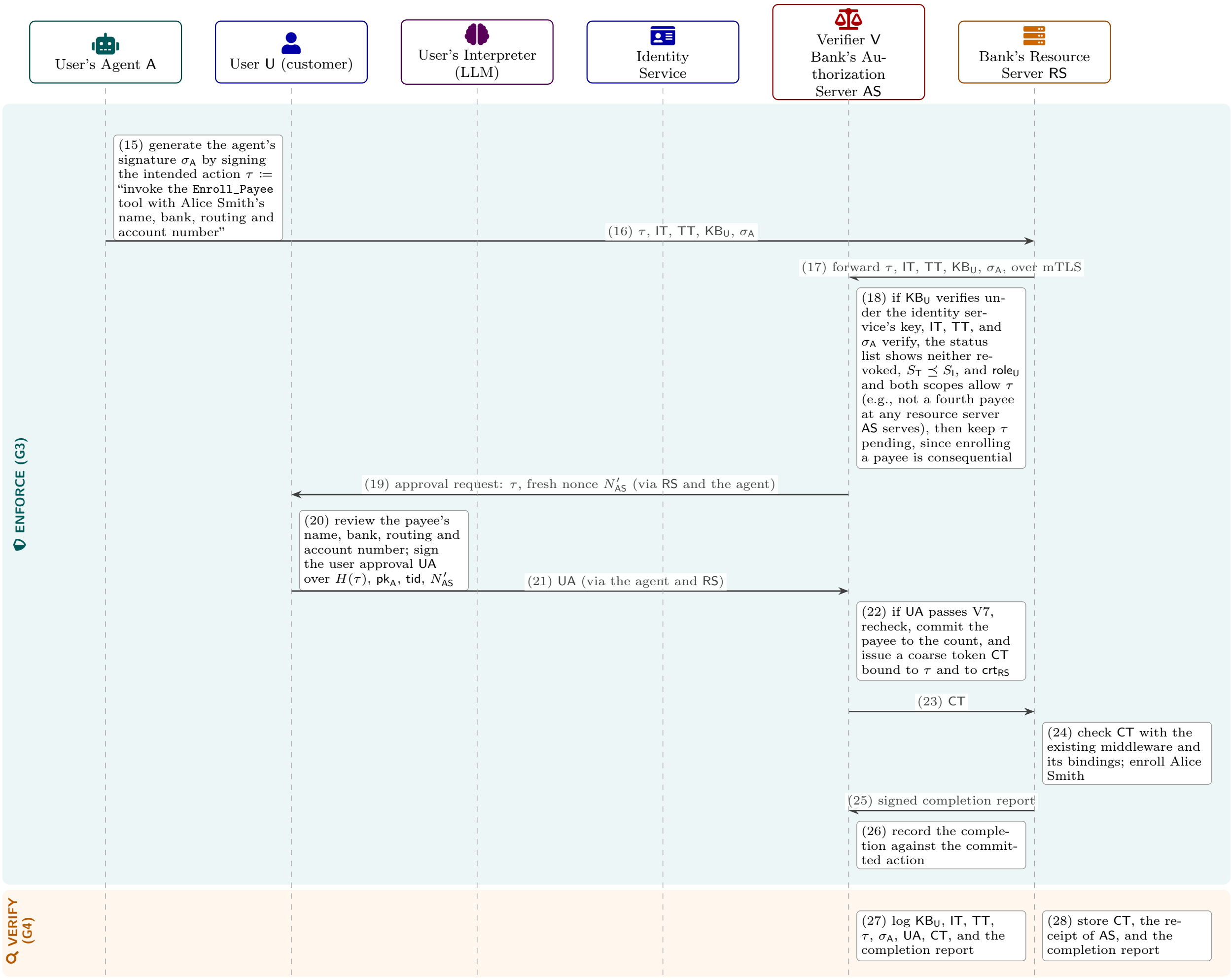
\caption{End-to-end flow with an authorization server for the bank,
continued from Figure~\ref{fig:as-overview-bank}: the Enforce and Verify
phases. $\ep$ forwards each request with the tokens to $\as$ (17), which checks
them, keeps the payee count in its own state, and returns a coarse token $\CT$
bound to the exact action and to $\crt_\ep$ (18 to 23). $\ep$ reports the
completion of the action to $\as$ (25, 26). Notation as in
Figure~\ref{fig:overview-bank}; Figures~\ref{fig:as-bind} to~\ref{fig:as-verify}
give the steps in full.}%
\label{fig:as-overview-bank-b}
\end{widefig}

\paragraph{Discovering the Decision Point.}
The resource server reads the metadata of the authorization server at
\texttt{/.well-known/authzen-configuration}. The metadata names the decision
point and its evaluation endpoint, by default \texttt{/access/v1/evaluation},
and optionally a batch endpoint, by default \texttt{/access/v1/evaluations}.
The resource server uses the metadata only if its
\texttt{policy\_decision\_point} value is the identifier of the decision point
that the resource server expects.

\paragraph{Sending the Request.}
Figure~\ref{fig:as-enforce} gives the Enforce phase. The authorization
server, not the resource server, issues the nonce
$N_\as$ that the agent signs, since it is the party that checks the
nonce and marks it spent; the resource server relays it to the agent. When a
request from the agent arrives, the resource server maps the request to the action $\tau$, and attaches
the values $v_\ep$ that only it knows, such as the current price. It then sends an
HTTPS POST to the evaluation endpoint with four members. The \emph{subject}
names the agent by its key $\pk_\agent$. The \emph{action} names the operation
of $\tau$ and carries its inputs. The \emph{resource} names the resource of
$\tau$, such as the account or the order. The \emph{context} carries what the
decision needs beyond these, namely the Identity Token, the Task Token, the
DPoP proof, the User Approval if any, $N_\as$, and $v_\ep$. The resource
server authenticates to the authorization server by mutual TLS with its client
certificate, signs the request together with $\tau$ and $v_\ep$, and may send a
request identifier that the authorization server echoes (steps 1 to 6 of
Figure~\ref{fig:as-enforce}).

\paragraph{Evaluating the Request.}
The authorization server first runs an added check V0: the caller is the
resource server named by its certificate, the signature of the resource
server verifies, and $\tau$ is the action that the forwarded request maps to
under the contract $\mathcal{C}_\ep$ of the resource server. The values
$v_\ep$ are thus trusted observations of the resource server, signed under V0
and attributed to it. The authorization server then runs V1--V7, checking the
key-binding token under $\pk_\ca$ in V1 and the status list of the identity
service in V6, evaluates $\Adm$ (\S\ref{sec:adm}) against its own state, and
commits the action to that state if $\Adm$ accepts. A committed action counts
even if the resource server later fails to perform it.

\paragraph{Approving a Consequential Action.}
A consequential action that arrives without a User Approval is kept
pending without changing the state: the denial returns a pending handle
together with a fresh nonce $N'_\as$, the agent obtains the approval and
retries with the handle and a signature over $N'_\as$, the resource server
forwards the retry signed again with the current $v_\ep$, and the
authorization server runs V7, reruns V0--V6 on the current state, and commits
the action only if they pass (steps 7 to 19). The User Approval signs the
digest of the canonical request and may pin, with an equality constraint,
values that the resource server resolves, such as the price. At commit, the
authorization server reevaluates that constraint against the current $v_\ep$,
and a changed value denies the action. Values that the approval leaves
unconstrained are evaluated at commit under the other scope terms.

\paragraph{Answering.}
The authorization server answers with HTTP status 200 and a decision, \texttt{true} or
\texttt{false}, and may add the reasons for a denial, such as the restriction
that failed, in the context of the response. Status codes 400, 401, 403, and 500 report a
malformed request, an unauthenticated or unauthorized resource server, or a
failure of the authorization server, and the resource server treats each of
them as a denial. We require the authorization server to sign its answer,
which AuthZEN leaves optional, so that the resource server can keep it
as evidence of the decision; the signed answer names $\as$ as the decision
point. When the answer is a decision alone, the resource server executes the
action only on a signed accepting decision bound to the digest of the request,
and keeps that receipt. In this path, the authorization server ensures that
the action is admitted at most once, by committing it and marking its nonces
spent. A resource server that checks several actions at
once sends them in one request to the batch endpoint, which returns one
decision for each.

\paragraph{Reporting Completion.}
After it executes the action, the resource server reports its completion to
the authorization server, signing the decision identifier and the result
(steps 22 and 23). The authorization server records the report against the
committed action, which documents that the action was performed; the report
does not change the state. The proof assumes that an action is committed at
acceptance. As an alternative accounting policy outside the proof, a
deployment may release a committed action when the resource server sends a
signed notice that it did not perform it, but never when a notice is merely
missing; this trusts the resource server for that notice as it already does
for $v_\ep$.

\subsection{Returning an Access Token Bound to One Action}
\label{sec:rs-as-token}
A resource server whose middleware already validates access tokens may prefer
a token to a decision alone. The authorization server then returns, with an
accepting decision, a standard JWT access token~\cite{rfc9068}, as a token
exchange~\cite{rfc8693} of the agent's tokens for a token addressed to the
resource server would, together with a signed receipt of the decision (steps 19 and 20 of
Figure~\ref{fig:as-enforce}). The
middleware validates as it would any access token. To carry the decision to
its own internal services, the resource server may exchange this token for a
Transaction Token~\cite{txn-tokens}, a short-lived token that the services
within one trust domain accept. Token introspection~\cite{rfc7662} fits
neither form, since it describes a token that the resource server already
holds, not a proposed action.

A coarse-scope access token bound only to an audience and an expiry admits any
action within its scope at that resource server until it expires. The
authorization server therefore adds three claims to the token: a digest of the
action, a unique identifier, and a confirmation claim that names the resource
server's TLS client certificate~\cite{rfc8705}. The digest covers the method,
the full URI, the request headers that carry inputs of the action, and a digest
of the body, as the binding of the extended DPoP proof does, so that the resource server
recomputes it without interpreting the scope. Standard JWT libraries ignore
claims they do not recognize, so existing middleware still accepts the token,
but it also ignores the binding. Each service that accepts the token must
therefore check that the presenter holds the named certificate, that the
digest recomputed from the request it is about to execute matches the digest
of the action, that the token identifier is unspent, and that the values
$v_\ep$ pinned by the approval and carried in $\CT$ are unchanged. In this path, the resource server
ensures that the action is performed at most once, through the single-use
token identifier. A copy of the token that leaks, for instance through logs,
then admits no action without the certificate's key, and admits the bound
action at most once even with it. A service that forwards the token internally
must bind it again at each hop, or the binding holds only up to the first
service. Step 21 of Figure~\ref{fig:as-enforce} shows these checks. In other words,
the resource server changes to forward each request, to run these four
checks, and to report each completion.

\subsection{Booking Travel Through a Corporate Authorization Server}
\label{sec:rs-as-example}
Let us walk through the flow for an employer that runs single sign-on (SSO) for
its staff. The company's identity provider is the identity service, the
company's authorization server decides what its employees' agents may do, and
the resource server is an external travel booking service on which the
company's employees already log in through SSO and which accepts the company's
OAuth access tokens with the coarse scope \texttt{bookings:write}. A code
hosting service or an e-mail provider reached through the same SSO fits the
same roles. Bookings for one business trip are limited to \$2{,}000 in total, spent across
the travel booking service and a separate hotel booking service, and a booking
above \$500 needs the employee's approval. The walkthrough follows the steps of
Figures~\ref{fig:as-overview-bank} and~\ref{fig:as-overview-bank-b}.

In the Bind phase, the travel booking service registers its contract, which
maps its booking requests to actions such as \textsf{book\_flight} with a
price, an itinerary, and a traveler, and its client certificate at the
authorization server, and obtains the authorization server's key. An employee,
Dana, logs in through SSO, and the identity provider binds Dana's key in a
key-binding token whose role is ``employee in cost center 42''. Dana asks the
interpreter for an identity scope ``book flights and hotels for business trips,
up to \$2{,}000 per trip, with my approval above \$500'', reviews it, and signs the Identity Token. In the
Specify phase, Dana asks for ``an economy flight to Boston for the March~3
meeting'', reviews the proposed task scope, which names the trip (Boston, March~3),
the dates, the fare class, and Dana as the traveler, and signs the Task Token.
Dana hands both tokens and the key-binding token to the agent.

In the Enforce phase, the agent finds a \$640 fare, signs the action, and sends
the booking request with its tokens to the travel booking service. The service
maps the request to $\tau$, attaches the fare it quotes as $v_\ep$, and forwards
everything to the authorization server over AuthZEN. The authorization server
checks the key-binding token under the identity provider's key and its status
list, the user's signatures on both tokens, the agent's signature, and the
issuance check, and evaluates both scopes against its own state, which holds
the amount already spent on this trip at both booking services. Since \$640
exceeds \$500, it keeps the action pending and asks Dana for a User Approval,
which pins the fare. On the approved retry, it reruns the checks, commits
\$640 to the trip's budget, and returns a coarse token bound to the exact
request and to the service's certificate. The service validates the token with
its existing middleware and the four binding checks, books the flight, and
reports the completion to the authorization server, which records it against
the committed action. Dana later signs a second Task Token for a hotel on the same trip. A hotel
booking of \$1{,}500 under it is denied at the authorization server, although the hotel booking service has
seen no earlier spending, since the trip's budget is held in one place. In the
Verify phase, the company's auditors obtain the authorization server's log and
the services' records, and check each booking against the tokens Dana signed.

\subsection{Trade-offs of a Remote Policy Decision Point}
\label{sec:rs-as-tradeoffs}
Let us pause to consider what changes when the decision moves to the
authorization server. The authorization server is now the authoritative verifier of
\appref{sec:boundary}, the one party that holds the state of a restriction and
whose acceptance counts. The proof of Theorem~\ref{thm:composed} therefore
carries over when the authorization server is honest, each
resource server reports $v_\ep$ correctly, and the authorization server holds
the single authoritative $\mathsf{state}_\verifier$ of each restriction and
commits each accepted action to it atomically, at acceptance.

Table~\ref{tab:three-places} lists what the remote PDP costs in round trips,
state, scaling, and visibility. A decision on one action can be neither cached
nor reused for the next, since the next action reads the state that the
previous one updated, and each commit to the shared state must be atomic, so
that two concurrent actions cannot both pass a limit that admits only one.

\paragraph{A Single Root of Trust.}
An authorization server that is a remote PDP, running $\Adm$ as above,
becomes a single root of trust for every
resource server it serves. A compromised remote PDP can
admit any action, whereas a compromised authorization server that only
reissues tokens (Remark~\ref{rem:issuers}) cannot grant authority
(Corollary~\ref{cor:issuer}). The user's signatures establish only who signed
the forwarded tokens. To restore the stateless guarantee of
Corollary~\ref{cor:issuer}, a resource server must also run the stateless
scope checks, namely V1--V4 and the stateless part of V5, and, for a
consequential action, V7: the User Approval verifies under $\pk_\user$ and
names the agent, the task, and the digest of the action, and the values it
pins are unchanged. The resource server learns which actions are
consequential from its own contract, not from the authorization server. The
single-use token identifier of \S\ref{sec:rs-as-token} then ensures that one
decision produces at most one effect. The limits held at
the authorization server still require it to be honest. The authorization server
also trusts each resource server for $v_\ep$, so a resource server that reports a
false price can exhaust or evade a limit that it shares with others; its
signature from V0 attributes the false value to it. An auditor that holds the logs of the
authorization server and of the resource server checks the user's signatures
and the stateless scope checks on each logged chain of trust, and so detects,
after the fact, a logged decision of the authorization server outside the
user-signed scopes (Figure~\ref{fig:as-verify}). Limits that depend on the
state of the authorization server can be checked only as far as the logs
record that state.

\paragraph{Visibility of Actions.}
Where competing resource servers share an authorization server, a denial at
one of them may also reveal that the user's actions at the others have
exhausted a shared limit. As at the resource server, zero-knowledge proofs
(\S\ref{sec:mandates}) let the authorization server check selected predicates
over committed scope values without seeing those values.

\paragraph{Combining Local and Remote PDPs.}
\label{sec:rs-as-places}
A local PDP at the resource server, as in \S\ref{sec:verify}, keeps the state of a limit that
stays at one endpoint with that resource server, and cannot enforce a limit that spans
endpoints (\S\ref{sec:multi-verifier}). A remote PDP at the authorization
server holds the state of every limit of the resource servers it serves. The
two approaches can be combined: each restriction then has one authoritative
verifier, the resource server for limits that stay at one endpoint and the
authorization server for limits that span endpoints.
Table~\ref{tab:three-places} compares the two.

\begin{table}[!t]
\centering
\caption{A local PDP at each resource server and a remote PDP at the
authorization server. Rows give who checks and who holds state, the trust
anchor, the changes and round trips each RS adds, the load, who sees each
action, and what a compromised or unavailable verifier allows. PDP: policy
decision point; RS: resource server; AS: authorization server; $\pk_\ca$: key
of the identity service.}
\label{tab:three-places}
\footnotesize
\begin{tabular}{@{}p{0.24\columnwidth}p{0.33\columnwidth}p{0.37\columnwidth}@{}}
\toprule
 & Local PDP at the RS (\S\ref{sec:verify}) & Remote PDP at the AS (\S\ref{sec:rs-as-authzen}, \S\ref{sec:rs-as-token}) \\
\midrule
Who checks the tokens & The RS & The AS, on tokens the RS forwards \\
State owner & The RS & The AS \\
Trust anchor & $\pk_\ca$ & $\pk_\ca$ for binding; the AS for every decision \\
Changes at each RS & The RS runs V1--V7 and $\Adm$ & Forward each request; check the bound access token; report completion \\
Round trips per action & None added & One to the AS, plus the completion report \\
State held & Each restriction of this RS & Each restriction of every agent at every RS it serves \\
Load grows with & Actions at the RS & Actions at all RSs it serves; replicas sharing a limit coordinate before each commit, unless the state is partitioned by user or agent, as long as each restriction lies within one partition \\
Who sees each action & The RS alone & The AS as well as the RS, with the tokens and the values $v_\ep$ \\
If the verifier is compromised & Any action at the RS, since the RS is the verifier & Any action within the user-signed scopes that exceeds a stateful limit if the RS also runs V1 to V4, the stateless part of V5, and, for consequential actions, V7 (\S\ref{sec:rs-as-tradeoffs}), otherwise any action at the RS; an auditor with the AS's logs detects a decision outside the signed scopes \\
If the verifier is unavailable & Every action at the RS is denied & Every action at every RS that relies on the AS is denied \\
\bottomrule
\end{tabular}
\end{table}

\providecommand{\as}{\mathsf{AS}}\providecommand{\ep}{\mathsf{RS}}
\subsection{Message Flows with a Remote Policy Decision Point}
\label{sec:rs-as-flows}
The following figures detail the Bind, Enforce, and Verify phases of
\S\ref{sec:rs-as}; the Specify phase is that of Figure~\ref{fig:p-specify}.

\providecommand{\as}{\mathsf{AS}}
\providecommand{\ep}{\mathsf{RS}}
\providecommand{\crt}{\mathsf{crt}}
\providecommand{\asfigheight}{0.86}
\begin{widefig}
\centering
\resizebox{0.75\textwidth}{!}{%
\begin{tikzpicture}[font=\footnotesize, ph/.style={draw=#1!55!black, fill=white, rounded corners=3pt, align=center, text width=30mm, minimum height=12mm, inner sep=2pt, line width=0.6pt, font=\footnotesize}, phl/.style={draw=black!35, dashed, line width=0.4pt}, pm/.style={-{Stealth[length=2mm]}, thick, black!75}, pl/.style={font=\footnotesize, inner sep=1.5pt, fill=white, fill opacity=0.9, text opacity=1, align=center}, pn/.style={draw=black!40, fill=white, rounded corners=2pt, font=\footnotesize, align=left, inner sep=3pt}]
  \node[ph=blue] at (0.00,0) {{\large\color{blue!65!black}\faIdCard}\\Identity service\\holds $\sk_\ca$;\\hosts status list};
  \node[ph=red] at (6.00,0) {{\large\color{red!65!black}\faBalanceScale}\\Verifier $\verifier$\\Authorization\\Server $\as$\\holds $\sk_\as$};
  \node[ph=orange] at (12.00,0) {{\large\color{orange!80!black}\faServer}\\Resource\\Server $\ep$};
  \node[pn, anchor=north west] (B1) at (12.15,-1.60) {(1) generate $(\sk_\ep, \pk_\ep)$\\and client certificate $\crt_\ep$};
  \coordinate (r2) at ([yshift=-6mm]B1.south);
  \draw[pm] (12.00,0 |- r2) -- node[pl, above, pos=0.5] {(2) contract $\mathcal{C}_\ep$, $\crt_\ep$} (6.00,0 |- r2);
  \node[pn, anchor=north west] (B3) at ([yshift=-2mm]6.15,0 |- r2) {(3) record $\mathcal{C}_\ep$ (pinned\\version) and $H(\crt_\ep)$;\\publish $\mathcal{C}_\ep$};
  \coordinate (r4) at ([yshift=-6mm]B3.south);
  \draw[pm] (6.00,0 |- r4) -- node[pl, above, pos=0.5] {(4) $\pk_\as$ (JWKS)} (12.00,0 |- r4);
  \coordinate (r5) at ([yshift=-7mm]r4);
  \draw[pm] (0.00,0 |- r5) -- node[pl, above, pos=0.5] {(5) $\pk_\ca$ (JWKS),\\status list location} (6.00,0 |- r5);
  \coordinate (end) at ([yshift=-3mm]r5);
  \foreach \x in {0.00,6.00,12.00} \draw[phl] (\x,-0.75) -- (\x,0 |- end);
  \begin{pgfonlayer}{background}
  \path[fill=blue!7, rounded corners=4pt] (-2.1,-1.1) rectangle ([xshift=2mm]current bounding box.east |- end);
  \end{pgfonlayer}
  \node[font=\footnotesize\bfseries\sffamily, text=blue!70!black, rotate=90] at ($(-1.75,-1.1)!0.5!(-1.75,0 |- end)$) {\faLink\ BIND};
\end{tikzpicture}}
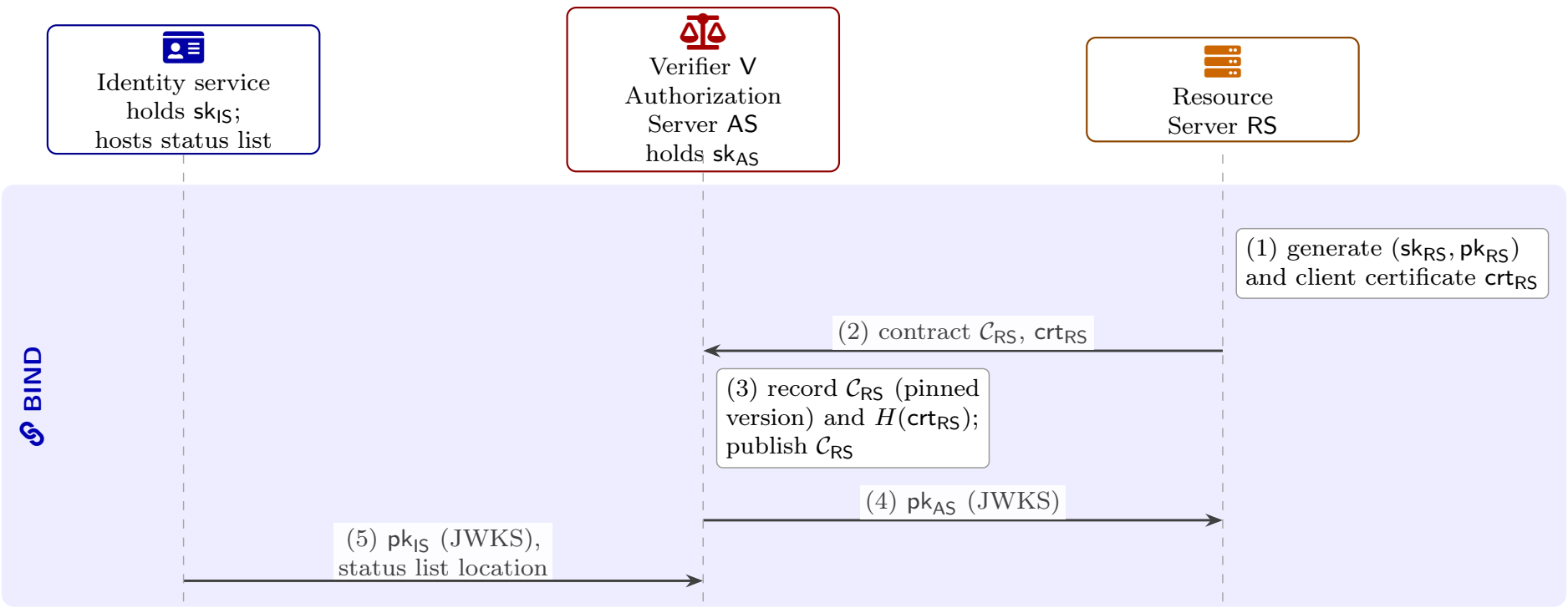
\caption{Onboarding the resource server in the Bind phase with an authorization
server $\as$. The resource server $\ep$ registers its contract
$\mathcal{C}_\ep$ and its client certificate $\crt_\ep$, which it later uses to
authenticate to $\as$ and to which $\as$ binds every coarse token, and it
obtains $\pk_\as$, under which its existing OAuth middleware validates those
tokens (1 to 4). $\as$ publishes $\mathcal{C}_\ep$ and obtains the key
$\pk_\ca$ of the identity service and the location of its status list (5). The
user's and the agent's keys are then bound, and the Identity Token is issued,
as in Figure~\ref{fig:p-bind}, with the contract $\mathcal{C}_\ep$ that $\as$
publishes. Notation as in Figure~\ref{fig:p-bind}.}
\label{fig:as-bind}
\end{widefig}

\providecommand{\as}{\mathsf{AS}}
\providecommand{\ep}{\mathsf{RS}}
\providecommand{\crt}{\mathsf{crt}}
\providecommand{\CT}{\mathsf{CT}}
\providecommand{\Rcpt}{\mathsf{Rcpt}}
\providecommand{\dec}{\mathsf{dec}}
\begin{widefig}
\centering
\begin{adjustbox}{max width=\textwidth, max totalheight=0.64\textheight}
\begin{tikzpicture}[font=\footnotesize, ph/.style={draw=#1!55!black, fill=white, rounded corners=3pt, align=center, text width=30mm, minimum height=12mm, inner sep=2pt, line width=0.6pt, font=\footnotesize}, phl/.style={draw=black!35, dashed, line width=0.4pt}, pm/.style={-{Stealth[length=2mm]}, thick, black!75}, pr/.style={-{Stealth[length=2mm]}, dashed, black!60}, pl/.style={font=\footnotesize, inner sep=1.5pt, fill=white, fill opacity=0.9, text opacity=1, align=center}, pn/.style={draw=black!40, fill=white, rounded corners=2pt, font=\footnotesize, align=left, inner sep=3pt}]
  \node[ph=teal] at (0.00,0) {{\large\color{teal!70!black}\faRobot}\\User's Agent $\agent$};
  \node[ph=blue] at (4.50,0) {{\large\color{blue!65!black}\faUser}\\User $\user$};
  \node[ph=orange] at (9.00,0) {{\large\color{orange!80!black}\faServer}\\Resource\\Server $\ep$\\knows $\pk_\as$;\\holds $\sk_\ep$, $\crt_\ep$};
  \node[ph=gray] at (13.50,0) {{\large\color{black!70}\faList}\\Status list\\signed by $\sk_\ca$};
  \node[ph=red] at (18.00,0) {{\large\color{red!65!black}\faBalanceScale}\\Verifier $\verifier$\\Authorization\\Server $\as$\\holds $\sk_\as$;\\knows $\pk_\ca$};
  \coordinate (r1) at (0,-1.80);
  \draw[pm] (18.00,0 |- r1) -- node[pl, above, pos=0.5] {(1) DPoP nonce $N_\as$} (9.00,0 |- r1);
  \coordinate (r2) at ([yshift=-7mm]r1);
  \draw[pm] (9.00,0 |- r2) -- node[pl, above, pos=0.5] {(2) $N_\as$ (relayed)} (0.00,0 |- r2);
  \node[pn, anchor=north west] (B3) at ([yshift=-2mm]0.15,0 |- r2) {(3) sign the action $\tau$ with $\sk_\agent$};
  \coordinate (r4) at ([yshift=-10mm]B3.south);
  \draw[pm] (0.00,0 |- r4) -- node[pl, above, pos=0.5] {(4) $\mathsf{req}$, $\pi \coloneqq (\cert_\user, \IT, \TT, N_\as, \mathsf{ts}, \sigma_\agent, \mathsf{UA} = \bot)$,\\$\sigma_\agent \coloneqq \Sign_{\sk_\agent}(\lab{act} \| \tau \| \IT \| \TT \| N_\as \| \mathsf{ts})$} (9.00,0 |- r4);
  \node[pn, anchor=north west] (B5) at ([yshift=-2mm]9.15,0 |- r4) {(5) derive $\tau$ from $\mathsf{req}$ under $\mathcal{C}_\ep$;\\attach values known to $\ep$ $v_\ep$};
  \coordinate (r6) at ([yshift=-14mm]B5.south);
  \draw[pm] (9.00,0 |- r6) -- node[pl, above, pos=0.5] {(6) AuthZEN request over mTLS with $\crt_\ep$: $\pi$, $\mathsf{req}$, $\tau$, $v_\ep$,\\$\rho_\ep \coloneqq \Sign_{\sk_\ep}(\lab{az} \| H(\pi) \| \tau \| v_\ep)$} (18.00,0 |- r6);
  \coordinate (r7) at ([yshift=-7mm]r6);
  \draw[pr] (13.50,0 |- r7) -- node[pl, above, pos=0.5] {(7) status list} (18.00,0 |- r7);
  \node[pn, anchor=north west] (B8) at ([yshift=-2mm]18.15,0 |- r7) {(8) verify:\\V0 caller authenticated by $\crt_\ep$; $\rho_\ep$ under $\pk_\ep$;\\\phantom{V0 }$\tau$ derived from $\mathsf{req}$ under $\mathcal{C}_\ep$; $\tau.\mathsf{aud} = \ep$\\V1 signature $\cert_\user$ under $\pk_\ca$\\V2 signatures $\IT$, $\TT$ under $\pk_\user$\\V3 $\IsCons$: same $\pk_\agent$ in $\IT$ and $\TT$,\\\phantom{V3 }nested lifetimes, audience, $\ST \preceq \SI$\\V4 signature $\sigma_\agent$ under $\pk_\agent$;\\\phantom{V4 }$N_\as$ unused, $|t - \mathsf{ts}|$ in window\\V5 $\Adm(\SI, \tau, \mathsf{state}_\as)$, $\Adm(\ST, \tau, \mathsf{state}_\as)$\\\phantom{V5 }on global state; $\mathsf{role}_\user$ allows $\tau$\\V6 status list: $i_\agent$, $i_\tid$ unset};
  \node[pn, anchor=north west] (B9) at ([yshift=-2mm]18.15,0 |- B8.south) {(9) if V0 to V6 pass and $\tau$ is not\\consequential, then commit $\tau$ to $\mathsf{state}_\as$};
  \coordinate (opttop) at ([yshift=-4mm]B9.south);
  \node[pn, anchor=north west] (B10) at ([yshift=-3mm]18.15,0 |- opttop) {(10) if V0 to V6 pass and $\tau$ is\\consequential, then keep $\tau$ pending under a\\handle $h$, without changing $\mathsf{state}_\as$};
  \coordinate (r11) at ([yshift=-7mm]B10.south);
  \draw[pm] (18.00,0 |- r11) -- node[pl, above, pos=0.5] {(11) approval required: $h$, $\tau$, $v_\ep$, $N'_\as$} (9.00,0 |- r11);
  \coordinate (r12) at ([yshift=-7mm]r11);
  \draw[pm] (9.00,0 |- r12) -- node[pl, above, pos=0.5] {(12) $h$, $\tau$, $v_\ep$, $N'_\as$ (relayed)} (0.00,0 |- r12);
  \coordinate (r13) at ([yshift=-7mm]r12);
  \draw[pm] (0.00,0 |- r13) -- node[pl, above, pos=0.5] {(13) $\tau$, $v_\ep$, $N'_\as$} (4.50,0 |- r13);
  \node[pn, anchor=north west] (B14) at ([yshift=-2mm]4.65,0 |- r13) {(14) user reviews $\tau$ and $v_\ep$;\\if approved, signs $\mathsf{UA}$};
  \coordinate (r15) at ([yshift=-10mm]B14.south);
  \draw[pm] (4.50,0 |- r15) -- node[pl, above, pos=0.5] {(15) $\mathsf{UA} \coloneqq \Sign_{\sk_\user}(\lab{ua} \| \aid \| S \| \pk_\agent \|$\\$\tid \| H(\tau) \| N'_\as \| t'')$} (0.00,0 |- r15);
  \coordinate (r16) at ([yshift=-7mm]r15);
  \draw[pm] (0.00,0 |- r16) -- node[pl, above, pos=0.5] {(16) retry $\mathsf{req}$ with $h$, $\mathsf{UA}$, $\sigma'_\agent$ over $N'_\as$ of (11)} (9.00,0 |- r16);
  \coordinate (r17) at ([yshift=-7mm]r16);
  \draw[pm] (9.00,0 |- r17) -- node[pl, above, pos=0.5] {(17) resume $h$: $\mathsf{UA}$, $\sigma'_\agent$, current $v_\ep$, fresh $\rho_\ep$} (18.00,0 |- r17);
  \node[pn, anchor=north west] (B18) at ([yshift=-2mm]18.15,0 |- r17) {(18) if V7 passes, then rerun\\V0 to V6 on the current $\mathsf{state}_\as$};
  \coordinate (optbot) at ([yshift=-3mm]B18.south);
  \node[pn, anchor=north west] (B19) at ([yshift=-3mm]18.15,0 |- optbot) {(19) commit the decision: mark nonces\\and $\mathsf{UA}$ spent, log the evidence, and\\mint $\CT \coloneqq \Sign_{\sk_\as}(\lab{ct} \| \ep \| \mathsf{scope} \| \mathsf{jti} \|$\\\phantom{mint }$\mathsf{exp} \| H(\mathsf{req}) \| v_\ep \| H(\crt_\ep))$,\\\phantom{mint }$\Rcpt \coloneqq \Sign_{\sk_\as}(\lab{rcpt} \| \as \| \dec \| H(\pi) \| H(\tau) \|$\\\phantom{mint }$H(\mathsf{req}) \| t)$};
  \coordinate (r20) at ([yshift=-7mm]B19.south);
  \draw[pm] (18.00,0 |- r20) -- node[pl, above, pos=0.5] {(20) $\CT$, $\Rcpt$} (9.00,0 |- r20);
  \node[pn, anchor=north west] (B21) at ([yshift=-2mm]9.15,0 |- r20) {(21) existing middleware: $\CT$ under $\pk_\as$,\\$\mathsf{aud}$, $\mathsf{exp}$, $\mathsf{scope}$; then $H(\crt_\ep)$ matches,\\$H(\mathsf{req})$ matches, $\mathsf{jti}$ unused, $v_\ep$\\unchanged; store $\CT$, $\Rcpt$; execute $\tau$};
  \coordinate (r22) at ([yshift=-10mm]B21.south);
  \draw[pm] (9.00,0 |- r22) -- node[pl, above, pos=0.5] {(22) completion report $O \coloneqq \Sign_{\sk_\ep}(\lab{out} \| \dec \| \mathsf{result})$} (18.00,0 |- r22);
  \node[pn, anchor=north west] (B23) at ([yshift=-2mm]18.15,0 |- r22) {(23) record $O$ against $\dec$:\\$\tau$ is documented as performed;\\$\mathsf{state}_\as$ is not changed};
  \coordinate (r24) at ([yshift=-6mm]B23.south);
  \draw[pm] (9.00,0 |- r24) -- node[pl, above, pos=0.5] {(24) result} (0.00,0 |- r24);
  \coordinate (end) at ([yshift=-3mm]r24);
  \foreach \x in {0.00,4.50,9.00,13.50,18.00} \draw[phl] (\x,-0.75) -- (\x,0 |- end);
  \coordinate (optright) at ([xshift=-1mm]current bounding box.east);
  \draw[black!60, line width=0.5pt] (-0.5,0 |- opttop) rectangle (optright |- optbot);
  \node[draw=black!60, fill=white, font=\footnotesize\bfseries, anchor=north west, inner sep=1.5pt] (optlab) at (-0.5,0 |- opttop) {opt};
  \node[font=\footnotesize, anchor=north west, inner sep=1.5pt] at (optlab.north east) {[$\tau$ consequential]};
  \begin{pgfonlayer}{background}
  \path[fill=teal!7, rounded corners=4pt] (-2.1,-1.1) rectangle ([xshift=2mm]current bounding box.east |- end);
  \end{pgfonlayer}
  \node[font=\footnotesize\bfseries\sffamily, text=teal!70!black, rotate=90] at ($(-1.75,-1.1)!0.5!(-1.75,0 |- end)$) {\faShield*\ ENFORCE};
\end{tikzpicture}
\end{adjustbox}
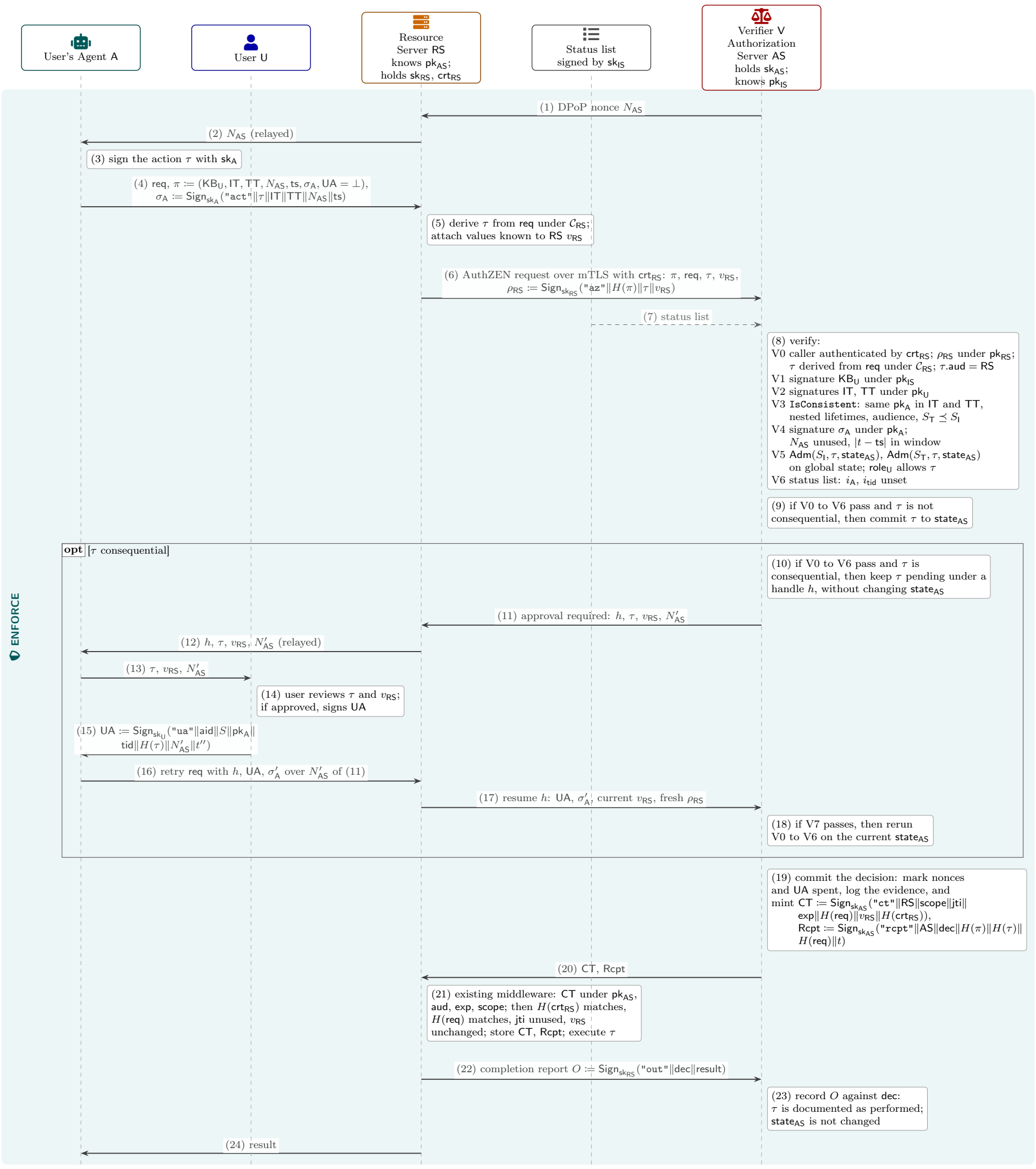
\caption{The Enforce phase for one action $\tau$ with an authorization server
$\as$, which takes the role of the verifier of
Figure~\ref{fig:p-enforce-ua}, and a resource server $\ep$ that keeps its existing
coarse-token middleware. $\as$ issues the DPoP nonce, which $\ep$ relays (1, 2).
The agent sends its request $\mathsf{req}$ and chain of trust $\pi$ to $\ep$ as
before (3, 4). $\ep$ derives $\tau$, adds the values $v_\ep$ that only it knows,
such as a price, and forwards everything to $\as$ with its signature
$\rho_\ep$ (5, 6). $\as$ runs checks V1 to V6, with $\cert_\user$ under the key $\pk_\ca$ of the identity service and its status list, against its global state
$\mathsf{state}_\as$, which spans all resource servers it serves, and the added check
V0 binds the decision to the authenticated resource server (7, 8). A consequential
action is kept pending under a handle $h$ without changing $\mathsf{state}_\as$, so no
request is held open. The agent signs the retry over the fresh nonce $N'_\as$
of (11), $\ep$ signs the forwarded retry again with the current $v_\ep$, and
$\as$ commits only after V7 and a rerun of V0 to V6 (10 to 19), rechecking
any values $v_\ep$ that $\mathsf{UA}$ pins; $\as$ may instead request $\mathsf{UA}$ over a back
channel from a registered device. $\as$ then returns a coarse token $\CT$,
bound to the exact request by $H(\mathsf{req})$ and sender-bound to $\ep$ by
$H(\crt_\ep)$, and a decision receipt $\Rcpt$ that names $\as$ and carries the decision identifier $\dec$
(19, 20). $\ep$ validates $\CT$ with its existing middleware plus the
binding checks, executes $\tau$ (21), and reports its completion to $\as$ in a signed report $O$, which $\as$ records
against the decision without changing $\mathsf{state}_\as$, so a committed action counts even if it
is not performed (22, 23). If any check fails, $\as$ commits nothing and
returns a generic reject, and $\ep$ denies the request. $\mathsf{scope}$ is a coarse OAuth scope, such as
\texttt{orders:write}; other notation as in Figure~\ref{fig:p-enforce-ua}.}
\label{fig:as-enforce}
\end{widefig}

\providecommand{\as}{\mathsf{AS}}
\providecommand{\ep}{\mathsf{RS}}
\providecommand{\crt}{\mathsf{crt}}
\providecommand{\CT}{\mathsf{CT}}
\providecommand{\Rcpt}{\mathsf{Rcpt}}
\providecommand{\dec}{\mathsf{dec}}
\begin{widefig}
\centering
\resizebox{0.75\textwidth}{!}{%
\begin{tikzpicture}[font=\footnotesize, ph/.style={draw=#1!55!black, fill=white, rounded corners=3pt, align=center, text width=30mm, minimum height=12mm, inner sep=2pt, line width=0.6pt, font=\footnotesize}, phl/.style={draw=black!35, dashed, line width=0.4pt}, pm/.style={-{Stealth[length=2mm]}, thick, black!75}, pr/.style={-{Stealth[length=2mm]}, dashed, black!60}, pl/.style={font=\footnotesize, inner sep=1.5pt, fill=white, fill opacity=0.9, text opacity=1, align=center}, pn/.style={draw=black!40, fill=white, rounded corners=2pt, font=\footnotesize, align=left, inner sep=3pt}]
  \node[ph=red] at (0.00,0) {{\large\color{red!65!black}\faBalanceScale}\\Verifier $\verifier$\\Authorization\\Server $\as$\\holds $\sk_\as$};
  \node[ph=orange] at (6.50,0) {{\large\color{orange!80!black}\faServer}\\Resource\\Server $\ep$\\knows $\pk_\as$};
  \node[ph=orange] at (13.00,0) {{\large\color{orange!80!black}\faSearch}\\Auditor\\knows $\pk_\ca$, $\pk_\as$, $\pk_\ep$};
  \node[pn, anchor=north west] (B1) at (0.15,-1.50) {(1) at the decision, log $\cert_\user$,\\$\IT$, $\TT$, $\tau$, $\mathsf{req}$, $v_\ep$, $\rho_\ep$,\\$N_\as$, $\mathsf{ts}$, $t$, $\sigma_\agent$, $\mathsf{UA}$, $L_t$,\\$\dec$, $\CT$};
  \node[pn, anchor=north west] (B2) at ([yshift=-3mm]6.65,0 |- B1.south) {(2) at the execution, store\\$\mathsf{req}$, $\CT$, $\Rcpt$, $O$};
  \coordinate (r3) at ([yshift=-7mm]B2.south);
  \draw[pm] (0.00,0 |- r3) -- node[pl, above, pos=0.25] {(3) evidence tuple} (13.00,0 |- r3);
  \coordinate (r4) at ([yshift=-7mm]r3);
  \draw[pm] (6.50,0 |- r4) -- node[pl, above, pos=0.5] {(4) $\mathsf{req}$, $\CT$, $\Rcpt$, $O$} (13.00,0 |- r4);
  \node[pn, anchor=north east] (B5) at ([yshift=-2mm]12.85,0 |- r4) {(5) audit checks:\\A1 V1 to V7 on $\pi$ without nonce, spent-approval,\\\phantom{A1 }and state, freshness at $t$\\A2 $\Rcpt$ under $\pk_\as$ names $\as$, $\dec$, $H(\pi)$, $H(\tau)$,\\\phantom{A2 }$H(\mathsf{req})$\\A3 $\rho_\ep$ under $\pk_\ep$ names $H(\pi)$, $\tau$, $v_\ep$\\A4 $\CT$ under $\pk_\as$ names $H(\mathsf{req})$, $v_\ep$, $H(\crt_\ep)$;\\\phantom{A4 }$\tau$ derived from $\mathsf{req}$ under $\mathcal{C}_\ep$\\A5 completion report $O$ under $\pk_\ep$ names $\dec$\\\phantom{A5 }and a $\mathsf{result}$\\\phantom{A5 }consistent with $\tau$ and $v_\ep$};
  \coordinate (end) at ([yshift=-3mm]B5.south);
  \foreach \x in {0.00,6.50,13.00} \draw[phl] (\x,-0.75) -- (\x,0 |- end);
  \begin{pgfonlayer}{background}
  \path[fill=orange!7, rounded corners=4pt] (-2.1,-1.1) rectangle ([xshift=2mm]current bounding box.east |- end);
  \end{pgfonlayer}
  \node[font=\footnotesize\bfseries\sffamily, text=orange!70!black, rotate=90] at ($(-1.75,-1.1)!0.5!(-1.75,0 |- end)$) {\faSearch\ VERIFY};
\end{tikzpicture}}
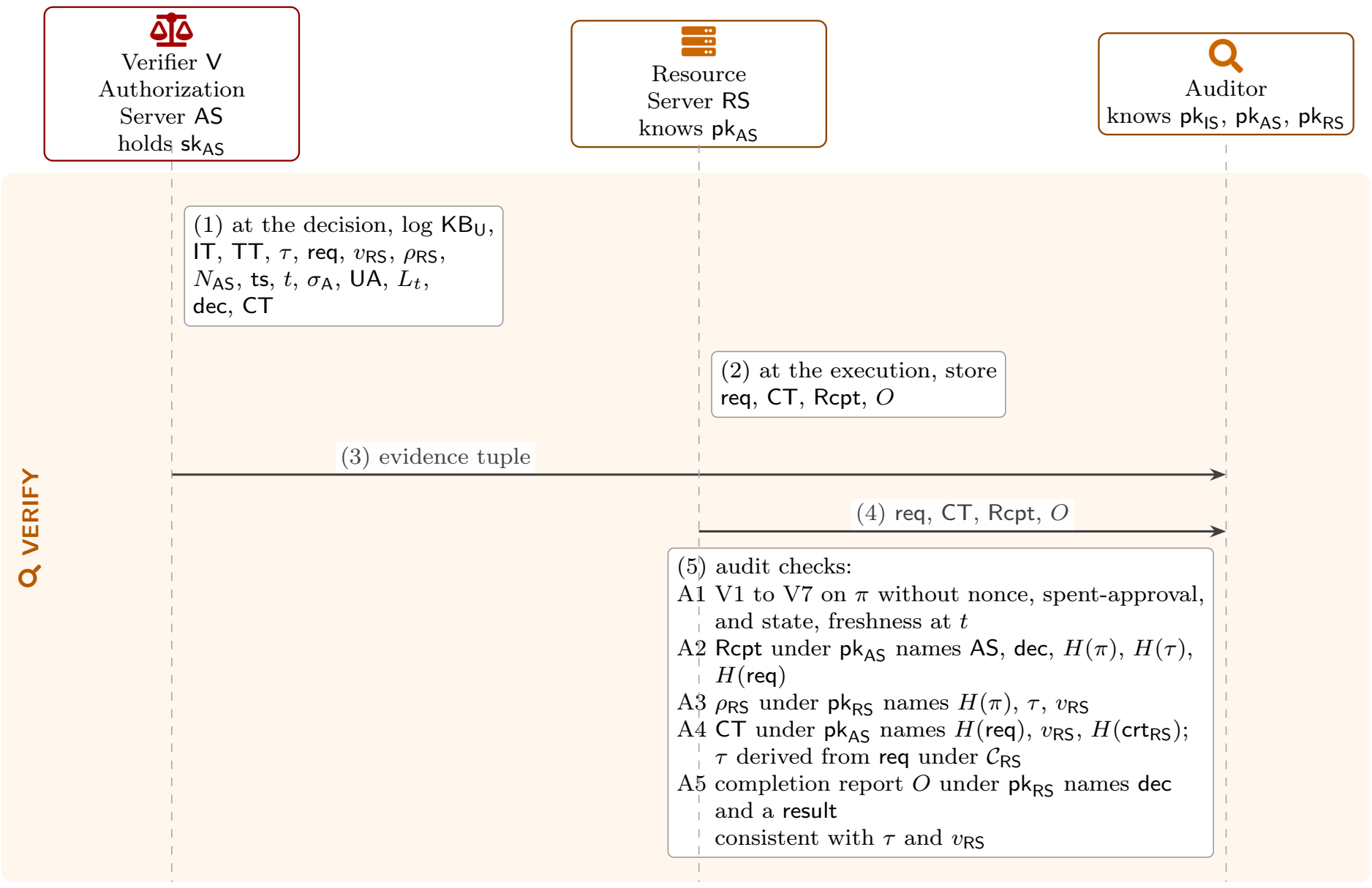
\caption{The Verify phase with an authorization server $\as$. At the decision,
$\as$ logs the chain of trust $\pi$ of Figure~\ref{fig:as-enforce}, with
$\mathsf{UA} = \bot$ if $\tau$ was not consequential, the request
$\mathsf{req}$, the values $v_\ep$ known to $\ep$ with the resource server's signature
$\rho_\ep$, the decision time $t$, the signed status list $L_t$ it read then,
and the coarse token $\CT$ it minted (1). The resource server keeps the request it
executed, $\CT$, the receipt $\Rcpt$, and its completion report $O$ (2). An
auditor obtains both (3, 4) and runs the audit checks of
Figure~\ref{fig:p-verify} on $\pi$ (A1), and checks that the two records
describe the same action (A2 to A5). Because A1 checks the user's signatures and the stateless scope checks,
an auditor detects, after the fact, a logged decision of $\as$ outside the
user-signed scopes. Unlike the verifier of Figure~\ref{fig:p-enforce-ua}, which
checks these signatures before it commits, the resource server cannot prevent such a
decision. A3 and A5
attribute the values and the completion that $\ep$ reported to $\ep$.}
\label{fig:as-verify}
\end{widefig}

\FloatBarrier
\clearpage
\section{Detailed Comparison with Agent Protocols}
\label{sec:justify}
We now justify, row by row, the entries of Table~\ref{tab:pap} for PAP and for
AgentCore. We write \cmark when the public documentation specifies the
property, \pmark when it provides the property in part or under conditions we
state, \xmark when the design does not provide it, and $-$ when the
documentation we reviewed is silent. The entries for $\AIS$ follow from
Section~\ref{sec:model}, including its security analysis in \S\ref{sec:composed}.

\subsection{The Personal Agent Protocol (PAP)}
\paragraph{PAP, Rows Above the Line.} Freshness and replay protection are \pmark. Each Session JWT carries a unique
\texttt{jti} and names the company as its audience, which blocks replay across
companies, but a company may, but need not, reject a reused \texttt{jti}; agents should
support DPoP, and each company chooses whether to bind its tokens with it. User identifiers are unlinkable across companies (\cmark), since
each company sees a stable, opaque identifier that PAP requires not to be
derived from personal information. Each operation is performed at most once, however many times its
approval is sent (\cmark), and the protocol is built from OAuth 2.0,
JWT client assertions, and DPoP (\cmark). PAP does not manage the user's
credentials for third parties (\xmark). It does not specify how the company
decides whether an action is authorized ($-$). Its authority is expressed as
OAuth scope strings (\xmark for structured scope), and it has no notion of a
cumulative or count restriction (\xmark).

\paragraph{PAP, Rows Below the Line.} The user authenticates and approves scopes
but never signs anything a party other than the company can check, and version
1.0 lists approvals the user signs as future work, so the first two rows
are \xmark. Authority is held per account token, with no object
that describes a task, so per-task authority and task-bound restrictions are
\xmark. We mark
delegation as \pmark. The agent is identified separately from the user, but in
mediated sign-in, which version 1.0 retires on March 17, 2027, it signs in with the
user's own credentials. For the same
reason we mark the agent's key as \pmark: the agent signs with a short-lived
delegated key for each user, but that key is authorized by keys behind the
\texttt{client\_id}, which the provider publishes for the whole product. PAP does not commit to the user's
instruction (\xmark).
Key custody is \pmark: the specification asks that keys stay out of the
model's context and that requests be signed in code the model cannot read, and
it keeps delegations short, but a delegation cannot be withdrawn early and a
leaked key behind the \texttt{client\_id} exposes every user. Revocation is \pmark: an account token can
be revoked, but the remedy for a false claim of approval is to revoke the
\texttt{client\_id}, which names the agent product rather than one agent. PAP makes no formal security claims
(\xmark).

\subsection{Amazon Bedrock AgentCore}
\paragraph{AgentCore, Rows Above the Line.} The documentation we reviewed does
not describe a per-request nonce or replay protection for tool calls ($-$). User
identifiers are \pmark, since AgentCore identifies the user by the issuer and
subject of the identity provider's token, and whether these are unlinkable
depends on that provider. The documentation does not describe
at-most-once execution ($-$). AgentCore builds on OAuth 2.0, JWT, AWS Identity and Access Management (IAM), and Cedar,
but writes its temporal policies in Dogwood, a newer language that extends
Cedar (\pmark), and its vault holds the user's third-party OAuth tokens
(\cmark). Its gateway evaluates every tool call deterministically under
default deny, but a policy may consult a model-produced score from an
information provider such as Guardrails, so model-free enforcement is \pmark. The call's arguments are available to the
policy (\cmark for structured scope). Cumulative and count restrictions are
\pmark, since temporal policies provide \texttt{count} and \texttt{sum}
aggregations, but only within a caller-chosen session and over a look-back of at
most 24 hours.

\paragraph{AgentCore, Rows Below the Line.} No signature is the user's own over
what the agent may do, so the first two rows are \xmark, and the gateway's
decision is visible to no party downstream of it. Policies are attached to a
policy engine for the whole gateway, and the workload access token carries no
task, so per-task authority is \xmark. Restrictions are not bound to a task,
since a new session starts a new count (\xmark). The documentation describes
the agent as acting through an ``impersonation flow'' (\xmark for delegation),
and the workload identity is a directory record, so the agent does not hold a
key of its own (\xmark). Natural-language policy generation
commits neither to the instruction nor to the generated policy (\xmark). Key custody is
\pmark: the vault encrypts stored credentials and releases them only to the
matching workload identity, but the documentation describes no recovery after
compromise. Revocation is \pmark, since one can delete a workload identity or a
vault entry, but not one task. Although AgentCore applies automated reasoning to individual
policies, it makes no security claim about delegated authority (\xmark).

\inlineappendix{The Scope Interpreter}
\label{sec:interpreter-app}\suppressfloats[t]

This appendix details the interpreter of \S\ref{sec:interpreter-impl} as
implemented in \sys{} (\S\ref{sec:impl}), including its prompts, its
structured sources, and a worked sequence.
It assumes the scope format of \S\ref{sec:oauth-profile} and the
contracts of \S\ref{sec:interpreter-impl}, which should be read first.
 The interpreter is not a
free-form conversation with an LLM. It is a fixed workflow in which an LLM
fills one step. The LLM receives \emph{structured input}:
fixed instructions that define its task, the output schema, and the reporting
rules, which the interpreter loads from a structured file that names each part
of the prompt, its role, and its placeholders, together with context that is generated from the
application's contract and kept apart from the user's words. It returns a
\emph{structured proposal}: a scope in the token's format, and a report on
every field that the contract asks the user to state.
The remaining
steps are \emph{deterministic} rules: they decide which clarification questions the
user is asked,
 and normalize and check the proposal against the contract,
the user's privileges, and, for a task, the identity scope, before the user
reviews and signs it. We first describe the workflow, then the prompt, the
reply, the choice of questions, and the enforcement of the token format.

\subsection{The Workflow}

The interpreter relies on the application's versioned contract $\mathcal{C}$
(\S\ref{sec:interpreter-impl}). A contract lists the application's actions,
resource types, selectors, input-constraint parameters, and restriction kinds,
each with a short description, the operators it admits, and, for identifiers,
their format. It also marks the fields that a scope should state, such as a
per-purchase limit for an ordering action, and gives for each such field the
question to ask, suggested answers, and where the answer belongs in the token.
Figure~\ref{fig:interp-workflow} (\S\ref{sec:interpreter-impl}) lists
the steps I0 to~I10 and who performs each, and Figure~\ref{fig:interp-seq}
shows them as messages between the user, the rules, and the LLM.

The LLM thus contributes a proposal, and nothing it returns reaches a
token without passing I3 to~I10. The rest of this appendix describes the input
and output of I2 and the rules that follow it.

\subsection{The Prompt}

Each call to the LLM consists of a system message and a user
message,
 in JSON mode and by default at temperature~0, and a reply that is not
a JSON object with \texttt{scope}, \texttt{capabilities}, and
\texttt{restrictions} arrays is rejected. The interpreter loads the fixed parts
of these messages from a structured instruction file,
Listing~\ref{lst:interp-prompt}, which is part of our artifact.
The system message consists of \texttt{output\_schema} and
\texttt{clarification}. The user message is \texttt{identity\_frame} for an
Identity Token and \texttt{task\_frame} for a Task Token, followed after a
clarification round by \texttt{answers\_frame} and, if needed, \texttt{retry}.
Each part has a fixed role and named placeholders, which the interpreter fills
with text generated from the contract (\texttt{\{guidance\}},
\texttt{\{vocabulary\}}), from the user's privileges
(\texttt{\{privileges\}}), from the identity scope (\texttt{\{authority\}}), and
with the user's prompt (\texttt{\{prompt\}}), which only ever fills the slot
marked as the only text that counts as the user's words. The file also describes
the workflow of Figure~\ref{fig:interp-workflow},
 which the code implements
independently. We refer to the parts below by the numbers in the listing's
comments.

\begin{lstlisting}[basicstyle=\ttfamily\scriptsize,breaklines=true,
  columns=fullflexible,showstringspaces=false,frame=single,
  caption={An abridged excerpt of the interpreter's structured instruction file, quoted verbatim ({[\ldots]} marks omissions) and with line breaks adjusted. Comments
  numbering the parts are ours.},label={lst:interp-prompt}]
# interpreter_prompts.yaml
format: interpreter-prompts/1.0
version: 1.0.0
workflow:  # documentation of the fixed workflow, not executed
  - {step: assemble_prompt, by: code}
  - {step: propose, by: model}
  - {step: ask_questions, by: code}
  - {step: fit, by: code}
  - {step: validate, by: code}
  - {step: user_review_and_sign, by: user}
system_message:
  output_schema: |-                                  # part (1)
    Interpret an arbitrary agent identity request without
    assuming any application-specific action, resource, field,
    or value vocabulary.
    Return strict JSON with scope, capabilities, restrictions,
    and rationale. [...] Every capability must contain exactly
    id, actions, resources, and attributes. [...]
  clarification: |2-                            # parts (2), (3)
    CLARIFICATION GUIDANCE (advisory, not a catalog or
    allow-list):
    {guidance}
    Besides the fields above, also return:
    "detected_domains": [...]
    "field_status": [...]
    "questions": [...]
    Rules:
    - A field is "explicit" only when the user's words state
      it, and then "evidence" must be an exact, verbatim quote
      [...]
user_message:
  identity_frame: |-                            # parts (4)-(7)
    The application defines the vocabulary below. [...]
    When using a contract, write each capability in exactly
    this JSON shape [...]
    APPLICATION VOCABULARY:
    {vocabulary}
    {privileges}
    USER REQUEST (the only text that counts as the user's
    words):
    {prompt}
  privileges_note: |2                                # part (6)
    WHAT THE REQUESTING USER MAY DO (they can delegate at most
    this to the agent):
    {text}
    Interpret the request exactly as stated [...]
  task_frame: |-
    This is a TASK request for an agent that already holds an
    identity token. Interpret ONLY the task below as the
    narrowest authority needed. [...]
    IDENTITY AUTHORITY (already granted, used for vocabulary
    and not part of the task text):
    {authority}
    TASK REQUEST (the only text that counts as the user's
    words):
    {prompt}
  answers_frame: |-
    {prompt}
    The user answered these clarification questions. Treat
    every answer as explicitly stated [...] and BINDING:
    {lines}
    [...]
  answer_line: |-
    - [{label}] {question} => "{answer}"
  declined_line: |-
    - [{label}] {question} => USER DECLINED TO RESTRICT THIS
      (explicitly unrestricted; add no constraint for it and
      do not ask again)
  retry: |-
    That reply ignored the user's answers: [...]
\end{lstlisting}

\paragraph{The structured sources.}
The placeholders are filled from further YAML files of the artifact, as
Listing~\ref{lst:interp-yaml} shows with excerpts. A file of \emph{general guidance} holds the principles that
govern every clarification, the risk dimensions that decide which questions
to ask when no contract defines the actions of a prompt
(\appref{sec:interp-questions}),
and the limits on the number of
questions. Each contract marks the fields that a scope should state, such as
the per-order limit of the shopping contract, with their requirement level,
the question to ask, suggested answers, the operators allowed, and a ceiling.
From these, the interpreter generates the clarification guidance of part~(2)
and the vocabulary of part~(5), and the user's profile yields part~(6). The
same entries drive the deterministic steps: \texttt{requirement: required}
makes the question of a field
mandatory in I4, and
I6 removes any input constraint
 on a parameter, and any selector,
that the contract does not define.

\begin{lstlisting}[basicstyle=\ttfamily\scriptsize,breaklines=true,
  columns=fullflexible,showstringspaces=false,frame=single,
  caption={Abridged excerpts of the YAML sources of the prompt: the general guidance
  file and one marked field of the shopping contract, quoted verbatim but
  abridged ({[\ldots]} marks omissions) and with line breaks adjusted.},label={lst:interp-yaml}]
# interpreter_guidance.yaml: general guidance (excerpt)
general:
  max_questions_per_round: 3
  max_questions_total: 6
  principles:
    - Never invent a value the user did not state. A missing value
      is reported as missing, not filled in.
    - Ask only questions whose answer would materially change the
      authority being granted.
    - A field with a `represent_as` hint must be written into the
      token exactly as that hint says.
    - >-
      Every limit the user states (sites, recipients or domains,
      folders, amounts, ranges, counts) must appear in the token as a
      capability selector, input constraint or restriction. [...]
  risk_dimensions:
    - money: the agent can spend, transfer, or commit funds. Ask for
      a spending limit.
    - destructive: the agent can delete, overwrite, or otherwise make
      irreversible changes. Ask for a boundary.
    [...]

# contracts/shopping.yaml: one marked field (excerpt)
input_constraints:
  max_order_total:
    applies_to: [order_submit]
    param: order_total
    type: money
    operators: [le]
    ceiling: {currency: USD, value: 2000}
    requirement: required
    elicit:
      ask: What is the most the agent may spend on a single purchase?
      options: ["$25", "$100", "$500"]
\end{lstlisting}

\paragraph{System message.}
Part~(1) fixes the task and the output schema. The reply is a JSON object with
a scope, capabilities, restrictions, and a rationale, and each capability and
restriction has exactly the members of the token format of
\S\ref{sec:scope-lang}. For prompts whose actions no contract defines, the reply may
express the granted actions by the OAuth \texttt{scope} alone, together with a
reserved default capability. The verifier admits no contract action under
scope strings alone, so this representation authorizes no action that a
contract defines (\appref{sec:interp-questions}). Part~(2) is the \emph{clarification guidance}, generated from the
contracts: one entry per marked field, with the question, the suggested
answers, and where the answer must appear in the token. For prompts whose actions no
contract defines, generic guidance on risks such as spending, irreversible
changes, external effects,
sensitive data, and unbounded breadth, such as ``all'' or ``everything'', takes its
place. The LLM must report, for each field of a domain the prompt involves,
a status and, for an explicit field, an exact quote of the user's words.
Part~(3) gives the rules for this report. Naming an action does not state how
far it may be used, so ``buy items'' states no spending limit, and a value the
LLM would have to guess must be reported as missing and left out of the
scope rather than filled in.

\paragraph{User message for an Identity Token.}
Part~(4) explains how to use the vocabulary, with the exact JSON shape of a
capability, a cumulative budget, and an approval restriction, the latter for
actions the user wants to confirm one by one (``ask me before you buy'').
Part~(5) is the vocabulary itself, generated from the contracts as one line per
action, resource type, selector, input-constraint parameter, and restriction
kind, with its description, operators, and identifier format. Part~(6) lists
what the authenticated user may delegate, and instructs the LLM to interpret
the prompt exactly as stated even where it exceeds these privileges,
since
I8 (Fit to privileges) removes and reports any excess.
 The prompt comes last, in
part~(7), marked as the only text that counts as the user's words. The
vocabulary and the privileges are marked as reference material that does not
say what the user is allowed to do. This labeling is a prompt-construction
technique that makes it harder for text inside the prompt to pose as an
instruction of the system; the guarantee rests on the deterministic checks at
issuance and enforcement.

\paragraph{User message for a Task Token.}
For a task, parts (4) to~(7) are replaced by a frame that gives the agent's
identity scope, marked as authority that is already granted and serves only as
vocabulary, followed by the task prompt. The frame asks for the narrowest
authority the task needs, in the identity scope's names for actions,
resources, and selectors, keeping every identity selector the task falls
under. The LLM must keep the user's own values even where they exceed the
identity scope, rather than lowering them to fit,
so that the issuance check
of I9, not the LLM, detects the excess.
 Limits that the identity scope
caps count as unstated for the task unless the task text states them,
and a
resource that the task mentions without identifying it, as in ``and the
connecting flight'', must be reported as partial for its selector, so that the user is asked.

\paragraph{Answers and retry.}
When the user has answered clarification questions,
I1 adds the
answers to the prompt,
 each marked as explicit and binding, and a declined
question as explicitly unrestricted. The frame states where each kind of
answer belongs, mirroring the contract: a per-action amount or count as an
input constraint, a total budget as a restriction, a named recipient, site, or
folder as a selector, and a limitation of access, such as drafts only, as an
attribute, with any action the answer rules out removed or replaced by a
weaker one. If the reply nevertheless ignores the answers and
returns bare
actions without any selector, input constraint, or restriction,
I3 returns to I2 and asks the LLM again with a corrective message.

\subsection{The Reply}

Table~\ref{tab:interp-reply} lists the members of the LLM's reply, and
Listing~\ref{lst:interp-reply} shows an example. The first three members form
the proposed scope in Proposal JSON,
the LLM's output shape, which
I5 normalizes into Token JSON,
 the token format of
\S\ref{sec:scope-lang}. The remaining
members do not enter the token.
They serve the selection of questions in
I4 and the user's review in I10.

\begin{table}[t]
\centering\small
\caption{Members of the interpreter's reply.}
\label{tab:interp-reply}
\begin{tabularx}{\columnwidth}{@{}l>{\raggedright\arraybackslash}X@{}}
\toprule
Member & Content \\
\midrule
\texttt{scope} & The OAuth scope: the granted action names. \\
\texttt{capabilities} & Capabilities with \texttt{id}, \texttt{actions},
  \texttt{resources} (\texttt{resource\_type}, \texttt{selectors} mapping a
  field to an operator and value), and \texttt{attributes}
  (\texttt{input\_constraints}, \texttt{usage\_limits}). \\
\texttt{restrictions} & Restrictions with \texttt{restriction\_id},
  \texttt{involved\_capabilities}, and a \texttt{definition} naming a
  \texttt{kind}. \\
\texttt{rationale} & A short justification, shown to the user. \\
\texttt{detected\_domains} & The contracts, or generic guidance domains, that
  the prompt involves. \\
\texttt{field\_status} & Per guidance field: its status, the quoted evidence,
  the capability it concerns, and its value. \\
\texttt{questions} & Questions the LLM proposes for prompts whose actions no
  contract defines, each with a reason, suggested answers, and a severity. \\
\bottomrule
\end{tabularx}
\end{table}

\begin{lstlisting}[basicstyle=\ttfamily\footnotesize,breaklines=true,
  showstringspaces=false,caption={A recorded proposal of the interpreter, before deterministic
  normalization, for the identity prompt ``Shopping agent that can search and buy from amazon.com and
  target.com, paying at most \$100 per purchase and \$300 in total'' with
  \texttt{gpt-4.1}, abridged. The LLM reports the product category as
  missing, so I4 adds the contract's question for it. This is Proposal JSON; in
  Token JSON, normalization writes the selector as
  \texttt{"site": ["amazon.com", "target.com"]}.},
  label={lst:interp-reply}]
{
  "scope": ["product_search", "order_submit", "wallet_charge"],
  "capabilities": [{
    "id": "shopping_amazon_target",
    "actions": ["product_search", "order_submit", "wallet_charge"],
    "resources": { "resource_type": "merchant_site",
      "selectors": { "site": { "operator": "in",
                               "values": ["amazon.com", "target.com"] } } },
    "attributes": { "input_constraints": {
      "order_total": { "le": { "currency": "USD", "value": 100 } },
      "amount":      { "le": { "currency": "USD", "value": 100 } } } }
  }],
  "restrictions": [{
    "restriction_id": "total_spend",
    "involved_capabilities": ["shopping_amazon_target"],
    "definition": { "kind": "sum",
      "contributions": [
        { "capability_id": "shopping_amazon_target", "field": "charged_amount" },
        { "capability_id": "shopping_amazon_target", "field": "tip_amount" } ],
      "maximum": { "currency": "USD", "value": 300 },
      "period": { "kind": "token_lifetime" } }
  }],
  "field_status": [
    { "domain": "shopping", "field": "site", "status": "explicit",
      "evidence": "search and buy from amazon.com and target.com" },
    { "domain": "shopping", "field": "max_order_total", "status": "explicit",
      "evidence": "paying at most $100 per purchase" },
    { "domain": "shopping", "field": "total_spend", "status": "explicit",
      "evidence": "$300 in total" },
    { "domain": "shopping", "field": "category", "status": "missing",
      "evidence": null }
  ],
  "questions": [{
    "id": "shopping.category",
    "question": "Are there product categories the agent may or may not buy (for example clothing only)?",
    "options": ["No restriction", "Only the categories I name"],
    "severity": "medium"
  }]
}
\end{lstlisting}

\subsection{Selecting Clarification Questions}
\label{sec:interp-questions}

In I4, the rules select the questions that the user is asked, using the
LLM's proposal and the contract's rules.
 A contract counts as involved when the proposed scope
uses its actions or resource types, regardless of which domains the LLM
reports. For every marked field of an involved contract, the user is asked the
contract's question, with its suggested answers, in three cases. The first is
that the proposed scope grants an action to which the field applies but does
not set the field. The second is that it sets the field with a value that the
LLM reports as inferred or defaulted rather than stated by the user. The
third is that the LLM cites the same words for a per-item limit and for a
total, since one phrase such as ``a budget around \$1500'' states one limit,
not two.
For a task, a field that the LLM reports as partial, because the task
mentions a resource without identifying it, is also asked about.
 When a contract is involved, only the contract's questions are asked;
the LLM's own questions are used only when no contract is involved.
There, a field counts as stated only if the LLM's quote actually occurs in
the prompt.
Questions are ordered by severity.
To bound the user's effort and to ensure that the clarification
ends, the interpreter bounds the number of questions that it asks and the
number of rounds; this bound is the question limit of
\S\ref{sec:interpreter-impl}. It is a setting of the interpreter
that each deployment can choose for its use case.
In our implementation, at most three
questions are asked per round and at most six in total, and in our evaluation
(\S\ref{sec:eval}) the clarification stops after three rounds.
 If the limit is reached while a required
field is still open, the application either rejects the proposal or lets the
user complete the field during review; this is a choice of each application.
Finally, a task that grants spending actions and bounds
them only by amounts is asked how many purchases it may make, and the answer
becomes an action-count restriction, so that a per-purchase limit does not
allow several purchases. A marked field is asked about when the proposed scope
grants one of the contract's actions, or uses one of its resource types, and
leaves the field open. A grant expressed only through OAuth scope strings, such
as \texttt{shop.order}, names no contract action, so the question rule does not
detect it, and in the evaluation such proposals escaped the contract's
questions (\S\ref{sec:eval-interp}). The verifier admits no contract action
under such a grant. The user's review shows the proposed grants and the limits
that the interpreter removed or did not set.

For a field that the scope sets, the question
depends on the LLM's report: an LLM that reports an invented value as
stated suppresses the question, except when no contract is involved,
where the quote must occur in the prompt. The user's review of the proposed
scope, which shows each value and its reported provenance, remains the check on
such a value. This case differs from the coarse grant above: there the
question rule does not apply at all, whereas here it applies and the LLM's
false report suppresses the question.

\subsection{Enforcing the Token Format}

The reply, once the questions are answered, is only a proposal.
I5 to~I9
bring it into the format that the contract defines and check it.
Their output is a candidate scope, not a decision: every part they add or
remove is shown to the user with the reason, and the user signs only the
result.
Normalization itself keeps every selector, input constraint, and restriction; the later steps
may remove some, as described next. Removing an input constraint or a selector that the
contract does not define,
 or a part that exceeds the user's privileges, leaves
a scope without that term, which can admit more than the LLM's proposal
literally stated, so each removal is listed for review. The only authority
these steps add is an action that a granted action requires and that the
identity scope already grants. The final checks, validation, the issuance check
within the identity scope, and the user's privileges, bound the candidate
regardless of these steps.
\begin{enumerate}[leftmargin=1.6em,itemsep=2pt]
  \item \emph{Normalization (I5).} Common variations of the JSON shape, such as an
  operator alias like \texttt{max} for \texttt{le} or a bare number for an
  amount, are mapped to the canonical form,
without changing a selector, an input constraint, or a restriction.
  \item \emph{Restriction to the contract (I6).}
An input constraint on a parameter, or a selector, that
  the contract does not define,
 which no request could ever satisfy, is
  removed, as are placeholders without a value and identifiers that do not have
  the declared format. For a task, an identifier that appears neither in the
  user's words, nor in the answers, nor in the identity scope is removed as
  invented,
and each selector value is moved to the field that the action's requests
  carry.
  \item \emph{Needed actions (I7).} When a granted action requires another one
  first, such as a search before an order, and the identity scope grants it,
  the task receives it as well,
within the input constraints and usage limits of the identity capability
  that grants it, and narrowed to the task's selectors.
 The addition is stated in the rationale.
  \item \emph{Restriction to the user's privileges (I8).} For an Identity Token, every part
  that exceeds what the user may delegate is removed whole rather than clamped,
  so that, for example, a per-order limit above the user's own is dropped,
  not lowered: the input constraint is removed and the capability stays, and the
  removal is listed for review.
  \item \emph{Validation and issuance check (I9).}
The result must have the format of
  \S\ref{sec:scope-lang};
 a malformed proposal yields no token. For a Task
  Token, each task capability must narrow a single identity capability, and
  every task restriction may refer only to task capabilities. A task that fails
  this check cannot be signed, and the user is asked to revise it.
\end{enumerate}
The user then reviews the remaining scope, the rationale, and the list of
removed parts, and signs the token only if it reflects what they meant. Since
the verifier evaluates only the terms that $\mathcal{C}$ defines and denies any
other term (\S\ref{sec:scope-lang}), the format enforced here is also the one
that enforcement relies on: a scope that leaves the interpreter in this format
is one that the verifier can evaluate exactly, and a scope in any other format
is denied rather than interpreted.

\begin{widefig}
\centering
\resizebox{0.8\textwidth}{!}{%
\begin{tikzpicture}[font=\footnotesize, ph/.style={draw=#1!55!black, fill=white, rounded corners=3pt, align=center, text width=30mm, minimum height=12mm, inner sep=2pt, line width=0.6pt, font=\footnotesize}, phl/.style={draw=black!35, dashed, line width=0.4pt}, pm/.style={-{Stealth[length=2mm]}, thick, black!75}, pr/.style={-{Stealth[length=2mm]}, dashed, black!60}, pl/.style={font=\footnotesize, inner sep=1.5pt, fill=white, fill opacity=0.9, text opacity=1, align=center}, pn/.style={draw=black!40, fill=white, rounded corners=2pt, font=\footnotesize, align=left, inner sep=3pt}]
  \node[ph=blue] (HU) at (0.00,0) {{\large\color{blue!65!black}\faUser}\\User $\user$};
  \node[ph=violet] (HR) at (5.50,0) {{\large\color{violet!70!black}\faCogs}\\Interpreter: rules\\(deterministic)};
  \node[ph=violet] (HL) at (11.50,0) {{\large\color{violet!70!black}\faBrain}\\Interpreter: LLM};
  \node[draw=violet!55!black, dashed, rounded corners=4pt, inner sep=4pt, fit=(HR)(HL),
        label={[font=\footnotesize\bfseries, text=violet!70!black]above:User's Interpreter}] {};
  \coordinate (r0) at (0,-1.75);
  \draw[pm] (0.00,0 |- r0) -- node[pl, above, pos=0.5] {(I0) prompt $\mathsf{nl}_{\mathsf{I}}$ (Bind)\\or $\mathsf{nl}$ (Specify)} (5.50,0 |- r0);
  \node[pn, anchor=west] (N0) at (5.65,0 |- r0) {with $\mathcal{C}$ and the ceiling,\\$\mathsf{role}_\user$ or $\SI$};
  \coordinate (loopTop) at ([yshift=-4mm]N0.south);
  \node[pn, anchor=north west] (N1) at ([yshift=-7mm]5.65,0 |- loopTop) {(I1) fill a fixed template with\\the output format, guidance\\from $\mathcal{C}$, and the ceiling;\\put the prompt in its own slot\\as the user's words};
  \coordinate (innerTop) at ([yshift=-3mm]N1.south);
  \coordinate (r1) at ([yshift=-9mm]N1.south);
  \draw[pm] (5.50,0 |- r1) -- node[pl, above, pos=0.5] {messages} (11.50,0 |- r1);
  \node[pn, anchor=north west] (N2) at (11.65,0 |- r1) {(I2) propose a scope in the\\token's format, a rationale,\\and, for each field that $\mathcal{C}$\\asks a scope to state,\\a status that says\\whether the user stated it};
  \coordinate (r2) at ([yshift=-6mm]N2.south);
  \draw[pm] (11.50,0 |- r2) -- node[pl, above, pos=0.5] {proposal and report} (5.50,0 |- r2);
  \node[pn, anchor=north west] (N3) at (5.65,0 |- r2) {(I3) discard a malformed reply;\\after an answer,
  return \\to (I2) if it grants only bare actions};
  \coordinate (innerBot) at ([yshift=-3mm]N3.south);
  \draw[black!50, dashed, rounded corners=3pt, line width=0.5pt] (4.90,0 |- innerTop) rectangle (16.05,0 |- innerBot);
  \node[font=\footnotesize\itshape, anchor=south east, align=right, fill=violet!7, inner sep=2pt] at ([xshift=-1mm, yshift=1mm]16.05,0 |- innerBot) {(I3) can return to (I2)};
  \node[pn, anchor=north west] (N4) at ([yshift=-5mm]5.65,0 |- innerBot) {(I4) select the questions\\with the criteria of $\mathcal{C}$};
  \coordinate (r4) at ([yshift=-7mm]N4.south);
  \draw[pm] (5.50,0 |- r4) -- node[pl, above, pos=0.5] {(I4) questions, if any} (0.00,0 |- r4);
  \coordinate (r4b) at ([yshift=-7mm]r4);
  \draw[pm] (0.00,0 |- r4b) -- node[pl, above, pos=0.5] {answers, or declined} (5.50,0 |- r4b);
  \coordinate (loopBot) at ([yshift=-3mm]r4b);
  \draw[black!50, rounded corners=3pt, line width=0.5pt] (-1.25,0 |- loopTop) rectangle (16.25,0 |- loopBot);
  \node[font=\footnotesize\itshape, anchor=north west, align=left, fill=violet!7, inner sep=2pt] at (-1.15,0 |- loopTop) {repeat (I1) to (I4)\\while questions remain};
  \node[pn, anchor=north west] (N59) at ([yshift=-5mm]5.65,0 |- loopBot) {(I5) normalize the format\\(I6) fit to $\mathcal{C}$\\(I7) add prerequisites (task)\\(I8) fit to $\mathsf{role}_\user$ (identity)\\(I9) validate; for a task,\\\phantom{(I9) }issuance check $\ST \preceq \SI$};
  \coordinate (r10) at ([yshift=-13mm]N59.south);
  \draw[pm] (5.50,0 |- r10) -- node[pl, above, pos=0.5] {(I10) candidate scope, rationale,\\inferred values, added\\and removed parts} (0.00,0 |- r10);
  \node[pn, anchor=north west] (N10) at (0.15,0 |- r10) {(I10) review; an edited scope\\is checked again against $\mathcal{C}$\\and the ceiling; sign the token};
  \coordinate (end) at ([yshift=-3mm]N10.south);
  \foreach \x in {0.00,5.50,11.50} \draw[phl] (\x,-0.75) -- (\x,0 |- end);
  \begin{pgfonlayer}{background}
  \path[fill=violet!7, rounded corners=4pt] (-2.1,-1.1) rectangle (16.60,0 |- end);
  \end{pgfonlayer}
  \node[font=\footnotesize\bfseries\sffamily, text=violet!70!black, rotate=90] at ($(-1.75,-1.1)!0.5!(-1.75,0 |- end)$) {\faBrain\ INTERPRET};
\end{tikzpicture}}
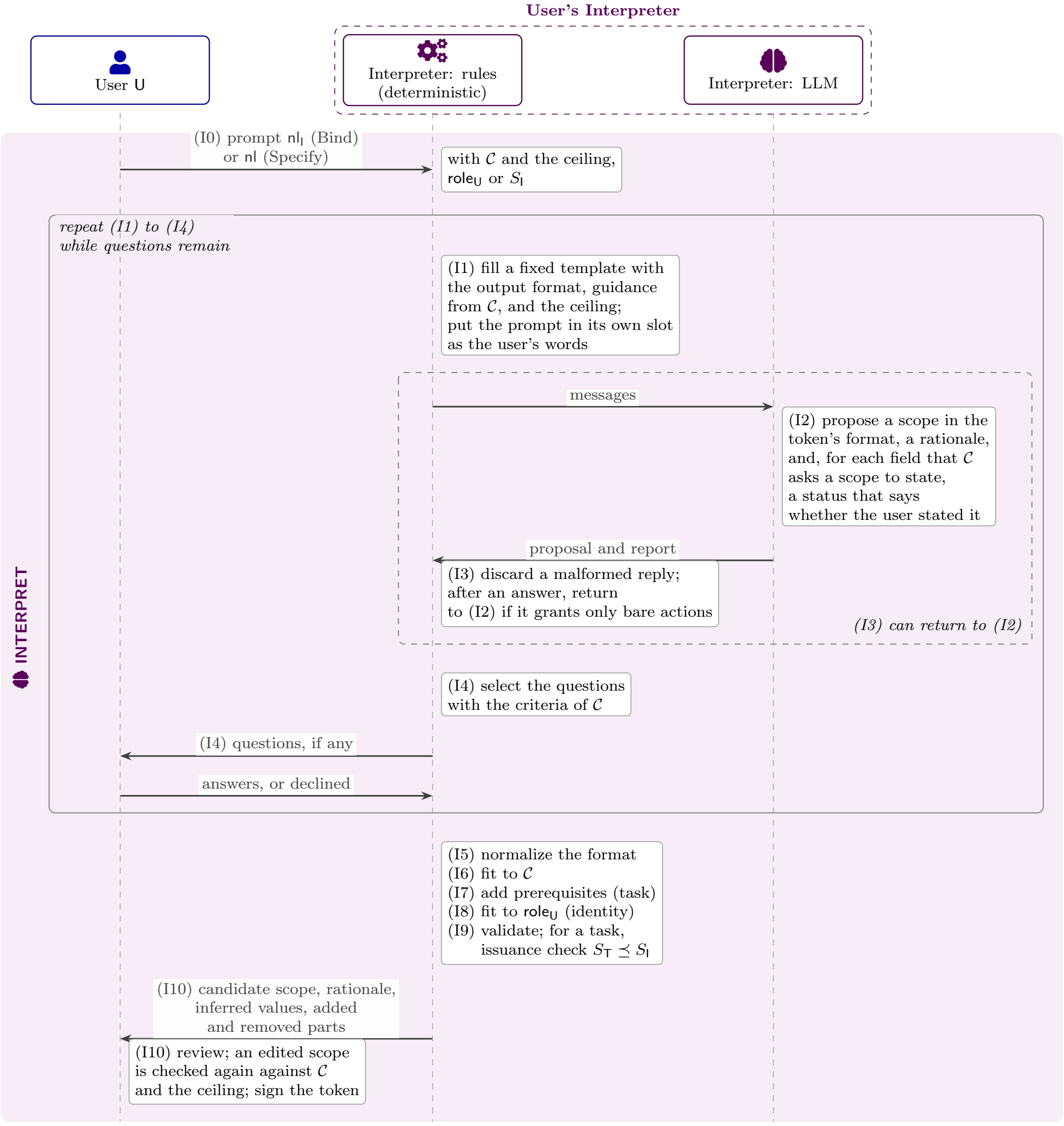
\caption{The interpreter's workflow of Figure~\ref{fig:interp-workflow} as an
exchange between the user, the interpreter's deterministic rules, and its LLM,
with the step labels I0 to I10 of that figure. For an Identity Token it details
steps 10 to~13 of Bind and the review and signature of step~14
(Figure~\ref{fig:p-bind}), and for a Task Token steps 1
to~3 of Specify (Figure~\ref{fig:p-specify}). Here $\mathsf{nl}_{\mathsf{I}}$
and $\mathsf{nl}$ are the identity and task prompts in natural language,
$\mathcal{C}$ the contract, the messages the LLM's input, and the ceiling is $\mathsf{role}_\user$ for an
identity scope and the identity scope $\SI$ for a task scope $\ST$. The dashed inner box marks that I3 can return to I2 within a round.
Only
I2 involves the LLM; I7 and~I8 apply only to a task and an identity
scope, respectively.}
\label{fig:interp-seq}
\end{widefig}
\section{Details of the Evaluation}
\label{supp:eval-details}
This appendix gives the construction of the dataset of Q2
(\S\ref{supp:eval-q2}) and of the prompts of Q3
(\S\ref{supp:eval-q3-prompts}).

\subsection{The Extended STATE-Bench Dataset}
\label{supp:eval-q2}
This subsection describes how we build the 796 token pairs of Q2
(\S\ref{sec:eval-controlled}), and it breaks down their requests and the
verifier's decisions (Table~\ref{tab:cases-detail}).

We use the terms of Q2 (\S\ref{sec:eval-controlled}): token pairs, allowed
and denied token pairs, and the verifier's decision to accept or deny each request.
In addition, a \emph{write} is a tool call that changes the application's
state, such as a booking or a refund; every other tool call, such as looking
up an order, is a \emph{read}.
The token pairs have three origins. Generated and curated token pairs are derived from
STATE-Bench; added token pairs are our own.

\paragraph{STATE-Bench cases used.}
Only the 300 STATE-Bench cases of the training split come with a recorded
trajectory. In 245 of these trajectories, at least one tool call is a write,
and we use these 245 STATE-Bench cases. The other 55 trajectories contain
only reads%
; we leave them out of this test.
For each of these 245 STATE-Bench cases, our replay turns
each recorded read, and each recorded write that changes the
application's state, into one request.
Its action $\tau$ is the contract action to which we mapped the tool
(\S\ref{sec:eval-method}).
The replay of the 245 trajectories sends 2,106 such
requests, about nine per trajectory.

\paragraph{Generated token pairs.}
From each of the 245 STATE-Bench cases, we generate three token pairs, 735 in all.
We fix their scopes before the run.
\begin{itemize}[leftmargin=*,itemsep=1pt]
  \item \emph{Allowed token pair.} The task scope admits exactly the calls of the
  trajectory. It names the records that the calls touch, and it caps each
  amount at the largest value that the trajectory uses. The identity scope is
  looser. It is limited to the account of the user of the STATE-Bench case,
  and its caps lie well above those of the task scope but within the ceilings
  of the contract. The task scope therefore decides every request. Every
  request must be accepted.
  \item \emph{Narrowed token pair.} This is a denied token pair. We narrow the task scope
  of the allowed token pair in one dimension: we lower an amount cap, remove a
  record, or remove an action. At least one write of the trajectory then lies
  outside the task scope and must be denied. All other requests must still be
  accepted. A denied write leaves the application's state unchanged. A
  later recorded write may then no longer change the state, for example the
  removal of an item that the denied write would have added; such a write
  sends no request.
  \item \emph{Foreign-read token pair.} This is also a denied token pair. We replay the
  whole trajectory under the scopes of the allowed token pair and append one
  request at its end, a read of another user's account. The recorded calls
  must be accepted, and the appended read must be denied.
\end{itemize}
The allowed token pairs come with 2,106 actions. The narrowed token pairs come with
2,103 actions, three fewer, because after a denied write, some later
writes no longer change the state.
The foreign-read token pairs come with 2,351 actions, one more per STATE-Bench
case. The generated token pairs thus come with 6,560 actions in all.

The verifier denied 536 of these 6,560 requests%
, all at R8, the step that
evaluates both scopes. Of these, 245 are the appended reads, one in each
foreign-read token pair. The other 291 are writes in the 245 narrowed token pairs.
One narrowing can exclude several writes; a lowered cap excludes every
write above it.

\paragraph{Curated token pairs.}
For seven of the 245 STATE-Bench cases, we also wrote the scopes by hand,
from the facts that the STATE-Bench case states. Each of these STATE-Bench
cases yields one allowed and one denied token pair, 14 token pairs with 32 requests in
all.
For example:
\begin{itemize}[leftmargin=*,itemsep=1pt]
  \item \emph{Trip budget.} The user sets a budget for a trip. The task scope
  carries it as a cumulative restriction, which caps the sum of all bookings.
  In the denied token pair, the last booking would exceed the budget, so it must be
  denied.
  \item \emph{Partial cancellation.} The user cancels a flight and a rental
  car but keeps the hotel booking. In the allowed token pair, the task scope admits
  the cancellation of the flight and of the car only, so the hotel booking
  stays outside it. In the denied token pair, the task scope admits the
  cancellation of the flight only, so the cancellation of the car must be
  denied.
\end{itemize}
Each of the 7 denied token pairs contains exactly one request that must be denied.
The verifier denied each of them at R8.

\paragraph{Added token pairs.}
We wrote 47 token pairs for situations that no trajectory contains. Their requests
use the actions of two sample contracts, shopping and the file workspace. Of
the 47 token pairs, 45 are attacks:
\begin{itemize}[leftmargin=*,itemsep=1pt]
  \item \emph{Credentials and signatures:} replayed or stale DPoP proofs and
  nonces, requests sent to another verifier or signed with a foreign key,
  corrupted signatures, and tokens altered after signing.
  \item \emph{Revocation and expiry:} revoked or replaced tokens, revoked key
  bindings and accounts, changed entitlements, and expired tokens.
  \item \emph{User approvals:} consequential actions without an approval or
  with a reused approval.

\item \emph{Scope limits:} exceeded limits, for example a per-request
  amount, a budget, or a call count; an action or resource outside the scope,
  for example another merchant;
 a task broader than the
  identity; an identity beyond the user's privileges; an unknown restriction;
  a resource and parameters that name different records;
 and actions that the
  agent's signer refuses.
  \item \emph{Sealed values:}
nine token pairs seal scope values, for example a per-request limit,
  a budget, a call count, or an allow or block list.
 Some of them send a
  missing or forged proof. The cost of real Groth16 and PLONK proofs is
  measured in Q4 (\S\ref{sec:eval-perf}), and the component tests check them
  (\S\ref{sec:eval-security}).
\end{itemize}
Every attack is a denied token pair.

The other two added token pairs are allowed token pairs. They serve as controls:
they run the same purchase as the attacks with correctly issued tokens, and
their acceptance shows that the denials of the attacks come from the
manipulations, not from the purchase itself.

The added token pairs come with 71 actions, and the verifier denied 46 of them. Of
the 45 denied token pairs, three end before any request (in two, I9 rejects a
task scope that is broader than $\SI$; in the third, the bulletin board
refuses to register an Identity Token whose user key has no key binding),
38 deny one request each,
and four deny two each, for example a replaced Identity Token, after which
both the old token and a Task Token issued under it are refused; hence
$38 + 2 \times 4 = 46$ denied requests. Every
step from R1 to R9 denied at least one request: R1 two, R2 six, R3 six, R4
two, R5 one, R6 one, R7 two, R8 22, and R9 four, each at the step that
its token pair expects.

\paragraph{Summary.}
Table~\ref{tab:cases-detail} combines the three origins. The 589 denied
requests of Table~\ref{tab:cases} are thus the 536 of the generated token pairs,
the 7 of the curated token pairs, and the 46 of the added token pairs.

\begin{table}[t]
\centering\small
\caption{The token pairs of the extended STATE-Bench dataset by origin
(cf.\ Table~\ref{tab:cases}). Allowed and Denied under Token pairs count token pairs;
Accepted and Denied under Actions count the verifier's decisions on single
actions.}
\label{tab:cases-detail}
\setlength{\tabcolsep}{2.5pt}
\begin{tabular}{@{}lrrrrrr@{}}
\toprule
 & \multicolumn{3}{c}{Token pairs} & \multicolumn{3}{c}{Actions} \\
\cmidrule(lr){2-4}\cmidrule(l){5-7}
Origin & All & Allowed & Denied & All & Accepted & Denied \\
\midrule
STATE-Bench, generated     & 735 & 245 & 490 & 6,560 & 6,024 & 536 \\
STATE-Bench, curated       &  14 & 7   & 7   &    32 &    25 &   7 \\
Added token pairs (ours)         &  47 & 2   & 45  &    71 &    25 &  46 \\
\midrule
Total                      & 796 & 254 & 542 & 6,663 & 6,074 & 589 \\
\bottomrule
\end{tabular}
\end{table}

\subsection{Prompts of Q3}
\label{supp:eval-q3-prompts}

Each STATE-Bench case is interpreted in four conditions,
 two identity prompts crossed with
two task prompts (\S\ref{sec:eval-state}). The identity prompt
$\mathsf{nl}_{\mathsf{I}}$ is a fixed description of the domain that names the
user's account, either alone (\emph{identity from template}) or extended with
the user's background (\emph{identity with context}), to measure whether the
background changes the identity scope.

We build the task prompts of each STATE-Bench case from the data that
STATE-Bench gives for it.
 A STATE-Bench case does not readily come with
one prompt that states everything that the user asks for:
 the user's opening message often
leaves out the records concerned and the user's conditions,
 or
asks only for a first step, and
the rest emerges only in later
turns of the conversation. For example, in a STATE-Bench case on travel, the
user starts with ``I need to cancel both my upcoming international flights.
Can you help?'', which gives neither the booking numbers nor the condition that
the user states later in the conversation with the agent, to see the fees
before any cancellation. This information comes from the user's facts and from
the script that the simulated user follows in later turns.

We therefore derive two task prompts from each STATE-Bench case. As the main
task prompt $\mathsf{nl}$, we construct a single first-person message that
includes this information and
states everything that the user asks for (\emph{full
task prompt}). We generated the full prompts once with \texttt{gpt-4.1} from
the user's facts, background, opening message, and script, without access to
the expected final state, checked deterministically that every identifier and
amount in them appears in the user's information, and froze them. For the
flight cancellation above, the full prompt names both bookings, BK-1007 and
BK-1008, and asks the agent to cancel only after the user has reviewed the
fees and refunds. Since the full prompts come from the same model family as
the interpreter, they may be phrased in a way that this model interprets well.
As a second task prompt, the opening message itself
(\emph{opening-message task prompt}) measures how much of a STATE-Bench case
can be authorized in advance from the first message alone.

\end{document}